\documentclass[11pt,a4paper]{article}
\usepackage[margin=2.1cm]{geometry}
\usepackage{amsmath,amssymb}
\usepackage[dvipsnames]{xcolor}
\usepackage{booktabs,adjustbox,array}
\usepackage{enumitem}
\usepackage[colorlinks=true,linkcolor=blue!50!black,citecolor=blue!50!black,urlcolor=blue!50!black]{hyperref}
\usepackage{titlesec}
\usepackage{graphicx}
\usepackage{cite}
\titleformat{\section}{\large\bfseries}{\thesection.}{0.5em}{}
\titleformat{\subsection}{\normalsize\bfseries}{\thesubsection}{0.5em}{}
\setlist{itemsep=0.15em,topsep=0.25em}
\numberwithin{equation}{section}
\newcommand{\vk}{\mathbf k}
\newcommand{\vq}{\mathbf q}
\newcommand{\vp}{\mathbf p}
\newcommand{\vv}{\mathbf v}
\newcommand{\vQ}{\mathbf Q}
\newcommand{\tv}{\tilde{\mathbf v}}
\newcommand{\geff}{g_{\rm eff}}
\newcommand{\gpk}{g_{\rm pk}}
\newcommand{\GG}{G^RG^A}
\newcommand{\ImV}{\operatorname{Im}V^R}
\newcommand{\eps}{\epsilon}
\newcommand{\Tst}{T^{*}}
\newcommand{\evh}{\epsilon_{\rm vH}}
\newcommand{\ph}{p_{\rm h}}
\renewcommand{\Re}{\operatorname{Re}}
\renewcommand{\Im}{\operatorname{Im}}
\newcommand{\cP}{\mathcal P}
\newcommand{\cQ}{\mathcal Q}
\newcommand{\cE}{\mathcal E}
\newcommand{\vU}{\mathbf U}
\newcommand{\dfe}{\Big(-\frac{\partial n_F}{\partial\eps}\Big)}

\title{Fermi liquid conductivity with vertex corrections for cuprate-like
 metals}
\date{\number\day~\ifcase\month\or January\or February\or March\or April\or May\or June\or July\or August\or September\or October\or November\or December\fi~\number\year}
\author{George Kastrinakis\thanks{E-mail: kast@iesl.forth.gr; giwkast@gmail.com}\\[0.4em]
  {\small Institute for Electronic Structure and Laser (IESL),}\\
  {\small Foundation for Research and Technology-Hellas (FORTH),}\\
  {\small N.\ Plastira 100, Vassilika Vouton, GR-70013 Iraklio, Crete, Greece}}

\begin{document}
\maketitle
\begin{abstract}
  In the Fermi liquid regime, we calculate the conductivity of cuprate-like
  metals in 2D with vertex corrections for finite temperature $T$. We include
  the Aslamazov--Larkin terms and weak disorder. The electron-electron
  interaction is energy-dependent and peaked at the four points
  $\vQ=(\pm d,\pm d)$, $d=\pi/2$--$\pi$. We consider two forms of it,
  $V_A$, a sum of four Lorentzian peaks, and $V_B$, a single periodic term.
  The quasi-particle scattering rate goes like $T^p$, $p=1$--$2$. We present a
  formal solution for the current vertex equation,
  and three different approximate algebraic solutions of it, which we call
  1, 2, and 3. We show that the resistivity varies like $T^n$,
  with $n=p+\delta n$, both via algebraic analysis and through numerical
  calculations. We elaborate on $\delta n$, and present concrete
  cases with $|\delta n|/p\le 0.05$ for the average of $n$ over $\ln T$,
  and $|\delta n|/p\le0.06$ for its average over $T$.
  The exact numerical solution of the vertex equation is the reference for all
  results; Solution 3 is the most accurate among the approximate algebraic
  forms for the conductivity at $d\ge0.85\pi$ and hole doping $\ph=0.20$, $0.30$.
\end{abstract}
\section{Introduction}\label{sec:intro}

The in-plane resistivity of the hole-doped cuprates changes its temperature $T$
dependence systematically with doping. In La$_{2-x}$Sr$_x$CuO$_4$ it is linear
in $T$ near optimal doping and follows a power law close to $T^{1.5}$ in the
overdoped range $x>0.2$, up to 1000~K \cite{takagi}.
Over a wide overdoped
range it is described by $\rho_0+\alpha_1T+\alpha_2T^2$, with a linear term
that persists far from optimal doping \cite{cooper}.
Tl$_2$Ba$_2$CuO$_{6+\delta}$ displays a resistivity which changes continuously
with doping from $T$-linear at optimal doping to $T^2$ in the overdoped regime, up to temperatures exceeding 300~K
\cite{kubo}.
A $T$-linear resistivity is found in several cuprates
\cite{legros}. Angle-resolved photoemission (ARPES) measures
the quasi-particle scattering rate directly.
In optimally doped Bi$_2$Sr$_2$CaCu$_2$O$_{8+\delta}$, Valla et al.\ found
that $\Im\Sigma$ along the nodal direction is linear in $T$ and in the binding
energy $\epsilon$ \cite{valla99}. The linear temperature dependence
extends over most of the Fermi surface, with a rate that is strongly
anisotropic and smallest at the node \cite{valla00,yuso}.

Actually these ARPES experimental results for the scattering rate
in the normal state were predicted, for the most part, as far as the linearity
in $\max\{T,\epsilon\}$ is concerned (in proper ranges), in our
eprint \cite{kas97}, contained also in our \cite{kas00}. We note that the
gradual crossover from $T^2$ to $T$-linear is a natural behavior of the
scattering rate and resistivity of a Fermi liquid. The coexistence of these terms can be
modelled by a single $T^p$ term, $1<p<2$. With this in mind we present our
calculations with $p=1,1.5,2$ below.
After the superconducting state experiments were
published, we showed that these results for the scattering rate also hold for the $d$-wave state,
but {\it not} for the $s$-wave state \cite{kas05}. Related theoretical results
were later obtained inter alia in \cite{gril1}, \cite{gril2}, \cite{gril3},
\cite{feng}, \cite{jiang}, \cite{curr}, \cite{pelz}, \cite{gril4}, \cite{deve}.

The resistivity and the quasi-particle scattering rate need not have the same
temperature dependence. The conductivity is set by the transport rate,
which follows from the current vertex, not by the rate of the quasi-particles
alone. The vertex obeys a Bethe--Salpeter equation, whose irreducible
vertex must be derived from the self-energy for the scheme to be
conserving \cite{bk}; it contains the exchange (Maki--Thompson) term
and the Aslamazov--Larkin (AL) terms \cite{al}. In a Galilean-invariant
system, collisions that conserve momentum do not relax the current
\cite{pym}. In the Kubo formula, with the self-energy and the vertex
corrections treated consistently, the $T^2$ resistivity from normal
scattering then vanishes \cite{yy86}; for the present scheme the exact
cancellation of the exchange and AL terms in a parabolic band is shown in
Appendix~\ref{sec:parab}. The resistivity then comes only from umklapp
processes, from the band structure (including non-convex or multiply
connected Fermi surfaces) and from disorder \cite{pym}. With an anisotropic
rate, with hot spots, the weakly scattered regions of the Fermi surface
carry a large part of the current, and the disorder rate limits their
contribution. Further, the analytic continuation of the vertex to real
energies \cite{eli} mixes the RA and RR sectors. The exponent of
$\rho(T)$ thus depends on the anisotropy of the rate, on the momentum
dependence of the interaction, on the band and on the disorder, and need
not equal the exponent of the rate.

Previous calculations of the conductivity with vertex corrections in this
context include those of Kontani, Kanki and Ueda (KKU) \cite{kku}, with the
FLEX approximation near an antiferromagnetic instability, and of Maebashi
and Varma (MV) \cite{mv}, with quantum critical fluctuations of the
quantum XY model, and the memory-matrix method. MV include the AL terms. KKU neglect
them in their main calculation, and estimate them in their Appendix~B.
A comparison with these two works is deferred until Section~\ref{sec:comp}.

Here we calculate the conductivity of a two-dimensional cuprate-like metal for
an interaction peaked at $\vQ_i=(\pm d,\pm d)$, in two forms $V_A$ and $V_B$, non-critical for $c>0$ and critical as $c\to0$, with the exchange
and AL vertex corrections, the latter reduced to first order in the
interaction following Ref.~\cite{cbe}. We follow the route of our previous
work in Ref.~\cite{kas18}. The scattering rate is $S=s_0+bT^p$, $p=1$--2,
generated by the same interaction. Inter alia, this work aims at
elucidating the relation between the exponent $n$ of $\rho(T)$ and $p$.

The paper is organized as follows. Section~\ref{sec:model} introduces the
model: band, interaction, scattering rate and parameters.
Section~\ref{sec:diag} sets
up the Kubo formula, Ward's identity and the current vertex equation with the
exchange and AL terms. Section~\ref{sec:cont} continues it to real
energies and reduces the AL terms to first order in $V$. Overall, our
present approach is similar to our work on weakly disordered metals close
to quantum critical point with $V(q,\omega)$ peaked at $q=0$ \cite{kas18}.
Section~\ref{sec:closed} gives the energy integrals of the kernels in closed form.
Section~\ref{sec:final} gives the final formulae for the conductivity, the
full solution of the vertex equation and the three approximate local forms 1,
2 and 3 (hybrid). Section~\ref{sec:np} determines the exponent $n$ and its relation
to $p$. Subsections~\ref{sec:boltz}--\ref{sec:nV} contain an analysis
exclusively for Solution 1. Subsection~\ref{sec:npic} contains a detailed discussion of the
{\it conditional proximity} of the two exponents $n$ and $p$. Section~\ref{sec:dres3} gives results for $\ph=0.30$, $p=1$ as
a function of $d$. Section~\ref{sec:comp} compares with MV and KKU, and
Section~\ref{sec:overview} is the Overview. Appendix~\ref{sec:mu} gives
the chemical potential $\mu(T)$. Appendix~\ref{sec:poles} shows why the
pole terms of the contour equation vanish. Appendix~\ref{sec:WRRapp}
derives the RR/AA terms of the vertex equation: the velocity renormalization $\nabla_{\vk}\Re\Sigma$, which is kept, and thermal-window terms, which are small and are
neglected. Appendix~\ref{sec:flex} demonstrates how the reduction of the AL terms to
first order in $V$ works in FLEX. Appendix~\ref{sec:parab} shows the exact cancellation of the
exchange and AL terms for a parabolic band. Appendix~\ref{sec:rate} computes
the scattering rate generated by $V$. Appendix~\ref{sec:numconv} describes the
numerical convergence of the vertex equation. Appendix~\ref{sec:res3} presents
$\rho(T)$ data for $\ph=0.30$ and $p=1$, which do {\it not} fit the
criteria of Tables~\ref{tab:repT1} and \ref{tab:repT1B}, and $\rho(T)$ from
Solution 1 for the cases of Figures~\ref{fig:wide1}--\ref{fig:wide3B}. Finally, Appendix~\ref{sec:dres} presents
the results for $\ph=0.20$, $p=2$ as a function of $d$.

\section{Model}\label{sec:model}

The model is a two-dimensional tight-binding metal ($t=1$, $t'=-0.2$, $t''=0.1$) with Lorentzian-broadened electrons. The electrons are coupled to an overdamped mode $V$, in one of two forms $V_A$ and $V_B$, peaked at $\vQ_i=(\pm d,\pm d)$, non-critical for $c>0$, and they supply all of its damping. Units: $\hbar=k_B=e=1$, lattice constant 1, energies in units of $t$; the parameter $c$ of $V$ is dimensionless.

\subsection{Band}\label{sec:band}
\begin{figure}[!htb]
\centering
\begin{minipage}[t]{0.485\linewidth}
\centering
\includegraphics[width=\linewidth]{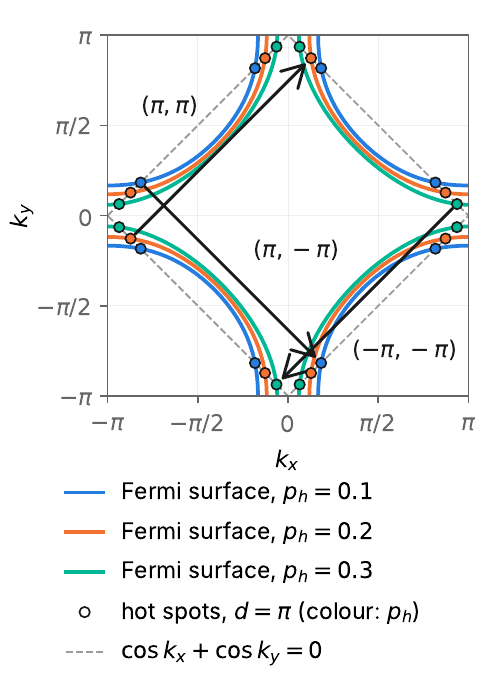}
\caption{Fermi surfaces $\xi_{\vk}=0$ at $T=0$ for $\ph=0.10$, $0.20$ and $0.30$ (band (\ref{eq:band}), $\mu(0)$ of Table~\ref{tab:band}), in the zone
  $-\pi\le k_x,k_y\le\pi$ centred on $(0,0)$; each surface is closed around
  the zone corner $(\pi,\pi)$. Dots: the eight hot spots of each doping for
  $d=\pi$, in the colour of its Fermi surface, where $\vk$ and $\vk+\vQ$,
  $\vQ=(\pi,\pi)$, both lie on the Fermi surface; since
  $\xi_{\vk+\vQ}-\xi_{\vk}=4t(\cos k_x+\cos k_y)$, they lie on the line
  $\cos k_x+\cos k_y=0$ (dashed). In the first quadrant they lie at
  $(0.58,2.57)$, $(0.40,2.74)$ and $(0.20,2.94)$ for $\ph=0.10$, $0.20$, $0.30$, and at the points obtained by $k_x\leftrightarrow k_y$ and sign changes;
  with increasing $\ph$ they move towards $(0,\pm\pi)$ and $(\pm\pi,0)$.
  Each arrow joins one pair of hot spots of one doping; it is labelled by
  the wave vector $\vQ_i=(\pm\pi,\pm\pi)$ that joins the pair within the
  zone. At $d=\pi$ the four $\vQ_i$ differ by reciprocal-lattice vectors
  and are the same vector $\vQ=(\pi,\pi)$. Generated by Claude Opus.}
\label{fig:fs}
\end{minipage}\hfill
\begin{minipage}[t]{0.485\linewidth}
\centering
\includegraphics[width=\linewidth]{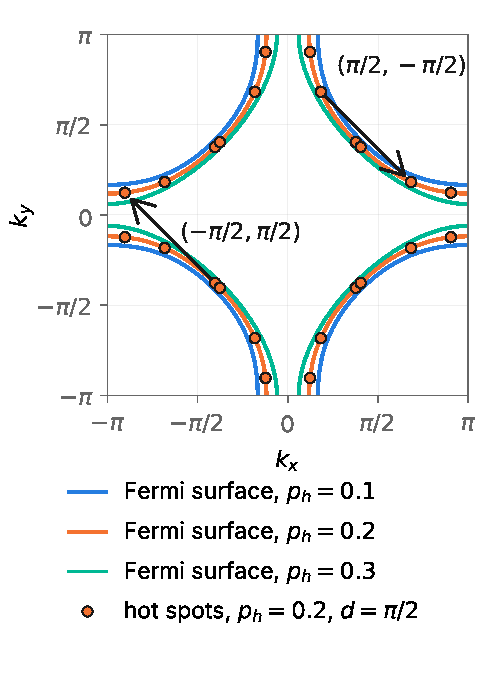}
\caption{As Figure~\ref{fig:fs}, for $d=\pi/2$: the Fermi surfaces of $\ph=0.10$, $0.20$, $0.30$, and the hot spots of $\ph=0.20$ (dots), the points $\vk$
  on the Fermi surface for which $\vk+\vQ_i$ also lies on it for one of the
  four distinct vectors $\vQ_i=(\pm\pi/2,\pm\pi/2)$. There are 24 hot spots,
  {\it six per quadrant}, vs.\ eight at $d=\pi$; the partner $\vk+\vQ_i$
  of each is itself one of the 24. They are of two kinds. (i) Two of the six
  in each quadrant have their partner in the same quadrant: in the first
  quadrant $(0.58,2.15)$ and $(2.15,0.58)$, joined by $\vQ_i=(\pi/2,-\pi/2)$
  (upper-right arrow). (ii) The other four have their partner in a
  neighbouring quadrant: in the first quadrant $(1.27,1.18)$ and $(2.84,0.39)$
  pair with points in the fourth quadrant, $(1.18,1.27)$ and $(0.39,2.84)$
  with points in the second. The lower-left arrow, $\vQ_i=(-\pi/2,\pi/2)$,
  joins $(-1.27,-1.18)$ in the third quadrant to $(-2.84,0.39)$ in the second. Generated by Claude Opus.}
\label{fig:fs2}
\end{minipage}
\end{figure}

All energies are in units of the nearest-neighbour hopping $t$; we take $t=250$~meV. The band is
\begin{equation}
\begin{gathered}\varepsilon_{\vk}=-2t(\cos k_x+\cos k_y)-4t'\cos k_x\cos k_y-2t''(\cos 2k_x+\cos 2k_y),\\ \xi_{\vk}=\varepsilon_{\vk}-\mu(T),\qquad t'=-0.2,\ t''=0.1 ,\end{gathered}
\label{eq:band}
\end{equation}
where $\mu(T)$ is the chemical potential. The van Hove saddle points
$(0,\pm\pi)$, $(\pm\pi,0)$ lie at the band energy
$\evh=\varepsilon_{(0,\pi)}=4t'-4t''=-1.2t$, below $\mu$ at every doping
computed. The value $t'/t=-0.2$ lies within the range obtained from
band-structure calculations for hole-doped cuprates \cite{pav}. The electron
density is
\begin{equation}
n_e=2\sum_{\vk}n_{\vk},\qquad n_{\vk}=n_F(\xi_{\vk}),\qquad \ph=1-n_e,
\label{eq:density}
\end{equation}
with $n_{\vk}$ the fermionic occupation factor and the factor 2 for spin; at fixed $\ph$, (\ref{eq:density}) fixes $\mu(T)$ at every $T$ (Appendix~\ref{sec:mu}). The Fermi surface is a closed contour around
$(\pi,\pi)$. Figures~\ref{fig:fs} and \ref{fig:fs2} show the
Fermi surfaces
for $\ph=0.10$, $0.20$, $0.30$, along with the hot spots for $d=\pi$ and $\pi/2$.

\begin{table}[h]
\centering\small
\caption{Band quantities at $T=0$. $\evh-\mu$ is the energy of the van Hove singularity measured from $\mu$; $\Tst=(\mu-\evh)/4$ (\ref{eq:Tstar}) \cite{kas00}; $N(0)=\sum_{\vk}\delta(\xi_{\vk})$ per spin; $\Phi=\sum_{\vk}\delta(\xi_{\vk})(v^x_{\vk})^2$; $v_h$ is the magnitude of the hot-spot velocity at $d=\pi$, the same at all hot spots; $\Pi_1$ is the hot-spot sum (\ref{eq:damp}); $\geff$ is for $\omega_0=0.2t$, for $V_A$ and $V_B$ alike; it does not depend on $c$. The last column is the static peak height $V(\vQ,0)=\geff/c^2$ for $c^2=10^{-2}$ (for $c^2=1$ it equals $\geff$). All other entries do not depend on $c$. A brute-force $\Pi_1$ (Gaussian $\delta$ of width $0.01t$) agrees to 0.3\% for $\ph\le0.25$ and to 1.7\% at $\ph=0.30$. These are $T=0$ values; the coupling used in the calculations is evaluated at $\mu(T_b)$, where $T_b=0.1t$ is the temperature at which the rate and the coupling are fixed (Section~\ref{sec:VAB}, Tables~\ref{tab:dcoup} and \ref{tab:d3coup}).}
\label{tab:band}
\begin{tabular}{cccccccccc}
\toprule
$\ph$ & $\mu$ & $\evh-\mu$ & $\Tst$ & $N(0)$ & $\Phi$ & $v_h$ & $\Pi_1(\vQ)$ & $\geff$ & $\geff/c^2$\\
 & ($t$) & ($t$) & ($t$) & ($1/t$) & ($t$) & ($t$) & ($1/t^2$) & ($t$) & ($t$), $c^2=10^{-2}$\\
\midrule
0.10 & $-0.726$ & $-0.474$ & 0.119 & 0.197 & 0.456 & 1.85 & 0.400 & 12.5 & 1250\\
0.15 & $-0.847$ & $-0.353$ & 0.088 & 0.216 & 0.441 & 1.63 & 0.511 & 9.79 & 979\\
0.20 & $-0.957$ & $-0.243$ & 0.061 & 0.241 & 0.424 & 1.37 & 0.711 & 7.04 & 704\\
0.25 & $-1.054$ & $-0.146$ & 0.037 & 0.277 & 0.403 & 1.08 & 1.142 & 4.38 & 438\\
0.30 & $-1.136$ & $-0.064$ & 0.016 & 0.339 & 0.379 & 0.72 & 2.546 & 1.96 & 196\\
\bottomrule
\end{tabular}
\end{table}
For $t=250$~meV, $\Tst$ runs from 46~K at $\ph=0.30$ to 344~K
at $\ph=0.10$.

\subsection{Green's function and scattering rate}\label{sec:green}
The retarded self-energy depends on momentum, energy and temperature, $\Sigma^R(\vk,\eps,T)={}$\allowbreak$\Re\Sigma^R(\vk,\eps,T)-iS(\vk,\eps,T)$; below, the argument $T$ is not written, $\Sigma^R(\vk,\eps)\equiv\Sigma^R(\vk,\eps,T)$, $S(\vk,\eps)\equiv S(\vk,\eps,T)$. With it,
\begin{equation}
\begin{gathered}G^{R,A}(\vk,\eps)=\frac{1}{\eps-\xi_{\vk}-\Re\Sigma^R(\vk,\eps)\pm iS(\vk,\eps)},\qquad \xi_{\vk}=\varepsilon_{\vk}-\mu(T),\\ S(\vk,\eps)\to S_{\vk}(T)=s_{0\vk}+b_{\vk}\,T^{p}.\end{gathered}
\label{eq:G}
\end{equation}
The formulae below hold for a general $\Sigma^R(\vk,\eps,T)$. In the model, only the rate is kept: its energy dependence is dropped, $S(\vk,\eps,T)=S_{\vk}(T)$, and $\Re\Sigma^R=0$ in all numerical calculations (\ref{eq:qp0}). The whole temperature dependence of $\Sigma^R$ thus enters through $S_{\vk}(T)$. The $T$-independent part $s_{0\vk}$ is due to the weak disorder present in the materials, i.e.\ to elastic scattering by impurities and defects \cite{leeram}. $G^R$ is analytic in the upper half plane and $G^R\to1/\eps$ for $|\eps|\to\infty$, since $\Sigma^R$ is causal and bounded. The derivation of Sections~\ref{sec:diag}--\ref{sec:final} and of Appendices~\ref{sec:poles} and \ref{sec:WRRapp} is carried out with the general form (\ref{eq:G}). Where closed forms are needed (Section~\ref{sec:closed}), we use the quasi-particle form, in which over the energies that enter (the thermal window and the range of $\ImV[n_B+n_F]$)
\begin{equation}
\Re\Sigma^R(\vk,\eps)\simeq\Re\Sigma^R(\vk,0)-\gamma_{\vk}\,\eps,\qquad \gamma_{\vk}=-\frac{\partial\Re\Sigma^R}{\partial\eps}\Big|_{\eps=0},
\label{eq:qp}
\end{equation}
so that, with the quasi-particle residue $Z_{\vk}=1/(1+\gamma_{\vk})$,
\begin{equation}
G^{R,A}(\vk,\eps)=\frac{Z_{\vk}}{\eps-\xi^*_{\vk}\pm iS^*_{\vk}},\qquad \xi^*_{\vk}=Z_{\vk}\big[\xi_{\vk}+\Re\Sigma^R(\vk,0)\big],\qquad S^*_{\vk}=Z_{\vk}S_{\vk}.
\label{eq:Gqp}
\end{equation}
The renormalized Fermi surface is $\xi^*_{\vk}=0$, with the quasi-particle velocity $\vv^*_{\vk}=\nabla_{\vk}\xi^*_{\vk}$.

All numerical calculations and data of this paper, in every table and figure, are given strictly for $\Re\Sigma=0$, i.e.\ with the bare band (\ref{eq:band}). Then
\begin{equation}
\begin{gathered}\Re\Sigma(\vk,\eps)=0,\\ Z_{\vk}=1,\qquad \gamma_{\vk}=0,\qquad \xi^*_{\vk}=\xi_{\vk},\qquad S^*_{\vk}=S_{\vk},\qquad \vv^*_{\vk}=\vv_{\vk},\end{gathered}
\label{eq:qp0}
\end{equation}
and (\ref{eq:G}) and (\ref{eq:Gqp}) coincide with the form of Ref.~\cite{kas18}, Eq.~(5), $G^{R,A}=1/(\eps-\xi_{\vk}\pm iS_{\vk})$. Hence $\evh$ coincides with the energy $\varepsilon_{(0,\pi)}=\varepsilon_{(\pi,0)}$
of the saddle points of the bare band (\ref{eq:band}).
The band renormalization, and the pinning of the van Hove point by
$\Re\Sigma$ \cite{kas00}, are not computed here; the formulae for them are given with (\ref{eq:ReSigR}).

$S_{\vk}(T)$ is generic in form; $s_{0\vk}=s_0$ and $b_{\vk}$ are fixed, and the exponent $p$ is an input of the model. $b_{\vk}$ is fixed from the rate that $V$, i.e.\ $V_A$ or $V_B$ of Section~\ref{sec:VAB}, produces at the temperature $T_b$ (Appendix~\ref{sec:rate}): $T_b=0.1t$ for all $p$ and $\ph$; the static form of $V$, for $d=\pi/2$ and $0.85\pi$, $r=1$ and $2$, is shown in Figures~\ref{fig:VsA1}--\ref{fig:VsB2}.

About the exponent $p$ herein. $p=2$ is the Fermi-liquid form, valid below the crossover temperature $\Tst$ of (\ref{eq:Tstar}); we use it at $\ph=0.10$ and $0.20$. $p=1$ is the form derived in Refs.~\cite{kas97,kas00,kas05} when the van Hove singularity of the density of states, at the energy $\evh$, lies within $4T$ of $\mu$, i.e.\
\begin{equation}
T>\Tst=\frac{\mu-\evh}{4}\quad\text{and}\quad T>\eps;
\label{eq:Tstar}
\end{equation}
we use it at $\ph=0.30$, where $\Tst=0.016t$. In Refs.~\cite{kas97,kas00,kas05} we also showed that the scattering rate is linear in $\eps$ for $\eps>4\Tst$ (and up to the bandwidth) and $\eps>T$. These criteria hold for all quasi-particles, {\it not} e.g.\ just within a shell around the Fermi surface, and also {\it provided that the curvature of the latter does not switch sign} \cite{kas00}. Moreover, these results were demonstrated to hold to {\it infinite order} of perturbation theory. The intermediate value $p=1.5$ is introduced at $\ph=0.20$ and $0.30$ for $d=0.85\pi$, $r=1$ and $2$ (Section~\ref{sec:wide}). In the calculations the exponent $p$ is imposed over the whole range $0.006t\le T\le0.14t$, i.e.\ $p=1$ also below $\Tst$ and $p=2$ also above it.

$\ImV$ is linear in $\omega$ at small $\omega$ (Ref.~\cite{kas00},
Eqs.~13--19).

No relation between $S$ and $T$ is assumed for the mathematical derivation
henceforth. The energy integrals of the exchange kernel, of the pair weight of the AL loop and of the bubble are
done in closed form (Section~\ref{sec:closed}); they are exact for the quasi-particle form (\ref{eq:Gqp}) with energy-independent $Z_{\vk}$, $\xi^*_{\vk}$ and $S^*_{\vk}$, and in particular for $\Re\Sigma=0$ and an energy-independent rate.

\subsection{Interaction $V(\vq,\omega)$}\label{sec:VAB}
\begin{figure}[!ht]
\centering
\includegraphics[width=\linewidth]{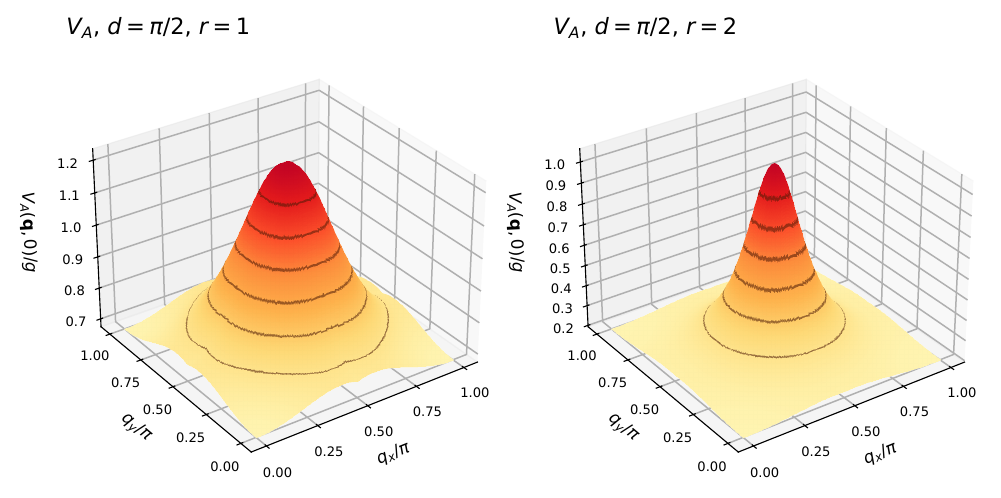}
\caption{$V_A(\vq,0)/g$ (\ref{eq:VA}) for $d=\pi/2$, $c^2=1$, $r=1$ (left) and $r=2$ (right), on the quadrant $0\le q_x,q_y\le\pi$. The lines on the surface are isopotential lines, at six equally spaced values between the minimum and the maximum of each surface. Generated by Claude Opus.}
\label{fig:VsA1}
\end{figure}

\begin{figure}[!ht]
\centering
\includegraphics[width=\linewidth]{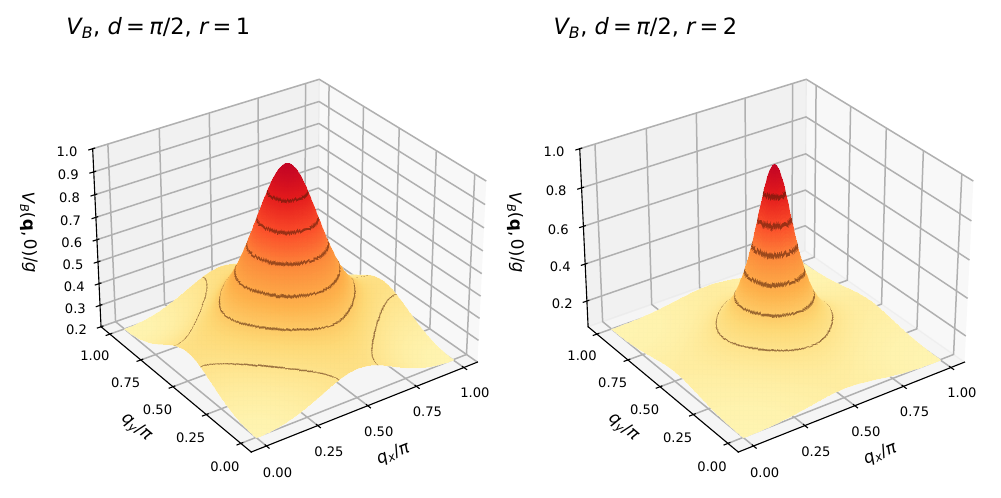}
\caption{$V_B(\vq,0)/g$ (\ref{eq:VB}) for $d=\pi/2$, $c^2=1$, $r=1$ (left) and $r=2$ (right), on the quadrant $0\le q_x,q_y\le\pi$. The lines on the surface are isopotential lines, at six equally spaced values between the minimum and the maximum of each surface. Generated by Claude Opus.}
\label{fig:VsB1}
\end{figure}

\begin{figure}[!ht]
\centering
\includegraphics[width=\linewidth]{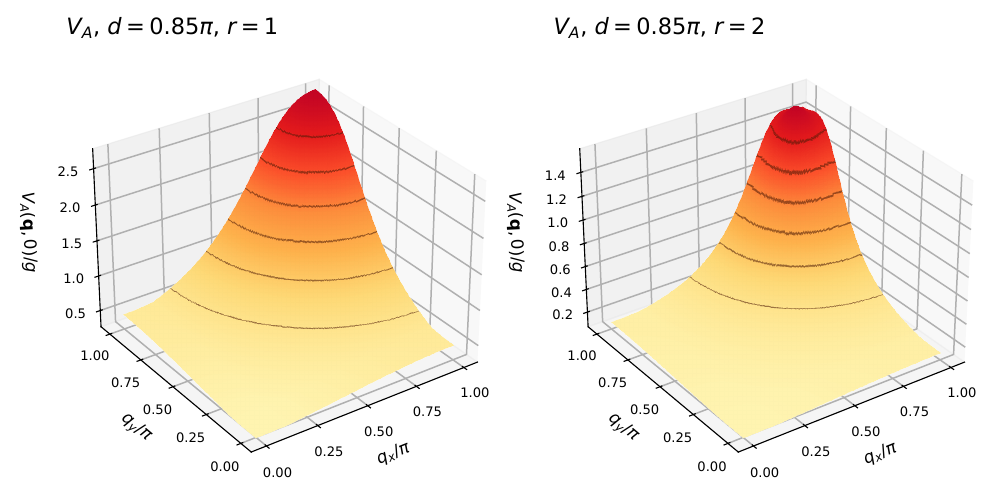}
\caption{$V_A(\vq,0)/g$ (\ref{eq:VA}) for $d=0.85\pi$, $c^2=1$, $r=1$ (left) and $r=2$ (right), on the quadrant $0\le q_x,q_y\le\pi$. The lines on the surface are isopotential lines, at six equally spaced values between the minimum and the maximum of each surface. Generated by Claude Opus.}
\label{fig:VsA2}
\end{figure}

\begin{figure}[!ht]
\centering
\includegraphics[width=\linewidth]{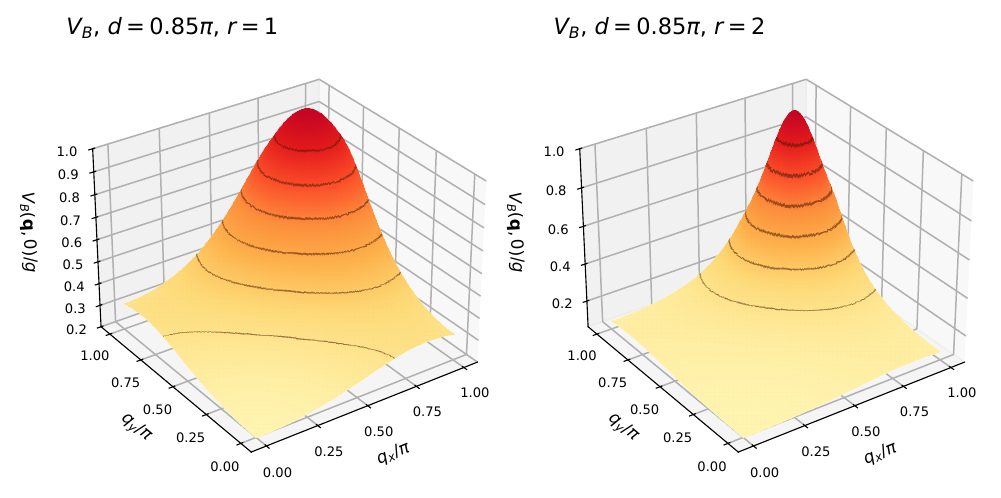}
\caption{$V_B(\vq,0)/g$ (\ref{eq:VB}) for $d=0.85\pi$, $c^2=1$, $r=1$ (left) and $r=2$ (right), on the quadrant $0\le q_x,q_y\le\pi$. The lines on the surface are isopotential lines, at six equally spaced values between the minimum and the maximum of each surface. Generated by Claude Opus.}
\label{fig:VsB2}
\end{figure}

We consider two forms of the interaction. $V_A$ is a sum of four Lorentzian peaks,
\begin{equation}
V_A^{R}(\vq,\omega)=\sum_{i=1}^{4}\frac{g}{a_i(\vq)-i\omega/\omega_0},\qquad a_i(\vq)=c^2+r^2(\vq-\vQ_i)^2,\qquad \vQ_i=(\pm d,\pm d),
\label{eq:VA}
\end{equation}
with $\vq-\vQ_i$ reduced to the first Brillouin zone. $V_B$ is a single term,
\begin{equation}
V_B^{R}(\vq,\omega)=\frac{g}{a(\vq)-i\omega/\omega_0},\qquad a(\vq)=c^2+r^2\big[2+\cos(q_xa_0)+\cos(q_ya_0)\big],\qquad a_0=\frac{\pi}{d},
\label{eq:VB}
\end{equation}
with $\vq$ in the first zone, $-\pi\le q_x,q_y\le\pi$. $V_A(\vq,0)$ and $V_B(\vq,0)$ are shown in Figures~\ref{fig:VsA1}--\ref{fig:VsB2}. For $d=\pi/2$, $0.85\pi$ and $\pi$, $a_0=2$, $20/17$ and $1$. $a(\vq)$ takes its smallest value $c^2$ at the same four points $\vQ_i$ as $V_A$. Near a peak, $a(\vq)\simeq c^2+(r^2a_0^2/2)(\vq-\vQ_i)^2$: a peak of $V_B$ has the shape of a peak of $V_A$ with $r\to ra_0/\sqrt2$, i.e.\ its width is $\sqrt2\,c/(ra_0)$. Away from the peaks the two forms differ: the peaks of $V_A$ overlap through their tails, which decay as $(\vq-\vQ_i)^{-2}$, while for $V_B$ $a(\vq)\le c^2+4r^2$, so that $V_B$ is bounded from below by $g/(c^2+4r^2)$ at $\omega=0$.

Both forms are written as
\begin{equation}
\ImV(\vq,\omega)=\sum_i\frac{g\,\omega_0\,\omega}{a_i(\vq)^2\omega_0^2+\omega^2},
\label{eq:ImV}
\end{equation}
with the four $a_i$ of (\ref{eq:VA}) for $V_A$, and the single $a_1\equiv a$ of (\ref{eq:VB}) for $V_B$. $V$ denotes either form, wherever a statement holds for both.

$V$ has no poles off the real axis. Its only singularity is the cut on
the real $\omega$ axis, with discontinuity $2i\,\ImV$. For $c>0$, $V(q,\omega)$ is
non-critical: $a_i\ge c^2>0$, and the mode does not soften. At $\vq=\vQ_i$ the static height of a peak is $g/c^2$, its width is $c/r$ for $V_A$ and $\sqrt2\,c/(ra_0)$ for $V_B$, and the characteristic energy of the mode is $c^2\omega_0$. As $c\to0$ the peaks diverge and $V$ becomes critical. Further, $\ImV$
is used with its full $\omega$-dependence (\ref{eq:ImV}) everywhere;
no small-$\omega$ expansion is made. The specific $\vq$ and $\omega$ dependence of $V(\vq,\omega)$ is also
influenced by similar effective potentials which arise in self-consistent
numerical calculations, e.g.\ in the frame of the FLEX approximation as in
Refs.~\cite{kas00,sca}. In what follows, the peak width $c/r$ of $V_A$ stands for $\sqrt2\,c/(ra_0)$ when $V_B$ is used.

All momenta quoted in this paper lie in the first zone, $-\pi\le k_x,k_y\le\pi$.

For $V_A$ at $d=\pi$ the four peaks coincide, giving one peak with
coupling $\geff=4g$ and static height $\geff/c^2$; for $V_B$ at $d=\pi$ ($a_0=1$) we write $\geff=g$. We consider $d=\pi/2$, $0.85\pi$ and $\pi$.


\subsection{Electronic origin for the damping}\label{sec:dampel}
The mode is generated by the electrons themselves. We take the RPA form \cite{acs,hm}:
\begin{equation}
V^{-1}=V_0^{-1}-\chi_0,\qquad \chi_0(\vq,i\omega_m)=-2T\sum_{\vp,\eps_n}G(\vp,i\eps_n)\,G(\vp+\vq,i\eps_n+i\omega_m).
\label{eq:rpa}
\end{equation}
This form is not the only one possible: in the FLEX approximation, for example, the electrons generate modes in the spin and in the charge channel (Appendix~\ref{sec:flex}). The reduction of the AL terms in Section~\ref{sec:al} requires only that $V$ depends on $G$ through $\chi_0$ alone, and it holds in both cases. The coupling below is that of the form (\ref{eq:rpa}).

The static part of $\chi_0$ is absorbed into $V_0$ and the phenomenological
$a_i(\vq)$. The dynamic part, $\Im\chi_0^R=\omega\,\Pi_1(\vq)$ with
$\Pi_1(\vq)=2\pi\sum_{\vp}\delta(\xi_{\vp})\delta(\xi_{\vp+\vq})$, supplies all
of the damping of $V$. Matching $\Im V^{-1}$ near the peak gives, at $d=\pi$,
\begin{equation}
\geff\,\omega_0=\frac{1}{\Pi_1(\vQ)},\qquad \Pi_1(\vQ)=\sum_{\text{hot spots }h}\frac{1}{2\pi\,|\vv_h\times\vv_{h+\vQ}|}.
\label{eq:damp}
\end{equation}
The hot-spot sum follows from $\Pi_1(\vQ)=2\pi\int_{-\pi}^{\pi}\!\int_{-\pi}^{\pi}\frac{dp_x\,dp_y}{(2\pi)^2}\,\delta(\xi_{\vp})\,\delta(\xi_{\vp+\vQ})$: near
each hot spot $h$, where both $\xi_{\vp}$ and $\xi_{\vp+\vQ}$ vanish, the
change of variables $(p_x,p_y)\to(\xi_{\vp},\xi_{\vp+\vQ})$ has the Jacobian
$|\partial(\xi_{\vp},\xi_{\vp+\vQ})/\partial(p_x,p_y)|=|\vv_h\times\vv_{h+\vQ}|$,
so that each hot spot contributes $2\pi/[(2\pi)^2|\vv_h\times\vv_{h+\vQ}|]$.
For $d\neq\pi$, the same matching at $\vQ_1$ gives the amplitude per peak
\begin{equation}
g=\frac{\sum_j a_j(\vQ_1)^{-2}}{\omega_0\big(\sum_j a_j(\vQ_1)^{-1}\big)^2\,\Pi_1(\vQ_1)},
\label{eq:gpeak}
\end{equation}
which reduces to (\ref{eq:damp}) at $d=\pi$; here $a_1(\vQ_1)=c^2$. $V_B$ has a single term, with $a(\vQ_1)=c^2$, and the same matching gives, for every $d$,
\begin{equation}
g\,\omega_0=\frac{1}{\Pi_1(\vQ_1)}\qquad(V_B),
\label{eq:gB}
\end{equation}
which is (\ref{eq:damp}) at $d=\pi$. {\it We emphasize that our choice of $\omega_0$, the form of $V(\vq,\omega)$ and the band automatically fix the coupling $g$.} For $\Re\Sigma\neq0$, in the
quasi-particle form (\ref{eq:Gqp}),
\begin{equation}
\Pi_1(\vq)=2\pi\sum_{\vp}Z_{\vp}Z_{\vp+\vq}\,\delta(\xi^*_{\vp})\,\delta(\xi^*_{\vp+\vq}):
\label{eq:Pi1qp}
\end{equation}
the hot spots lie on the renormalized Fermi surface, $\vv_h\to\vv^*_h$
in (\ref{eq:damp}) with a factor $Z_hZ_{h+\vQ}$ per hot spot, and $g$ changes
accordingly; for $\Re\Sigma=0$, (\ref{eq:qp0}), these are the expressions
above. The coupling $\geff$ of (\ref{eq:damp}) does not depend on $c$,
while the static peak height $\geff/c^2$ does. For $V_A$ with $d\ne\pi$
and $c\to0$ the own peak dominates the sums in (\ref{eq:gpeak}), and
$g\to1/[\omega_0\Pi_1(\vQ_1)]$. The electronic damping
$\gamma(\vq,\Omega)\propto\Omega/\Gamma(\vq)$ of Chubukov, Betouras and
Efremov (CBE) \cite{cbe}, where $\Gamma(\vq)$ is their momentum-dependent damping scale, not the vertex, has the same origin, and (\ref{eq:rpa}) is what
makes the AL terms linear in $V$ (Section~\ref{sec:al}).

\subsection{Parameters}

The mode scale is $\omega_0=0.2t$, i.e.\ 50~meV for $t=250$~meV \cite{kas00};
at the peak the mode energy is $c^2\omega_0$.
$\geff$ then follows from (\ref{eq:damp}); its values at $T=0$ are in Table~\ref{tab:band}. The coupling used in the calculations is evaluated at $\mu(T_b)$; its values are in Tables~\ref{tab:dcoup} ($\ph=0.20$) and \ref{tab:d3coup} ($\ph=0.30$).
For the range of $V$ we consider $r=0.5,\,1,\,2$, for both $V_A$ and $V_B$,
except $V_A$ at $d=\pi/2$, $r=0.5$: there the four broad peaks of $V_A$
merge, and $V_A$ is nearly flat, without a maximum at $\vQ_i$. All
numerical results of this paper, in every table and figure, are
for $c^2=1$; Tables~\ref{tab:band}, \ref{tab:P1}, \ref{tab:d3coup} and
\ref{tab:dcoup} also give the quantities that depend on $c$ for $c^2=10^{-2}$.

The (mostly weak) disorder background rate is taken as
$s_0=0.01,\,0.03,\,0.1t$, independent of $\vk$.
The temperature $T$ is measured in units of $t$. All calculations cover
$T_1\le T\le T_2$, with $T_1=0.006t\simeq17$~K and $T_2=0.14t\simeq406$~K
for $t=250$~meV. Comparisons at a single temperature are made at the reference temperature $T_0=0.04t\simeq116$~K.

We consider hole doping, $\ph=0.10,\,0.20,\,0.30$ for transport. It is written
$\ph$ to distinguish it from the exponent $p$ of (\ref{eq:G}).

\section{Diagrammatics}\label{sec:diag}
The conductivity is the Kubo bubble with a current vertex that obeys a
Bethe--Salpeter equation. Its irreducible vertex is $\delta\Sigma/\delta G$.
This produces one exchange (Maki--Thompson) term and two Aslamazov--Larkin
(AL) terms \cite{al}. Taking the vertex as a derivative of $\Sigma$ makes
the scheme conserving in the sense of Baym and Kadanoff \cite{bk}.

\subsection{Kubo bubble and Eliashberg's formula}
The external energy is $\Omega$. The factor 2 for the spin is included, and $\sum_{\vk}\equiv\int_{-\pi}^{\pi}\!\int_{-\pi}^{\pi}dk_x\,dk_y/(2\pi)^2$ \cite{mah}:
\begin{equation}
\sigma_{xx}=-2\lim_{\Omega\to0}\frac{\Im\Pi^R_{xx}(\Omega)}{\Omega},\qquad
\Pi_{xx}(i\Omega_l)=T\sum_{\eps_n}\sum_{\vk}v^x_{\vk}\,\Gamma^x(\vk;i\eps_n,i\eps_n+i\Omega_l)\,G(\vk,i\eps_n)\,G(\vk,i\eps_n+i\Omega_l).
\label{eq:kubo}
\end{equation}
Eliashberg's analytic continuation \cite{eli} gives the exact dc result
\begin{equation}
\sigma_{xx}=\frac{1}{\pi}\int_{-\infty}^{+\infty}d\eps\Big(-\frac{\partial n_F}{\partial\eps}\Big)\sum_{\vk}v^x_{\vk}\Big\{\Gamma^x_{RA}(\vk,\eps)\,\GG(\vk,\eps)-\Re\big[\Gamma^x_{RR}(\vk,\eps)\,\big(G^R(\vk,\eps)\big)^2\big]\Big\},
\label{eq:eliash}
\end{equation}
where $n_F(\eps)=1/(e^{\eps/T}+1)$ is the Fermi function. Both terms are kept in full below.

\subsection{The RR vertex from Ward's identity}\label{sec:ward}
In Matsubara form, Ward's identity fixes the vertex in the static,
uniform limit \cite{bk,mah}:
\begin{equation}
\Gamma(K;\Omega_l=0)=-\nabla_{\vk}G^{-1}(K)=\vv_{\vk}+\nabla_{\vk}\Sigma(\vk,i\eps_n),
\label{eq:wardM}
\end{equation}
with $G^{-1}=i\eps_n-\xi_{\vk}-\Sigma$ and the full, complex $\Sigma$. Here
\begin{equation}
\vv_{\vk}=\nabla_{\vk}\xi_{\vk}
\label{eq:vk}
\end{equation}
is the band velocity; $\mu(T)$ does not depend on $\vk$, so
$\vv_{\vk}=\nabla_{\vk}\varepsilon_{\vk}$ at every $T$. Ref.~\cite{kas18} writes
the same identity as the factor $1+\partial\Sigma/\partial\xi_{\vk}$
(its Eq.~(9) and the text that follows). The RR vertex has both legs in the
upper half plane. There the vertex is analytic, so the limits $\vq\to0$
and $\Omega\to0$ commute, and (\ref{eq:wardM}) continues to
\begin{equation}
\Gamma_{RR}(\vk,\eps)=\vv_{\vk}+\nabla_{\vk}\Sigma^R(\vk,\eps)=\tv(\vk,\eps)-i\,\nabla_{\vk}S(\vk,\eps),\qquad \Gamma_{AA}=\Gamma_{RR}^{*},
\label{eq:ward}
\end{equation}
with the renormalized velocity
\begin{equation}
\tv(\vk,\eps)\equiv\vv_{\vk}+\nabla_{\vk}\Re\Sigma^R(\vk,\eps).
\label{eq:vtil}
\end{equation}
In the quasi-particle form (\ref{eq:qp}), on the renormalized Fermi surface $\xi^*_{\vk}=0$, $\vv^*_{\vk}=Z_{\vk}\,\tv(\vk,0)$. With $\Re\Sigma=0$ (\ref{eq:qp0}), $\tv=\vv_{\vk}$ and
$\Gamma_{RR}=\vv_{\vk}-i\nabla_{\vk}S_{\vk}$.

The form $\tv=\vv+\nabla\Re\Sigma$ used by several authors is the hermitian
part $\tfrac12(\Gamma_{RR}+\Gamma_{AA})$ of (\ref{eq:ward}). Using it for
$\Gamma_{RR}$ drops $\nabla_{\vk}\Im\Sigma^R=-\nabla_{\vk}S_{\vk}$. That is
exact when the rate does not depend on $\vk$, which is the situation of
Ref.~\cite{kas18} (text after its Eq.~(10)). Here $S_{\vk}$ varies strongly
around the Fermi surface (hot spots, Appendix~\ref{sec:rate}), so the
imaginary part is kept. In the conductivity it gives the term
$-v^x\,\partial_{k_x}S\,\Im(G^R)^2$ of (\ref{eq:sigmafinal}), and $\tv$ gives the term $-\vv\cdot\tv\,\Re(G^R)^2$.

The RA vertex is not given by Ward's identity \cite{kas18,mah}. Its two
legs lie on opposite sides of the real axis, and it follows from the vertex
equation of Section~\ref{sec:vertex}.

\subsection{Current vertex equation}\label{sec:vertex}
The self-energy generated by $V$ is, as in Ref.~\cite{kas18} ($\Sigma=\mathrm{Tr}\,G\circ V$) and e.g. in FLEX \cite{kas00,sca,kku},
\begin{equation}
\Sigma(K)=+T\sum_{Q}V(Q)\,G(K+Q),\qquad K=(\vk,i\eps_n),\quad Q=(\vq,i\omega_m).
\label{eq:sigma}
\end{equation}
Its continuation, by the contour equation of Section~\ref{sec:contour},
gives the rate generated by $V$,
\begin{equation}
S_V(\vk,\eps)=-\Im\Sigma^R=\sum_{\vk'}\int_{-\infty}^{+\infty}d\eps'\,\ImV(\vk'-\vk,\eps'-\eps)\,\big[n_B(\eps'-\eps)+n_F(\eps')\big]\,A(\vk',\eps')\ \ge 0,
\label{eq:SV}
\end{equation}
where $A=-\Im G^R/\pi$ is the spectral function, and
\begin{equation}
n_B(\omega)=\frac{1}{e^{\omega/T}-1},\qquad n_F(\eps)=\frac{1}{e^{\eps/T}+1}
\label{eq:nBnF}
\end{equation}
are the Bose and Fermi functions; the same $n_B$ and $n_F$ are used throughout. The product
$\ImV(\omega)[n_B(\omega)+n_F(\eps+\omega)]$ is non-negative for
every $\omega$, as causality requires.

\begin{figure}[!ht]
\centering
\includegraphics[width=3.85in]{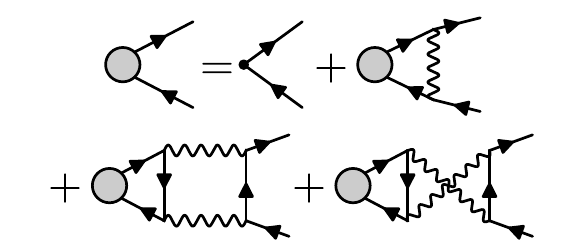}
\caption{Bethe--Salpeter equation for the current vertex $\Gamma$ (shown as the circle). $V$ is shown as the wiggly line. The Aslamazov--Larkin (AL) terms are shown in the lower part of the figure. Generated by Claude Opus.}
\label{fig:BS}
\end{figure}

The irreducible vertex is $\delta\Sigma/\delta G$. Varying the explicit $G$
in (\ref{eq:sigma}) gives the exchange ladder. Varying the $G$ inside
$\chi_0$, and therefore inside $V$, gives two terms through
$\delta V=V\,\delta\chi_0\,V$, one for each line of the polarization loop.
With $L=(\vp,i\eps_n')$ (Figure~\ref{fig:BS}):
\begin{equation}
\begin{aligned}
\Gamma(K;\Omega)={}&\vv_{\vk}+T\sum_{Q}V(Q)\,G(K+Q)\,G(K+Q+\Omega)\,\Gamma(K+Q;\Omega)\\
&-2T^2\sum_{Q,L}V(Q)\,V(Q-\Omega)\,G(K+Q)\,\big[G(L+Q)+G(L-Q+\Omega)\big]\\&\quad\times G(L)\,G(L+\Omega)\,\Gamma(L;\Omega).
\end{aligned}
\label{eq:BS}
\end{equation}
The factor $-2$ of the AL terms comes from their closed fermion loop: $-1$ for the loop, and 2 for the two spin directions of the electron in it.

$\ImV(\vq,\omega)>0$ for $\omega>0$ (\ref{eq:ImV}): the dynamic part of
$V$ has positive spectral weight, as for a spin-fluctuation (paramagnon)
interaction, $V=V_0/(1-V_0\chi_0)$ (\ref{eq:rpa}). 

In the static limit, $\Gamma=-\nabla_{\vk}G^{-1}$ of (\ref{eq:wardM}) must
solve (\ref{eq:BS}).
With $\nabla_{\vk}G=-G^2\,\nabla_{\vk}G^{-1}=G^2\,\Gamma$, the gradient of
(\ref{eq:sigma}) is $\nabla_{\vk}\Sigma(K)=T\sum_QV(Q)\,G(K+Q)^2\,\Gamma(K+Q)$,
and $\Gamma=\vv+\nabla\Sigma$ becomes, for the full $\Sigma$, $\Re\Sigma$ included, \begin{equation}\Gamma(K)=\vv_{\vk}+T\sum_QV(Q)\,G(K+Q)^2\,\Gamma(K+Q).\label{eq:wardchk}\end{equation}
This is precisely the exchange term of (\ref{eq:BS}) at $\Omega=0$.

The AL terms vanish in this limit. With $G(L)^2\Gamma(L)=\nabla_{\vp}G(L)$,
the closed fermion
loop of the AL terms becomes $\sum_L[G(L+Q)+G(L-Q)]\nabla_{\vp}G(L)$.
Shifting $L\to L+Q$ in
the second term turns it into $\sum_L\nabla_{\vp}[G(L)G(L+Q)]=0$, a
total derivative over the Brillouin zone.

The two AL terms differ in the third propagator of their closed fermion
loop, $G(L+Q)$ or $G(L-Q+\Omega)$,
and these terms are finite here. For a constant side vertex, such as the
density at zero momentum, the AL terms cancel against the self-energy
and exchange terms \cite{cbe}. For the current vertex, which is
odd in $\vp$, they do not.

The background part $s_{0\vk}$ of $S_{\vk}$ enters through
$G$ in (\ref{eq:G}) and, through $\nabla S$, the Ward vertex
(\ref{eq:ward}); here $s_0$ is taken independent of $\vk$, so only the
first remains.

The Bethe--Salpeter equation (\ref{eq:BS}) follows from $\delta\Sigma/\delta G$ and does not depend on the form of $\Sigma$: it holds unchanged for $\Re\Sigma\neq0$, with $G$ of (\ref{eq:G}).

\section{Analytic continuation}\label{sec:cont}
All Matsubara sums are converted into real-energy integrals by one
contour equation,
the analogue of Eq.~(15) of Ref.~\cite{kas18}. Every term used later,
$W_{RA}$, $W_{RR/AA}$, the rate $S_V$ and the AL term, follows from it.

\subsection{The contour equation}\label{sec:contour}
Fix $\vk'$, $\vq=\vk'-\vk$, and write the Matsubara sum of the exchange term
of (\ref{eq:BS}) as
\begin{equation}
W(\vk';i\eps_n,i\Omega_l)\equiv T\sum_{m}V(\vq,i\omega_m)\,\Xi(i\eps_n+i\omega_m),\qquad
\Xi(w)=G(\vk',w)\,G(\vk',w+i\Omega_l)\,\Gamma(\vk';w,w+i\Omega_l),
\label{eq:Wdef}
\end{equation}
so that the exchange term is $+\sum_{\vk'}W$. We consider the function of the complex variable $z$
\begin{equation}
F(z)=n_B(z)\,V(\vq,z)\,\Xi(i\eps_n+z),\qquad n_B(z)=\frac{1}{e^{z/T}-1},
\label{eq:Fz}
\end{equation}
and let $C$ be the circle $|z|=\varrho\to\infty$, run counterclockwise. Cauchy's theorem gives
\begin{equation}
\frac{1}{2\pi i}\oint_C dz\,F(z)=W+I_V+I_1+I_2+R_V+R_1+R_2+L=0.
\label{eq:contour}
\end{equation}

The contour $C$ is the circle $|z|=\varrho_N=2\pi T(N+\tfrac12)$, $N\to\infty$, which passes between the poles of $n_B$; on it $|n_B|\le1+1/(e^{\pi}-1)$. With $|V|\le\sum_ig\omega_0/|z|$ and $|\Xi|\le C/|z|^2$ for large $|z|$, $|F|\le C'/\varrho_N^3$ and the integral over $C$ vanishes; this is the same decay used for the closed forms of Section~\ref{sec:closed}. Inside $C$, $F$ is analytic except at the poles and cuts listed below; $C$ is deformed into small circles around each pole and contours hugging each cut.

$W$ is the sum of the residues at the poles $z=i\omega_m$ of $n_B$, each $T\,V(\vq,i\omega_m)\Xi(i\eps_n+i\omega_m)$.

$I_V$, $I_1$, $I_2$ are the integrals around the three cut lines: $\Im z=0$ (cut of $V$), $\Im z=-\eps_n$ (cut of the first $G$ and of $\Gamma$) and $\Im z=-\eps_n-\Omega_l$ (cut of the second $G$ and of $\Gamma$). A cut on the line $\Im z=\zeta$ contributes $\frac{1}{2\pi i}\int_{-\infty}^{+\infty}dx\,[F(x+i\zeta-i0)-F(x+i\zeta+i0)]$.

$R_V$, $R_1$, $R_2$ would be residues at poles of $V$ and of the two $G$'s off the cut lines, and $L$ the contribution of singularities of $\Gamma$ off the cut lines. All four vanish; the proof is given in Appendix~\ref{sec:poles}.

Hence
\begin{equation}
W=-\big(I_V+I_1+I_2\big).
\label{eq:Wcuts}
\end{equation}
Ref.~\cite{kas18} uses $n(z)=\tfrac12\coth(z/2T)=n_B(z)+\tfrac12$ in (\ref{eq:Fz}). The extra $\tfrac12$ adds $\tfrac12\oint_CV\Xi\,dz/(2\pi i)=0$, so both choices give the same result.

\subsection{The three cut integrals $I_1,I_2, I_V$ }
With $n_B(x-i\eps_n)=n_B(x-i\eps_n-i\Omega_l)=-n_F(x)$, and $V(x\pm i0)=V^{R/A}(x)$,
\begin{align}
I_V&=-\frac{1}{\pi}\int_{-\infty}^{+\infty}dx\,\ImV(\vq,x)\,n_B(x)\,\Xi(i\eps_n+x),\label{eq:IV}\\
I_1&=-\frac{1}{2\pi i}\int_{-\infty}^{+\infty}dx\,n_F(x)\,V(\vq,x-i\eps_n)\,G(\vk',x+i\Omega_l)\nonumber\\&\qquad\times\Big[G^A(\vk',x)\,\Gamma(\vk';x-i0,x+i\Omega_l)-G^R(\vk',x)\,\Gamma(\vk';x+i0,x+i\Omega_l)\Big],\label{eq:I1}\\
I_2&=-\frac{1}{2\pi i}\int_{-\infty}^{+\infty}dx\,n_F(x)\,V(\vq,x-i\eps_n-i\Omega_l)\,G(\vk',x-i\Omega_l)\nonumber\\&\qquad\times\Big[G^A(\vk',x)\,\Gamma(\vk';x-i\Omega_l,x-i0)-G^R(\vk',x)\,\Gamma(\vk';x-i\Omega_l,x+i0)\Big].\label{eq:I2}
\end{align}

\subsection{Continuation to the RA sector}
The RA sector of (\ref{eq:kubo}) is the strip $-\Omega_l<\eps_n<0$,
continued as $i\eps_n\to\eps-i0$, $i\eps_n+i\Omega_l\to\eps+\Omega+i0$;
then $\Omega\to0$. In (\ref{eq:IV})--(\ref{eq:I2}) this gives
$V(\vq,x-i\eps_n)\to V^R(\vq,x-\eps)$, $V(\vq,x-i\eps_n-i\Omega_l)\to V^A(\vq,x-\eps)$, $G(\vk',x+i\Omega_l)\to G^R(\vk',x)$ and
$G(\vk',x-i\Omega_l)\to G^A(\vk',x)$. Each cut integral splits into an
RA part, with $G^R(\vk',\eps')G^A(\vk',\eps')$, and an RR or AA part.
With $\vk'=\vk+\vq$,
\begin{align}
I_V&\to-\frac1\pi\int_{-\infty}^{+\infty}d\eps'\,\Im V^R(\vk'-\vk,\eps'-\eps)\,n_B(\eps'-\eps)\,G^R(\vk',\eps')\,G^A(\vk',\eps')\,\Gamma_{RA}(\vk',\eps'),\label{eq:IVc}\\
I_1+I_2&\to-\frac1\pi\int_{-\infty}^{+\infty}d\eps'\,n_F(\eps')\,\Im V^R(\vk'-\vk,\eps'-\eps)\,G^R(\vk',\eps')\,G^A(\vk',\eps')\,\Gamma_{RA}(\vk',\eps')\nonumber\\
&\quad+\frac1\pi\int_{-\infty}^{+\infty}d\eps'\,n_F(\eps')\,\Im\Big\{V^R(\vk'-\vk,\eps'-\eps)\,G^R(\vk',\eps')\,G^R(\vk',\eps')\,\Gamma_{RR}(\vk',\eps')\Big\}.\label{eq:I12c}
\end{align}
In (\ref{eq:I12c}) the first term is the RA part, from $V^R(\vk'-\vk,\eps'-\eps)-V^A(\vk'-\vk,\eps'-\eps)=2i\,\Im V^R(\vk'-\vk,\eps'-\eps)$; the second is the RR part from $I_1$ and the AA part from $I_2$, with $\Gamma_{AA}(\vk',\eps')=\Gamma_{RR}(\vk',\eps')^*$.
With (\ref{eq:Wcuts}) and the exchange term $+\sum_{\vk'}W$, the exchange part of the RA vertex is
\begin{equation}
W\;\longrightarrow\;W_{RA}+W_{RR/AA},
\label{eq:Wsplit}
\end{equation}
\begin{equation}
W_{RA}(\vk,\eps)=\frac{1}{\pi}\sum_{\vk'}\int_{-\infty}^{+\infty}d\eps'\,\ImV(\vk'-\vk,\eps'-\eps)\,\big[n_B(\eps'-\eps)+n_F(\eps')\big]\,\GG(\vk',\eps')\,\Gamma^x_{RA}(\vk',\eps'),
\label{eq:WRA}
\end{equation}
\begin{equation}
W_{RR/AA}(\vk,\eps)=\frac{1}{2\pi}\sum_{\vk'}\int_{-\infty}^{+\infty}d\eps'\,\tanh\frac{\eps'}{2T}\,\Im\Big\{V^R(\vk'-\vk,\eps'-\eps)\,\big[G^R(\vk',\eps')\big]^2\,\Gamma^x_{RR}(\vk',\eps')\Big\}.
\label{eq:WRR}
\end{equation}
$W_{RA}$ collects the RA parts of all three cuts; $W_{RR/AA}$ collects the RR part of $I_1$ and the AA part of $I_2$. In (\ref{eq:WRR}), $-n_F=\tfrac12\tanh-\tfrac12$ was used; the constant $-\tfrac12$ drops out, because $V^R(\eps'-\eps)(G^R(\eps'))^2\Gamma_{RR}$ is analytic in the upper half $\eps'$-plane and decays as $\eps'^{-3}$.

No cutoff is needed. The $\eps'$-integral of (\ref{eq:WRA}) converges because $n_B+n_F$ vanishes exponentially for $|\eps'-\eps|\gg T,|\eps|$.

The rate. The same steps applied to (\ref{eq:sigma}), with $\Xi(w)\to G(\vk',w)$, give
\begin{equation}
\Im\Sigma^R(\vk,\eps)=-\sum_{\vk'}\int_{-\infty}^{+\infty}d\eps'\,\ImV\,\big[n_B(\eps'-\eps)+n_F(\eps')\big]\,A(\vk',\eps'),
\label{eq:ImSigrate}
\end{equation}
i.e.\ (\ref{eq:SV}) with $S_V\ge0$. Self-energy and vertex kernel thus come from the same function of $V$. The full continuation is
\begin{equation}
\Sigma^R(\vk,\eps)=\sum_{\vk'}\int_{-\infty}^{+\infty}d\eps'\Big[\frac1\pi\,n_B(\eps'-\eps)\,\ImV(\vq,\eps'-\eps)\,G^R(\vk',\eps')+n_F(\eps')\,V^A(\vq,\eps'-\eps)\,A(\vk',\eps')\Big],
\label{eq:SigR}
\end{equation}
and its real part is
\begin{equation}
\begin{split}
\Re\Sigma^R(\vk,\eps)=\frac1\pi\sum_{\vk'}\int_{-\infty}^{+\infty}d\eps'\Big[&n_B(\eps'-\eps)\,\ImV(\vq,\eps'-\eps)\,\Re G^R(\vk',\eps')\\
&-n_F(\eps')\,\Re V^R(\vq,\eps'-\eps)\,\Im G^R(\vk',\eps')\Big].
\end{split}
\label{eq:ReSigR}
\end{equation}
Both terms converge: $n_B$ cuts off $\ImV$ for $\eps'-\eps\gg T$, and $\Re V^R(\omega)=\sum_ig a_i/(a_i^2+\omega^2/\omega_0^2)$ decays as $\omega^{-2}$. The second term contains a static, $\vk$-dependent exchange shift from $\Re V^R$ near $\omega=0$, of order $g\sum_{\vk'}n_F(\xi_{\vk'})/a$. With $G$ of (\ref{eq:G}), (\ref{eq:ImSigrate}) and (\ref{eq:ReSigR}) form one self-consistent problem for $\Sigma^R$, with $\mu(T)$ fixed by the density including $\Re\Sigma$. Here $S$ is imposed (Section~\ref{sec:green}), and in all numerical calculations $\Re\Sigma=0$ (\ref{eq:qp0}).

The Matsubara sums of the AL terms of (\ref{eq:BS}) are treated by the same contour equation, after the reduction of Section~\ref{sec:al}.

The AL terms appear in Kontani, Kanki and Ueda (KKU) \cite{kku}. Their continued exchange kernel, Eq.~(A9) of Ref.~\cite{kku}, has $[\coth((\eps'-\eps)/2T)-\tanh(\eps'/2T)]\times2i\,\Im V$; the bracket equals $2[n_B+n_F]$, so the product is $4i\,\Im V\,[n_B+n_F]$. Their continued AL kernels, Eqs.~(A10) and (A11), carry the same thermal factor, (A11) after the substitution $\eps'\to-\eps'$ and up to a sign.

\subsection{AL terms: integrals, and reduction to first order in $V$}\label{sec:al}
We write the AL terms of (\ref{eq:BS}) as $-2\sum_{\vq}X(\vq)$, with
\begin{equation}
X(\vk,\vq;i\eps_n,i\Omega_l)=T\sum_mV(\vq,i\omega_m)\,V(\vq,i\omega_m-i\Omega_l)\,G(\vk+\vq,i\eps_n+i\omega_m)\,\Pi_\Gamma(\vq;i\omega_m,i\Omega_l),
\label{eq:Xouter}
\end{equation}
\begin{equation}
\begin{gathered}\Pi_\Gamma(\vq;z,i\Omega_l)=\sum_{\vp}T\sum_s\mathcal L(\vp,\vq;i\eps_s),\\ \mathcal L(\vp,\vq;w)=\big[G(\vp+\vq,w+z)+G(\vp-\vq,w-z+i\Omega_l)\big]\,G(\vp,w)\,G(\vp,w+i\Omega_l)\,\Gamma(\vp;w,w+i\Omega_l),\end{gathered}
\label{eq:loop}
\end{equation}
where $z=i\omega_m$. The loop is evaluated first, then the outer sum, then the continuation; only after that are momentum sums considered.

Step 1: the loop contour. As a function of $w$, $\mathcal L(\vp,\vq;w)$ has cuts on four lines: $\Im w=0$ (from $G(\vp,w)$ and $\Gamma$), $\Im w=-\Omega_l$ (from $G(\vp,w+i\Omega_l)$ and $\Gamma$), $\Im w=-\omega_m$ (from $G(\vp+\vq,w+z)$) and $\Im w=\omega_m-\Omega_l$ (from $G(\vp-\vq,w-z+i\Omega_l)$). By the argument of Appendix~\ref{sec:poles} it has no other singularity, and with $n_F(w)$ in place of $n_B$ the contour equation gives
\begin{equation}
\begin{gathered}T\sum_s\mathcal L(\vp,\vq;i\eps_s)=J_a+J_b+J_c+J_d,\\ J(\zeta)=-\frac{1}{2\pi i}\int_{-\infty}^{+\infty}dy\,n_F(y)\big[\mathcal L(\vp,\vq;y+i\zeta+i0)-\mathcal L(\vp,\vq;y+i\zeta-i0)\big],\end{gathered}
\label{eq:Jcuts}
\end{equation}
with $J_a=J(0)$, $J_b=J(-\Omega_l)$, $J_c=J(-\omega_m)$, $J_d=J(\omega_m-\Omega_l)$; since all four $\zeta$ are bosonic, $n_F(y+i\zeta)=n_F(y)$. With $G^R-G^A=-2\pi iA$, the cut of $G(\vp+\vq,w+z)$ and that of $G(\vp-\vq,w-z+i\Omega_l)$ give
\begin{equation}
\begin{aligned}
J_c&=\int_{-\infty}^{+\infty}dy\,n_F(y)\,A(\vp+\vq,y)\,G(\vp,y-z)\,G(\vp,y-z+i\Omega_l)\,\Gamma(\vp;y-z,y-z+i\Omega_l),\\
J_d&=\int_{-\infty}^{+\infty}dy\,n_F(y)\,A(\vp-\vq,y)\,G(\vp,y+z-i\Omega_l)\,G(\vp,y+z)\,\Gamma(\vp;y+z-i\Omega_l,y+z).
\end{aligned}
\label{eq:Jcd}
\end{equation}
$J_a$ and $J_b$ contain the discontinuities of $G(\vp,w)\,G(\vp,w+i\Omega_l)\,\Gamma(\vp;w,w+i\Omega_l)$ across $\Im w=0$ and $\Im w=-\Omega_l$. 

Step 2: analytic structure in $z$. In (\ref{eq:Jcd}) and in $J_a$, $J_b$, the variable $z$ enters through $G(\vp,y-z)$, $G(\vp,y-z+i\Omega_l)$, $G(\vp,y+z-i\Omega_l)$, $G(\vp,y+z)$, $G(\vp+\vq,y+z)$ and $G(\vp-\vq,y-z+i\Omega_l)$, and, in $J_b$, also $G(\vp+\vq,y+z-i\Omega_l)$ and $G(\vp-\vq,y-z)$. These are singular only for $\Im z=0$ or $\Im z=\Omega_l$. Hence $\Pi_\Gamma(\vq;z,i\Omega_l)$ is analytic in $z$ off these two lines.

Step 3: the outer contour. With $F(z)=n_B(z)V(\vq,z)V(\vq,z-i\Omega_l)G(\vk+\vq,i\eps_n+z)\Pi_\Gamma(\vq;z,i\Omega_l)$, the cuts lie on $\Im z=0$ (from $V(z)$ and $\Pi_\Gamma$), $\Im z=\Omega_l$ (from $V(z-i\Omega_l)$ and $\Pi_\Gamma$) and $\Im z=-\eps_n$ (from $G$). The poles $z=0$ and $z=i\Omega_l$ of $n_B$ lie on cut lines and are treated as in Appendix~\ref{sec:poles}, item 5. Then
\begin{equation}
X=-\big(I_0+I_\Omega+I_K\big),
\label{eq:Xcuts}
\end{equation}
\begin{equation}
\begin{aligned}
I_0&=\frac{1}{2\pi i}\int_{-\infty}^{+\infty}dx\,n_B(x)\,V(\vq,x-i\Omega_l)\,G(\vk+\vq,i\eps_n+x)\\&\qquad\times\Big[V(\vq,x-i0)\,\Pi_\Gamma(\vq;x-i0,i\Omega_l)-V(\vq,x+i0)\,\Pi_\Gamma(\vq;x+i0,i\Omega_l)\Big],\\
I_\Omega&=\frac{1}{2\pi i}\int_{-\infty}^{+\infty}dx\,n_B(x)\,V(\vq,x+i\Omega_l)\,G(\vk+\vq,i\eps_n+i\Omega_l+x)\\&\qquad\times\Big[V(\vq,x-i0)\,\Pi_\Gamma(\vq;x+i\Omega_l-i0,i\Omega_l)-V(\vq,x+i0)\,\Pi_\Gamma(\vq;x+i\Omega_l+i0,i\Omega_l)\Big],\\
I_K&=-\int_{-\infty}^{+\infty}dx\,n_F(x)\,A(\vk+\vq,x)\,V(\vq,x-i\eps_n)\,V(\vq,x-i\eps_n-i\Omega_l)\,\Pi_\Gamma(\vq;x-i\eps_n,i\Omega_l).
\end{aligned}
\label{eq:I0OK}
\end{equation}

Step 4: the RA part. Continue $i\eps_n\to\eps-i0$, $i\eps_n+i\Omega_l\to\eps+\Omega+i0$, then $\Omega\to0$. Denote by $\Pi_\Gamma^{RA}(\vq;\omega)$ the boundary value of $\Pi_\Gamma(\vq;z)$ from inside the strip $0<\Im z<\Omega_l$, and by $\Pi_\Gamma^{RR}$, $\Pi_\Gamma^{AA}$ those from above and below it. In $I_K$, $V(x-i\eps_n)\to V^R(\vq,x-\eps)$, $V(x-i\eps_n-i\Omega_l)\to V^A(\vq,x-\eps)$, and $\Pi_\Gamma(x-i\eps_n)\to\Pi_\Gamma^{RA}(\vq;x-\eps)$. In $I_0$ and $I_\Omega$, the terms with $\Pi_\Gamma$ inside the strip carry $V^RV^A$ and $G^A(\vk+\vq,x+\eps)$, $G^R(\vk+\vq,x+\eps)$ respectively, and combine into $G^R-G^A=-2\pi iA$; the remaining terms carry $V^RV^R\Pi_\Gamma^{RR}$ or $V^AV^A\Pi_\Gamma^{AA}$. With $x\to\eps'-\eps$ in $I_K$,
\begin{equation}
X^{RA}(\vk,\vq;\eps)=\int_{-\infty}^{+\infty}d\eps'\,\big[n_B(\eps'-\eps)+n_F(\eps')\big]\,A(\vk+\vq,\eps')\,V^R(\vq,\eps'-\eps)\,V^A(\vq,\eps'-\eps)\,\Pi_\Gamma^{RA}(\vq;\eps'-\eps),
\label{eq:XRA}
\end{equation}
with the thermal factor of (\ref{eq:WRA}). The $V^RV^R\Pi_\Gamma^{RR}$ and $V^AV^A\Pi_\Gamma^{AA}$ terms are the RR/AA parts of the AL terms; they are treated with $W_{RR/AA}$ (Section~\ref{sec:Q}).

Step 5: the loop in the RA sector. For $0<\Im z<\Omega_l$, the arguments in (\ref{eq:Jcd}) satisfy $\Im(y-z)<0<\Im(y-z+i\Omega_l)$ and $\Im(y+z-i\Omega_l)<0<\Im(y+z)$: the pair $G(\vp,\cdot)\,G(\vp,\cdot)\,\Gamma(\vp;\cdot)$ in $J_c$ and $J_d$ is an RA pair. In $J_a$ and $J_b$ the RA pair appears with the third line $G(\vp\pm\vq,\cdot)$ evaluated on both sides of its cut; after the continuation and $\Omega\to0$, these terms combine into $-n_F(y)[A(\vp+\vq,y+\omega)+A(\vp-\vq,y-\omega)]$. The terms of $J_a$, $J_b$ with an RR or AA pair belong to the RR/AA parts. Shifting $y$ in $J_c$, $J_d$ so that the RA pair has energy $y$, and using (\ref{eq:GGA}),
\begin{equation}
\begin{aligned}\Pi_\Gamma^{RA}(\vq;\omega)=\sum_{\vp}\int_{-\infty}^{+\infty}dy\,\frac{\pi}{S(\vp,y)}A(\vp,y)\,\Gamma_{RA}(\vp,y)\Big\{&\big[n_F(y+\omega)-n_F(y)\big]A(\vp+\vq,y+\omega)\\&+\big[n_F(y-\omega)-n_F(y)\big]A(\vp-\vq,y-\omega)\Big\}.\end{aligned}
\label{eq:LRA}
\end{equation}

Here $\Gamma_{RA}(\vp,y)$ is the vertex with the exact energy indices of the RA pair: in $J_c$, after $z\to\omega$ inside the strip, $\Omega\to0$ and the shift $y\to y+\omega$, the pair is $G^A(\vp,y)\,G^R(\vp,y)$, and
\begin{equation}
\Gamma_{RA}(\vp,y)\equiv\lim_{\Omega\to0}\Gamma(\vp;\,y-i0,\,y+\Omega+i0),
\label{eq:GRAdef}
\end{equation}
and likewise in $J_d$ with $y\to y-\omega$. In (\ref{eq:LRA}) the product $G^R(\vp,y)G^A(\vp,y)=\GG(\vp,y)$ has been replaced by $(\pi/S(\vp,y))A(\vp,y)$, (\ref{eq:GGA}).

The loop at finite energy. In the first term of the braces of (\ref{eq:LRA}) substitute $\vp\to\vp-\vq$, in the second $y\to y+\omega$; for the energy-independent rate of the model $S(\vp,y)=S_{\vp}$. Both terms then contain the same weight,
\begin{equation}
w_{\vq}(\vp,y;\omega)=\big[n_F(y)-n_F(y+\omega)\big]\,A(\vp-\vq,y)\,A(\vp,y+\omega),
\label{eq:wq}
\end{equation}
and, exactly, at every $\omega$,
\begin{equation}
\Pi_\Gamma^{RA}(\vq;\omega)=-\pi\sum_{\vp}\int_{-\infty}^{+\infty}dy\,w_{\vq}(\vp,y;\omega)\Big[\frac{\Gamma_{RA}(\vp-\vq,y)}{S_{\vp-\vq}}-\frac{\Gamma_{RA}(\vp,y+\omega)}{S_{\vp}}\Big].
\label{eq:Lexact}
\end{equation}
$w_{\vq}$ has the sign of $\omega$. The two AL terms give the current at $\vp-\vq$ and at $\vp$ with opposite signs. Case of a constant vertex: if $\Gamma_{RA}(\vp,y)/S_{\vp}$ depends neither on $\vp$ nor on $y$, (\ref{eq:Lexact}) vanishes at every $\omega$, and the two AL terms cancel each other.

The same weight gives the dynamic part of the polarization of (\ref{eq:rpa}),
\begin{equation}
\Im\chi_0^R(\vq,\omega)=2\pi\sum_{\vp}\cE(\vp-\vq,\vp;\omega),\qquad
\cE(\vp',\vp;\omega)=\int_{-\infty}^{+\infty}dy\,\big[n_F(y)-n_F(y+\omega)\big]\,A(\vp',y)\,A(\vp,y+\omega),
\label{eq:chiE}
\end{equation}
at every $\omega$, in closed form in Section~\ref{sec:Aclosed}. With the AL average with the positive normalized weights $w_{\vq}/\sum_{\vp}\int dy\,w_{\vq}$,
\begin{equation}
\langle X\rangle_{\vq,\omega}=\frac{\sum_{\vp}\int_{-\infty}^{+\infty}dy\,w_{\vq}(\vp,y;\omega)\,X_{\vp,y}}{\sum_{\vp}\int_{-\infty}^{+\infty}dy\,w_{\vq}(\vp,y;\omega)} ,
\label{eq:pavg}
\end{equation}
defined at $\omega=0$ by its limit, (\ref{eq:Lexact}) reads
\begin{equation}
\Pi_\Gamma^{RA}(\vq;\omega)=-\frac12\,\Im\chi_0^R(\vq,\omega)\,\Big\langle\frac{\Gamma_{RA}(\vp-\vq,y)}{S_{\vp-\vq}}-\frac{\Gamma_{RA}(\vp,y+\omega)}{S_{\vp}}\Big\rangle_{\vq,\omega}.
\label{eq:Lchi}
\end{equation}
At low energy, $n_F(y)-n_F(y+\omega)=\omega(-\partial n_F/\partial y)+O(\omega^2)$, and with inversion symmetry of the band
\begin{equation}
\begin{aligned}&\Im\chi_0^R(\vq,\omega)=2\pi\,\omega\sum_{\vp}D(\vp,\vp-\vq)+O(\omega^3),\\
&D(\vp,\vp')=\int_{-\infty}^{+\infty}d\eps''\Big(-\frac{\partial n_F}{\partial\eps''}\Big)A(\vp,\eps'')\,A(\vp',\eps''),\end{aligned}
\label{eq:Aweight}
\end{equation}
which is used below only to characterize the loop, $\Pi(\vq)\equiv2\pi\sum_{\vp}D(\vp,\vp-\vq)$; no expansion in $\omega$ is made. The RA pair of the loop enters through
\begin{equation}\GG(\vp,\eps'')\,\Gamma_{RA}(\vp,\eps'')=\frac{\pi}{S(\vp,\eps'')}\,A(\vp,\eps'')\,\Gamma_{RA}(\vp,\eps''),\label{eq:GGA}\end{equation}
which holds exactly for any $\Re\Sigma$, because $\Im G^R=-S\,|G^R|^2$ by (\ref{eq:G}); for the energy-independent rate of the model, $S(\vp,\eps'')=S_{\vp}$.

Step 6: the reduction to first order in $V$. The AL terms of (\ref{eq:BS}) contain the product $V(Q)V(Q-\Omega)$, i.e.\ $V^R(\vq,\omega)V^A(\vq,\omega)$ in (\ref{eq:XRA}). Following Chubukov, Betouras and Efremov (CBE) \cite{cbe}, this product is reduced to a difference. If the whole energy dependence of $V$ comes from $\chi_0$, i.e.\ (\ref{eq:rpa}) with an energy-independent $V_0$, then exactly
\begin{equation}
V(Q)\,V(Q-\Omega)=\frac{V(Q)-V(Q-\Omega)}{\chi_0(Q)-\chi_0(Q-\Omega)} ,
\label{eq:cbe}
\end{equation}
which is first order in $V$; it holds for $\Re\Sigma\neq0$ as well, provided $\chi_0$ is the bubble of the same $G$ of (\ref{eq:G}). CBE attribute this to the fact that the mode is damped only by the electrons; Eq.~(11) of Ref.~\cite{mv} expresses the same property. In the RA sector, at $\Omega\to0$, $V(Q)-V(Q-\Omega)\to2i\,\ImV$ and $\chi_0(Q)-\chi_0(Q-\Omega)\to2i\,\Im\chi_0^R$, so that
\begin{equation}
V^R(\vq,\omega)\,V^A(\vq,\omega)=\frac{\ImV(\vq,\omega)}{\Im\chi_0^R(\vq,\omega)}
\label{eq:cbeRA}
\end{equation}
at every $\omega$. No expansion in $\omega$ is involved. With (\ref{eq:Lchi}) the factor $\Im\chi_0^R$ cancels exactly, at every $\omega$:
\begin{equation}
V^RV^A\,\Pi_\Gamma^{RA}(\vq;\omega)=-\frac12\,\ImV(\vq,\omega)\,\Big\langle\frac{\Gamma_{RA}(\vp-\vq,y)}{S_{\vp-\vq}}-\frac{\Gamma_{RA}(\vp,y+\omega)}{S_{\vp}}\Big\rangle_{\vq,\omega}.
\label{eq:VVPi}
\end{equation}
The magnitude of the loop does not enter, only the shape of its weights. No low-energy form of the loop is used; its validity would be limited to $|\omega|$ small compared with the distance $\mu-\evh$ of the chemical potential from the van Hove energy, which is small near the van Hove filling, and smaller still when the van Hove peak is pinned near $\mu$ by $\Re\Sigma$ \cite{kas00}.

In Appendix~\ref{sec:flex} we show how this reduction to first order in $V(\vq,\omega)$ works for the FLEX approximation \cite{kas00,sca,kku}.

An alternative is not to reduce, and to keep $|V^R|^2$ of the given $V$ in (\ref{eq:XRA}). The factor $\ImV$ of (\ref{eq:VVPi}) is then replaced by $|V^R|^2\,\Im\chi_0^R$, of second order in $V$. For a mode with an additional damping $\gamma_0(\vq,\omega)\ge0$ ($\omega>0$) of non-electronic origin, $\Im(1/V^R)=-\Im\chi_0^R-\gamma_0$ and
\begin{equation}
\big|V^R\big|^2\,\Im\chi_0^R=\ImV\,\frac{\Im\chi_0^R}{\Im\chi_0^R+\gamma_0}\,\le\,\ImV .
\label{eq:Lgen}
\end{equation}
Here all of the damping comes from the electrons, as (\ref{eq:rpa}) states, $\gamma_0=0$, and we use (\ref{eq:VVPi}).

Inserting (\ref{eq:VVPi}) in (\ref{eq:XRA}), multiplying by $-2$ and summing over $\vq$, with $A(\vk',\eps')=(S_{\vk'}/\pi)\GG(\vk',\eps')$, $\vk'=\vk+\vq$, gives the AL RA terms:
\begin{equation}
\begin{aligned}W^{AL}_{RA}(\vk,\eps)={}&\frac{1}{\pi}\sum_{\vk'}\int_{-\infty}^{+\infty}d\eps'\,\ImV(\vq,\eps'-\eps)\big[n_B(\eps'-\eps)+n_F(\eps')\big]S_{\vk'}\GG(\vk',\eps')\\&\times\Big\langle\frac{\Gamma^x_{RA}(\vp-\vq,y)}{S_{\vp-\vq}}-\frac{\Gamma^x_{RA}(\vp,y+\eps'-\eps)}{S_{\vp}}\Big\rangle_{\vq,\eps'-\eps},\qquad \vq=\vk'-\vk .\end{aligned}
\label{eq:WAL}
\end{equation}
The coupling $g$ is fixed by (\ref{eq:gpeak}) for $V_A$ and by (\ref{eq:gB}) for $V_B$, so that the total $V$ satisfies (\ref{eq:cbeRA}) at $\vq=\vQ_i$ to first order in $\omega$ at $T_b$. Elsewhere the phenomenological $V_A$, $V_B$ need not satisfy it, and (\ref{eq:WAL}) defines the AL terms by $\ImV$, the same function of $V$ that gives the rate (\ref{eq:SV}) and the exchange term (\ref{eq:WRA}).

The AL part of the vertex correction to the resistivity is
\begin{equation}
\Delta_{\rm AL}=\frac{\rho-\rho_{\rm ex}}{\rho_{\rm bub}}=\sigma^{\rm bub}_{xx}\Big(\frac{1}{\sigma_{xx}}-\frac{1}{\sigma^{\rm ex}_{xx}}\Big),
\label{eq:DAL}
\end{equation}
with $\rho_{\rm ex}$ obtained with the exchange term alone and $\rho_{\rm bub}$ the empty bubble. The three conductivities are the diagonal component of (\ref{eq:sigX}) at the same $T$, $\mu(T)$ and rate: $\sigma_{xx}$ with the vertex of the full kernel, exchange (\ref{eq:WRA}) plus AL (\ref{eq:WAL}); $\sigma^{\rm ex}_{xx}$ with the vertex of the exchange kernel alone; and $\sigma^{\rm bub}_{xx}\equiv\sigma_{\rm bub}$ with $\Gamma=\vv$. By $C_4$ symmetry $\sigma_{yy}=\sigma_{xx}$ and $\sigma_{xy}=0$, so that $\rho=1/\sigma_{xx}$ in each case. In the numerical evaluation $\sigma_{xx}$ and $\sigma^{\rm ex}_{xx}$ are both from the full solution of (\ref{eq:vertex}), with the respective kernel (Section~\ref{sec:altrend}). Here and below, a difference between vertex corrections is given as an absolute difference of $\rho/\rho_{\rm bub}-1$, which is a number in units of $\rho_{\rm bub}$: a difference of $0.014$ means $0.014\,\rho_{\rm bub}$ in $\rho$, i.e.\ $1.4\%$ of $\rho_{\rm bub}$, not $1.4\%$ of the vertex correction itself.

Parabolic band. In a parabolic band with small-$q$ scattering, normal collisions must leave the current unrelaxed \cite{pym}. With (\ref{eq:WAL}) and (\ref{eq:WRA}), which contain the same $\ImV$, exchange and AL cancel exactly there, for any weights in the average (\ref{eq:pavg}) (Appendix~\ref{sec:parab}).

RR/AA parts. The AL terms also have RR/AA parts (Steps 4 and 5); they are treated with (\ref{eq:WRR}) in Section~\ref{sec:Q}.

\section{Energy integrals in closed form}\label{sec:closed}
The energy integrals of the exchange kernel, of the pair weight of the AL loop and of the bubble are done here, by residues, before any momentum sum. The $\eps'$-integral of the AL kernel $\cQ$ and the outer $\eps$-integral of the vertex term are done numerically. The closed forms are exact for the quasi-particle form (\ref{eq:Gqp}) and the $V$ of (\ref{eq:ImV}). Each of them is the same rational integral as for a Lorentzian with pole $\xi^*-iS^*$, times a factor $Z$ for each $G$: they are written below for general $\Re\Sigma$, and for $\Re\Sigma=0$, (\ref{eq:qp0}), $Z=1$, $\xi^*=\xi$ and $S^*=S$. Beyond the quasi-particle form, for a strongly energy-dependent $\Re\Sigma$, the integrals must be done numerically. The results contain the digamma function $\psi$ and its derivatives $\psi'$, $\psi''$ at complex argument.

\subsection{Two contour integrals}
For a pole $p$ off the real axis let
\begin{equation}
y_p=\frac{-i\,p}{2\pi T}\ \ (\Im p>0),\qquad y_p=\frac{+i\,p}{2\pi T}\ \ (\Im p<0),\qquad\text{so that }\Re y_p>0 .
\end{equation}
With a symmetric cutoff $E_c\to\infty$,
\begin{equation}
\int_{-E_c}^{E_c}\!d\omega\,\frac{\tanh(\omega/2T)}{\omega-p}=2\ln\frac{E_c}{2\pi T}-2\psi\big(\tfrac12+y_p\big),\qquad
{\rm P}\!\!\int_{-E_c}^{E_c}\!d\omega\,\frac{\coth(\omega/2T)}{\omega-p}=2\ln\frac{E_c}{2\pi T}-\psi(y_p)-\psi(1+y_p).
\label{eq:Jint}
\end{equation}
They follow from $\tanh(z/2T)=\sum_{n=-\infty}^{+\infty}2T/(z-i\eps_n)$, $\eps_n=(2n+1)\pi T$, and $\coth(z/2T)=\sum_{m=-\infty}^{+\infty}2T/(z-i\omega_m)$, $\omega_m=2m\pi T$. For a rational $f(\omega)=\sum_jr_j/(\omega-p_j)$ that decays at least as $\omega^{-2}$, $\sum_jr_j=0$ and the cutoff terms cancel:
\begin{equation}
\begin{aligned}&\int_{-\infty}^{+\infty}d\omega\,\tanh\frac{\omega+\eps}{2T}\,f(\omega)=-2\sum_jr_j\,\psi\big(\tfrac12+y_{p_j+\eps}\big),\\
&{\rm P}\!\!\int_{-\infty}^{+\infty}d\omega\,\coth\frac{\omega}{2T}\,f(\omega)=-\sum_jr_j\big[\psi(y_{p_j})+\psi(1+y_{p_j})\big].\end{aligned}
\label{eq:lemma}
\end{equation}

\subsection{The exchange kernel}
The $\eps'$-integral of (\ref{eq:WRA}), with the vertex taken out (Section~\ref{sec:final}), defines the kernel
\begin{equation}
\begin{aligned}\cP(\vk,\vk';\eps)&\equiv\frac1\pi\int_{-\infty}^{+\infty}d\eps'\,\ImV(\vk'-\vk,\eps'-\eps)\big[n_B(\eps'-\eps)+n_F(\eps')\big]\,\GG(\vk',\eps')\\&=Z_{\vk'}^2\sum_i\cP_1\big(w_i;\,\xi^*_{\vk'},S^*_{\vk'};\,\eps\big),\end{aligned}
\label{eq:Pdef}
\end{equation}
with one term per peak of $V_A$, or the single term of $V_B$, and $w_i\equiv a_i(\vk'-\vk)\,\omega_0$. Use $n_B(\omega)+n_F(\omega+\eps)=\tfrac12[\coth(\omega/2T)-\tanh((\omega+\eps)/2T)]$, and $\omega=\eps'-\eps$. With (\ref{eq:Gqp}), $\GG=Z^2/[(\eps'-\xi^*)^2+S^{*2}]$. The integrand is $\tfrac12 g\omega_0Z^2$ times $f(\omega)=\omega/(\omega^2+w^2)\cdot1/[(\omega+\eps-\xi)^2+S^2]$ and the thermal factor, with $\xi=\xi^*_{\vk'}$, $S=S^*_{\vk'}$. $f$ has poles at $\pm iw$ and at $\xi-\eps\pm iS$, and decays as $\omega^{-3}$. Then (\ref{eq:lemma}) gives
\begin{equation}
\begin{aligned}
\cP_1(w;\xi,S;\eps)=\frac{g\,\omega_0}{\pi}\,\Re\Bigg\{&\frac{2\psi\big(\tfrac12+\frac{w-i\eps}{2\pi T}\big)-\psi\big(\frac{w}{2\pi T}\big)-\psi\big(1+\frac{w}{2\pi T}\big)}{2\big[(\eps-\xi+iw)^2+S^2\big]}\\
&+\frac{(\xi-\eps+iS)\Big[2\psi\big(\tfrac12+\frac{S-i\xi}{2\pi T}\big)-\psi\big(\frac{S-i(\xi-\eps)}{2\pi T}\big)-\psi\big(1+\frac{S-i(\xi-\eps)}{2\pi T}\big)\Big]}{2iS\big[(\xi-\eps+iS)^2+w^2\big]}\Bigg\}.
\end{aligned}
\label{eq:P1}
\end{equation}

 $\cP\ge0$, because $\ImV(\omega)[n_B(\omega)+n_F(\eps+\omega)]\ge0$. We emphasize that (\ref{eq:P1}) is valid for both $V_A$ and $V_B$, because they are both in the form $V(\vq,\omega)=g/(a(\vq)-i\omega/\omega_0)$, term by term, with $a=a_i$ of (\ref{eq:VA}) or $a$ of (\ref{eq:VB}).

Moreover, neither the $\eps'$-range nor the form of $n_B$, $n_F$ is approximated. $\GG(\vk',\eps')$ is kept at the scattered momentum and energy.

For $V_A$ at $d=\pi$ the four peaks coincide; (\ref{eq:Pdef})
is one term with $g\to\geff$ and
$w=a(\vk'-\vk)\,\omega_0$, $a=c^2+r^2(\vk'-\vk-\vQ)^2$. For $V_B$ it is one term at every $d$, with $a$ of (\ref{eq:VB}).

\subsection{Representative values and asymptotic forms of $\cP_1$}\label{sec:P1asym}
On shell, $\eps=\xi$. With $\Psi(u)\equiv2\psi\big(\tfrac12+\frac{u-i\eps}{2\pi T}\big)-\psi\big(\frac{u}{2\pi T}\big)-\psi\big(1+\frac{u}{2\pi T}\big)$, (\ref{eq:P1}) reduces to
\begin{equation}
\cP_1(w;\eps,S;\eps)=\frac{g\,\omega_0}{2\pi}\,\frac{\Re\big[\Psi(S)-\Psi(w)\big]}{w^2-S^2}.
\label{eq:P1on}
\end{equation}
At $S=w$ both denominators of (\ref{eq:P1}) vanish; the singularity is removable, and the limit is
\begin{equation}
\cP_1(w;\eps,w;\eps)=-\frac{g\,\omega_0}{4\pi w}\,\Re\,\Psi'(w),\qquad
\Psi'(u)=\frac{1}{2\pi T}\Big[2\psi'\big(\tfrac12+\tfrac{u-i\eps}{2\pi T}\big)-\psi'\big(\tfrac{u}{2\pi T}\big)-\psi'\big(1+\tfrac{u}{2\pi T}\big)\Big].
\label{eq:P1lim}
\end{equation}

Asymptotic forms. Let $S=\eta T$, and
\begin{equation}
F(\eta)=\frac1\pi\int_{-\infty}^{\infty}dx\,\frac{x}{\sinh x}\,\frac{\eta}{x^2+\eta^2},\qquad F(0)=1,\quad F(\eta)\to\frac{\pi}{2\eta}\ (\eta\gg1).
\label{eq:Fc}
\end{equation}
$F(0.25)=0.899$, $F(1)=0.682$, $F(4)=0.326$; the large-$\eta$ limit is approached slowly.

$T,S\ll w$: $\ImV$ is linear in $\omega$ over the thermal window, and
\begin{equation}
\cP_1\simeq\frac{g\,\omega_0}{w^2}\,\frac{T}{S}\,F\Big(\frac{S}{T}\Big)\;=\;
\begin{cases}g\,\omega_0\,T/(w^2S), & S\ll T,\\[2pt] \pi g\,\omega_0\,T^2/(2w^2S^2), & S\gg T.\end{cases}
\label{eq:P1low}
\end{equation}
For $S\propto T$, $\cP_1\to g\omega_0F(\eta)/(\eta w^2)$ as $T\to0$: it stays finite.

$T\gg w$: $n_B(\omega)\simeq T/\omega$ over the range of $\ImV$, and
\begin{equation}
\cP_1\simeq\frac{g\,\omega_0\,T}{w\,S\,(w+S)} .
\label{eq:P1high}
\end{equation}
Temperatures $T\ge\omega_0=0.2t$ are given to show the asymptotics. Since $w\ge c^2\omega_0$, the form (\ref{eq:P1low}) needs $T,S\ll c^2\omega_0$ at the centre of a peak; for small $c$ the form (\ref{eq:P1high}) applies there already at low $T$ (Table~\ref{tab:P1}, $c^2=10^{-2}$).

\begin{table}[h]
\centering\small
\caption{$\cP_1(w;\xi,S;\eps)$ at $\eps=\xi=0$, $S=\eta T$, in units of $g/\omega_0$, with $g\to\geff$ at $d=\pi$ ($\geff/\omega_0=37.8$ at $\ph=0.20$, with $\geff$ at $\mu(T_b)$, Table~\ref{tab:dcoup}). The column $T\to0$ is the limit (\ref{eq:P1low}), reproduced by (\ref{eq:P1}) at $T=10^{-4}\omega_0$ to three digits. The entries at $S=w$ use (\ref{eq:P1lim}). Upper part: $c^2=1$; lower part: $c^2=10^{-2}$. In each part the three values of $w/\omega_0=c^2$, $c^2+4$, $c^2+9$ are the centre of a peak and $|\vk'-\vk-\vQ_i|=2/r$, $3/r$ for $V_A$ (for $V_B$, $2\sqrt2/(ra_0)$, $3\sqrt2/(ra_0)$, within the quadratic form of $a(\vq)$ near the peak); for $c^2=10^{-2}$ the column $T\to0$ requires $T,S\ll c^2\omega_0$.}
\label{tab:P1}
\begin{tabular}{cc|cccc|ccc}
\toprule
 & & \multicolumn{4}{c|}{(\ref{eq:P1})} & \multicolumn{3}{c}{(\ref{eq:P1high})}\\
$\eta$ & $w/\omega_0$ & $T\to0$ & $T=\omega_0$ & $5\omega_0$ & $10\omega_0$ & $T=\omega_0$ & $5\omega_0$ & $10\omega_0$\\
\midrule
\multicolumn{9}{l}{$c^2=1$}\\
\midrule
0.25 & 1 & 3.60 & 3.11 & 1.77 & 1.14 & 3.20 & 1.78 & 1.14\\
0.25 & 5 & 0.144 & 0.142 & 0.124 & 0.105 & 0.152 & 0.128 & 0.107\\
0.25 & 10 & 0.0360 & 0.0358 & 0.0340 & 0.0311 & 0.0390 & 0.0356 & 0.0320\\
\midrule
1 & 1 & 0.682 & 0.455 & 0.163 & 0.0898 & 0.500 & 0.167 & 0.0909\\
1 & 5 & 0.0273 & 0.0261 & 0.0182 & 0.0126 & 0.0333 & 0.0200 & 0.0133\\
1 & 10 & 0.00682 & 0.00674 & 0.00571 & 0.00455 & 0.00909 & 0.00667 & 0.00500\\
\midrule
4 & 1 & 0.0815 & 0.0400 & 0.0113 & 0.00594 & 0.0500 & 0.0119 & 0.00610\\
4 & 5 & 0.00326 & 0.00295 & 0.00160 & 0.000983 & 0.00556 & 0.00200 & 0.00111\\
4 & 10 & 0.000815 & 0.000791 & 0.000573 & 0.000400 & 0.00179 & 0.000833 & 0.000500\\
\midrule
\multicolumn{9}{l}{$c^2=10^{-2}$}\\
\midrule
0.25 & 0.01 & $3.60\times10^{4}$ & 1540 & 317 & 159 & 1540 & 317 & 159\\
0.25 & 4.01 & 0.224 & 0.220 & 0.185 & 0.151 & 0.234 & 0.190 & 0.153\\
0.25 & 9.01 & 0.0443 & 0.0441 & 0.0415 & 0.0376 & 0.0479 & 0.0433 & 0.0386\\
\midrule
1 & 0.01 & 6820 & 98.9 & 20.0 & 9.99 & 99.0 & 20.0 & 9.99\\
1 & 4.01 & 0.0424 & 0.0398 & 0.0256 & 0.0170 & 0.0498 & 0.0277 & 0.0178\\
1 & 9.01 & 0.00840 & 0.00828 & 0.00686 & 0.00535 & 0.0111 & 0.00792 & 0.00584\\
\midrule
4 & 0.01 & 815 & 6.22 & 1.25 & 0.625 & 6.23 & 1.25 & 0.625\\
4 & 4.01 & 0.00507 & 0.00441 & 0.00216 & 0.00128 & 0.00778 & 0.00260 & 0.00142\\
4 & 9.01 & 0.00100 & 0.000968 & 0.000675 & 0.000462 & 0.00213 & 0.000956 & 0.000566\\
\bottomrule
\end{tabular}
\end{table}

{\it On the hot and far points.} The three values $w/\omega_0=c^2$, $c^2+4$ and $c^2+9$ of each part of Table~\ref{tab:P1} are chosen as follows. $w=c^2\omega_0$ ($a=c^2$) is the centre of a peak, i.e.\ a hot-spot pair. Since $w/\omega_0=c^2+r^2|\vk'-\vk-\vQ_i|^2$, $w=(c^2+4)\omega_0$ and $(c^2+9)\omega_0$ correspond to $|\vk'-\vk-\vQ_i|=2/r$ and $3/r$ for $V_A$. For $V_B$, with $a(\vq)\simeq c^2+(r^2a_0^2/2)(\vq-\vQ_i)^2$ near the peak, they correspond to $2\sqrt2/(ra_0)$ and $3\sqrt2/(ra_0)$, provided $a\le c^2+4r^2$ allows these values of $w$. Table~\ref{tab:P1} thus gives $\cP_1$ at a hot-spot pair and at two momenta away from it, on the scale of the peak width.

At $T=0.08t=0.4\omega_0$, (\ref{eq:P1low}) differs from (\ref{eq:P1}) at $w=\omega_0$, the centre of a peak for $c^2=1$, by 4\% ($\eta=0.25$), 14\% ($\eta=1$) and 16--31\% ($\eta=1.25$--$4$, reached at the hot spots for $s_0=0.1t$), and at $w=5\omega_0$ by at most $2\%$ (below $1\%$ for $\eta\le1$). The kernel thus scales as $1/w^2$, i.e.\ as $a^{-2}$, away from the centre of the peak, and at its centre, for $c^2=1$, it departs from this scaling by the amounts just given. The numerical results use (\ref{eq:P1}) throughout.

\subsection{The rate}
With $A=(S/\pi)\GG$, (\ref{eq:GGA}), which holds for any $\Re\Sigma$, the rate (\ref{eq:SV}) is a weighted sum of the same kernel, with the rate $S_{\vk'}$ itself (not $S^*_{\vk'}$) as the weight:
\begin{equation}
S_V(\vk,\eps)=\sum_{\vk'}S_{\vk'}\,\cP(\vk,\vk';\eps).
\label{eq:SVP}
\end{equation}

\subsection{The AL weight}\label{sec:Aclosed}
Let
\begin{equation}
E=\xi^*_{\vp}-iS^*_{\vp},\qquad E'=\xi^*_{\vp'}-iS^*_{\vp'}
\label{eq:Edef}
\end{equation}
be the complex energies of the poles of $G^R(\vp,\eps)$ and $G^R(\vp',\eps)$ of (\ref{eq:Gqp}) in the lower half plane ($E=\xi_{\vp}-iS_{\vp}$ for $\Re\Sigma=0$), and $\Theta_T(E)=\int_{-\infty}^{+\infty}d\eps\,(-\partial n_F/\partial\eps)/(\eps-E)$. For $\Im E<0$,
\begin{equation}
\Theta_T(E)=-\frac{i}{2\pi T}\,\psi'\Big(\frac12+\frac{iE}{2\pi T}\Big),\qquad \Theta_T(E^{*})=\Theta_T(E)^* .
\label{eq:PhiT}
\end{equation}
With (\ref{eq:Edef}), $A(\vp,\eps)=-\pi^{-1}Z_{\vp}\Im(\eps-E)^{-1}$, and partial fractions, the weight (\ref{eq:Aweight}) is
\begin{equation}
D(\vp,\vp')=\frac{Z_{\vp}Z_{\vp'}}{2\pi^2}\,\Re\Bigg\{\frac{\Theta_T(E)-\Theta_T(E'^{*})}{E-E'^{*}}-\frac{\Theta_T(E)-\Theta_T(E')}{E-E'}\Bigg\}.
\label{eq:Aclosed}
\end{equation}

$D$ is the low-energy limit of the pair weight $\cE$ of (\ref{eq:chiE}), $\cE(\vp',\vp;\omega)=\omega D(\vp',\vp)+O(\omega^2)$. $\cE$ itself is also in closed form. With the Lorentzian continued to complex argument,
\begin{equation}
\mathcal A_{\vp}(z)=\frac{Z_{\vp}}{\pi}\,\frac{S^*_{\vp}}{(z-\xi^*_{\vp})^2+S^{*2}_{\vp}},\qquad A(\vp,y)=\mathcal A_{\vp}(y)\ \ (y\ \text{real}),
\label{eq:Acont}
\end{equation}
the integrand $A(\vp',y)A(\vp,y+\omega)$ of (\ref{eq:chiE}) is rational in $y$, with simple poles at $E_{\vp'}$, $E^*_{\vp'}$, $E_{\vp}-\omega$ and $E^*_{\vp}-\omega$, and decays as $y^{-4}$. With $n_F(y)-n_F(y+\omega)=\frac12[\tanh((y+\omega)/2T)-\tanh(y/2T)]$, (\ref{eq:lemma}) applies to each term, and the residues in the lower half plane are the complex conjugates of those in the upper half plane:
\begin{equation}
\begin{aligned}\cE(\vp',\vp;\omega)=\frac1\pi\,\Im\Big\{&Z_{\vp'}\,\mathcal A_{\vp}\big(E^*_{\vp'}+\omega\big)\Big[\psi\Big(\tfrac12-\tfrac{iE^*_{\vp'}}{2\pi T}\Big)-\psi\Big(\tfrac12-\tfrac{i(E^*_{\vp'}+\omega)}{2\pi T}\Big)\Big]\\
&+Z_{\vp}\,\mathcal A_{\vp'}\big(E^*_{\vp}-\omega\big)\Big[\psi\Big(\tfrac12-\tfrac{i(E^*_{\vp}-\omega)}{2\pi T}\Big)-\psi\Big(\tfrac12-\tfrac{iE^*_{\vp}}{2\pi T}\Big)\Big]\Big\}.\end{aligned}
\label{eq:Eclosed}
\end{equation}
All arguments of $\psi$ have real part $\frac12+S^*/2\pi T$. Where $E^*_{\vp'}+\omega=E^*_{\vp}$ the two terms have poles of opposite residue that cancel, and the singularity is removable. With (\ref{eq:chiE}), (\ref{eq:Eclosed}) gives $\Im\chi_0^R(\vq,\omega)$, at every $\omega$.

\subsection{The AL kernel}\label{sec:ALkernel}
With the vertex inside the loop held at zero energy, $\Gamma_{RA}(\vp-\vq,y)\approx\Gamma_{RA}(\vp-\vq)$ and $\Gamma_{RA}(\vp,y+\omega)\approx\Gamma_{RA}(\vp)$, which is exact for an energy-independent vertex, and is otherwise part of the locality of Section~\ref{sec:rational} ($w_{\vq}$ confines $y$ to the interval between $-\omega$ and $0$, broadened by $T$ and $S$, and the outer thermal factor confines $|\omega|\lesssim\max(T,|\eps|)$), (\ref{eq:WAL}) becomes
\begin{equation}
W^{AL}_{RA}(\vk,\eps)=\sum_{\vk'}S_{\vk'}\sum_{\vp}\cQ(\vk,\vk',\vp;\eps)\Big[\frac{\Gamma^x_{RA}(\vp-\vq)}{S_{\vp-\vq}}-\frac{\Gamma^x_{RA}(\vp)}{S_{\vp}}\Big],\qquad \vq=\vk'-\vk,
\label{eq:WALQ}
\end{equation}
with the AL kernel
\begin{equation}
\begin{gathered}\cQ(\vk,\vk',\vp;\eps)=2\int_{-\infty}^{+\infty}d\eps'\,\big[n_B(\eps'-\eps)+n_F(\eps')\big]\,\GG(\vk',\eps')\,\ImV(\vq,\omega)\,\frac{\cE(\vp-\vq,\vp;\omega)}{\Im\chi_0^R(\vq,\omega)}\ \ge0,\\ \omega=\eps'-\eps .\end{gathered}
\label{eq:Qdef}
\end{equation}
The average (\ref{eq:pavg}) is contained in $\cQ$: with the vertex at zero energy the $y$-integral gives $\cE$, and $2\pi\cE/\Im\chi_0^R$ is its normalized weight. {\it (\ref{eq:WALQ}) is used in Solutions 1, 2 and 3 only}; the full solution uses (\ref{eq:vertex}), with the average over $\vp$ and $y$.
$\cQ\ge0$ because $\cE/\Im\chi_0^R$ and $\ImV(\omega)[n_B(\omega)+n_F(\eps+\omega)]$ are non-negative. The $\eps'$-integrand contains the $\psi$-functions of (\ref{eq:Eclosed}) and is not rational, so the $\eps'$-integral of $\cQ$ is done numerically.

Numerical evaluation. $\cQ$ is never stored. In (\ref{eq:vertex}) the loop enters only through $\langle\cdots\rangle_{\vq,\omega}=\mathcal B(\vq,\omega)/\Im\chi_0^R(\vq,\omega)$, with $\mathcal B(\vq,\omega)=2\pi\sum_{\vp}\int dy\,w_{\vq}(\vp,y;\omega)[\Gamma(\vp-\vq,y)/S_{\vp-\vq}-\Gamma(\vp,y+\omega)/S_{\vp}]$, a function of $(\vq,\omega)$. On the uniform energy grid of Section~\ref{sec:numeval}, with $n_F(y)-n_F(y+\omega)$ split into its two terms, $\mathcal B$ is a sum of four correlations in $(\vp,y)$ at the lag $(\vq,\omega)$, done by fast Fourier transforms over the $256\times256$ momentum grid and, with zero padding, along the energy grid. The outer $\vk'$- and $\eps'$-sums, with $n_B(\omega)+n_F(\eps')$ split into its two terms on the same finite grid, are correlations of the same kind; at $\omega=0$, $n_B(\omega)\ImV\langle\cdots\rangle_{\vq,\omega}$ is finite and equals $T\,\partial_\omega\ImV\,\partial_\omega\mathcal B/\partial_\omega\Im\chi_0^R$. The $y$-sum on the energy grid reproduces $\Im\chi_0^R$ of (\ref{eq:Eclosed}) to within $1.7\times10^{-3}$ of itself for $|\omega|\le5T$, in 19 sets of parameters ($\ph=0.10$, $0.20$ and $0.30$, both $V$, $s_0=0.01$--$0.1t$, $T=0.006$, $0.04$ and $0.14t$), each at four wave vectors $\vq$; the difference grows to $1.3\times10^{-2}$ at $|\omega|=9T$, because the energy grid ends at $12T$.

\subsection{The outer $\eps$-integrals}
With
\begin{equation}
z_{\vk}\equiv\frac12+\frac{S^*_{\vk}+i\xi^*_{\vk}}{2\pi T},
\label{eq:zk}
\end{equation}
(\ref{eq:PhiT}) and its derivative give
\begin{equation}
\int_{-\infty}^{+\infty}d\eps\dfe\GG(\vk,\eps)=\frac{Z_{\vk}^2\,\Re\psi'(z_{\vk})}{2\pi T\,S^*_{\vk}},\qquad
\int_{-\infty}^{+\infty}d\eps\dfe\big(G^R(\vk,\eps)\big)^2=\frac{Z_{\vk}^2\,\psi''(z_{\vk})}{(2\pi T)^2}.
\label{eq:outer}
\end{equation}
For $\Re\Sigma=0$, $z_{\vk}=\tfrac12+(S_{\vk}+i\xi_{\vk})/2\pi T$ and the factors $Z^2_{\vk}$ are 1. For $T\ll S^*_{\vk}$, $\psi'(z)\to(z-\tfrac12)^{-1}$ and $\psi''(z)\to-(z-\tfrac12)^{-2}$, and (\ref{eq:outer}) become $Z^2/(\xi^{*2}+S^{*2})$ and $Z^2/(\xi^*-iS^*)^2$: the
values at $\eps=0$.

\section{Final formulae for the conductivity}\label{sec:final}
The conductivity sought for is given by a formula similar to that of our previous work
\cite{kas18}, with both Eliashberg terms, the RR vertex from (\ref{eq:ward}),
and the RA vertex from the local forms Solutions 1, 2 and 3 below, or
from the full solution of the vertex equation. The energy integrals
inside the kernels are those of Section~\ref{sec:closed}.

The roles of the solutions are distinct. The full solution is the exact solution of (\ref{eq:vertex}): it is obtained numerically on the $(\vk,\eps)$ grid, with no approximation to (\ref{eq:vertex}) beyond the discretization (Section~\ref{sec:full}); (\ref{eq:vertex}) itself contains the approximation (\ref{eq:WRR0}). It is the reference: all values of $\rho(T)$, of its exponent and of the vertex corrections quoted as results (Sections~\ref{sec:wide}, \ref{sec:altrend}, \ref{sec:npic}, \ref{sec:dres3} and Appendix~\ref{sec:dres}) are from it, $\Delta_{\rm AL}$ of (\ref{eq:DAL}) included. Solutions 1, 2 and 3 are approximate, local, algebraic forms of the same vertex. They have two roles. First, they give the conductivity as an explicit formula, (\ref{eq:sigX}), from which the exponent $n$ can be analysed algebraically; the analysis of Sections~\ref{sec:boltz}--\ref{sec:nV} rests on Solution 1, the only form with a Boltzmann transport rate. Second, compared with the full solution, they show which features of the vertex control $\sigma$: its magnitude, its direction relative to $\vv$, and the exactness to first order in the kernel. They are compared with the full solution throughout, and are not used for the final numbers.

\subsection{Vertex equation and conductivity}\label{sec:Q}
$W_{RR/AA}$ collects all RR/AA contributions to the RA vertex: the exchange part (\ref{eq:WRR}), and the RR/AA parts of the AL terms (Steps 4 and 5 of Section~\ref{sec:al}). By Appendix~\ref{sec:WRRapp}, exactly and for any $\Re\Sigma$,
\begin{equation}
W_{RR/AA}(\vk,\eps)=\nabla_{\vk}\Re\Sigma^R(\vk,\eps)+W_{\rm th}(\vk,\eps).
\label{eq:WRRsplit}
\end{equation}
The first term is the velocity renormalization, the partner of $\Re\Sigma$ in $G$ and in Ward's identity (\ref{eq:ward}); it is kept, and together with $\vv_{\vk}$ it forms the driving term $\tv$ of (\ref{eq:vtil}). $W_{\rm th}$ is the sum of the thermal-window terms, $-\nabla_{\vk}\Delta$ of (\ref{eq:WexReS}) and the inner AL RR/AA parts (\ref{eq:PiinRR}). They do not vanish. They carry the factor $n_B+n_F$ but not the large factor $1/S$ of the retained kernels, so they are small compared with them, and we neglect them:
\begin{equation}
W_{\rm th}(\vk,\eps)\simeq0 .
\label{eq:WRR0}
\end{equation}
For $\Re\Sigma=0$, (\ref{eq:WRRsplit}) is $W_{RR/AA}=W_{\rm th}$; with (\ref{eq:WRR0}) it is neglected, and $\tv=\vv$. All results of this paper are for $W_{\rm th}$ neglected.

{\it The error of this approximation was calculated as follows.} If $W_{\rm th}$ is kept, it adds to the driving term of (\ref{eq:vertex}) below, i.e.\ $\Gamma=\tv+W_{\rm th}+\mathcal K\,\Gamma$ in the notation of (\ref{eq:vertexK}), and it changes $\Gamma$ by $(1-\mathcal K)^{-1}W_{\rm th}$. Both parts of $W_{\rm th}$ were calculated from (\ref{eq:ReSigX}) and (\ref{eq:PiinRR}), and the resulting change of $\sigma$ from the full solution, for 212 sets of parameters ($\ph=0.10$, $0.20$ and $0.30$, both $V$, $T=0.006$--$0.14t$). At $d\ge0.85\pi$, $\sigma$ changes by at most $1.3\%$, and at $d=\pi/2$ by at most $3.4\%$; the largest changes occur at $T_2=0.14t$ for $s_0=0.01t$. At $T\le0.042t$ they are at most $0.5\%$ and $0.9\%$, respectively. The average exponent $n_L$ of Section~\ref{sec:npic} changes, in the 41 cases calculated, by at most $0.004$ at $d\ge0.85\pi$ and by at most $0.015$ at $d=\pi/2$. The average $n_{AV}$ was calculated with $W_{\rm th}$ in four of these cases, all for $s_0=0.1t$: it changes by at most $0.004$ in the two cases at $d=0.85\pi$, $r=1$, and by at most $0.014$ in the two cases at $d=\pi/2$, $r=2$.

Collecting (\ref{eq:BS}), (\ref{eq:WRA}), (\ref{eq:WAL}) and (\ref{eq:WRRsplit})--(\ref{eq:WRR0}),
the RA vertex $\Gamma\equiv\Gamma_{RA}$ obeys
\begin{equation}
\begin{aligned}
\Gamma(\vk,\eps)={}&\tv(\vk,\eps)+\frac1\pi\sum_{\vk'}\int_{-\infty}^{+\infty}d\eps'\,\ImV(\vq,\omega)\,\big[n_B(\omega)+n_F(\eps')\big]\,\GG(\vk',\eps')\\
&\times\Big\{\Gamma(\vk',\eps')+S_{\vk'}\Big\langle\frac{\Gamma(\vp-\vq,y)}{S_{\vp-\vq}}-\frac{\Gamma(\vp,y+\omega)}{S_{\vp}}\Big\rangle_{\vq,\omega}\Big\},\\
&\vq=\vk'-\vk,\qquad\omega=\eps'-\eps,
\end{aligned}
\label{eq:vertex}
\end{equation}
with $G$ of (\ref{eq:G}). Symbolically, (\ref{eq:vertex}) reads
\begin{equation}
\Gamma=\tv+\mathcal K\Gamma ,
\label{eq:vertexK}
\end{equation}
where the kernel $\mathcal K$ is the linear integral operator of (\ref{eq:vertex}) acting on $\Gamma$: the exchange term $\Gamma(\vk',\eps')$ and the AL term $S_{\vk'}\langle\Gamma(\vp-\vq,y)/S_{\vp-\vq}-\Gamma(\vp,y+\omega)/S_{\vp}\rangle_{\vq,\omega}$ in the braces, with the weight $\pi^{-1}\ImV(\vq,\omega)[n_B(\omega)+n_F(\eps')]\,\GG(\vk',\eps')$, summed over $\vk'$ and integrated over $-\infty<\eps'<+\infty$; $\langle\cdots\rangle_{\vq,\omega}$ is the average (\ref{eq:pavg}). We write $\mathcal K=\mathcal K_{\rm ex}+\mathcal K_{\rm AL}$. For $\Re\Sigma=0$ the driving term is $\vv_{\vk}$; this is the equation solved in all numerical calculations.

Already, with (\ref{eq:vertex}) we can see the $T$ dependence of
$\sigma(T)$. $\GG$ yields
\begin{equation}
n\sim p
\label{eq:nsimp}
\end{equation}
(cf.\ after (\ref{eq:sigX0})
and see Sections~\ref{sec:trate} and \ref{sec:nV}). Modifications of $n$ originate from the crossover between the clean and dirty limits, from the vertex corrections, exchange and AL, and from $\mu(T)$ and the anisotropy of the rate (Sections~\ref{sec:nV} and \ref{sec:bandpart}). The AL terms enter in the form $S\langle\Gamma/S\rangle$ of (\ref{eq:vertex}). The vertex corrections, exchange and AL, follow the kernel, whose ratio to the imposed rate, $\kappa_S$ of (\ref{eq:kappaS}), varies with $T$; at $\ph=0.30$, $p=1$, this makes them grow with $T$ (Sections~\ref{sec:rateoff} and \ref{sec:altrend}).

With (\ref{eq:ward}) in (\ref{eq:eliash}), and averaging $\sigma_{xx}$ and $\sigma_{yy}$, which are equal by $C_4$ (Section~\ref{sec:c4}):
\begin{equation}
\begin{aligned}\sigma=\frac{1}{2\pi}\int_{-\infty}^{+\infty}d\eps\dfe\sum_{\vk}\Big[&\vv_{\vk}\cdot\Gamma(\vk,\eps)\,\GG(\vk,\eps)-\vv_{\vk}\cdot\tv(\vk,\eps)\,\Re\big(G^R(\vk,\eps)\big)^2\\&-\vv_{\vk}\cdot\nabla_{\vk}S(\vk,\eps)\,\Im\big(G^R(\vk,\eps)\big)^2\Big].\end{aligned}
\label{eq:sigmafinal}
\end{equation}
In the quasi-particle form (\ref{eq:Gqp}) the $G$-factors are explicit functions of $x^*=\eps-\xi^*_{\vk}$, $S^*_{\vk}$ and $Z_{\vk}$:
\begin{equation}
\GG=\frac{Z^2}{x^{*2}+S^{*2}},\qquad \Re(G^R)^2=Z^2\frac{x^{*2}-S^{*2}}{(x^{*2}+S^{*2})^2},\qquad \Im(G^R)^2=-Z^2\frac{2x^*S^*}{(x^{*2}+S^{*2})^2}.
\label{eq:Gfac}
\end{equation}
For $\Re\Sigma=0$, (\ref{eq:qp0}), $\tv=\vv$ and $\vv\cdot\tv=|\vv_{\vk}|^2$ in (\ref{eq:sigmafinal}), $\nabla S=\nabla S_{\vk}$, and (\ref{eq:Gfac}) are $\GG=1/(x^2+S^2)$, $\Re(G^R)^2=(x^2-S^2)/(x^2+S^2)^2$, $\Im(G^R)^2=-2xS/(x^2+S^2)^2$, with $x=\eps-\xi_{\vk}$, $S=S_{\vk}$.
The $\vk$-sums run over the whole zone. With $\Gamma=\vv$, $\Re\Sigma=0$ and constant $S$, (\ref{eq:sigmafinal}) is the Lorentzian-broadened bubble; for $S\to0$ it reduces to the Boltzmann form $2\sum_{\vk}(-\partial n_F/\partial\xi)(v^x)^2\tau$, $\tau=1/2S$. For $\Re\Sigma$ that depends only on $\eps$, $\tv=\vv$ and $\xi^*=Z[\xi+\Re\Sigma^R(0)]$; the constant $\Re\Sigma^R(0)$ is absorbed into $\mu$, so that $\xi^*=Z\xi$, and $\GG\to(\pi Z/S)\,\delta(\eps-Z\xi_{\vk})$ for $S\to0$: the $\xi$-integral supplies $1/Z$, which cancels $Z$, and the Boltzmann form is unchanged, independent of $Z$, the known cancellation of the mass enhancement in the dc conductivity. A $\vk$-dependent $\Re\Sigma$ changes $\sigma$ through $\tv$ and through the renormalized Fermi surface $\xi^*=0$.

\subsection{The vertex as a rational function, and locality}\label{sec:rational}
This subsection connects the integral equation (\ref{eq:vertex}) with the explicit formulae for $\Gamma$ below.

{\it The exact solution has the form of a rational function.} Write in-plane vectors $\mathbf w$ as complex numbers, $w_c=w^x+iw^y$, and $\hat v_c$ for the unit vector $\hat\vv_{\vk}=\vv_{\vk}/|\vv_{\vk}|$, $|\hat v_c|=1$. $\mathcal K$ is real and acts in the same way on both components of $\Gamma$, so it acts on $\Gamma_c$ as on a scalar function. Wherever $\vv_{\vk}\neq0$ the vertex can be written exactly as
\begin{equation}
\Gamma_c(\vk,\eps)=\hat v_c(\vk)\,M_c(\vk,\eps),
\label{eq:Mc}
\end{equation}
where $|M_c|=|\Gamma|$ is the magnitude of the vertex and $\arg M_c$ rotates it away from the velocity. Multiplying $\Gamma=\tv+\mathcal K\Gamma$ by $\hat v_c^{\,*}(\vk)$, and dividing and multiplying the last term by $M_c(\vk,\eps)$, gives, wherever $M_c\neq0$,
\begin{equation}
M_c(\vk,\eps)=\frac{\hat v_c^{\,*}(\vk)\,\tilde v_c(\vk,\eps)}{1-\mathcal R[M_c](\vk,\eps)},\qquad
\mathcal R[M_c](\vk,\eps)=\hat v_c^{\,*}(\vk)\,\frac{\big(\mathcal K\,\hat v_cM_c\big)(\vk,\eps)}{M_c(\vk,\eps)} .
\label{eq:Mexact}
\end{equation}
For $\Re\Sigma=0$ the numerator is $|\vv_{\vk}|$. (\ref{eq:Mexact}) is exact, and contains all orders in $\mathcal K$. The unknown function appears in $\mathcal R$ only through the ratios of its values at the points from which the kernel draws to its value at $(\vk,\eps)$: with (\ref{eq:vertex}),
\begin{equation}
\begin{aligned}
\mathcal R[M_c](\vk,\eps)={}&\frac1\pi\sum_{\vk'}\int_{-\infty}^{+\infty}d\eps'\,\ImV(\vq,\omega)\,\big[n_B(\omega)+n_F(\eps')\big]\,\GG(\vk',\eps')\,\hat v_c^{\,*}(\vk)\\
&\times\Big\{\hat v_c(\vk')\frac{M_c(\vk',\eps')}{M_c(\vk,\eps)}+S_{\vk'}\Big\langle\frac{\hat v_c(\vp-\vq)}{S_{\vp-\vq}}\frac{M_c(\vp-\vq,y)}{M_c(\vk,\eps)}-\frac{\hat v_c(\vp)}{S_{\vp}}\frac{M_c(\vp,y+\omega)}{M_c(\vk,\eps)}\Big\rangle_{\vq,\omega}\Big\},
\end{aligned}
\label{eq:Rfunc}
\end{equation}
with $\vq=\vk'-\vk$, $\omega=\eps'-\eps$.

{\it Locality} is the replacement of these ratios by 1,
\begin{equation}
\frac{M_c(\vk',\eps')}{M_c(\vk,\eps)}\to1,\qquad \frac{M_c(\vp-\vq,y)}{M_c(\vk,\eps)}\to1,\qquad \frac{M_c(\vp,y+\omega)}{M_c(\vk,\eps)}\to1 .
\label{eq:local}
\end{equation}
$M_c$ then leaves the integrals, and the functional $\mathcal R[M_c]$ becomes a known function of $(\vk,\eps)$,
\begin{equation}
\mathcal R[M_c](\vk,\eps)\;\to\;R_c(\vk,\eps)=\hat v_c^{\,*}(\vk)\,\big(\mathcal K\hat v_c\big)(\vk,\eps)\equiv R(\vk,\eps)+iP(\vk,\eps),
\label{eq:Rc}
\end{equation}
so that the vertex is a rational function of $R$ and $P$. No series is cut: the denominator $1-R_c$ contains all orders. In (\ref{eq:Rc}) $\mathcal K$ acts on the unit vector $\hat\vv$, which does not depend on energy. For such a vector the energy integrals of (\ref{eq:vertex}) act on the weights alone: those of the exchange term give $\cP$ of (\ref{eq:Pdef}), and those of the AL term give $\cQ$ of (\ref{eq:Qdef}), i.e.\ (\ref{eq:WALQ}) is then exact. (\ref{eq:WALQ}) is therefore not a further approximation in the forms below; it is a part of (\ref{eq:local}).

{\it The error} follows from (\ref{eq:Mexact}) and its local form $M_c^{\rm loc}$, in which $\mathcal R[M_c]\to R_c$. Exactly,
\begin{equation}
\frac{M_c^{\rm loc}}{M_c}-1=-\frac{\mathcal R[M_c]-R_c}{1-R_c},\qquad
\mathcal R[M_c]-R_c=\hat v_c^{\,*}(\vk)\Big(\mathcal K\,\hat v_c\Big[\frac{M_c}{M_c(\vk,\eps)}-1\Big]\Big)(\vk,\eps).
\label{eq:locerr}
\end{equation}
The error is the product of two factors: the kernel, and the relative variation of $M_c$ over the region from which the kernel draws. It is small where the kernel is small, even if $M_c$ varies. To lowest order $M_c=|\vv|$, and $\mathcal R[M_c]-R_c$ is of first order in $\mathcal K$, with the variation of $|\vv|$ over the region.

{\it The first order can be made exact.} Apply the same steps to the part of the vertex generated by the kernel, $\Gamma_c-\tilde v_c=\hat v_c\,\delta M_c$, which obeys $\Gamma-\tv=\mathcal K\tv+\mathcal K(\Gamma-\tv)$. Exactly, wherever $\delta M_c\neq0$,
\begin{equation}
\delta M_c(\vk,\eps)=\frac{\hat v_c^{\,*}(\vk)\,\big(\mathcal K\tilde v_c\big)(\vk,\eps)}{1-\mathcal R[\delta M_c](\vk,\eps)} .
\label{eq:dMexact}
\end{equation}
For $\Re\Sigma=0$ the numerator is again the action of $\mathcal K$ on an energy-independent vector, $\vv$, and is known exactly. Locality, $\mathcal R[\delta M_c]\to R_c$, now enters only the denominator. The error of $\delta M_c$ is given by (\ref{eq:locerr}) with $\delta M_c$ in place of $M_c$, and since $\delta M_c$ is itself of first order, the error of $\Gamma$ is of second order in $\mathcal K$.

The three explicit forms follow. Solution 1 (Section~\ref{sec:At}) is (\ref{eq:Mexact}) with (\ref{eq:Rc}) and a real $M_c$, i.e.\ $\Gamma\parallel\vv$, so that only $R$ enters. Solution 2 (Section~\ref{sec:Bt}) keeps $M_c$ complex, with $R$ and $P$. Solution 3 (Section~\ref{sec:hyb}) is (\ref{eq:dMexact}) with (\ref{eq:Rc}).

{\it Accuracy of the locality approximation} (\ref{eq:local}). We now compare the local forms with the full solution, in order to determine the error made by (\ref{eq:local}). Table~\ref{tab:locerr} gives averages over $\vk$ and $\eps$, in four cases. They are taken with the weight $(-\partial n_F/\partial\eps)|\vv_{\vk}|^2\GG$ with which the vertex enters the conductivity.

\begin{table}[!ht]
\caption{Accuracy of the locality approximation (\ref{eq:local}) for $p=1$, $\ph=0.30$, $s_0=0.03t$, $T=0.04t$. $\Gamma$ is the full solution and $\Gamma^{\rm loc}$ the local form. The averages over $\vk$ and $\eps$ are taken with the weight $(-\partial n_F/\partial\eps)|\vv_{\vk}|^2\GG$. The first four rows are averages of magnitudes. The last two rows are averages of the projection on $\hat\vv$ with its sign.}\vspace{4pt}
\label{tab:locerr}
\centering\footnotesize
\begin{adjustbox}{max width=\linewidth}
\begin{tabular}{lcccc}
\toprule
 & $V_A$, $d=\pi$, & $V_B$, $d=0.85\pi$, & $V_B$, $d=\pi$, & $V_B$, $d=\pi/2$,\\
 & $r=2$ & $r=1$ & $r=0.5$ & $r=1$\\
\midrule
Kernel, $|R_c|$ & 0.007 & 0.020 & 0.039 & 0.094\\
Departure from locality, $|\mathcal R[M_c]-R_c|$ & 0.002 & 0.019 & 0.015 & 0.042\\
\midrule
$|\Gamma^{\rm loc}-\Gamma|/|\vv|$, Solution 2 & 0.002 & 0.019 & 0.015 & 0.048\\
$|\Gamma^{\rm loc}-\Gamma|/|\vv|$, Solution 3 & 0.0002 & 0.006 & 0.006 & 0.026\\
\midrule
$\hat\vv\cdot(\Gamma^{\rm loc}-\Gamma)/|\vv|$, Solution 2 & $-$0.0009 & $-$0.007 & $-$0.006 & $-$0.022\\
$\hat\vv\cdot(\Gamma^{\rm loc}-\Gamma)/|\vv|$, Solution 3 & $-$0.0001 & $-$0.001 & $-$0.002 & $-$0.022\\
\bottomrule
\end{tabular}
\end{adjustbox}
\end{table}

The first row gives the size of the kernel, which grows from left to right. The second row gives the departure from locality, calculated with $M_c$ of the full solution. It is not always small compared with $|R_c|$: in the second case the two are nearly equal. It is, however, small compared with 1, and by (\ref{eq:locerr}) this is the condition for a small error of the vertex. The third row confirms (\ref{eq:locerr}): the error of the vertex of Solution 2 follows the departure from locality. The fourth row shows that the error of Solution 3 is smaller in all four cases, since in this solution locality enters only from second order in $\mathcal K$ on, (\ref{eq:dMexact}). The conductivity contains only the projection of $\Gamma$ on $\vv$. The last two rows show that the error of this projection is smaller in magnitude than the error of the vertex itself: the component of the latter perpendicular to $\vv$ does not contribute, and contributions of opposite sign cancel in the average. In this projection Solution 3 is more accurate than Solution 2 in the first three cases. In the fourth, at $d=\pi/2$, the two are equally accurate: there the exact first order of Solution 3 brings no gain for the conductivity.

The error of the conductivity is correspondingly small. At $\ph=0.30$, $T_0$, Solutions 1, 2 and 3 agree with the full solution in $\sigma$ to within $1.5\%$, $1.6\%$ and $0.7\%$, respectively, in all 36 cases at $d\ge0.85\pi$. At $d=\pi/2$ the kernel is larger, as in the last column of Table~\ref{tab:locerr}, and so are the deviations of $\sigma$, which are given in Section~\ref{sec:formcmp}. The deviations for $\ph=0.20$ are given in Appendix~\ref{sec:dres}.

\subsection{The two kernels}
In the kernels the renormalized velocity is taken at zero energy, $\tv_{\vk}\equiv\tv(\vk,0)$; by (\ref{eq:qp}) the remainder is $-\eps\nabla_{\vk}\gamma_{\vk}$, which vanishes when $\gamma$ does not depend on $\vk$. The functions $R$ and $P$ of (\ref{eq:Rc}), and the numerator of (\ref{eq:dMexact}), are written here in terms of $\cP$ and $\cQ$. $\mathcal K$ acts on energy-independent vectors, so the AL terms enter through (\ref{eq:WALQ}), with the vector kernel
\begin{equation}
\vU(\vk,\vk';\eps)=\sum_{\vp}\cQ(\vk,\vk',\vp;\eps)\Big[\frac{\tv_{\vp-\vq}}{S_{\vp-\vq}}-\frac{\tv_{\vp}}{S_{\vp}}\Big],\qquad \vq=\vk'-\vk,
\label{eq:uq}
\end{equation}
with $\cQ$ of (\ref{eq:Qdef}). With the closed exchange kernel $\cP$ of (\ref{eq:P1}) define, for every $\vk$ and $\eps$,
\begin{equation}
\tilde R(\vk,\eps)=\sum_{\vk'}\frac{\vv_{\vk}\cdot\big[\cP(\vk,\vk';\eps)\,\tv_{\vk'}+S_{\vk'}\vU(\vk,\vk';\eps)\big]}{|\vv_{\vk}|^2},\qquad
\tilde P(\vk,\eps)=\sum_{\vk'}\frac{\big[\vv_{\vk}\times\big(\cP\,\tv_{\vk'}+S_{\vk'}\vU\big)\big]_z}{|\vv_{\vk}|^2}
\label{eq:RP}
\end{equation}
with $\vq=\vk'-\vk$ and $\cP$ of (\ref{eq:Pdef}). For $\Re\Sigma=0$, $\tv_{\vk'}=\vv_{\vk'}$ in (\ref{eq:uq}) and (\ref{eq:RP}). Here
\begin{equation}
\big[\mathbf a\times\mathbf b\big]_z\equiv a_xb_y-a_yb_x
\label{eq:cross}
\end{equation}
is the component of the cross product along the unit vector $\hat z$ normal to the $(k_x,k_y)$ plane. $\tilde R$ is the projection of the scattered current on $\vv_{\vk}$, and $\tilde P$ its projection on the perpendicular in-plane direction $\hat z\times\vv_{\vk}$. The first term in each bracket is the exchange part, the second the AL part.

$\tilde R$ and $\tilde P$ weight the scattered current by $1/|\vv_{\vk}|^2$. With the unit vector $\hat\vv_{\vk}$ ($\vv_{\vk}\neq0$), the exchange part of $\tilde R$ reads, for $\Re\Sigma=0$,
\begin{equation}
\tilde R_{\rm ex}(\vk,\eps)=\sum_{\vk'}\cP(\vk,\vk';\eps)\,\frac{|\vv_{\vk'}|}{|\vv_{\vk}|}\;\hat\vv_{\vk}\cdot\hat\vv_{\vk'} .
\label{eq:Rvel}
\end{equation}
The ratio $|\vv_{\vk'}|/|\vv_{\vk}|$ is unbounded near the points where $\vv_{\vk}=0$. Cf.\ Section~\ref{sec:locality} about this eventuality. The forms below remove it from every denominator. There they use $R$ and $P$ of (\ref{eq:Rc}), the kernels with unit vectors,
\begin{equation}
R(\vk,\eps)=\sum_{\vk'}\hat\vv_{\vk}\cdot\big[\cP(\vk,\vk';\eps)\,\hat\vv_{\vk'}+S_{\vk'}\hat\vU(\vk,\vk';\eps)\big],\qquad
P(\vk,\eps)=\sum_{\vk'}\big[\hat\vv_{\vk}\times\big(\cP\,\hat\vv_{\vk'}+S_{\vk'}\hat\vU\big)\big]_z,
\label{eq:RPt}
\end{equation}
\begin{equation}
\hat\vU(\vk,\vk';\eps)=\sum_{\vp}\cQ(\vk,\vk',\vp;\eps)\Big[\frac{\hat\vv_{\vp-\vq}}{S_{\vp-\vq}}-\frac{\hat\vv_{\vp}}{S_{\vp}}\Big],\qquad \vq=\vk'-\vk .
\label{eq:uqt}
\end{equation}
$R$ and $P$ contain only unit vectors of the bare velocity; $\Re\Sigma$ enters them through $\cP$ and $\cQ$ alone. In the numerical evaluation $\cP$, $\cQ$, $\vU$ and $\hat\vU$ are {\it not stored}: $R$, $P$, $\tilde R$ and $\tilde P$ follow from the action of the kernel $\mathcal K$ of (\ref{eq:vertexK}) on $\hat\vv$ and $\vv$, by the correlations of Section~\ref{sec:ALkernel}. For the exchange part,
\begin{equation}
\big|R_{\rm ex}+iP_{\rm ex}\big|\le\sum_{\vk'}\cP(\vk,\vk';\eps),
\label{eq:boundt}
\end{equation}
since $|\hat\vv_{\vk}\cdot\hat\vv_{\vk'}+i\,\hat\vv_{\vk}\times\hat\vv_{\vk'}|=1$.

\subsection{Locality: which factor is held local}\label{sec:locality}
The replacement (\ref{eq:local}) can be made for the magnitude $M$ of the vertex, or for the factor $L$ that multiplies $\vv$. Wherever $\vv_{\vk}\neq0$, for the component of $\Gamma$ along $\vv$,
\begin{equation}
\Gamma(\vk,\eps)=\hat\vv_{\vk}\,M(\vk,\eps),\qquad M(\vk,\eps)=|\vv_{\vk}|\,L(\vk,\eps),
\label{eq:GLL}
\end{equation}
so that $\Gamma=\vv_{\vk}L$. Both choices lead to a rational function, and the result depends on which factor is held local.

$L$ local, $L(\vk',\eps')\approx L(\vk,\eps)$, is the choice of
Ref.~\cite{kas18}, Eqs.~(34)--(38). The steps of Section~\ref{sec:rational} with $\vv$ in place of $\hat\vv$ give
$L=1/(1-\tilde R)$ with $\tilde R$ of (\ref{eq:RP}). This form is exact to first order, since $L=1$ to lowest order, but $\tilde R$ contains the
ratio of (\ref{eq:Rvel}). Near the points where $|\vv_{\vk}|$ is small this
ratio can drive $\tilde R$ above 1 inside the $\vk$-sum, and $1/(1-\tilde R)$
then has a pole. At $d=\pi/2$, $\ph=0.30$, $r=2$, $s_0=0.01t$, $p=1$,
$T=0.04t$, this happens inside the thermal window: $\tilde R$ exceeds 1
already at $|\eps|=1.5T$ and reaches $1.6$ for both $V$ at $|\eps|=3T$, at
$\vk\simeq(\pm2.5,0)$ to $(\pm2.65,0)$ and the equivalent points, where
$|\vv_{\vk}|=0.23$--$0.33$ and $\xi_{\vk}=-0.12t$ to $-0.17t$; at the largest
$|\eps|$ of the energy grid, $0.48t$, it reaches $12.3$ for $V_A$, at
$\vk=(0,3.12)$, where $|\vv_{\vk}|=0.01$ and $\xi_{\vk}=-0.07t$, and $10.9$
for $V_B$, at $\vk=(0,2.87)$, where $|\vv_{\vk}|=0.11$ and
$\xi_{\vk}=-0.09t$. All these points lie off the Fermi surface, near the
saddle points. On the Fermi surface itself, where $|\vv_{\vk}|\ge0.71$ in
this case, the thermally averaged $\tilde R$ is at most $0.16$ for both $V$. The large values come
from the small velocity near the saddle points, i.e.\ from the band, and
they occur for both $V$; this choice is not used, for either $V$.

$M$ local, $M(\vk',\eps')\approx M(\vk,\eps)$, is used
below, as in Section~\ref{sec:rational}. It gives the unit-vector kernels
(\ref{eq:RPt}), {\it without} a potentially diverging velocity ratio.

All local forms lead to the same expression for the conductivity, with one
factor $Y(\vk,\eps)$ that depends on the form. With (\ref{eq:Gfac}),
$x^*=\eps-\xi^*_{\vk}$, $Z=Z_{\vk}$, $S^*=S^*_{\vk}$:
\begin{equation}
\begin{aligned}\sigma=\frac{1}{2\pi}\sum_{\vk}\int_{-\infty}^{+\infty}d\eps\dfe\Bigg\{&|\vv_{\vk}|^2\Bigg[Y(\vk,\eps)\,\frac{Z^2}{x^{*2}+S^{*2}}-\frac{\vv_{\vk}\cdot\tv_{\vk}}{|\vv_{\vk}|^2}\,Z^2\frac{x^{*2}-S^{*2}}{\big(x^{*2}+S^{*2}\big)^2}\Bigg]\\&+Z^2\frac{2x^*S^*\,\vv_{\vk}\cdot\nabla_{\vk}S_{\vk}}{\big(x^{*2}+S^{*2}\big)^2}\Bigg\},\qquad Y=\frac{\vv_{\vk}\cdot\Gamma(\vk,\eps)}{|\vv_{\vk}|^2}.\end{aligned}
\label{eq:sigX}
\end{equation}
For $\Re\Sigma=0$, with (\ref{eq:qp0}), $Z=1$, $x^*=\eps-\xi_{\vk}$, $S^*=S_{\vk}$ and $\vv\cdot\tv=|\vv_{\vk}|^2$, (\ref{eq:sigX}) becomes
\begin{equation}
\begin{aligned}\sigma=\frac{1}{2\pi}\sum_{\vk}\int_{-\infty}^{+\infty}d\eps\dfe\Bigg\{&|\vv_{\vk}|^2\Bigg[Y(\vk,\eps)\,\frac{1}{(\eps-\xi_{\vk})^2+S_{\vk}^2}-\frac{(\eps-\xi_{\vk})^2-S_{\vk}^2}{\big[(\eps-\xi_{\vk})^2+S_{\vk}^2\big]^2}\Bigg]\\&+\frac{2(\eps-\xi_{\vk})\,S_{\vk}\,\vv_{\vk}\cdot\nabla_{\vk}S_{\vk}}{\big[(\eps-\xi_{\vk})^2+S_{\vk}^2\big]^2}\Bigg\},\end{aligned}
\label{eq:sigX0}
\end{equation}
which is the form used in all numerical calculations.
We write $\sigma_1$, $\sigma_2$, $\sigma_3$ for $\sigma$ of (\ref{eq:sigX}),
or (\ref{eq:sigX0}) for $\Re\Sigma=0$, with $Y=Y_1$, $Y_2$, $Y_3$ of
Solutions 1, 2, 3.
$\GG(\vk',\eps')$ stays inside $\cP$, at the scattered momentum and
energy; in Ref.~\cite{kas18} the corresponding factor is taken outside
as $\GG(\vk,\eps)$. The empty bubble is $Y=\vv_{\vk}\cdot\tv_{\vk}/|\vv_{\vk}|^2$, i.e.\ $Y=1$ for $\Re\Sigma=0$.

From (\ref{eq:sigX}) we can infer that the temperature dependence of the
resistivity is $\rho(T)\sim T^n$, with $n\sim p$: the rate enters through
the Lorentzians of $\GG$, each giving $\pi/S_{\vk}$ on integration
over $\xi_{\vk}$. Cf.\ the detailed discussion in Sections~\ref{sec:trate}
and \ref{sec:nV}.

The region over which $M$ must vary little, or the kernel be small, is the one from which the kernel draws
$(\vk',\eps')$, and the corresponding one for the vertices inside the AL loop. In
momentum space this region is $|\vk'-\vk-\vQ_i|\lesssim c/r$ for $V_A$ and
$\lesssim\sqrt2\,c/(ra_0)$ for $V_B$, within a shell
$|\xi_{\vk'}-\eps'|\lesssim S$ around the energy $\eps'$. In energy it is
set by the thermal factor $n_B(\eps'-\eps)+n_F(\eps')$ of $\cP$, which
confines the energy transfer to $|\eps'-\eps|\lesssim\max(T,|\eps|)$: at
$T=0$ the factor is non-zero only for $\eps'$ between $0$ and $\eps$, and
at $\eps=0$ the window is $\sim T$. The rate $S$ broadens the final states
in $\xi_{\vk'}$. But it does {\it not} widen this window. In the conductivity $\eps$
itself is confined to $|\eps|\lesssim$ a few $T$
by $-\partial n_F/\partial\eps$, so the energy window is a few $T$. Over
it, $R(\vk,\eps)$ grows with $|\eps|$ close to the Fermi-liquid form, $1+\eps^2/(\pi T)^2$ times its value at $\eps=0$. The
average of this factor over the thermal window of the conductivity is
\begin{equation}
\int_{-\infty}^{+\infty}d\eps\,\Big(-\frac{\partial n_F}{\partial\eps}\Big)\Big[1+\frac{\eps^2}{(\pi T)^2}\Big]=1+\frac{1}{(\pi T)^2}\,\frac{(\pi T)^2}{3}=\frac43,
\label{eq:FL43}
\end{equation}
since $\int_{-\infty}^{+\infty}d\eps\,(-\partial n_F/\partial\eps)\,\eps^2=(\pi T)^2/3$ \cite{am}, and the calculated thermal average of $R(\vk,\eps)$ is $1.28$--$1.39$ ($V_A$) and $1.28$--$1.40$ ($V_B$) times $R(\vk,0)$ ($r=2$, $d=\pi$, $\ph=0.20$). The energy dependence of $M$ follows from that of $R$ through $M=|\vv|/(1-R)$, and is therefore much weaker than that of $R$ itself where $R\ll1$: with $R(\vk,0)=0.07$, the largest value on the Fermi surface at $d\ge0.85\pi$, $\ph=0.30$, $T=0.04t$ (Section~\ref{sec:At}), $M$ grows by $7\%$ between $\eps=0$ and $|\eps|=3T$. The energy dependence of $R$ and $P$ at the external $\eps$ is kept in all three forms.

The three forms rest on the same approximation, locality of the magnitude $M$; they differ in what they keep exactly. Their accuracy vs.\ the full solution is given below, in Sections~\ref{sec:formcmp} and \ref{sec:dres3}, and in Appendix~\ref{sec:dres}. Sections~\ref{sec:np}, \ref{sec:dres3} and Appendix~\ref{sec:dres} use Solutions 1, 2, 3 and the full solution side by side; where a single form is used, the text, table or figure states which.

\subsection{$C_4$ and mirror symmetry; the points $\vv_{\vk}=0$}\label{sec:c4}
The lattice, the band and $V$ (for every $d$) are invariant under the $90^\circ$ rotation $R_4:(k_x,k_y)\to(-k_y,k_x)$. The vertex therefore transforms as a vector, $\Gamma(R_4\vk,\eps)=R_4\Gamma(\vk,\eps)$, as does $\vv$. Hence
\begin{equation}
\Gamma^y(R_4\vk,\eps)=\Gamma^x(\vk,\eps),\qquad \sigma_{yy}=\sigma_{xx}.
\label{eq:c4}
\end{equation}

All local forms obey $C_4$ exactly. In complex form $R_4$ multiplies every vector by $i$, so $\tilde R$, $\tilde P$, $R$, $P$ and every $Y$ are invariant.

Mirrors. Write an in-plane vector $\mathbf w$ as the complex number $w_c=w^x+iw^y$ (as in Section~\ref{sec:rational}), so that $v_c=v^x+iv^y$ for the velocity. Under $k_x\to-k_x$, $v_c\to-v_c^*$, so every ratio $w_c/v_c$ of two such vectors goes to its complex conjugate, and $\tilde P\to-\tilde P$, $P\to-P$. The same holds for $k_y\to-k_y$ and $k_x\leftrightarrow k_y$. Hence $\tilde P=P=0$ on the mirror lines $k_x=0,\pi$, $k_y=0,\pi$ and $k_x=\pm k_y$. $C_4$ does not force $\tilde P=0$ elsewhere.

Where $\vv_{\vk}=0$. $\partial\xi_{\vk}/\partial k_x=\sin k_x\,[2+4t'\cos k_y+8t''\cos k_x]$, and for $t'=-0.2$, $t''=0.1$ the bracket is at least
$0.4$. So $\vv_{\vk}=0$ only at $(0,0)$, $(\pi,\pi)$, $(0,\pi)$ and $(\pi,0)$.
These are fixed points of both mirrors; $\Gamma^x$ is odd under $k_x\to-k_x$
and $\Gamma^y$ under $k_y\to-k_y$, so both components vanish at these
points: the exact $\Gamma$ vanishes there, and near them it is linear
in $\delta\vk$, like $\vv$. The Solutions 1, 2 and 3 (Sections~\ref{sec:At}--\ref{sec:hyb}) all give
$\Gamma\propto|\vv_{\vk}|\to0$ there, as the exact solution does.

\subsection{Solution 1: $\Gamma\parallel\vv$}\label{sec:At}
Two assumptions are made: $\Gamma(\vk',\eps')=\hat\vv_{\vk'}M(\vk',\eps')$ with $M$ real, and locality (\ref{eq:local}), both also for the vertices inside the AL loop. Projecting (\ref{eq:vertex}) on $\hat\vv_{\vk}$ gives $M=\hat\vv_{\vk}\cdot\tv_{\vk}+R\,M$, so
\begin{equation}
M_1(\vk,\eps)=\frac{\hat\vv_{\vk}\cdot\tv_{\vk}}{1-R(\vk,\eps)},\qquad
Y_1=\frac{\hat\vv_{\vk}\cdot\tv_{\vk}/|\vv_{\vk}|}{1-R(\vk,\eps)} .
\label{eq:FAt}
\end{equation}
For $\Re\Sigma=0$, $\hat\vv_{\vk}\cdot\tv_{\vk}=|\vv_{\vk}|$, $M_1=|\vv_{\vk}|/(1-R)$ and $Y_1=1/(1-R)$.
$M_1\to0$ as $|\vv_{\vk}|\to0$, provided $R\neq1$ (for $\Re\Sigma\neq0$, since $\hat\vv\cdot\nabla\Re\Sigma$ vanishes with $\vv$ at the points of Section~\ref{sec:c4} by symmetry). $Y_1$ has a pole on
the surface $R=1$ in the $(\vk,\eps)$ space (a curve in $\vk$ at
fixed $\eps$), if that surface exists.

Solution 1 makes one approximation at every order: the $n$-th order term
is $R^n$, without mixing of kernels. It is the only form with a Boltzmann
transport rate, $S_{\rm tr}=S(1-\bar{R})$ (\ref{eq:sigBoltz}), on which the
analysis of the resistivity exponent $n$ of (\ref{eq:rhon}) rests
(Section~\ref{sec:np}).

Its assumption $\Gamma(\vk)\parallel\vv_{\vk}$ is exact for $\vk$ on the
mirror lines, where $\Gamma(\vk)$ and $\vv_{\vk}$ are both directed along the
line (Section~\ref{sec:c4}). It is {\it not exact} inside the kernel,
whose $\vk'$ lie mostly off the line. The mirror lines are those on which
$P=0$, and on which Solutions 2 and 3 have their singular points; there
Solution 2 coincides with Solution 1.

Solution 1 is not exact to first order ($R$ instead of $\tilde R$). In
the cases computed at $\ph=0.30$ ($p=1$, both $V$, $d=\pi/2$, $0.85\pi$ and
$\pi$, $r=0.5$--$2$, without $V_A$ at $d=\pi/2$, $r=0.5$), $R$ stays
below 1 at $d\ge0.85\pi$: on the Fermi surface at $\eps=0$ it is at most
$0.07$ at $T=0.04t$ and $0.08$ at $T_b=0.1t$, and over the whole $(\vk,\eps)$
grid and the whole range $T_1\le T\le T_2$ it is at most $0.70$. At $d=\pi/2$
it is at most $0.14$ on the Fermi surface at $\eps=0$ at $T=0.04t$ and $0.31$
at $T_b$, but on the $(\vk,\eps)$ grid it exceeds 1 in part of the temperature
range for $r=2$, $s_0\le0.03t$, and for $r=1$ at $s_0=0.01t$ (and $0.03t$ for
$V_B$), reaching $1.8$ at $T=0.04t$ and $2.6$ at $T=0.08t$. These are the
cases with the largest kernel relative to the rate; there $Y_1$ has a pole on
the grid, $\sigma_1$ depends on the energy and momentum steps, and is not used:
all deviations of Solution 1 from the full solution in $\sigma$ and in the
exponents at $d=\pi/2$ are quoted for the cases with $R<1$ on the whole grid; the
errors of $\Gamma$ on the Fermi surface at $\eps=0$, where $R\le0.31$, are for all
cases.

{\it Comparison with the full solution.} For $\ph=0.30$, $p=1$, at $T=0.04t$,
the full solution shows that $\Gamma\parallel\vv$ holds on the Fermi surface
to within $4.7^\circ$ ($V_A$) and $8.5^\circ$ ($V_B$) at $d=\pi$ and $0.85\pi$,
and to within $17^\circ$ ($V_A$) and $16^\circ$ ($V_B$) at $d=\pi/2$;
$|\Gamma|/|\vv|$ lies within $0.90$--$1.06$ ($V_A$) and $0.88$--$1.10$ ($V_B$)
at $d\ge0.85\pi$, and within $0.94$--$1.17$ at $d=\pi/2$. At $T_b=0.1t$ the
rotation is larger, most for $s_0=0.01t$: up to $16^\circ$ ($V_A$) and
$29^\circ$ ($V_B$) at $d\ge0.85\pi$, and $42^\circ$ ($V_A$) and $43^\circ$
($V_B$) at $d=\pi/2$. For $s_0=0.1t$ it stays below $2.7^\circ$ ($V_A$) and
$4.2^\circ$ ($V_B$) at $d\ge0.85\pi$, and $13.4^\circ$ for both $V$ at
$d=\pi/2$. $|\Gamma|/|\vv|$ then lies within $0.70$--$1.13$ at $d\ge0.85\pi$,
and reaches $1.7$ at $d=\pi/2$. Solution 1 keeps $\Gamma\parallel\vv$, so its
error in direction is the full rotation; Solutions 2 and 3 rotate $\Gamma$
through $P$, and Solution 3 also through $\tilde P$. The mean angle between
$\Gamma$ of a local form and that of the full solution on the Fermi surface,
weighted by $|\vv|d\ell$, is at $T=0.04t$, at $d\ge0.85\pi$, $0.14^\circ$
($V_A$) and $0.26^\circ$ ($V_B$) for Solution 3, vs.\ $0.46^\circ$ and
$0.80^\circ$ for Solution 1 and $0.21^\circ$ and $0.32^\circ$ for Solution 2,
and at $d=\pi/2$, for both $V$, $0.5^\circ$ for Solution 3, vs.\ $3.0^\circ$ for
Solution 1 and $1.1^\circ$--$1.2^\circ$ for Solution 2. At $T_b=0.1t$, at $d\ge0.85\pi$,
Solutions 2 and 3 are equally close, $1.0^\circ$ and $1.1^\circ$ ($V_A$) and
$1.2^\circ$ and $1.3^\circ$ ($V_B$), vs.\ $2.1^\circ$ and $2.9^\circ$ for
Solution 1; at $d=\pi/2$ the mean angle is $1.2^\circ$--$1.5^\circ$ for
Solution 3, vs.\ $7.4^\circ$--$8.4^\circ$ and $3.0^\circ$--$3.3^\circ$ for
Solutions 1 and 2. Solution 3 has the smallest mean angle in all 30 cases at
$d=\pi/2$ (15 at each temperature) and in 47 of the 72 at $d\ge0.85\pi$,
Solution 2 in the other 25, all with $r\le1$.

In magnitude, at $d\ge0.85\pi$ Solution 3 is the closest to the full $\Gamma$:
the mean error of $|\Gamma|$ on the Fermi surface is $0.12\%$ ($V_A$) and
$0.20\%$ ($V_B$) at $T=0.04t$, vs.\ $1.0\%$ and $1.3\%$ for Solution 1, and
$0.9\%$ and $1.1\%$ vs.\ $3.1\%$ and $3.0\%$ at $T_b$. It is also the closest
to the full $\sigma$ there, in all 36 cases at $T_0$, and in the local
exponent $n$ of $\rho(T)-\rho(0)$, band part included, in 28 of them, with a
mean deviation of $n/p$ of $0.005$, vs.\ $0.007$ for Solution 1 and $0.009$
for Solution 2. At $d=\pi/2$ the mean error of $|\Gamma|$ at $T=0.04t$ is
$1.6\%$ ($V_A$) and $1.4\%$ ($V_B$) for Solution 3, vs.\ $1.9\%$ and $1.6\%$
for Solution 1, and at $T_b$ $9.7\%$ and $8.0\%$ vs.\ $7.6\%$ and $6.1\%$.
In spite of the similar errors on the Fermi surface, {\it Solution 1 is the
closest to the full solution in $\sigma$ at $d=\pi/2$} in all 9 cases without
a pole of $Y_1$ at $T_0$, with a mean deviation of $0.28\%$ ($V_A$) and
$0.36\%$ ($V_B$), vs.\ $0.61\%$ and $0.74\%$ for Solution 3. $\sigma$ averages
the projection $\vv\cdot\Gamma$ with its sign, and over energies $|\eps|$ of a
few $T$: for $V_A$, $r=1$, $s_0=0.1t$ the contribution of energy $\eps$ to
$\sigma$ is too small by $0.2\%$ at $\eps=0$ and by $0.4\%$ at $\eps=+3T$ in
Solution 3, and differs by $-0.02\%$ and $+0.06\%$ in Solution 1, whose errors
over the $\vk$-sum partly cancel. Solution 1 is also the closest in $n$ at
$T_0$ in the 8 of these cases in which $R<1$ at all $T$ between $0.027t$ and
$0.055t$. At $\ph=0.20$ the corresponding comparison is in
Appendix~\ref{sec:dres}. Figures~\ref{fig:S1w1}--\ref{fig:S1w3B} in Appendix~\ref{sec:res3} show several resistivity curves calculated with Solution 1.

\subsection{Solution 2: no assumption on the direction}\label{sec:Bt}
$M_c$ of (\ref{eq:Mc}) is complex, and no direction is assumed. The only approximation is locality (\ref{eq:local}). With (\ref{eq:Rc}) in (\ref{eq:Mexact}), and $w_c\hat v_c^{\,*}=\hat\vv\cdot\mathbf w+i(\hat\vv\times\mathbf w)_z$,
\begin{equation}
M_c(\vk,\eps)=\frac{\hat\vv_{\vk}\cdot\tv_{\vk}+i(\hat\vv_{\vk}\times\tv_{\vk})_z}{1-R(\vk,\eps)-iP(\vk,\eps)},\qquad
Y_2=\frac{\Re M_c}{|\vv_{\vk}|}.
\label{eq:FBt}
\end{equation}
For $\Re\Sigma=0$ the numerator is $|\vv_{\vk}|$, and
\begin{equation}
M_c=\frac{|\vv_{\vk}|}{1-R-iP},\qquad Y_2=\frac{1-R}{(1-R)^2+P^2}.
\label{eq:FBt0}
\end{equation}
The components are $\Gamma^x=\hat v^x\Re M_c-\hat v^y\Im M_c$ and $\Gamma^y=\hat v^y\Re M_c+\hat v^x\Im M_c$; Solution 2 reduces to Solution 1 where $P=0$.

The denominator vanishes only where $R=1$ and $P=0$ at the same time. Elsewhere, for $\Re\Sigma=0$, $|Y_2|\le1/(2|P|)$.

$P=0$ exactly on the mirror lines (Section~\ref{sec:c4}). At fixed $\eps$ the singular set of $Y_2$ is therefore made of isolated points, where the curve $R=1$ crosses a mirror line; in $(\vk,\eps)$ space these points form curves. Near such a point $Y_2$ behaves as $x/(x^2+y^2)$, with $x=1-R$, $y=P$, which is integrable over the two-dimensional $\vk$-sum.

The rotation of $\Gamma$ away from $\vv$ is a non-local effect, set by the variation of the scattered current over the scattering region; the local form represents it only by the factor $P^2$. For $\Re\Sigma=0$, wherever $1-R>0$, $Y_2=(1-R)/[(1-R)^2+P^2]\le Y_1$, so $\sigma_2\le\sigma_1$. Where both lie below the full solution in $\sigma$, as at $d=\pi$, Solution 2 therefore lies further from it than Solution 1.

\subsection{Solution 3: hybrid}\label{sec:hyb}
This is (\ref{eq:dMexact}) with $\mathcal R[\delta M_c]\to R_c$: (\ref{eq:vertex}) is iterated once exactly, and only the remainder is held local,
\begin{equation}
\delta M_c=|\vv_{\vk}|\,(\tilde R+i\tilde P)+(R+iP)\,\delta M_c ,
\end{equation}
where $\tilde R$, $\tilde P$ are those of (\ref{eq:RP}) (the first iteration is exact) and $R$, $P$ those of (\ref{eq:RPt}). Hence
\begin{equation}
Y_3=\frac{\vv_{\vk}\cdot\tv_{\vk}}{|\vv_{\vk}|^2}+\Re\frac{\tilde R+i\tilde P}{1-R-iP},
\label{eq:FH}
\end{equation}
with $\tilde R$, $\tilde P$ of (\ref{eq:RP}), which contain $\tv$. For $\Re\Sigma=0$,
\begin{equation}
Y_3=1+\Re\frac{\tilde R+i\tilde P}{1-R-iP}=1+\frac{\tilde R\,(1-R)-\tilde P\,P}{(1-R)^2+P^2}.
\label{eq:FH0}
\end{equation}
The advantages of Solution 3 are structural; they are stated for $\Re\Sigma=0$, and for $\Re\Sigma\neq0$ they hold with $1\to\vv\cdot\tv/|\vv|^2$:
\begin{enumerate}
\item Exact to first order in the kernel: $Y_3=1+\tilde R+O(\mathcal K^2)$, where $\mathcal K$ is the kernel of (\ref{eq:vertexK}). This is the first-order result (\ref{eq:sig1}) of the full solution. Solution 1 and Solution 2 give $1+R$ instead.
\item No velocity ratio in the denominator. The only denominator is that of Solution 2; (\ref{eq:boundt}) bounds its exchange part, while the AL part $S_{\vk'}\hat\vU$ of $R$, $P$ is not bounded by it.
\item Integrable singularities. As for Solution 2, the singular set is made of points on the mirror lines, not curves.
\item Regular at $|\vv|\to0$. The numerator $|\vv_{\vk}|^2(\tilde R+i\tilde P)=\sum_{\vk'}\big[\vv_{\vk}\cdot\mathbf w+i(\vv_{\vk}\times\mathbf w)_z\big]$, $\mathbf w=\cP\,\vv_{\vk'}+S_{\vk'}\vU$, vanishes linearly with $\vv_{\vk}$.
\item Parabolic band. With $|\vv|$ constant on the Fermi surface and an isotropic kernel, $R=\tilde R$ and $P=\tilde P=0$, so $Y_3=1+\tilde R/(1-\tilde R)=1/(1-\tilde R)$: Solutions 3, 1, 2 and the form $1/(1-\tilde R)$ of Ref.~\cite{kas18} coincide, and the exact cancellation of Appendix~\ref{sec:parab} is kept. ($R=\tilde R$ needs $|\vv_{\vk'}|=|\vv_{\vk}|$ for all $\vk'$ in the kernel, i.e.\ the on-shell limit.)
\end{enumerate}
These advantages concern the structure of the formula. At second order it mixes the two kernels, $\tilde R\,R-\tilde P\,P$, so that the velocity ratio of $\tilde R$ enters the higher orders through a denominator that does not contain it; it also carries the factor $P^2$ of Solution 2.

Numerically, for both $V_A$ and $V_B$, Solution 3 is the closest to the full solution in $\sigma$ at $d=\pi$ and $0.85\pi$, at $T_0$ in all 36 cases at $\ph=0.30$ and in 32 of the 35 without a pole of $Y_1$ at $\ph=0.20$. At $d=\pi/2$ the local forms deviate more from the full solution: at $\ph=0.30$ by up to $6.4\%$ (Solution 2) and $6.0\%$ (Solution 3) in $\sigma$ at $T_0$, and by up to $32\%$ and $33\%$ at $T_b=0.1t$; Solution 1 is the closest where $Y_1$ has no pole, with deviations of up to $0.8\%$ at $T_0$ and $7.4\%$ at $T_b$ (Section~\ref{sec:formcmp}). The conductivity needs only the projection $\vv\cdot\Gamma=|\vv||\Gamma|\cos\theta$: at $T_0$ the largest angle at $d\ge0.85\pi$, $4.7^\circ$ ($V_A$) or $8.5^\circ$ ($V_B$), costs a factor $\cos\theta=0.997$ or $0.989$, and at $T_b=0.1t$, $16^\circ$ ($V_A$) and $29^\circ$ ($V_B$) cost $0.96$ and $0.87$ at the points concerned, for $s_0=0.01t$.

\subsection{Relation to the full solution}\label{sec:full}

{\it The full solution has no closed form}. It is the series
$\Gamma=\sum_n\mathcal K^n\tv$ of the explicit kernel $\mathcal K$
of (\ref{eq:vertex}), i.e.\ (\ref{eq:vertex}) solved on a $(\vk,\eps)$
grid, and $\sigma_F$ is (\ref{eq:sigmafinal}) with that $\Gamma$; in all numerical calculations $\Re\Sigma=0$ and $\tv=\vv$. By
(\ref{eq:boundt}), and since $\cP\ge0$, the exchange part of the series
converges in the maximum norm if $\sum_{\vk'}\cP<1$ for every $(\vk,\eps)$;
the same condition keeps the exchange parts of the local forms free of
poles. The AL part of $R$ is not bounded by it and can produce $R\ge1$
(Section~\ref{sec:At}). The eigenvalues $\lambda$ of $\mathcal K$ that matter are those in the symmetry sector of the driving term $v^x$, odd in $k_x$ and even in $k_y$. The two of largest magnitude were calculated for $s_0=0.01t$, where the kernel is largest relative to the rate, for all $V$, $d$ and $r$, and are real in every case. The largest positive one is $0.72$ for $p=1$ at $\ph=0.30$ ($V_B$, $d=\pi/2$, $r=2$, $T_2$; $0.64$ at $T_b$), $0.71$ for $p=1.5$, and $0.79$ for $p=2$ ($\ph=0.10$, $V_B$, $d=0.85\pi$, $r=2$, $T=0.085t$). $1-\mathcal K$ is singular only for $\lambda=1$, so the solution of (\ref{eq:vertex}) exists and is unique in all these cases. The series itself converges if $|\lambda|<1$. This holds in all the cases calculated but one: for $V_A$, $d=\pi$, $r=2$, $\ph=0.10$ the largest $|\lambda|$ belongs to $\lambda=-1.01$ at $T=0.12t$ and $-1.07$ at $T_2$, where the solution is finite but is not given by the plain series. At $d=\pi$ scattering by $\vQ=(\pi,\pi)$ is close to backscattering, $\vv_{\vk+\vQ}\approx-\vv_{\vk}$, which produces the negative eigenvalues. The iterative solution, with the mixing described in Appendix~\ref{sec:numconv}, converged in every case computed, at all three dopings.

We discuss details of the numerical convergence procedure used in Appendix~\ref{sec:numconv}.

More steps of the iteration are needed whenever $|\lambda|$ is larger, i.e.\ whenever higher orders in $\mathcal K$ matter. $|\lambda|$ grows with the share $S_V/S$ of the rate generated by $V$, that is with $\bar y$ (\ref{eq:ybar}) and with the ratio of the rate generated by the kernel to the imposed rate. Each order in $\mathcal K$ is one order in $V$, so the number of orders that must be summed grows with the strength of $V$ relative to the disorder. This happens (i) for weaker disorder $s_0$; (ii) where the kernel is large relative to the imposed rate, i.e.\ where $\kappa_S$ of (\ref{eq:kappaS}) is large; and (iii) for a larger coupling, i.e.\ a larger kernel $\mathcal K$ at fixed $s_0$. As $T$ rises $S_V$ grows, and with it $S_V/S$, while for $p=2$ $\kappa_S$ decreases; for $p=2$ the number of steps is therefore largest at intermediate $T$. In the whole-range calculation of Section~\ref{sec:npic}, for $s_0=0.01t$, the number of steps grows from 3--4 at $T_1$ to 5--15 at $T_2$ for $p=1$ ($\ph=0.30$); for $p=2$ ($\ph=0.10$, $0.20$) it is 3--5 at $T_1$, 8--14 at $T_0$ and 5--17 at $T_2$, with its largest value, 23, at $T=0.1t$ ($\ph=0.10$, $V_A$, $d=\pi$, $r=2$). The vertex correction to $\rho$ grows from at most $1.8\%$ in magnitude at $T_1$ to between $-14\%$ and $+28\%$ at $T_2$ for $p=2$, with its most negative value, $-27\%$, at $T=0.08t$, and from at most $1.7\%$ at $T_1$ to between $-42\%$ and $+15\%$ at $T_2$ for $p=1$; the value $-42\%$, i.e.\ $\sigma_F/\sigma_{\rm bub}=1.72$, is that of $V_B$ at $d=\pi/2$, $r=2$, $s_0=0.01t$. Conversely, for $|\lambda|\lesssim0.05$ ($s_0=0.1t$, low $T$) the first order in $\mathcal K$ already gives the vertex correction to within a few per cent of itself.

{\it To first order} in the kernel, the full solution gives
$\vv\cdot\Gamma=\vv\cdot\tv+|\vv|^2\tilde R$, i.e.\ $|\vv|^2(1+\tilde R)$ for $\Re\Sigma=0$, and then
\begin{equation}
\sigma^{(1)}-\sigma_{\rm bub}=\frac{1}{2\pi}\sum_{\vk}\int_{-\infty}^{+\infty}d\eps\dfe\,|\vv_{\vk}|^2\,\frac{\tilde R(\vk,\eps)}{(\eps-\xi_{\vk})^2+S_{\vk}^2}.
\label{eq:sig1}
\end{equation}
Solution 3 reproduces (\ref{eq:sig1}); Solution 1 and Solution 2
replace $\tilde R$ by $R$.

{\it To second order} in the kernel, the full solution gives
$\vv\cdot\mathcal K^2\tv$, i.e.\ $\vv\cdot\mathcal K^2\vv$ for $\Re\Sigma=0$,
the case of (\ref{eq:second}). The local forms give $|\vv|^2$ times
\begin{equation}
\text{Solution 1}:\ R^2,\qquad \text{Solution 2}:\ R^2-P^2,\qquad \text{Solution 3}:\ \tilde R\,R-\tilde P\,P .
\label{eq:second}
\end{equation}

\subsection{The rate and the kernel}\label{sec:rateoff}
The rate $S_{\vk}=s_0+b_{\vk}T^p$ of Appendix~\ref{sec:rate} is defined on
the Fermi surface; in the $\vk$-sums it is needed everywhere in the zone,
and it is extended off the Fermi surface by its angle around $(\pi,\pi)$.
It does not depend on $\eps$. The rate that the kernel generates
at $(\vk,\eps)$,
\begin{equation}
S_V(\vk,\eps)=-\frac1\pi\sum_{\vk'}\int_{-\infty}^{+\infty}d\eps'\,\ImV(\vq,\eps'-\eps)\big[n_B(\eps'-\eps)+n_F(\eps')\big]\,\Im G^R(\vk',\eps'),
\label{eq:SVke}
\end{equation}
with $-\Im G^R=S_{\vk'}/[(\eps'-\xi_{\vk'})^2+S_{\vk'}^2]$ ($\Re\Sigma=0$) and the coupling fixed at $T_b$, equals $b_{\vk}T^p$ only approximately at $T_b$, and differs from it away from $T_b$. Let $\kappa_S(T)$ be the ratio of the Fermi-surface means, with weight $|\vv|\,d\ell$, of $S_V(\vk,0)$ and of $b_{\vk}T^p$,
\begin{equation}
\kappa_S(T)=\frac{\oint_{\rm FS}d\ell\,|\vv_{\vk}|\,S_V(\vk,0)}{\oint_{\rm FS}d\ell\,|\vv_{\vk}|\,b_{\vk}T^p},
\label{eq:kappaS}
\end{equation}
where the integrals run over the whole Fermi surface; $\kappa_S=1$ is the
conserving relation $S=s_0+S_V$. At $T_b=0.1t$, $\kappa_S=0.65$--$0.96$ at
$\ph=0.30$ and $0.76$--$0.99$ at $\ph=0.10$ and $0.20$; it differs from 1 by
the broadening of the final states by $S_{\vk'}$, which the on-shell rate
(\ref{eq:SVT}) leaves out. At $T_1$, $\kappa_S=0.07$--$0.09$ at $\ph=0.30$
($p=1$) and $1.10$--$1.37$ at $\ph=0.10$ and $0.20$ ($p=2$); at $T_2=0.14t$,
$\kappa_S=0.72$--$1.14$ and $0.56$--$0.91$, respectively. For $p=1$ the rate
that $V$ generates grows faster than the imposed one, and $\kappa_S$ exceeds 1
only at $T\ge0.12t$. For $p=2$ it grows as $T^2$ at low $T$ and more slowly
where $\ImV$ saturates, so that, with the two matched at $T_b$, $\kappa_S>1$
at low $T$, in all 102 cases, and $\kappa_S<1$ for $T\ge T_b$. Over the Fermi surface, at $\ph=0.30$, at $T=0.04t$ and $0.1t$,
$S_V(\vk,0)/(b_{\vk}T^p)$ lies within $\pm20.1\%$ of $\kappa_S$ at every point,
and within $\pm16\%$ of it at $99\%$ of the points averaged over the cases, and
at no less than $63.5\%$ of the points in any one case. For the
on-shell rate the conserving relation holds at $T_b$ by construction. With the
broadened final states of (\ref{eq:SVke}) it holds to within the factor
$\kappa_S$: $0.56$--$1.37$ over the whole range for $p=2$, and for $p=1$
$0.65$--$1.14$ at $T\ge T_b$, falling towards low $T$.

The size of the kernel follows $S_V$ of (\ref{eq:SVke}), not $b_{\vk}T^p$:
by (\ref{eq:SVP}), $\sum_{\vk'}S_{\vk'}\cP=S_V$. For $\kappa_S>1$ the kernel
is larger relative to the rate than in a conserving scheme. A smaller $T_b$
increases it at high $T$ for $p=1$: with $T_b=0.04t$ at $\ph=0.30$, $\kappa_S$
would reach $1.5$--$2.2$ at $T_2$. This is why $T_b=0.1t$ is used, for every
$p$ and $\ph$: $\kappa_S\le1.14$ over the whole range for $p=1$, and the eigenvalues of $\mathcal K$ in the symmetry sector of $v^x$ stay away from 1 (Section~\ref{sec:full}).
The price is a kernel that is small compared with the rate at low $T$ for
$p=1$, so that at $\ph=0.30$ the vertex corrections are small at low $T$ and
grow with $T$.

\subsection{The energy integral at $\eps=0$}\label{sec:eint}
If $Y$ is evaluated at $\eps=0$ and $S$ does not depend on $\eps$, the
remaining $\eps$-integrals in (\ref{eq:sigX}) are those of (\ref{eq:outer}).
With $z_{\vk}$ of (\ref{eq:zk}), for $\Re\Sigma=0$:
\begin{equation}
\sigma^{(0)}=\frac{1}{2\pi}\sum_{\vk}\Bigg\{|\vv_{\vk}|^2\Bigg[Y(\vk,0)\,\frac{\Re\psi'(z_{\vk})}{2\pi T\,S_{\vk}}-\frac{\Re\psi''(z_{\vk})}{(2\pi T)^2}\Bigg]-\vv_{\vk}\cdot\nabla_{\vk}S_{\vk}\,\frac{\Im\psi''(z_{\vk})}{(2\pi T)^2}\Bigg\},
\label{eq:sig0}
\end{equation}
for $Y=Y_1$, $Y_2$ or $Y_3$. For $\Re\Sigma\neq0$, by (\ref{eq:outer}), each term takes the factor $Z_{\vk}^2$, $S_{\vk}\to S^*_{\vk}$ in the first denominator, and the second term the factor $\vv_{\vk}\cdot\tv_{\vk}/|\vv_{\vk}|^2$.

The bubble terms are exact, for any $S/T$. The vertex term is not. $R(\vk,\eps)$ grows with $|\eps|$ on the scale $T$, close to the Fermi-liquid form $1+\eps^2/(\pi T)^2$, at both hot and cold points ($r=2$, $d=\pi$, $\ph=0.20$). Averaged with $-\partial n_F/\partial\eps$, it is 1.28--1.39 times $R(\vk,0)$ for $V_A$ and 1.28--1.40 times for $V_B$ ($T=0.011t$ and $0.042t$, $s_0=0.01t$ and $0.1t$), so (\ref{eq:sig0}) underestimates the first-order vertex correction of Solution 1 by 22--29\%. The $\eps$-integral form (\ref{eq:sigX}) is the final result; (\ref{eq:sig0}) is the analogue of Eq.~(39) of Ref.~\cite{kas18}.

For $T\ll S_{\vk}$, (\ref{eq:outer}) gives $\Re\psi'/(2\pi TS)\to1/(\xi^2+S^2)$ and $\psi''/(2\pi T)^2\to1/(\xi-iS)^2$. Then (\ref{eq:sig0}) takes the form of Ref.~\cite{kas18}, Eq.~(39), with $\GG(\vk',\eps')$ inside the kernels and the $\nabla S$ term added.

Grid. For the velocity-weighted kernel $\tilde R$ of (\ref{eq:RP}), values at $\eps=0$ on the Fermi surface on a $256\times256$ grid differ from those on a $512\times512$ grid by at most $0.1\%$ of its largest value there, in the case checked in Section~\ref{sec:numeval}; the resulting conductivity changes by much less (Section~\ref{sec:numeval}). The energy integrals are done before the $\vk'$-sum, so the summand $\cP$ is a smooth function of $\xi_{\vk'}$ on the scale $\max(T,S)$ and needs no finer grid.

\subsection{How $\mu(T)$ enters the final formulae}\label{sec:muformula}
At fixed density, $\mu=\mu(T)$ (Appendix~\ref{sec:mu}). This subsection, as all numerical work, is for $\Re\Sigma=0$; for $\Re\Sigma\neq0$, $\mu(T)$ is fixed with $\Re\Sigma$ included in $A$, and enters through $\xi^*_{\vk}$. Energies $\eps$, $\eps'$ are measured from $\mu(T)$, so $n_F(\eps)=1/(e^{\eps/T}+1)$ of (\ref{eq:nBnF}) in every formula, and $\mu(T)$ enters only through $\xi_{\vk}=\varepsilon_{\vk}-\mu(T)$. Written out, the ingredients of the conductivity are
\begin{equation}
\GG(\vk,\eps)=\frac{1}{\big[\eps+\mu(T)-\varepsilon_{\vk}\big]^2+S_{\vk}^2},\qquad
z_{\vk}=\frac12+\frac{S_{\vk}+i\big[\varepsilon_{\vk}-\mu(T)\big]}{2\pi T}\quad\text{as in (\ref{eq:zk})},
\label{eq:muGG}
\end{equation}
\begin{equation}
\begin{gathered}\cP(\vk,\vk';\eps)=\sum_i\cP_1\big(a_i(\vk'-\vk)\,\omega_0;\ \varepsilon_{\vk'}-\mu(T),\ S_{\vk'};\ \eps\big),\\
D(\vp,\vp')\ \text{with}\ E=\varepsilon_{\vp}-\mu(T)-iS_{\vp},\ E'=\varepsilon_{\vp'}-\mu(T)-iS_{\vp'}\ \text{in (\ref{eq:Edef})},\end{gathered}
\label{eq:muP}
\end{equation}
and, in the first bracket of (\ref{eq:sigX}),
\begin{equation}
Y(\vk,\eps)\,\frac{1}{\big[\eps+\mu(T)-\varepsilon_{\vk}\big]^2+S_{\vk}^2}-\frac{\big[\eps+\mu(T)-\varepsilon_{\vk}\big]^2-S_{\vk}^2}{\Big(\big[\eps+\mu(T)-\varepsilon_{\vk}\big]^2+S_{\vk}^2\Big)^2}.
\label{eq:muSig}
\end{equation}

The velocities do not depend on $\mu$: $\vv_{\vk}=\nabla_{\vk}\varepsilon_{\vk}$ (\ref{eq:vk}).

The coupling is fixed once: $\Pi_1(\vQ)$ and the hot spots are evaluated on the Fermi surface $\varepsilon_{\vk}=\mu(T_b)$, with $T_b=0.1t$ for all $p$ and $\ph$, and $g$ follows from (\ref{eq:gpeak}) for $V_A$ (at $d=\pi$, $\geff=1/[\omega_0\Pi_1(\vQ;\mu(T_b))]$ by (\ref{eq:damp})) and from (\ref{eq:gB}) for $V_B$, at every $T$. $\mu(T_b)$ is the chemical potential at the temperature at which these quantities are evaluated; at every other $T$, $\mu(T)$ is used.

$b_{\vk}$ is fixed by (\ref{eq:bk}) with $\xi_{\vk'}=\varepsilon_{\vk'}-\mu(T_b)$, and $\Tst(T)=[\mu(T)-\evh]/4$, with $\evh=-1.2t$.

In the conductivity, $\mu(T)$ produces a term proportional to the residual resistivity and to $T^2$ (Section~\ref{sec:np}).
\section{The temperature exponent of the resistivity}\label{sec:np}
This section determines the exponent $n$ of the resistivity
\begin{equation}
\rho(T)=\rho_0+\rho_1T^n,
\label{eq:rhon}
\end{equation}
with $\rho_0$, $\rho_1$ constants, when $S_{\vk}=s_0+b_{\vk}T^p$, with $p=1$
at $\ph=0.30$ and $p=2$ at $\ph=0.10$ and $0.20$, and $p=1.5$ at $\ph=0.20$ and $0.30$ in Section~\ref{sec:wide}; $p$ is an input of the
model (Section~\ref{sec:assump}). Throughout, $\rho=1/\sigma$ with
$\sigma=(\sigma_{xx}+\sigma_{yy})/2$; this is exact here, since $C_4$ gives
$\sigma_{yy}=\sigma_{xx}$ (\ref{eq:c4}) and in zero magnetic field
$\sigma_{xy}=0$ (mirror $k_x\leftrightarrow k_y$ and time reversal). The
section has three parts: the algebra of the Boltzmann limit of
(\ref{eq:sigX}) (Sections~\ref{sec:assump}--\ref{sec:bandpart}), the exact
decomposition used for the numbers (Sections~\ref{sec:bandpart}
and \ref{sec:numeval}), and the numbers, $\rho(T)$ for $T_1\le T\le T_2$,
from the three local forms and the full solution
(Sections~\ref{sec:numeval}--\ref{sec:npic}). In the numerical results we
write Solution 1A, 2A, 3A for Solutions 1, 2, 3 with $V_A$, and Solution 1B,
2B, 3B for those with $V_B$.

\subsection{Assumptions}\label{sec:assump}
As in all numerical calculations, $\Re\Sigma=0$ (\ref{eq:qp0}), so that
$Z_{\vk}=1$, $\tv=\vv$ and (\ref{eq:sigX0}) holds. The rate is
$S_{\vk}=s_0+b_{\vk}T^p$ at every $T$, with $s_0$ and $b_{\vk}$ fixed and
independent of energy. $b_{\vk}=S_V^{\rm os}(\vk,T_b)/T_b^{\,p}$ (\ref{eq:bk}),
with $T_b=0.1t$ in all cases, so that
at $T_b$ the rate on the Fermi surface is the on-shell rate that $V$ generates; the
coupling $g$ is fixed once, by (\ref{eq:gpeak}) and (\ref{eq:gB})
at $\mu(T_b)$, and the same $g$ enters the vertex at every $T$. The
exponent $p$ is an input: $p=1$ at $\ph=0.30$ and $p=2$ at $\ph=0.10$ and
$0.20$; in addition $p=1.5$ is used at $\ph=0.20$ and $0.30$ for $d=0.85\pi$, $r=1$ and $2$ (Section~\ref{sec:wide}). Away from $T_b$ the rate that $V$ generates
with this $g$ does not follow $T^p$ exactly (Appendix~\ref{sec:rate}), so
the conserving relation holds only at $T_b$, and there for the on-shell rate, $S=s_0+S_V^{\rm os}$;
Section~\ref{sec:rateoff} gives the size of the departure. The band term
of Section~\ref{sec:bandpart} depends on this choice: for Born impurities,
$s_0\propto N(\eps)$, the band coefficient changes (at $\ph=0.30$ by an
order of magnitude). $N(\eps)$ is the density of states.

\subsection{Reduction of $\sigma_1$ from Solution 1 in the Boltzmann limit}\label{sec:boltz}
{\it Sections~\ref{sec:boltz}--\ref{sec:nV} refer to Solution 1 only}: they analyse $\sigma_1$, i.e.\ (\ref{eq:sigX}) with $Y_1$, in the Boltzmann limit; the full solution and Solutions 2 and 3 enter from Section~\ref{sec:bandpart} on.
In (\ref{eq:sigX}) with $Y_1$ write $1/(1-R)=1+R/(1-R)$. With
$x=\eps-\xi_{\vk}$, the empty bubble terms combine into one kernel,
\begin{equation}
\begin{gathered}\GG-\Re(G^R)^2=\frac{1}{x^2+S^2}-\frac{x^2-S^2}{(x^2+S^2)^2}=\frac{2S^2}{(x^2+S^2)^2},\\ \int_{-\infty}^{+\infty}dx\,\frac{2S^2}{(x^2+S^2)^2}=\frac{\pi}{S},\qquad\int_{-\infty}^{+\infty}dx\,\frac{2S^2x^2}{(x^2+S^2)^2}=\pi S .\end{gathered}
\label{eq:kernS2}
\end{equation}
The vertex term carries $\GG$, whose integral is also $\pi/S$; the $\nabla S$ term is odd in $x$. For $S,T$ small compared with the energy scale on which the band varies, the $\xi$- and $\eps$-integrals give
\begin{equation}
\sigma_1=\Phi\,\Big\langle\frac{1}{S_{{\rm tr},\vk}}\Big\rangle_{w},\qquad S_{{\rm tr},\vk}=S_{\vk}\big[1-\bar{R}_{\vk}\big],
\label{eq:sigBoltz}
\end{equation}
where $\Phi\equiv\Phi(\mu)$ is the transport function of the band,
\begin{equation}
\Phi(\varepsilon)=\sum_{\vk}\delta(\varepsilon-\varepsilon_{\vk})\,(v^x_{\vk})^2 ,
\label{eq:Phi}
\end{equation}
at the Fermi level, $\langle X\rangle_w=\oint_{\rm FS}d\ell\,|\vv|\,X/\oint_{\rm FS}d\ell\,|\vv|$ is the Fermi-surface average with the Boltzmann weight $|\vv|\,d\ell$, and $\bar{R}_{\vk}$ is $R(\vk,\eps)$ averaged with $-\partial n_F/\partial\eps$. In (\ref{eq:sigBoltz}) the thermal average of $1/(1-R)$ is replaced by $1/(1-\bar R)$; the two agree to first order in $R$. (\ref{eq:sigBoltz}) is the average of the inverse rate, $\langle1/S\rangle$, not $1/\langle S\rangle$; the two agree only to first order in the anisotropy of the rate. For Solutions 2 and 3, $S_{\rm tr}=S/\bar{Y}$ with the corresponding factor.

\subsection{The transport rate}\label{sec:trate}
With (\ref{eq:RPt}),
\begin{equation}
S_{\vk}\,R_{\vk}=\sum_{\vk'}\frac{S_{\vk}}{S_{\vk'}}\,\big[S_{\vk'}\cP(\vk,\vk')\big]\,\hat\vv_{\vk}\cdot\hat\vv_{\vk'}+S_{\vk}\sum_{\vk'}S_{\vk'}\,\hat\vv_{\vk}\cdot\hat\vU(\vk,\vk'),
\label{eq:SR}
\end{equation}
so that
\begin{equation}
S_{{\rm tr},\vk}=s_0+b_{{\rm tr},\vk}\,T^p,
\label{eq:Str}
\end{equation}
with
\begin{equation}
b_{{\rm tr},\vk}=b_{\vk}\big[1-C_{\vk}\big],
\label{eq:btr}
\end{equation}
and we define
\begin{equation}
\bar y\equiv\frac{\langle b_{\rm tr}\rangle_wT^p}{s_0},
\label{eq:ybar}
\end{equation}
where $C_{\vk}$ is given by (\ref{eq:Ck}) below. If the kernel generated exactly $b_{\vk}T^p$, the bracket in (\ref{eq:SR}) would be $\propto T^p$, and $S_{\vk}/S_{\vk'}$ depends on $T$ through $T^p/s_0$, i.e.\ through $\bar y$ (\ref{eq:ybar}). The kernel gives $\sum_{\vk'}S_{\vk'}\cP(\vk,\vk';0)=S_V(\vk,0)$ of (\ref{eq:SVke}), which differs from $b_{\vk}T^p$ by the factor $\kappa_S$ on average over the Fermi surface, also at $T_b$ (Section~\ref{sec:rateoff}); $C_{\vk}$ is an average over the distribution of this rate over the final states $\vk'$: with $w_{\vk\vk'}=S_{\vk'}\cP(\vk,\vk';0)/(b_{\vk}T^p)$, the sum $\sum_{\vk'}w_{\vk\vk'}$ is $S_V(\vk,0)/(b_{\vk}T^p)$, whose numerator and denominator, each averaged over the Fermi surface, have the ratio $\kappa_S$,
\begin{equation}
C_{\vk}=\sum_{\vk'}w_{\vk\vk'}\,\frac{S_{\vk}}{S_{\vk'}}\,\hat\vv_{\vk}\cdot\hat\vv_{\vk'}+\frac{S_{\vk}}{b_{\vk}T^p}\sum_{\vk'}S_{\vk'}\,\hat\vv_{\vk}\cdot\hat\vU(\vk,\vk';0).
\label{eq:Ck}
\end{equation}
$C_{\vk}$, the current factor, is the average over the final states of the current carried into $\vk'$, projected on $\hat\vv_{\vk}$. It is the analogue of $\langle\cos\theta\rangle$ in the Boltzmann transport rate $1/\tau_{\rm tr}=(1/\tau)(1-\langle\cos\theta\rangle)$, here including the lifetime ratio $S_{\vk}/S_{\vk'}=\tau_{\vk'}/\tau_{\vk}$ and the AL term with $\hat\vU$. $C_{\vk}<0$ means that the scattered current is on average opposite to $\hat\vv_{\vk}$, and then $b_{{\rm tr},\vk}>b_{\vk}$.
The weights $w_{\vk\vk'}$ depend on $T$ in three ways that are not contained in $b_{\vk}T^p$.
\begin{enumerate}
\item On the width of the shell of final states. By (\ref{eq:P1}), $\cP$ selects final states with $|\xi_{\vk'}|\lesssim\max(T,S_{\vk'})$. The shell has
  width $\sim\max\{T,S\}$; across it, the direction $\hat\vv_{\vk'}$ and
  the AL vector change, so the average of $\hat\vv_{\vk}\cdot(\cdots)$ depends
  on $T$ and on $S/T$ separately. At fixed $\bar y$ (\ref{eq:ybar}) (fixed $T^p/s_0$) a
  change of $T$ changes $S/T$.
\item On the shape of the energy kernel. The weight of a final state at energy $\xi'$ is set by $\ImV(\vq,\xi')[n_B+n_F]$, whose shape in $\xi'/T$ changes from $\propto\xi'$ ($|\xi'|\ll a\omega_0$) to saturation ($|\xi'|\gtrsim a\omega_0$) as $T/\omega_0$ grows (Table~\ref{tab:P1}, (\ref{eq:P1low})).
\item On the thermal average and $\mu(T)$. $\bar{R}_{\vk}$ is $R(\vk,\eps)$ averaged over $|\eps|\lesssim T$, and $R$ grows with $|\eps|$ on the scale $T$ (Sections~\ref{sec:locality} and \ref{sec:eint}); the Fermi surface moves with $\mu(T)$.
\end{enumerate}
Hence $C_{\vk}$ is a function of $\bar y$ (\ref{eq:ybar}) and, in addition, of $T$ itself at fixed $\bar y$. With the coupling fixed at $T_b$ it also follows the ratio $\kappa_S(T)$ of (\ref{eq:kappaS}), to which the weights $w_{\vk\vk'}$ sum.

\begin{figure}[!ht]
\centering
\includegraphics[width=0.98\linewidth]{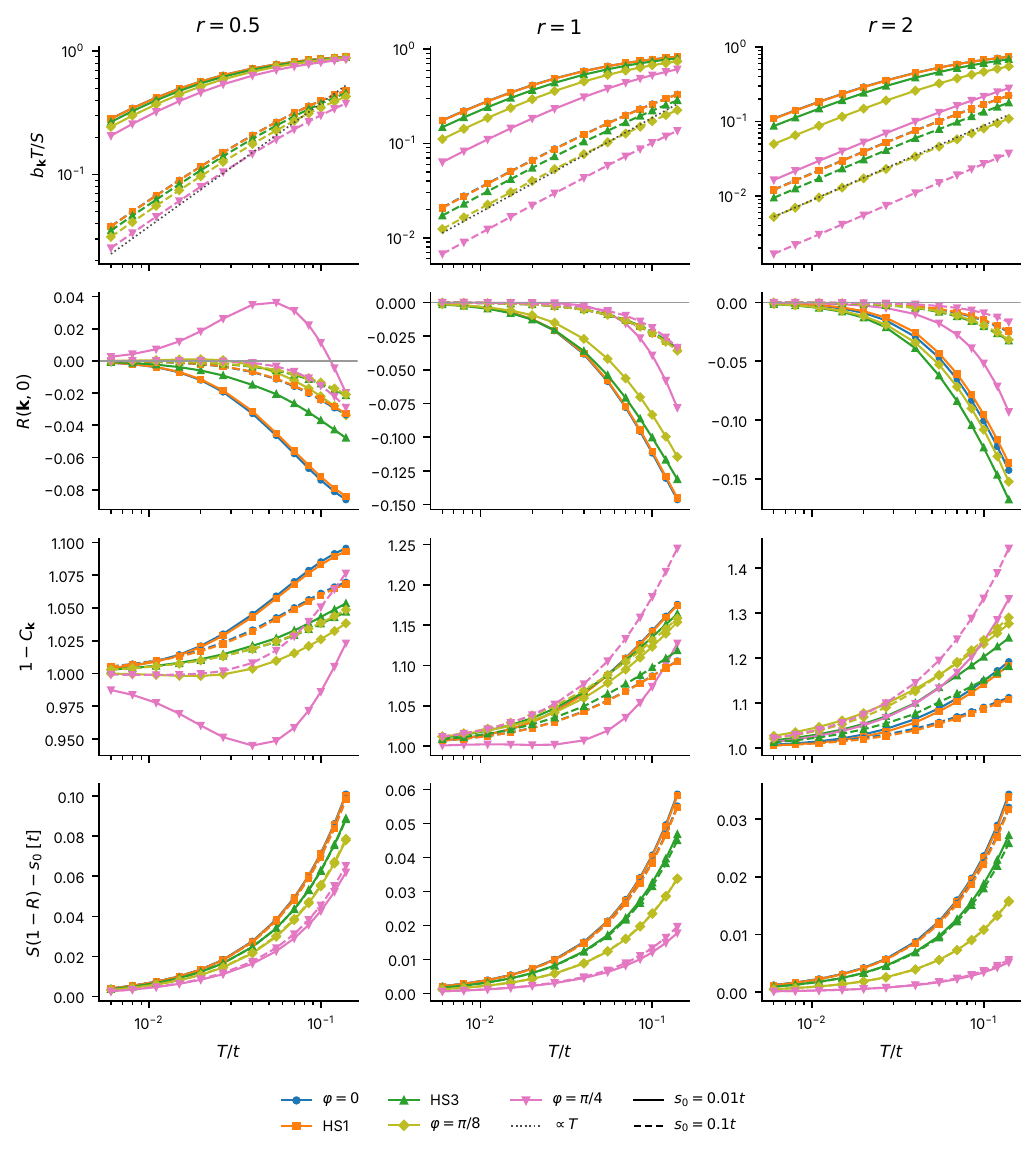}
\caption{$d=0.85\pi$, $\ph=0.30$, $p=1$, $\eps=0$, $V_A$, $T_1\le T\le T_2$: the share $b_{\vk}T/S$ of the imposed $V$ part in the rate, $R(\vk,0)$ (the kernel (\ref{eq:RPt}) of Solution 1), $1-C_{\vk}$ with $C_{\vk}=RS/(b_{\vk}T)$ of (\ref{eq:Ck}), and $S(1-R)-s_0$ vs.\ $T$ at $\varphi=0$, the first and third hot spots (HS1, HS3), $\varphi=\pi/8$ and $\varphi=\pi/4$; $\varphi$ is the angle at $(\pi,\pi)$ between $\vk-(\pi,\pi)$ and the direction towards $(\pi,0)$, so that $\varphi=0$ is the antinode and $\varphi=\pi/4$ the node (along the zone diagonal). Columns: $r=0.5$, $1$, $2$; solid $s_0=0.01t$, dashed $s_0=0.1t$. Dotted: $\propto T$.
{\it Note the linear vertical scale in the second, third and fourth rows}; the horizontal line in the second row is $R=0$. Generated by Claude Opus.}
\label{fig:RT}
\end{figure}

\begin{figure}[!ht]
\centering
\includegraphics[width=0.98\linewidth]{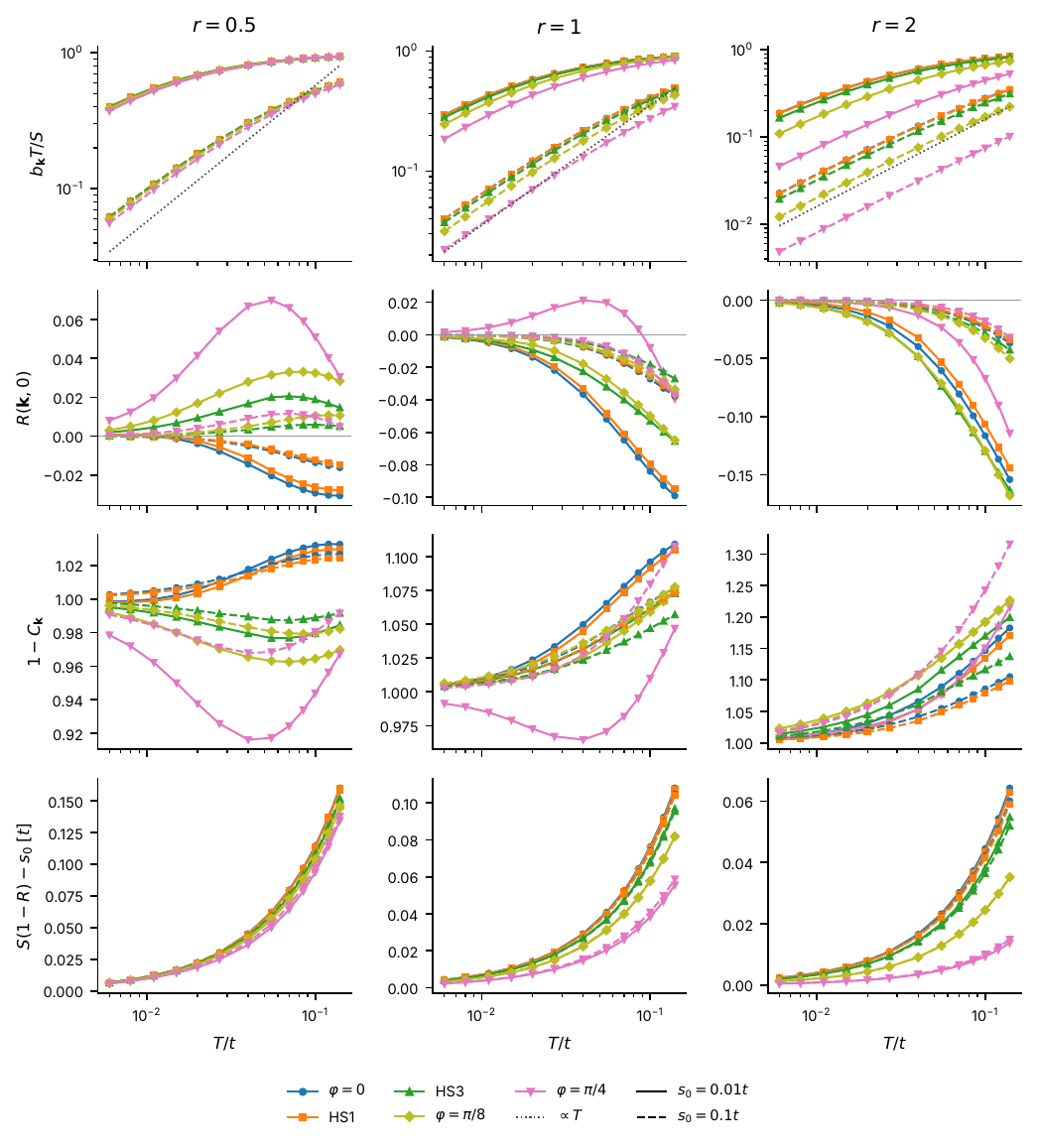}
\caption{As Figure~\ref{fig:RT}, for $V_B$. Generated by Claude Opus.}
\label{fig:RTB}
\end{figure}

$R$, $C_{\vk}$ and the transport rate vs.\ $T$. Since
$\sum_{\vk'}S_{\vk'}\cP=S_V(\vk)$, (\ref{eq:SR}) and (\ref{eq:Ck}) give
$R=(b_{\vk}T^p/S)\,C_{\vk}$: $R$ is the share $b_{\vk}T^p/S$ of the imposed $V$ part in the rate times the current factor $C_{\vk}$ (\ref{eq:Ck}). With $S=s_0+b_{\vk}T^p$, $S(1-R)=s_0+b_{\vk}T^p(1-C_{\vk})$, which is (\ref{eq:Str}) with (\ref{eq:btr}). Since the kernel is fixed by $V$ and not by the rate, the weights $w_{\vk\vk'}$ of (\ref{eq:Ck}) sum to the ratio $\kappa_S$ of (\ref{eq:kappaS}) rather than to 1, and $C_{\vk}$ carries its temperature dependence. Figures~\ref{fig:RT} and \ref{fig:RTB} show these quantities at $\eps=0$ for $d=0.85\pi$, $\ph=0.30$, $p=1$, $T_1\le T\le T_2$, for $V_A$ and $V_B$, at five points of the Fermi surface. A point $\vk$ of the Fermi surface is specified by the angle $\varphi$ at $(\pi,\pi)$ between $\vk-(\pi,\pi)$ and the direction towards $(\pi,0)$. By symmetry it suffices to consider $0\le\varphi\le\pi/4$: $\varphi=0$ is the antinode, and $\varphi=\pi/4$ is the node, which lies on the zone diagonal. The five points are $\varphi=0$, $\varphi=\pi/8$, $\varphi=\pi/4$, and the first and the third hot spot, where the hot spots are numbered in order of increasing $\varphi$.

The share $b_{\vk}T/S$ grows as $T$ while $b_{\vk}T\ll s_0$ (local slopes $0.93$--$1.00$ at $T_1$ for $s_0=0.1t$) and bends over as $b_{\vk}T$ approaches $s_0$ (at $s_0=0.01t$, $T=0.14t$ it reaches $0.28$--$0.90$ for $V_A$ and $0.53$--$0.94$ for $V_B$). $C_{\vk}$ instead grows with $\kappa_S$, from small values at $T_1$, and $R$ is not a power of $T$. The transport rate $S(1-R)-s_0=b_{\vk}T(1-C_{\vk})$ has local slopes 0.97--1.25 ($V_A$) and 0.96--1.17 ($V_B$): it rises faster than $T$ at high $T$, because $|C_{\vk}|$ grows with $\kappa_S$.

{\it The sign of $C_{\vk}$.} For $r\ge1$, $C_{\vk}$, and with it $R$, is negative, except at the node $\varphi=\pi/4$ for $V_B$, $r=1$, $s_0=0.01t$, where $R$ is positive for $T\le0.085t$. In this exception $R$ stays small: it grows from $0.002$ at $T_1$ to its maximum value $0.021$ at $T_0=0.04t$, then decreases, and becomes negative between $0.085t$ and $0.1t$. A negative $C_{\vk}$ means that the vertex correction raises the transport rate above the imposed rate, since then $b_{\vk}T(1-C_{\vk})>b_{\vk}T$; a positive $C_{\vk}$ means that it lowers it. At the first hot spot at $T_0$, for $r\ge1$, $C_{\vk}$ is $-0.04$ to $-0.06$ for $V_A$ and $-0.03$ to $-0.05$ for $V_B$; at the node, at $r=2$, $s_0=0.1t$, $T_2$, it reaches $-0.44$ ($V_A$) and $-0.32$ ($V_B$). Its magnitude grows with $T$, except at the node for $r=1$, $s_0=0.01t$, where $C_{\vk}$ is small and, for $V_B$, changes sign: at the first hot spot for $r=2$, $s_0=0.01t$, from $-0.006$ at $T_1$ to $-0.18$ at $T_2$ for $V_A$ and from $-0.005$ to $-0.17$ for $V_B$. 

{\it The two parts of $C_{\vk}$.} $R$, and with it $C_{\vk}$, is the sum of an exchange part and an AL part. The exchange part is negative at all five points, for all $r$, $s_0$ and $T$ of the figures: the exchange term scatters mostly backwards. The AL part is positive at the third hot spot, at $\varphi=\pi/8$ and at the node. At the antinode and at the first hot spot it is negative, except for $V_B$, $r=0.5$, where it also takes positive values, of at most $0.003$. Where it is positive it opposes the exchange part, and where it is the larger of the two $C_{\vk}$ is positive. An example is the node for $V_B$, $r=0.5$, $s_0=0.01t$, $T_0$, where the exchange part of $R$ is $-0.058$ and the AL part is $+0.125$, so that $R=0.067$. From $r=2$ to $r=0.5$, $C_{\vk}$ moves towards zero, for both $V$ and at every point where it does not change sign: for broad peaks the two parts cancel more completely, and the AL part can exceed the exchange part. At $r=0.5$ this happens for $V_A$ at the node for $s_0=0.01t$, $T\le0.1t$, where the maximum value of $R$ is $0.036$, at $T=0.055t$, and for $V_B$ at the node, at $\varphi=\pi/8$ and at the third hot spot at every $T$ for both $s_0$. For $V_B$ the largest value of $R$ is $0.070$, which occurs at the node for $s_0=0.01t$, $T=0.055t$. At the other points and values of $s_0$, $R$ is positive only at low $T$, and it does not exceed $0.001$ there. This is why, for $s_0=0.01t$, the curve of $1-C_{\vk}$ at the node lies apart from the others in the columns $r=0.5$ of Figure~\ref{fig:RT} and $r=0.5$, $1$ of Figure~\ref{fig:RTB}. It falls to a minimum at $T_0$, of $0.94$ ($V_A$, $r=0.5$), $0.92$ ($V_B$, $r=0.5$) and $0.96$ ($V_B$, $r=1$), and rises again at higher $T$. Where $R$ changes sign, it passes through 1. Throughout, $1-C_{\vk}$ lies between $0.92$ and $1.44$.

\subsection{The exponent of the $V$-generated part}\label{sec:nV}
{\it As in Sections~\ref{sec:boltz} and \ref{sec:trate}, everything in this section refers to Solution 1}: the transport rate $S_{\rm tr}$, the function $\mathcal G(\bar y)$ and the ratio $n/p$ of (\ref{eq:npT}) are those of $\sigma_1$; for Solutions 2 and 3 the same reasoning holds with $S_{\rm tr}=S/\bar Y$ (Section~\ref{sec:boltz}).
From (\ref{eq:sigX}) the leading estimate is $n\simeq p$. The rate enters the bubble terms through the Lorentzian $1/[(\eps-\xi_{\vk})^2+S_{\vk}^2]$ and its square; by (\ref{eq:kernS2}) both give $\pi/S_{\vk}$ on integration over $\xi_{\vk}$, and the $\nabla S$ term is odd and drops out. Each Fermi-surface point therefore contributes $1/S_{\vk}$, and
\begin{equation}
\rho\propto\frac{1}{\langle1/S_{\rm tr}\rangle_w},
\label{eq:harm}
\end{equation}
the harmonic mean of the transport rate over the Fermi surface, not its arithmetic mean $\langle S_{\rm tr}\rangle_w$. With $S_{\rm tr}=s_0+b_{\rm tr}T^p$, (\ref{eq:harm}) gives $n=p$ in two limits: for $b_{\rm tr}T^p\ll s_0$ it reduces to $\langle S_{\rm tr}\rangle_w$ to first order, $\rho-\rho(0)\propto\langle b_{\rm tr}\rangle_wT^p$; for $b_{\rm tr}T^p\gg s_0$, $\rho\propto\langle b_{\rm tr}^{-1}\rangle_w^{-1}T^p$. This leading estimate is corrected in three ways:
\begin{enumerate}
\item Anisotropy in the crossover. Between the two limits the slope in $T^p$ passes from the arithmetic to the harmonic mean of $b_{\rm tr}$, and $n_V=p\,h(\bar y)$ (\ref{eq:ybar}) with $h<1$ (below); the size of the dip is set by the anisotropy of the rate, which is large where hot spots dominate.
\item The vertex. $S_{\vk}$ also enters $Y=1/(1-R)$ through $R$: $b_{\rm tr}=b(1-C_{\vk})$, and $C_{\vk}$ depends on $T$ at fixed $\bar y$ (\ref{eq:ybar}) (Section~\ref{sec:trate}).
\item The band part. $\mu(T)$ and the thermal smearing add $\Delta\rho_b$, which is not a power of $T$ (Section~\ref{sec:bandpart}).
\end{enumerate}
The local exponent of the complete $\rho(T)$ from Solutions 1A and 1B at $d=0.85\pi$, $r=1$, shown in Figures~\ref{fig:S1w1}--\ref{fig:S1w3B} of Appendix~\ref{sec:res3}, gives the ratio
\begin{equation}
\frac{n}{p}=\begin{cases}0.99\text{--}1.02\ (V_A),\ \ 0.99\text{--}1.01\ (V_B), & T=0.011t,\\ 0.96\text{--}1.07,\ \ 0.97\text{--}1.03, & T=0.04t,\\ 0.94\text{--}1.11,\ \ 0.96\text{--}1.08, & T=0.085t,\\ 0.94\text{--}1.12,\ \ 0.96\text{--}1.09, & T=0.12t,\end{cases}
\label{eq:npT}
\end{equation}
over $\ph=0.10$ and $0.20$ ($p=2$) and $\ph=0.30$ ($p=1$); the value at $T_0$ is interpolated in $\ln T$ between the computed temperatures. For $T\ge T_0$ the values below 1 belong to $\ph=0.10$ and $0.20$, those above 1 to $\ph=0.30$. For Solution 1 the estimate $n\simeq p$ thus holds over the whole range to within $6.5\%$ ($V_A$) and $4.4\%$ ($V_B$) at $\ph=0.10$ and $0.20$, and to within $11.9\%$ and $9.6\%$ at $\ph=0.30$, where the exponent rises above $p$ at high $T$ (Section~\ref{sec:wide}, item 3).

The function $\mathcal G(\bar y)$ of (\ref{eq:rhoG}) below follows from (\ref{eq:sigBoltz}), (\ref{eq:Str}) and (\ref{eq:ybar}) by algebra alone.

\textit{First: Fermi-surface weight.} In $\sigma_{xx}$ the momentum sum on the Fermi surface is a line integral,
\begin{equation}
\sum_{\vk}\delta(\xi_{\vk})\,(v^x_{\vk})^2\,X_{\vk}=\oint_{\rm FS}\frac{d\ell}{(2\pi)^2\,|\vv|}\,(v^x)^2\,X .
\label{eq:FSline}
\end{equation}
For $X_{\vk}=1/S_{{\rm tr},\vk}$, which has the symmetry of the square lattice, $(v^x)^2$ may be replaced by $|\vv|^2/2$. Each element $d\ell$ then carries the weight $|\vv|\,d\ell$, which is the weight of $\langle\cdots\rangle_w$ in (\ref{eq:sigBoltz}), normalized by $\Phi$.

\textit{Second: the variable $\bar y$.} Write $b_{{\rm tr},\vk}=\langle b_{\rm tr}\rangle_w\,\beta_{\vk}$, $\langle\beta\rangle_w=1$. With $\bar y$ of (\ref{eq:ybar}),
\begin{equation}
S_{{\rm tr},\vk}=s_0+b_{{\rm tr},\vk}T^p=s_0\,\big(1+\beta_{\vk}\,\bar y\big).
\label{eq:Stry}
\end{equation}

\textit{Third: average and inversion.} Inserting (\ref{eq:Stry}) into (\ref{eq:sigBoltz}),
\begin{equation}
\sigma_1=\frac{\Phi}{s_0}\,\Big\langle\frac{1}{1+\beta\,\bar y}\Big\rangle_w ,
\label{eq:sigy}
\end{equation}
where $\Phi\equiv\Phi(\mu)$ is the transport function $\Phi(\varepsilon)$ of (\ref{eq:Phi}) evaluated at $\varepsilon=\mu$: $\Phi(\mu)=\sum_{\vk}\delta(\mu-\varepsilon_{\vk})(v^x_{\vk})^2=\sum_{\vk}\delta(\xi_{\vk})(v^x_{\vk})^2$, the sum of $(v^x)^2$ over the Fermi surface of the bare band (\ref{eq:band}). By (\ref{eq:FSline}) with $X_{\vk}=1$, $\Phi(\mu)=\oint_{\rm FS}d\ell\,|\vv|/[2(2\pi)^2]$, the normalization of the weight of $\langle\cdots\rangle_w$. $\Phi(\mu)$ depends only on the band and on $\mu$, not on the rate; in (\ref{eq:sigy}) and (\ref{eq:rhoG}) $\mu$ is held fixed, and the change of $\Phi$ through $\mu(T)$ and through the thermal smearing of $\Phi(\varepsilon)$ is the band part $\Delta\rho_b$ of (\ref{eq:bandexact}). $\rho=1/\sigma_1$. The profile $\beta_{\vk}$ follows from $b_{{\rm tr},\vk}=b_{\vk}[1-C_{\vk}]$; it depends on $T$ only through $\bar y$ (\ref{eq:ybar}) if $C_{\vk}$ does. In that case $\rho$ depends on $T$ only through $\bar y$:
\begin{equation}
\rho(T)=\frac{s_0}{\Phi}\,\mathcal G(\bar y),\qquad \mathcal G(\bar y)=\frac{1}{\big\langle1/(1+\beta\bar y)\big\rangle_w},\qquad \mathcal G(0)=1,
\label{eq:rhoG}
\end{equation}
with the same $\Phi=\Phi(\mu)$ as in (\ref{eq:sigy}), and, with $d\ln\bar y/d\ln T=p$ (\ref{eq:ybar}),
\begin{equation}
n_V\equiv\frac{d\ln[\rho(T)-\rho(0)]}{d\ln T}=p\,h(\bar y),\qquad h(\bar y)=\frac{d\ln[\mathcal G(\bar y)-1]}{d\ln\bar y}.
\label{eq:nh}
\end{equation}

$h$ depends only on $\bar y$ (\ref{eq:ybar}) and on the profile $\beta$, not on $p$. At equal $\bar y$, i.e.\ equal $\bar S_V/s_0$ with $\bar S_V\equiv\langle b_{\rm tr}\rangle_wT^p$ (\ref{eq:ybar}), $n_V(1):n_V(2)=1:2$. At fixed coupling and $s_0$ but different $T$, $\bar y$ (\ref{eq:ybar}) differs between the $p$'s, and so does $n_V/p$.

{\it Dirty limit}:
\begin{equation}
\bar y\ll1:\qquad \mathcal G-1=\bar y-\kappa\bar y^2+O(\bar y^3),\qquad h=1-\kappa\bar y+O(\bar y^2),\qquad \kappa=\langle\beta^2\rangle_w-1.
\label{eq:dirlim}
\end{equation}

{\it Clean limit}:
\begin{equation}
\begin{gathered}\bar y\gg1:\qquad \mathcal G-1=\bar y/\langle\beta^{-1}\rangle_w+\kappa'+O(\bar y^{-1}),\qquad h=\big[1+\kappa'\langle\beta^{-1}\rangle_w/\bar y\big]^{-1},\\ \kappa'=\langle\beta^{-2}\rangle_w/\langle\beta^{-1}\rangle_w^2-1.\end{gathered}
\label{eq:clelim}
\end{equation}

Hence $h\to1$ in both limits, and $h<1$ in between, since $\mathcal G$ is concave
with $\mathcal G(0)=1$. The two expansions and the concavity argument assume a fixed
profile $\beta$. Through $C_{\vk}(\bar y)$ (\ref{eq:ybar}) the profile can
itself depend on $\bar y$; (\ref{eq:rhoG}) and (\ref{eq:nh}) still hold,
but the expansions and the statement $h<1$ are then exact only to the
extent that $\beta$ varies slowly with $\bar y$. In the crossover the slope
of $\rho$ in $T^p$ falls from the arithmetic mean $\langle b_{\rm tr}\rangle_w$
to the harmonic mean $\langle b_{\rm tr}^{-1}\rangle_w^{-1}$. These statements
concern $n_V$, not the total exponent $n$ (Section~\ref{sec:bandpart}).

\subsection{Band part and the total exponent}\label{sec:bandpart}
Let $\rho_{\rm res}(T)$ be the resistivity with $V$ switched off ($S_{\vk}=s_0$, $\Gamma=\vv$), at the same $T$ and $\mu(T)$. Then, exactly,
\begin{equation}
\rho(T)-\rho(0)=\underbrace{\big[\rho(T)-\rho_{\rm res}(T)\big]}_{\Delta\rho_V}+\underbrace{\big[\rho_{\rm res}(T)-\rho_{\rm res}(0)\big]}_{\Delta\rho_b},\qquad
n=\frac{n_V+(B/A)\,n_b}{1+B/A},\qquad \frac BA\equiv\frac{\Delta\rho_b}{\Delta\rho_V},
\label{eq:ntot}
\end{equation}
with $n_V$, $n_b$ the exponents of the two parts. $\Delta\rho_b$ comes from the variation of the transport function over the window $\max(T,s_0)$ and from $\mu(T)$. It is calculated by direct thermal integration of the residual bubble, written with the transport function $\Phi(\varepsilon)=\sum_{\vk}\delta(\varepsilon-\varepsilon_{\vk})(v^x_{\vk})^2$ of (\ref{eq:Phi}) of the bare band (\ref{eq:band}) on the lattice (no Sommerfeld expansion):
\begin{equation}
\begin{gathered}
\Delta\rho_b=\frac{1}{\sigma_{\rm res}(T)}-\frac{1}{\sigma_{\rm res}(0)},\qquad \rho_{\rm res}(T)=\frac{1}{\sigma_{\rm res}(T)},\\
\sigma_{\rm res}(T)=\frac1\pi\int_{-\infty}^{+\infty}\!d\eps\Big(-\frac{\partial n_F}{\partial\eps}\Big)\int_{-\infty}^{+\infty}\!d\xi\,\Phi\big(\mu(T)+\xi\big)\frac{2s_0^2}{[(\eps-\xi)^2+s_0^2]^2},\qquad T\ge0 .
\end{gathered}
\label{eq:bandexact}
\end{equation}
$\sigma_{\rm res}(T)$ is $\sigma$ of (\ref{eq:sigX}) with $Y=1$ and the constant rate $S_{\vk}=s_0$, by (\ref{eq:kernS2}) and $\sigma_{yy}=\sigma_{xx}$, at the same $T$ and $\mu(T)$; at $T=0$, $-\partial n_F/\partial\eps\to\delta(\eps)$ and $\mu(T)\to\mu(0)$. Its $T$-dependence comes only from $\mu(T)$ and from the thermal smearing.

For $S,T\ll\mu-\evh$, $\Delta\rho_b\simeq-\rho_{\rm res}\gamma T^2$ with $\gamma=(\pi^2/6)(\Phi''/\Phi-\Phi'N'/(\Phi N))$, and $n_b\simeq2$. At $\ph=0.30$ the window $\pm4T$ and the Lorentzian width $s_0=0.1t$ reach the saddle at $0.064t$ below $\mu$: there $\Delta\rho_b$ is not a power of $T$; for $s_0=0.01t$ and $0.03t$ it is positive at every $T$, and its local exponent lies between $0.99$ and $1.27$ for $T\ge0.042t$; for $s_0=0.1t$, $\Delta\rho_b$ is negative at $T\le0.08t$, including $T_0$, and positive at $T\ge0.085t$.

Why $\Delta\rho_b<0$, and hence $B/A<0$, at $\ph=0.30$, $s_0=0.1t$, at $T\le0.08t$. $\Delta\rho_b$ is the sum of two terms of opposite sign, separated by evaluating (\ref{eq:bandexact}) once with $\mu$ held at $\mu(0)$ and once at $T=0$ with $\mu=\mu(T)$. (i) Thermal smearing of the transport function at fixed $\mu$ raises $\rho_{\rm res}$. (ii) The shift of $\mu$ lowers it: near the van Hove filling $N'(\mu)<0$, so $\mu$ rises with $T$ ($\delta\mu=0.0077t$ at $T_0$, Table~\ref{tab:mu}), and the transport function increases with energy, $\Phi(\mu_0-0.1t):\Phi(\mu_0):\Phi(\mu_0+0.1t)=0.87:1:1.07$. At $T_0$, in units of $\rho_{\rm res}(0)$, the shift gives $-6.8\times10^{-3}$ to $-7.1\times10^{-3}$ for all three $s_0$. The smearing gives $+11.2\times10^{-3}$ at $s_0=0.01t$ and $+10.3\times10^{-3}$ at $0.03t$ but only $+5.5\times10^{-3}$ at $s_0=0.1t$: a Lorentzian of width $s_0=0.1t$ already averages $\Phi$ over the curved region near the saddle, and the additional thermal smearing changes that average less. The totals from the full evaluation, which include the cross term of the two effects ($-0.5\times10^{-3}$ to $+0.3\times10^{-3}$), are $+3.9\times10^{-3}$ ($s_0=0.01t$), $+3.1\times10^{-3}$ ($0.03t$) and $-1.3\times10^{-3}$ ($0.1t$). $\Delta\rho_b$ depends only on $\ph$, $s_0$ and $T$, not on $V$, $d$ or $r$. $\Delta\rho_V$ is positive at every $T$ in all 17 cases at $s_0=0.1t$ ($V_A$: $d=\pi/2$ with $r=1$, $2$, and $d=0.85\pi$, $\pi$ with $r=0.5$, $1$, $2$; $V_B$: all three $d$ with all three $r$), for the full solution and for Solutions 1, 2 and 3. Hence in all 17 cases $B/A$ has the sign of $\Delta\rho_b$, i.e.\ $B/A<0$ for $T\le0.08t$. At $T_0$, $B/A$ lies between $-0.001$ ($V_B$, $d=\pi/2$, $r=0.5$) and $-0.109$ ($V_A$, $d=\pi$, $r=2$); over $T_1\le T\le T_2$ it lies between $-0.115$ and $+0.090$, both for $V_A$, $d=\pi$, $r=2$. At $\ph=0.10$ and $0.20$ the shift is smaller ($\delta\mu=0.0018t$ and $0.0033t$) and the smearing dominates, so $\Delta\rho_b>0$ at every $T$. At low $T$, $\Delta\rho_b$ is a small difference: at $\ph=0.20$, $s_0=0.1t$ it is $4.3\times10^{-5}\rho(0)$ at $T_1$. It is therefore calculated on a fine grid of $16384\times16384$ $\vk$-points, with $\mu(T)$ and $\mu(0)$ from the same fine grid (Appendix~\ref{sec:mu}). On an $8192\times8192$ grid $\Delta\rho_b/\rho(0)$ is the same to within $1\times10^{-7}$.

$n=n_V$ only when $|B/A|\ll1$. At fixed $T$, $s_0\to\infty$ makes $B/A\propto s_0\,T^{2}/\bar S_V\to\infty$, and $n\to n_b$, not $p$.

\subsection{Numerical evaluation of $\rho(T)$ }\label{sec:numeval}

$\rho(T)$ is computed from (\ref{eq:sigX}) with the three factors $Y_1$, $Y_2$, $Y_3$, and from the full solution of (\ref{eq:vertex}) (F), with the rate $S_{\vk}=s_0+b_{\vk}T^p$ and all energy integrals done numerically, at the temperatures of Section~\ref{sec:wide} and of Tables~\ref{tab:repT1} and \ref{tab:repT2}. For $d=0.85\pi$, $r=1$, $\rho(T)$ is shown in Figures~\ref{fig:wide1}--\ref{fig:wide3B} from the full solution and in Figures~\ref{fig:S1w1}--\ref{fig:S1w3B} (Appendix~\ref{sec:res3}) from Solution 1.

Momentum grids. The vertex equation is solved on a $256\times256$ grid of $\vk$-points, with $\mu(T)$ from (\ref{eq:mufix}) on the same grid at every $T$. The final $\vk$-sum of the conductivity is done on a finer grid of $1024\times1024$ points: the ratio $\Gamma^x/v^x$, which varies slowly with $\vk$, is interpolated linearly to this grid, and all other factors are calculated on it exactly. The finer grid is needed at low $T$ and small $s_0$, where the electron lines are narrower than the energy steps of the $256\times256$ grid. For example, for $V_A$, $d=\pi$, $r=2$, $\ph=0.20$, $s_0=0.01t$ and $T_1$, $\sigma_{\rm bub}$ is $43.65$ when it is summed on $256\times256$ points, and $42.22$ both on $1024\times1024$ and on $2048\times2048$ points. The band part $\Delta\rho_b$ is calculated separately, on a still finer grid (Section~\ref{sec:bandpart}).

Energy step. The outer $\eps$-integral is done with step $0.6\min(T,S)$, the vertex kernel, including the AL loop, with step $\max(0.3,\,0.6\min(T,s_0)/T)\,T$ over $|\eps|\le12T$. Reducing the smallest step of the vertex kernel from $0.3T$ to $0.2T$ changes $\rho/\rho_{\rm bub}-1$ by at most $1.7\times10^{-4}$ in three test cases. For $p=1$, $\ph=0.30$, $V_B$, $d=0.85\pi$, $r=1$ and $s_0=0.01t$, $0.03t$, $0.1t$, the full solution was also calculated with 1/5 of the above energy step, i.e.\ with $0.06T$--$0.12T$, at the seven temperatures $0.042t\le T\le0.14t$ of Figures~\ref{fig:wide1B}--\ref{fig:wide3B}: $\rho(T)$ changes by at most $2.2\times10^{-6}$ of itself, and $n(T)$ by at most $1\times10^{-4}$. The values $n>1$ at these temperatures are therefore not due to the energy grid. With the vertex equation solved on $256\times256$ and on $512\times512$ momentum grids the full-solution conductivity differs by $9\times10^{-6}$ of itself ($\ph=0.30$, $T=0.04t$, $V_A$, $d=0.85\pi$, $r=1$, $s_0=0.03t$), and $\sigma_{\rm bub}$ is the same on both grids. Extending the energy window from $|\eps|\le12T$ to $14T$ changes $\rho/\rho_{\rm bub}-1$ by $2\times10^{-4}$ for $\ph=0.20$, $d=\pi/2$, $r=0.5$ and by $2\times10^{-5}$ for $\ph=0.10$, $d=\pi$, $r=0.5$ (both for $V_B$, $p=2$, $s_0=0.01t$, $T=0.038t$).

The local exponent $n(T)$ is calculated from $\rho(T)-\rho(0)$ at the 14 temperatures by finite differences in $\ln T$, which are centred inside the range and one-sided at its two ends. $n(T_1)$ and $n(T_2)$ are therefore mean exponents over the first and the last interval, $0.006t$--$0.008t$ and $0.12t$--$0.14t$. A second-order formula at the two ends changes them by at most $0.05$ in all cases. $n_L$ does not depend on this choice.

$\Delta\rho_V=\rho-\rho_{\rm res}$ is a difference at equal $T$ on the same grid; $\Delta\rho_b$ is from (\ref{eq:bandexact}).

\subsection{The resistivity from $T=0$ to $T=0.14t$: $d=0.85\pi$, $r=1$}\label{sec:wide}

\begin{figure}[!ht]
\centering
\includegraphics[width=\linewidth]{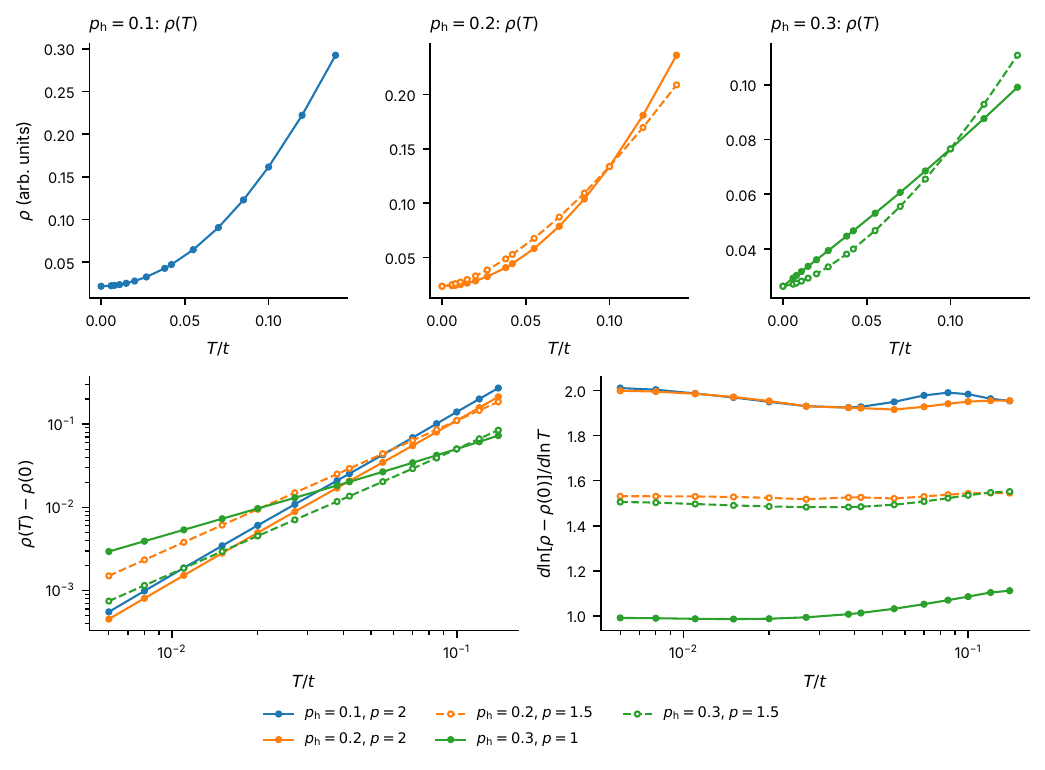}
\caption{$d=0.85\pi$, $r=1$, $s_0=0.01t$, $V_A$, from the full solution of eq.~(\ref{eq:vertex}), $0.006t\le T\le0.14t$: top row: $\rho(T)$ for $\ph=0.10$, $0.20$, $0.30$, one panel each (arbitrary units, with $\rho(0)$ at $T=0$); bottom left: $\rho(T)-\rho(0)$ (logarithmic); bottom right: the local exponent. Complete $\rho(T)$, band part included, for all three dopings. Colour: $\ph$. $T_b=0.1t$ in all cases. Dashed lines with open symbols: $p=1.5$ at $\ph=0.20$ and $0.30$. Generated by Claude Opus.}
\label{fig:wide1}
\end{figure}

\begin{figure}[!ht]
\centering
\includegraphics[width=\linewidth]{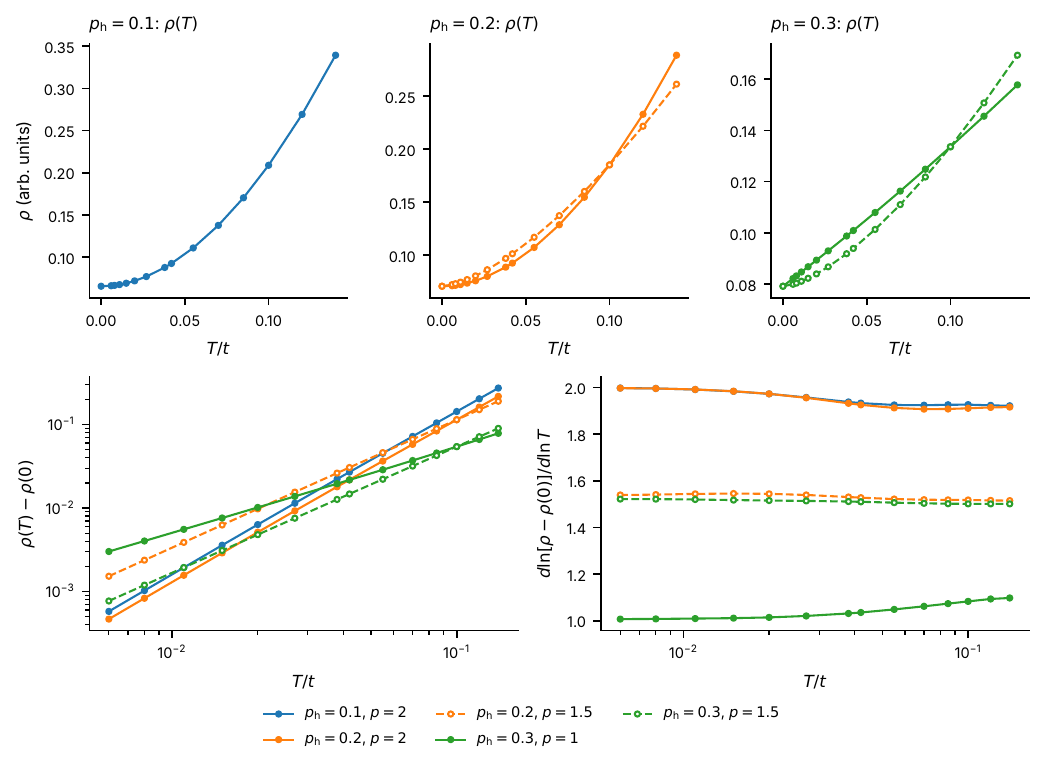}
\caption{As Figure~\ref{fig:wide1}, for $s_0=0.03t$. Generated by Claude Opus.}
\label{fig:wide2}
\end{figure}

\begin{figure}[!ht]
\centering
\includegraphics[width=\linewidth]{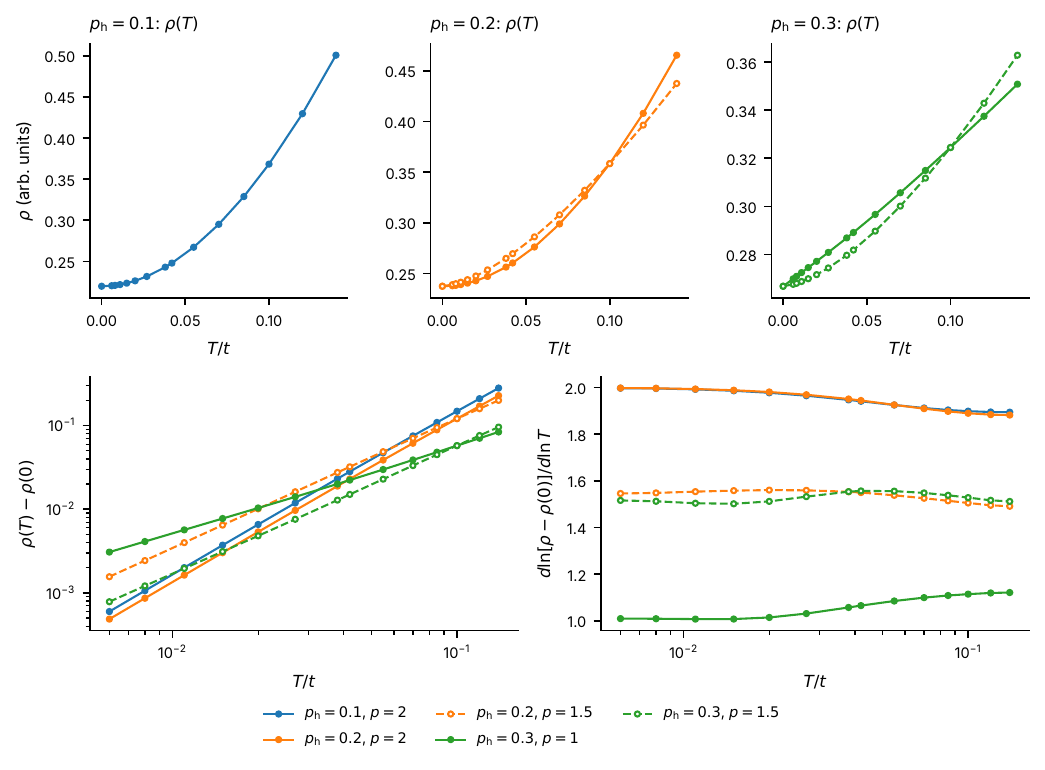}
\caption{As Figure~\ref{fig:wide1}, for $s_0=0.1t$. Generated by Claude Opus.}
\label{fig:wide3}
\end{figure}

\begin{figure}[!ht]
\centering
\includegraphics[width=\linewidth]{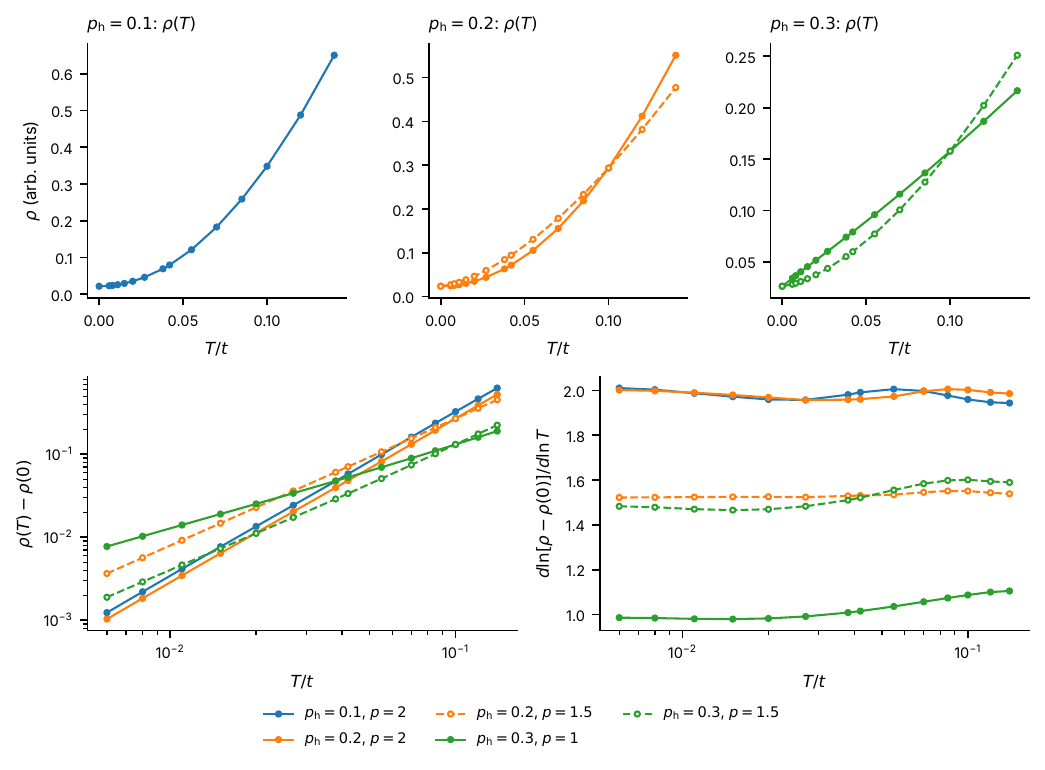}
\caption{As Figure~\ref{fig:wide1}, for $V_B$. Generated by Claude Opus.}
\label{fig:wide1B}
\end{figure}

\begin{figure}[!ht]
\centering
\includegraphics[width=\linewidth]{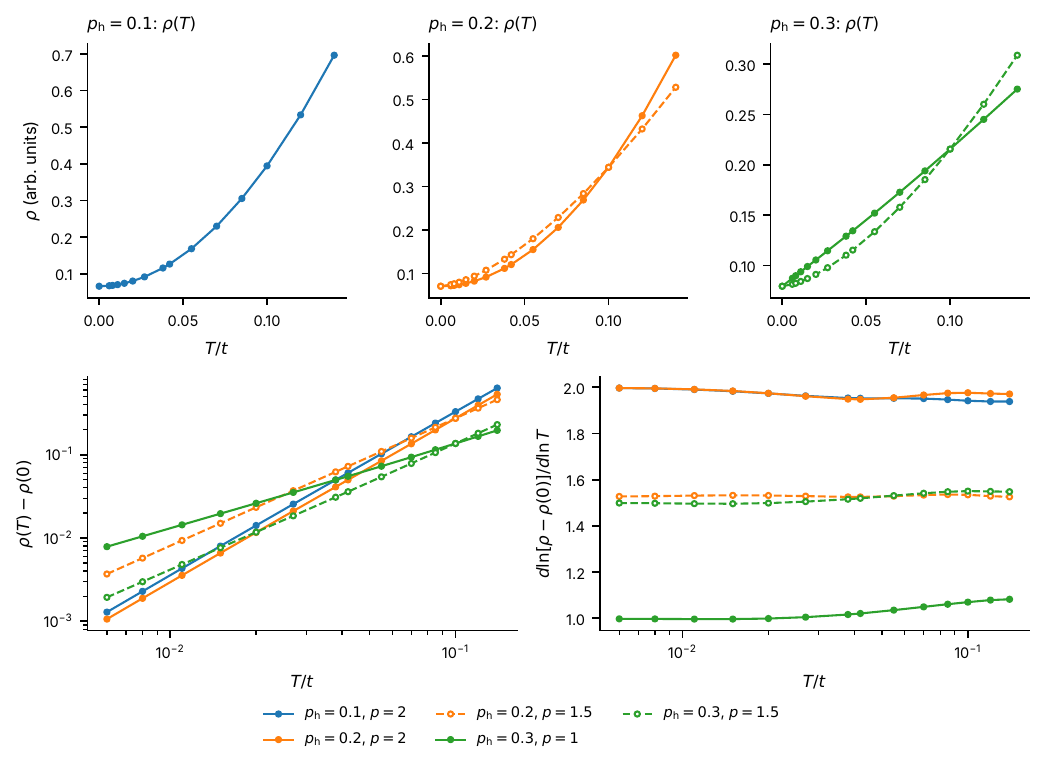}
\caption{As Figure~\ref{fig:wide1B}, for $s_0=0.03t$. Generated by Claude Opus.}
\label{fig:wide2B}
\end{figure}

\begin{figure}[!ht]
\centering
\includegraphics[width=\linewidth]{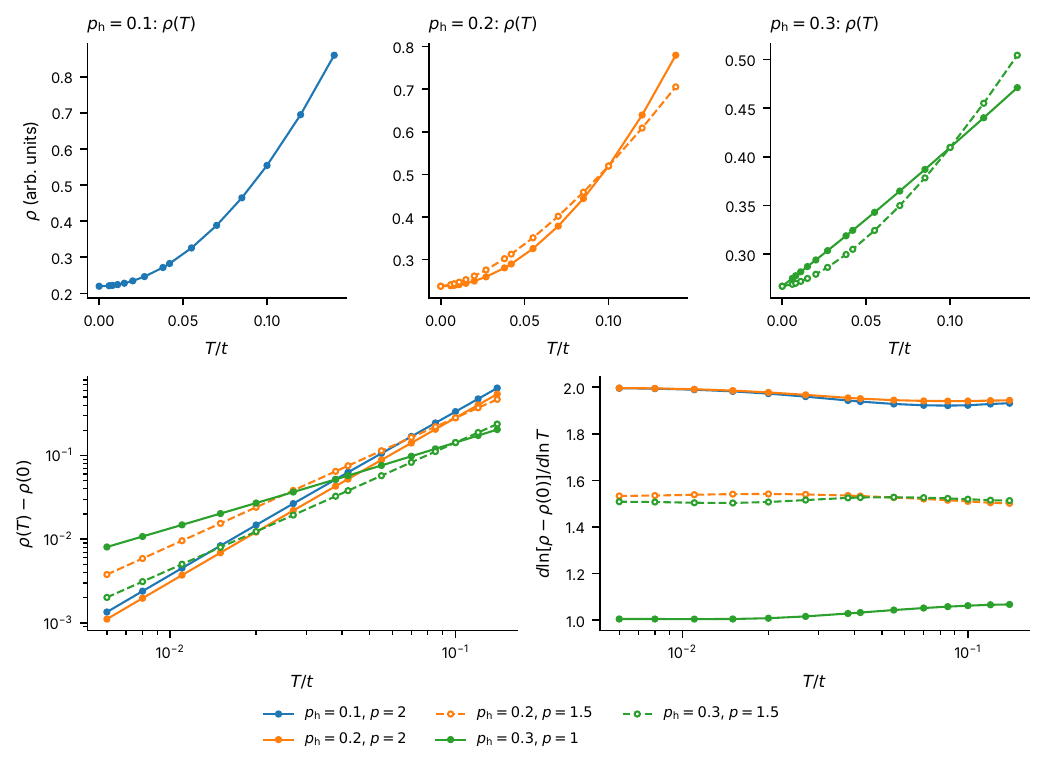}
\caption{As Figure~\ref{fig:wide1B}, for $s_0=0.1t$. Generated by Claude Opus.}
\label{fig:wide3B}
\end{figure}

Figures~\ref{fig:wide1}--\ref{fig:wide3B} show $\rho(T)$ for $d=0.85\pi$, $r=1$, $\ph=0.10$ and $0.20$ with $p=2$, and $\ph=0.30$ with $p=1$, for $s_0=0.01t$, $0.03t$, $0.1t$, from the full solution, for $V_A$ (Figures~\ref{fig:wide1}--\ref{fig:wide3}) and $V_B$ (Figures~\ref{fig:wide1B}--\ref{fig:wide3B}), at the 14 temperatures of Table~\ref{tab:repT1}. Figures~\ref{fig:S1w1}--\ref{fig:S1w3B} of Appendix~\ref{sec:res3} show the same data from Solution 1. The figures also show, as dashed lines with open symbols, $\rho(T)$ at $\ph=0.20$ and $0.30$ for the imposed exponent $p=1.5$; $b_{\vk}$ is shown in Figures~\ref{fig:bk} and \ref{fig:bkmore}. As in Section~\ref{sec:numeval}, $\rho(T)-\rho(0)=\Delta\rho_V+\Delta\rho_b$, with $\Delta\rho_V=1/\sigma_F-1/\sigma_{\rm res}$ on the lattice, $\sigma_F$ the conductivity of the full solution, and $\Delta\rho_b$ from (\ref{eq:bandexact}). Here $\sigma_{\rm res}(T)$ of (\ref{eq:bandexact}) is the residual conductivity, the conductivity without $V$, on the same lattice. $\Delta\rho_V$ is thus the part of $\rho$ due to $V$ alone. The rate is $S_{\vk}=s_0+b_{\vk}T^p$ with $b_{\vk}$ fixed at $T_b=0.1t$, and the coupling is that of (\ref{eq:gpeak}) and (\ref{eq:gB}) at $T_b$, at every $T$; $\mu(T)$ is evaluated at each $T$. The temperature range $T_1\le T\le T_2$ lies below the mode energy $c^2\omega_0=0.2t$ ($c^2=1$), the energy at which $\ImV(\vQ_i,\omega)$ of (\ref{eq:VB}) is largest: $T_2=0.14t=0.7\,c^2\omega_0$. For $V_A$ (\ref{eq:VA}) at $d=0.85\pi$, $r=1$, where all four terms contribute at $\vQ_i$, it is largest at $0.31t$. In each figure the top row shows $\rho(T)$, one panel per $\ph$; the bottom-left panel shows $\rho(T)-\rho(0)$ for all $\ph$, and the bottom-right panel the local exponent $d\ln[\rho-\rho(0)]/d\ln T$, i.e.\ the $n$ of (\ref{eq:rhon}) that fits at each $T$. For all three dopings the figures show the complete $\rho(T)$, band part included. The case $d=0.85\pi$, $r=1$ is a peak of intermediate width, away from the commensurate point $d=\pi$; for it $n\simeq p$ holds over the whole range for both $V$ at $\ph=0.10$ and $0.20$, in the full solution (Tables~\ref{tab:repT2}--\ref{tab:repT3B}) as in Solution 1 (Figures~\ref{fig:S1w1}--\ref{fig:S1w3B}).

What the figures show:
\begin{enumerate}
\item Low $T$. At $T=0.011t$ the local exponent is close to $p$ at all three dopings: $n/p=0.99$--$1.00$ for both $V$ at $\ph=0.10$ and $0.20$, and $0.99$--$1.01$ ($V_A$) and $0.98$--$1.00$ ($V_B$) at $\ph=0.30$.
\item $\ph=0.10$ and $0.20$. Above $T\simeq0.011t$ the local exponent stays below $p$, except for $V_B$, $s_0=0.01t$, where it returns to $p$ around $T=0.055t$ ($\ph=0.10$) and $T=0.085t$ ($\ph=0.20$), to at most $1.003p$: $n/p=0.96$--$0.97$ ($V_A$) and $0.97$--$0.99$ ($V_B$) at $T_0$, and $0.94$--$0.98$ ($V_A$) and $0.97$--$0.99$ ($V_B$) at $T_2$. This is the crossover $h(\bar y)<1$ of (\ref{eq:nh}), and in addition the kernel generated by $V$ falls below $b_{\vk}T^2$ at high $T$ (Section~\ref{sec:rateoff}), which weakens the vertex correction relative to the rate. At $T_2$, $\rho(T)-\rho(0)$ is $0.96$ to $12$ times $\rho(0)$ for $V_A$ and $2.3$ to $29$ times $\rho(0)$ for $V_B$, largest for $\ph=0.10$, $s_0=0.01t$.
\item $\ph=0.30$. The local exponent of $\rho(T)-\rho(0)$, divided by $p$, is given in Table~\ref{tab:nVwide}. In the full solution it is $0.99$--$1.01$ at $T_1$ and rises to $1.07$--$1.12$ at $T_2$: the kernel generated by $V$ grows faster than the imposed rate $b_{\vk}T$, $\kappa_S$ of (\ref{eq:kappaS}) rising from $0.07$--$0.09$ at $T_1$ to $0.72$--$1.14$ at $T_2$ (Section~\ref{sec:rateoff}), and so does the vertex correction. The rise is larger for $V_A$ than for $V_B$, whose rate is less anisotropic (Figure~\ref{fig:bk}). The band part does not depend on $V$, $d$ or $r$ (Section~\ref{sec:bandpart}); its sign depends on $s_0$ and $T$: for $s_0=0.01t$ and $0.03t$ it is positive at every $T$, and for $s_0=0.1t$ it is negative at $T\le0.08t$. Here it is small compared with $\Delta\rho_V$: at $T_0$, $s_0=0.1t$, $\Delta\rho_V=8.1\times10^{-2}\rho(0)$ ($V_A$) and $0.21\rho(0)$ ($V_B$), vs.\ $\Delta\rho_b=-1.3\times10^{-3}\rho(0)$, and over the whole range $|B/A|\le0.017$ in all six cases of the figures. It changes the local exponent by at most $0.005$ for $s_0\le0.03t$; for $s_0=0.1t$ it raises it at $T_2$ by $0.027$ ($V_A$) and $0.011$ ($V_B$), where $\Delta\rho_b$ is positive and grows with $T$. At $T_2$, $\rho(T)-\rho(0)$ is $0.31$ to $2.8$ times $\rho(0)$ for $V_A$ and $0.77$ to $7.2$ times $\rho(0)$ for $V_B$.
\begin{table}[!htbp]
\centering\small
\caption{$d=0.85\pi$, $r=1$, $\ph=0.30$, $p=1$: the local exponent of $\rho(T)-\rho(0)$, band part included, divided by $p$, $(1/p)\,d\ln[\rho(T)-\rho(0)]/d\ln T$, at $T_1$, $T_0$ and $T_2$, from the full solution and from Solutions 1A and 1B; the value at $T_0$ is interpolated in $\ln T$. A value of 1 means $\rho(T)-\rho(0)\propto T^p$. All entries are for $c^2=1$.}
\label{tab:nVwide}
\begin{tabular}{cc|ccc|ccc}
\toprule
 & & \multicolumn{3}{c|}{$V_A$} & \multicolumn{3}{c}{$V_B$}\\
 & $s_0/t$ & $T_1$ & $T_0$ & $T_2$ & $T_1$ & $T_0$ & $T_2$\\
\midrule
full & 0.01 & 0.99 & 1.01 & 1.11 & 0.99 & 1.01 & 1.11\\
full & 0.03 & 1.01 & 1.03 & 1.10 & 1.00 & 1.02 & 1.08\\
full & 0.10 & 1.01 & 1.06 & 1.12 & 1.00 & 1.03 & 1.07\\
\hline
Solution 1 & 0.01 & 1.00 & 1.02 & 1.12 & 0.99 & 1.03 & 1.10\\
Solution 1 & 0.03 & 1.01 & 1.04 & 1.10 & 1.00 & 1.03 & 1.08\\
Solution 1 & 0.10 & 1.01 & 1.07 & 1.12 & 1.01 & 1.03 & 1.07\\
\bottomrule
\end{tabular}
\end{table}
\begin{table}[!htbp]
\caption{$p=1$, $\ph=0.30$, $V_A$: cases with $|n_L-p|/p\le5\%$ and $|n_{AV}-p|/p\le6\%$. Values examined: $r=0.5$, $1$, $2$ at $d=(0.5,\,0.85,\,1)\pi$ (except $r=0.5$ at $d=\pi/2$) with $s_0=0.01t$, $0.03t$, $0.1t$. Full solution, band part included, at the 14 temperatures $T/t=0.006$, $0.008$, $0.011$, $0.015$, $0.02$, $0.027$, $0.038$, $0.042$, $0.055$, $0.07$, $0.085$, $0.1$, $0.12$, $0.14$, with the rate $S_{\vk}=s_0+b_{\vk}T^p$ of (\ref{eq:bk}) and the coupling of (\ref{eq:gpeak}) and (\ref{eq:gB}), both fixed at $T_b=0.1t$, and $\mu(T)$ at every $T$. $n(T)=d\ln[\rho(T)-\rho(0)]/d\ln T$ is the local exponent, and $\rho(T)-\rho(0)=\Delta\rho_V+\Delta\rho_b$ as in (\ref{eq:ntot}). $B/A=\Delta\rho_b/\Delta\rho_V$: its smallest and largest value over $0.006t\le T\le0.14t$. $n_{\min}$--$n_{\max}$: the smallest and largest value of $n(T)$ in this range. $n_L$: the average of $n(T)$ over $\ln T$, $n_L=\int_{T_1}^{T_2}d\ln T\,n(T)/\int_{T_1}^{T_2}d\ln T=\ln\{[\rho(T_2)-\rho(0)]/[\rho(T_1)-\rho(0)]\}/\ln(T_2/T_1)$, in which each decade of $T$ has equal weight. $n_{AV}$: the average of $n(T)$ over $T$, $n_{AV}=\int_{T_1}^{T_2}dT\,n(T)/\int_{T_1}^{T_2}dT$, dominated by the upper part of the range. The cases not meeting these criteria are given in Appendix~\ref{sec:res3}, Table~\ref{tab:fail3A}. All entries are for $c^2=1$.}
\label{tab:repT1}
\centering\footnotesize
\begin{adjustbox}{max width=\linewidth}
\begin{tabular}{ccccccccc}
\toprule
$d$ & $r$ & $s_0/t$ & $B/A$ & $n_{\min}$--$n_{\max}$ & $n_L$ & $\frac{|n_L-p|}{p}$ (\%) & $n_{AV}$ & $\frac{|n_{AV}-p|}{p}$ (\%)\\
\midrule
$\pi/2$ & 1 & 0.01 & 0.0002 to 0.0009 & 0.94--1.09 & 0.978 & 2.2 & 1.013 & 1.3\\
$\pi/2$ & 1 & 0.03 & 0.0005 to 0.002 & 0.95--1.06 & 0.981 & 1.9 & 1.007 & 0.7\\
$\pi/2$ & 1 & 0.10 & $-$0.003 to 0.002 & 0.97--1.03 & 0.985 & 1.5 & 0.999 & 0.1\\
\hline
$\pi/2$ & 2 & 0.10 & $-$0.007 to 0.007 & 0.95--0.99 & 0.965 & 3.5 & 0.968 & 3.2\\
\hline\hline
$0.85\pi$ & 0.5 & 0.01 & 0.0004 to 0.002 & 0.98--1.11 & 1.015 & 1.5 & 1.052 & 5.2\\
$0.85\pi$ & 0.5 & 0.03 & 0.001 to 0.005 & 0.99--1.09 & 1.019 & 1.9 & 1.046 & 4.6\\
$0.85\pi$ & 0.5 & 0.10 & $-$0.006 to 0.006 & 1.00--1.07 & 1.022 & 2.2 & 1.043 & 4.3\\
\hline
$0.85\pi$ & 1 & 0.01 & 0.001 to 0.006 & 0.99--1.11 & 1.018 & 1.8 & 1.051 & 5.1\\
$0.85\pi$ & 1 & 0.03 & 0.004 to 0.013 & 1.01--1.10 & 1.035 & 3.5 & 1.059 & 5.9\\
\hline
$0.85\pi$ & 2 & 0.01 & 0.003 to 0.013 & 1.00--1.08 & 1.014 & 1.4 & 1.033 & 3.3\\
\hline\hline
$\pi$ & 0.5 & 0.01 & 0.0005 to 0.003 & 0.98--1.11 & 1.014 & 1.4 & 1.049 & 4.9\\
$\pi$ & 0.5 & 0.03 & 0.002 to 0.007 & 0.99--1.09 & 1.020 & 2.0 & 1.046 & 4.6\\
$\pi$ & 0.5 & 0.10 & $-$0.009 to 0.008 & 1.00--1.08 & 1.026 & 2.6 & 1.049 & 4.9\\
\hline
$\pi$ & 1 & 0.01 & 0.002 to 0.010 & 0.98--1.10 & 1.008 & 0.8 & 1.036 & 3.6\\
$\pi$ & 1 & 0.03 & 0.006 to 0.022 & 1.01--1.09 & 1.034 & 3.4 & 1.055 & 5.5\\
\hline
$\pi$ & 2 & 0.01 & 0.007 to 0.041 & 0.98--1.03 & 0.996 & 0.4 & 0.998 & 0.2\\
\bottomrule
\end{tabular}
\end{adjustbox}
\end{table}

\begin{table}[!htbp]
\caption{$p=1$, $\ph=0.30$, $V_B$: cases with $|n_L-p|/p\le5\%$ and $|n_{AV}-p|/p\le6\%$. Values examined: $r=0.5$, $1$, $2$ at $d=(0.5,\,0.85,\,1)\pi$ with $s_0=0.01t$, $0.03t$, $0.1t$. As in Table~\ref{tab:repT1}. The cases not meeting these criteria are given in Appendix~\ref{sec:res3}, Table~\ref{tab:fail3B}.}
\label{tab:repT1B}
\centering\footnotesize
\begin{adjustbox}{max width=\linewidth}
\begin{tabular}{ccccccccc}
\toprule
$d$ & $r$ & $s_0/t$ & $B/A$ & $n_{\min}$--$n_{\max}$ & $n_L$ & $\frac{|n_L-p|}{p}$ (\%) & $n_{AV}$ & $\frac{|n_{AV}-p|}{p}$ (\%)\\
\midrule
$\pi/2$ & 0.5 & 0.01 & 0.0001 to 0.0004 & 0.97--1.06 & 1.006 & 0.6 & 1.034 & 3.4\\
$\pi/2$ & 0.5 & 0.03 & 0.0002 to 0.0010 & 0.98--1.06 & 1.004 & 0.4 & 1.028 & 2.8\\
$\pi/2$ & 0.5 & 0.10 & $-$0.001 to 0.001 & 0.98--1.05 & 0.999 & 0.1 & 1.016 & 1.6\\
\hline
$\pi/2$ & 1 & 0.01 & 0.0002 to 0.001 & 0.92--1.10 & 0.965 & 3.5 & 1.002 & 0.2\\
$\pi/2$ & 1 & 0.03 & 0.0006 to 0.003 & 0.94--1.07 & 0.971 & 2.9 & 0.997 & 0.3\\
$\pi/2$ & 1 & 0.10 & $-$0.003 to 0.003 & 0.97--1.03 & 0.982 & 1.8 & 0.996 & 0.4\\
\hline
$\pi/2$ & 2 & 0.10 & $-$0.011 to 0.011 & 0.95--0.98 & 0.965 & 3.5 & 0.968 & 3.2\\
\hline\hline
$0.85\pi$ & 0.5 & 0.01 & 0.0002 to 0.001 & 0.97--1.08 & 1.006 & 0.6 & 1.039 & 3.9\\
$0.85\pi$ & 0.5 & 0.03 & 0.0007 to 0.003 & 0.98--1.07 & 1.006 & 0.6 & 1.031 & 3.1\\
$0.85\pi$ & 0.5 & 0.10 & $-$0.003 to 0.003 & 0.99--1.05 & 1.004 & 0.4 & 1.020 & 2.0\\
\hline
$0.85\pi$ & 1 & 0.01 & 0.0004 to 0.002 & 0.98--1.11 & 1.017 & 1.7 & 1.052 & 5.2\\
$0.85\pi$ & 1 & 0.03 & 0.001 to 0.005 & 1.00--1.08 & 1.021 & 2.1 & 1.045 & 4.5\\
$0.85\pi$ & 1 & 0.10 & $-$0.006 to 0.006 & 1.00--1.07 & 1.026 & 2.6 & 1.045 & 4.5\\
\hline
$0.85\pi$ & 2 & 0.01 & 0.001 to 0.006 & 0.98--1.08 & 1.006 & 0.6 & 1.032 & 3.2\\
$0.85\pi$ & 2 & 0.03 & 0.004 to 0.014 & 1.01--1.07 & 1.029 & 2.9 & 1.043 & 4.3\\
\hline\hline
$\pi$ & 0.5 & 0.01 & 0.0003 to 0.002 & 0.96--1.09 & 0.998 & 0.2 & 1.032 & 3.2\\
$\pi$ & 0.5 & 0.03 & 0.001 to 0.004 & 0.97--1.07 & 1.000 & 0.0 & 1.025 & 2.5\\
$\pi$ & 0.5 & 0.10 & $-$0.005 to 0.005 & 0.98--1.05 & 1.000 & 0.0 & 1.017 & 1.7\\
\hline
$\pi$ & 1 & 0.01 & 0.0007 to 0.004 & 0.98--1.10 & 1.007 & 0.7 & 1.039 & 3.9\\
$\pi$ & 1 & 0.03 & 0.003 to 0.010 & 0.99--1.08 & 1.016 & 1.6 & 1.038 & 3.8\\
$\pi$ & 1 & 0.10 & $-$0.012 to 0.011 & 1.00--1.08 & 1.025 & 2.5 & 1.049 & 4.9\\
\hline
$\pi$ & 2 & 0.01 & 0.003 to 0.016 & 0.98--1.08 & 1.000 & 0.0 & 1.021 & 2.1\\
$\pi$ & 2 & 0.03 & 0.010 to 0.038 & 1.02--1.09 & 1.036 & 3.6 & 1.053 & 5.3\\
\bottomrule
\end{tabular}
\end{adjustbox}
\end{table}

\begin{table}[!htbp]
\centering\small
\caption{$p=1.5$, $T_b=0.1t$, $\ph=0.20$, $d=0.85\pi$, $r=1$ and $2$: full solution, complete $\rho(T)$, band part included, $T_1\le T\le T_2$. Columns as in Table~\ref{tab:repT1}. All entries are for $c^2=1$.}
\label{tab:p15a}
\begin{tabular}{ccccccccc}
\toprule
$V$ & $r$ & $s_0/t$ & $B/A$ & $n_{\min}$--$n_{\max}$ & $n_L$ & $\frac{|n_L-p|}{p}$ (\%) & $n_{AV}$ & $\frac{|n_{AV}-p|}{p}$ (\%)\\
\midrule
$V_A$ & 1 & 0.01 & 0.0006 to 0.002 & 1.52--1.55 & 1.528 & 1.8 & 1.533 & 2.2\\
$V_A$ & 1 & 0.03 & 0.002 to 0.007 & 1.51--1.55 & 1.533 & 2.2 & 1.524 & 1.6\\
$V_A$ & 1 & 0.10 & 0.007 to 0.020 & 1.49--1.56 & 1.541 & 2.7 & 1.525 & 1.6\\
\hline
$V_A$ & 2 & 0.01 & 0.001 to 0.005 & 1.48--1.54 & 1.509 & 0.6 & 1.494 & 0.4\\
$V_A$ & 2 & 0.03 & 0.004 to 0.015 & 1.46--1.56 & 1.529 & 1.9 & 1.500 & 0.0\\
$V_A$ & 2 & 0.10 & 0.014 to 0.042 & 1.47--1.58 & 1.552 & 3.4 & 1.525 & 1.7\\
\hline\hline
$V_B$ & 1 & 0.01 & 0.0002 to 0.0009 & 1.52--1.55 & 1.531 & 2.1 & 1.539 & 2.6\\
$V_B$ & 1 & 0.03 & 0.0007 to 0.003 & 1.53--1.54 & 1.530 & 2.0 & 1.530 & 2.0\\
$V_B$ & 1 & 0.10 & 0.003 to 0.008 & 1.50--1.54 & 1.530 & 2.0 & 1.520 & 1.4\\
\hline
$V_B$ & 2 & 0.01 & 0.0006 to 0.002 & 1.51--1.53 & 1.516 & 1.0 & 1.513 & 0.9\\
$V_B$ & 2 & 0.03 & 0.002 to 0.007 & 1.48--1.55 & 1.523 & 1.5 & 1.502 & 0.1\\
$V_B$ & 2 & 0.10 & 0.007 to 0.020 & 1.46--1.57 & 1.536 & 2.4 & 1.508 & 0.5\\
\bottomrule
\end{tabular}
\end{table}
\begin{table}[!htbp]
\centering\small
\caption{$p=1.5$, $T_b=0.1t$, $\ph=0.30$, $d=0.85\pi$, $r=1$ and $2$: full solution, complete $\rho(T)$, band part included, $T_1\le T\le T_2$. Columns as in Table~\ref{tab:repT1}. All entries are for $c^2=1$.}
\label{tab:p15b}
\begin{tabular}{ccccccccc}
\toprule
$V$ & $r$ & $s_0/t$ & $B/A$ & $n_{\min}$--$n_{\max}$ & $n_L$ & $\frac{|n_L-p|}{p}$ (\%) & $n_{AV}$ & $\frac{|n_{AV}-p|}{p}$ (\%)\\
\midrule
$V_A$ & 1 & 0.01 & 0.004 to 0.008 & 1.48--1.55 & 1.500 & 0.0 & 1.514 & 0.9\\
$V_A$ & 1 & 0.03 & 0.012 to 0.020 & 1.50--1.52 & 1.512 & 0.8 & 1.506 & 0.4\\
$V_A$ & 1 & 0.10 & $-$0.030 to 0.012 & 1.50--1.56 & 1.526 & 1.7 & 1.532 & 2.1\\
\hline
$V_A$ & 2 & 0.01 & 0.009 to 0.018 & 1.40--1.53 & 1.471 & 1.9 & 1.434 & 4.4\\
$V_A$ & 2 & 0.03 & 0.027 to 0.044 & 1.42--1.55 & 1.503 & 0.2 & 1.466 & 2.3\\
$V_A$ & 2 & 0.10 & $-$0.069 to 0.028 & 1.48--1.61 & 1.539 & 2.6 & 1.555 & 3.7\\
\hline\hline
$V_B$ & 1 & 0.01 & 0.002 to 0.003 & 1.47--1.60 & 1.517 & 1.1 & 1.557 & 3.8\\
$V_B$ & 1 & 0.03 & 0.004 to 0.008 & 1.50--1.55 & 1.516 & 1.1 & 1.533 & 2.2\\
$V_B$ & 1 & 0.10 & $-$0.012 to 0.005 & 1.50--1.53 & 1.514 & 1.0 & 1.519 & 1.2\\
\hline
$V_B$ & 2 & 0.01 & 0.004 to 0.009 & 1.44--1.51 & 1.473 & 1.8 & 1.465 & 2.3\\
$V_B$ & 2 & 0.03 & 0.013 to 0.020 & 1.44--1.53 & 1.493 & 0.4 & 1.464 & 2.4\\
$V_B$ & 2 & 0.10 & $-$0.031 to 0.013 & 1.47--1.55 & 1.519 & 1.3 & 1.509 & 0.6\\
\bottomrule
\end{tabular}
\end{table}

In the full solution $\rho(T)-\rho(0)$ thus departs from $T^p$ by up to $12\%$ ($V_A$) and $11\%$ ($V_B$) in the exponent at $T_2$. Solution 1 follows it closely (Figures~\ref{fig:S1w1}--\ref{fig:S1w3B}): it overestimates $n_L$ at $\ph=0.30$ by at most $0.026$ in the cases with $|n_L-p|/p\le5\%$ (Section~\ref{sec:npic}).
\item $p=1.5$ at $\ph=0.20$ and $0.30$. It is computed for $d=0.85\pi$, $r=1$ and $2$, with $s_0=0.01t$, $0.03t$, $0.1t$ and both $V$, 24 cases in all. The full solution converges in at most 12 steps in all 336 points; the dominant eigenvalue of $\mathcal K$ is at most $0.71$ at $T=0.07t$ and $T_2$, $s_0=0.01t$, and $\kappa_S$ of (\ref{eq:kappaS}) grows from $0.27$--$0.36$ at $T_1$ to $0.76$--$0.997$ at $T_2$, so that $\kappa_S<1$ over the whole range. Tables~\ref{tab:p15a} and \ref{tab:p15b} give the full solution. In all 24 cases $n\simeq p$: $n_L=1.471$--$1.552$ and $n_{AV}=1.434$--$1.557$, i.e.\ $|n_L-p|/p\le3.5\%$ and $|n_{AV}-p|/p\le4.4\%$, and the local exponent stays between $1.40$ and $1.61$. The band part is small, $|B/A|\le0.069$. Unlike $p=1$ at $\ph=0.30$, the exponent does not rise with $T$ in general: at $T_2$, $n/p=0.94$--$1.06$. The kernel follows the imposed rate more closely, since $\kappa_S$ changes by a factor $2.3$--$3.5$ over the range for $p=1.5$, vs.\ $8.6$--$14.9$ for $p=1$. In the figures ($r=1$) $n/p=0.98$--$1.07$ at every $T$. Over the 24 cases $n_L$ of the local forms agrees with that of the full solution to within $0.005$ (Solution 1) and $0.008$ (Solutions 2 and 3); the curves of Solution 1 for $r=1$ are the dashed lines of Figures~\ref{fig:S1w1}--\ref{fig:S1w3B}.
\end{enumerate}


\subsection{The three local forms vs.\ the full solution}\label{sec:formcmp}
At $T_0$, at $\ph=0.30$, both $V$, $d=\pi$, $0.85\pi$ and $\pi/2$, $r=0.5$--$2$ (except $V_A$ at $d=\pi/2$, $r=0.5$) and $s_0=0.01$--$0.1t$, the local forms deviate from the full solution in $\sigma$ by at most $1.5\%$ (Solution 1), $1.6\%$ (Solution 2) and $0.7\%$ (Solution 3) at $d=\pi$ and $0.85\pi$, with mean deviations of $0.42\%$ ($V_A$) and $0.50\%$ ($V_B$), $0.44\%$ and $0.54\%$, and $0.08\%$ and $0.16\%$, and at $d=\pi/2$ by up to $6.4\%$ (Solution 2) and $6.0\%$ (Solution 3), most for $s_0=0.01t$. In the 9 of the 15 cases at $d=\pi/2$ in which $Y_1$ has no pole at $T_0$, the deviations are at most $0.8\%$, $1.5\%$ and $1.6\%$ for Solutions 1, 2 and 3. Solution 3 has the smallest error in $\sigma$ in all 36 cases at $d\ge0.85\pi$, and Solution 1 in all 9 of these cases at $d=\pi/2$. The deviations grow as $s_0$ decreases. In the exponent they are small at $d\ge0.85\pi$: the mean deviation of $n/p$ is $0.007$, $0.009$ and $0.005$ for Solutions 1, 2 and 3, and Solution 3 is the closest in 28 of the 36 cases, Solution 1 in the other 8. At $d=\pi/2$ they grow with $r$: $0.011$, $0.042$ and $0.10$ for Solution 2 and $0.014$, $0.048$ and $0.12$ for Solution 3 at $r=0.5$, $1$ and $2$; Solution 1 is the closest in the 8 cases in which $Y_1$ has no pole around $T_0$, with deviations of at most $0.02$ on average at each $r$. The whole $\rho(T)$ of Solution 1 at $d=0.85\pi$, $r=1$ is compared with that of the full solution in Appendix~\ref{sec:res3} (Figures~\ref{fig:S1w1}--\ref{fig:S1w3B}). At $\ph=0.20$ the comparison is given in Appendix~\ref{sec:dres}.

{\it The anisotropy of the rate.} A smaller $r$ broadens $V$ as a function of $\vq$, which makes scattering more homogeneous over the Fermi surface. Cf.\ Table~\ref{tab:aniso} for a quantification: it gives the ratio of the largest to the smallest value of the on-shell rate $S_V^{\rm os}(\vk,T_b)$ on the Fermi surface ($\ph=0.30$, $T_b=0.1t$), which approaches 1 as the hot-spot anisotropy of the rate disappears.
\begin{table}[!htbp]
\centering\small
\caption{Anisotropy of the rate generated by $V$: ratio of the largest to the smallest value of the on-shell rate $S_V^{\rm os}(\vk,T)$ (\ref{eq:SVT}) on the Fermi surface, $\ph=0.30$, $T=T_b=0.1t$. The on-shell rate does not involve $s_0$, so the entries are independent of $s_0$. Since $b_{\vk}$ is fixed by (\ref{eq:bk}) at $T_b$, they are also the anisotropy of $S_{\vk}-s_0=b_{\vk}T^p$ at every $T$. All entries are for $c^2=1$.}
\label{tab:aniso}
\begin{tabular}{lccc}
\toprule
 & $r=0.5$ & $r=1$ & $r=2$\\
\midrule
$V_A$, $d=\pi$ & 1.7 & 4.9 & 21\\
$V_A$, $d=0.85\pi$ & 1.5 & 3.2 & 7.4\\
$V_A$, $d=\pi/2$ & -- & 1.5 & 2.6\\
$V_B$, $d=\pi$ & 1.2 & 2.0 & 6.7\\
$V_B$, $d=0.85\pi$ & 1.1 & 1.8 & 4.8\\
$V_B$, $d=\pi/2$ & 1.3 & 1.8 & 3.2\\
\bottomrule
\end{tabular}
\end{table}
The anisotropy itself follows a {\it systematic trend} (Table~\ref{tab:aniso}): it grows with $r$, for both $V$ and at every $d$. With a nearly isotropic rate, the magnitude $M=|\Gamma|$ of the vertex varies little over the Fermi surface, so the one assumption that the local forms make, $M(\vk',\eps')\approx M(\vk,\eps)$ (Section~\ref{sec:rational}), holds well; the accuracy of the local forms, however, does not follow this trend uniformly (Section~\ref{sec:overview}, item 5), see below. The locality holds even though the kernel draws $\vk'$ from a wider region, $|\vk'-\vk-\vQ_i|\lesssim c/r$ for $V_A$ and $\lesssim\sqrt2\,c/(ra_0)$ for $V_B$, $a_0=\pi/d$ (Section~\ref{sec:VAB}). Figures~\ref{fig:RT} and \ref{fig:RTB} show the same: from $r=2$ to $r=0.5$ the current factor $C_{\vk}$ moves towards zero, i.e.\ $1-C_{\vk}$ towards 1 (except near the node for $r=0.5$, where $C_{\vk}$ becomes positive, Section~\ref{sec:trate}), and the rotation of $\Gamma$ away from $\vv$ shrinks. The vertex correction itself does not become smaller at small $r$ (at $d=\pi$, $\ph=0.20$, $T_0$, for $V_A$ it is $8.9\%$ at $r=0.5$ vs.\ $3.3\%$ at $r=2$, $s_0=0.01t$; at $\ph=0.30$, $-1.8\%$ vs.\ $+0.9\%$). What improves is the locality of $M$, which shows at $d=\pi/2$ in the exponent (above), but not in $\sigma$ at $d=\pi$: there, at $\ph=0.30$, the mean deviation of Solution 3 in $\sigma$ is $0.03\%$, $0.05\%$ and $0.20\%$ at $r=2$, $1$ and $0.5$, and that of Solution 1 grows from $0.15\%$ to $0.63\%$, because at small $r$ the AL terms grow. At $d=\pi/2$, $R$ exceeds 1 on the $(\vk,\eps)$ grid where the kernel exceeds the rate (Section~\ref{sec:At}). The comparison over the whole range $0.006t\le T\le0.14t$ is given in Section~\ref{sec:npic}.

\subsection{Size and trends of the AL corrections}\label{sec:altrend}
The AL part of the vertex correction is measured by $\Delta_{\rm AL}$ of (\ref{eq:DAL}). It is computed from the diagonal conductivity $\sigma_{xx}$ of (\ref{eq:sigX}) ($\sigma_{yy}=\sigma_{xx}$ by $C_4$ symmetry, and $\sigma_{xy}=0$), evaluated three times at the same $T$, $\mu(T)$ and rate: with the full kernel, exchange (\ref{eq:WRA}) plus AL (\ref{eq:WAL}), which gives $\rho=1/\sigma_{xx}$; with the exchange kernel alone, which gives $\rho_{\rm ex}$; and with $\Gamma=\vv$, which gives the empty bubble $\rho_{\rm bub}$. $\sigma_{xx}$ and $\sigma^{\rm ex}_{xx}$ are both from the full solution of (\ref{eq:vertex}), with the respective kernel. The total vertex correction then splits as $\rho/\rho_{\rm bub}-1=\Delta_{\rm ex}+\Delta_{\rm AL}$, with $\Delta_{\rm ex}=\rho_{\rm ex}/\rho_{\rm bub}-1$. Both are fractions of the bubble resistivity, not errors: $|\Delta_{\rm AL}|=0.16$ means that the AL terms change $\rho$ by $16\%$ of $\rho_{\rm bub}$.

At $\ph=0.30$, $p=1$, over the 51 cases, at $T_1$, $T_0$, $0.08t$, $0.12t$ and $T_2$, the trends are as follows.
\begin{enumerate}
\item Sign. $\Delta_{\rm AL}<0$ in every case and at every $T$: {\it the AL terms lower} $\rho$. At $d\ge0.85\pi$ the exchange part is positive, so the two partly cancel.
\item Temperature. The largest $|\Delta_{\rm AL}|$ grows with $T$, following the growth of the kernel relative to the rate ($\kappa_S$ of (\ref{eq:kappaS})); in 12 of the 51 cases, all with $r\le1$, $|\Delta_{\rm AL}|$ passes through a maximum below $T_2$. It is at most $0.019$ at $T_1$, $0.106$ at $T_0$, $0.162$ at $T=0.08t$, $0.217$ at $T=0.12t$ and $0.239$ at $T_2$, the last for $V_B$, $d=\pi/2$, $r=2$, $s_0=0.01t$.
\item Disorder. $|\Delta_{\rm AL}|$ decreases as $s_0$ grows: at $T_0$ it is at most $0.106$, $0.066$ and $0.028$ for $s_0=0.01t$, $0.03t$ and $0.1t$, since the share of the rate generated by $V$ decreases.
\item Width of the peaks. At $d\ge0.85\pi$, for $T\le T_0$, the AL terms are largest for broad peaks, i.e.\ small $r$, and decrease with $r$; at higher $T$ they become comparable, or larger, at $r=1$ and, for $V_B$ at $d=0.85\pi$, at $r=2$. At $d=\pi$, $T_0$, they are at most $0.087$, $0.036$ and $0.006$ for $r=0.5$, $1$, $2$ ($V_A$), and $0.098$, $0.071$ and $0.020$ ($V_B$). The exchange part depends on $r$ less strongly, so that at $d\ge0.85\pi$ it is the larger of the two in most cases: at $T_0$ $|\Delta_{\rm AL}|$ exceeds $\Delta_{\rm ex}$ in 13 of the 36 cases, all with $r\le1$, and at $T_2$ in 5 cases ($V_B$, $r=0.5$).
\item Peak position. At $d=\pi/2$ the exchange part is small at $T_0$ ($|\Delta_{\rm ex}|\le0.042$), and the AL part is the larger in all 15 cases at every $T$; $\rho/\rho_{\rm bub}-1<0$ in all of them. For $r=1$, $s_0=0.01t$, $|\Delta_{\rm AL}|$ at $T_0$ decreases from $d=\pi/2$ to $d=\pi$: $0.104$, $0.057$, $0.036$ ($V_A$) and $0.106$, $0.093$, $0.071$ ($V_B$).
\end{enumerate}
At $\ph=0.20$, $p=2$, at $T=0.04t$ and $0.08t$, $|\Delta_{\rm AL}|$ reaches $0.22$ at $d=\pi/2$ and $0.14$ at $d\ge0.85\pi$ (Appendix~\ref{sec:dres}).

\subsection{Putting together the complete picture for $n(p)$}\label{sec:npic}
\begin{enumerate}
\item $n=[n_V+(B/A)n_b]/(1+B/A)$ (\ref{eq:ntot}): the total exponent is a weighted average of the exponent of the $V$-generated part and that of the band part. This is an identity, valid for the full solution and for Solutions 1, 2 and 3.
\item {\it This point refers to Solution 1}, on which the analysis of Section~\ref{sec:nV} rests. With the rate $s_0+b_{\vk}T^p$, and as long as $C_{\vk}$ of (\ref{eq:Ck}) depends on $T$ only through $\bar y$ (\ref{eq:ybar}), $n_V=p\,h(\bar y)$ (\ref{eq:nh}), with $h\to1$ in both limits, i.e.\ {\it clean} and {\it dirty}. For the empty bubble $C_{\vk}=0$, and $p\,h(\bar y)$ is the same for all solutions. The remaining $T$ dependence of the vertex corrections adds to it, in every solution, the full one included; with the coupling fixed at $T_b$ they carry the temperature dependence of the kernel that $V$ generates (Section~\ref{sec:rateoff}), which is {\it not} identical to $T^p$.
\end{enumerate}

Tables~\ref{tab:repT1}, \ref{tab:repT1B} and \ref{tab:repT2}--\ref{tab:repT3B} collect the cases in which $n\simeq p$ over the whole range $T_1\le T\le T_2$ for $p=1$ at $\ph=0.30$ and for $p=2$ at $\ph=0.20$ and $0.10$, from the full solution. Of the combinations of $d$, $r$ and $s_0$ examined for each $\ph$, 24 for $V_A$ ($d=\pi/2$, $r=0.5$ excluded) and 27 for $V_B$, at $\ph=0.30$ ($p=1$), $|n_L-p|/p\le5\%$ holds in 17 ($V_A$) and 23 ($V_B$), and with $|n_{AV}-p|/p\le6\%$ there remain 16 and 23 (Tables~\ref{tab:repT1} and \ref{tab:repT1B}; the other 8 and 4 are in Appendix~\ref{sec:res3}). For $p=2$, $|n_L-p|/p\le5\%$ holds at $\ph=0.20$ in 22 and 27, and at $\ph=0.10$ in 22 and 27; with $|n_{AV}-p|/p\le6\%$ ($V_A$) and $\le5\%$ ($V_B$) there remain 17 and 18 at $\ph=0.20$, and 22 and 27 at $\ph=0.10$. The criteria are applied to the unrounded values of $n_L$ and $n_{AV}$. In the cases kept, $n_L=0.965$--$1.036$ and $n_{AV}=0.968$--$1.059$ for $p=1$, and $n_L=1.920$--$2.068$ and $n_{AV}=1.887$--$2.095$ for $p=2$. The local exponent $n(T)$ stays between 0.92 and 1.11 for $p=1$, and between 1.80 and 2.23 for $p=2$.

At $\ph=0.30$, $p=1$, $\sigma_F/\sigma_{\rm bub}$ stays within $0.87$--$1.72$ over the whole range in all 51 cases. The cases that fail the criteria fail in two ways. At $d\ge0.85\pi$ the exponent rises above $p$ at high $T$, because the kernel grows faster than the imposed rate (Section~\ref{sec:rateoff}): $n_L=1.050$--$1.102$, and $n_{AV}$, dominated by the upper part of the range, is $1.067$--$1.221$; these are cases with $r\ge1$ and $s_0\ge0.03t$, and at $s_0=0.1t$ the excess is increased by the band part, which is positive and grows with $T$ for $T\ge0.085t$ (Section~\ref{sec:bandpart}), by $0.017$--$0.110$ in $n_{AV}$, most for $V_A$, $d=\pi$, $r=2$. At $d=\pi/2$, $r=2$, $s_0\le0.03t$, where the vertex correction is largest and of the AL sign, the exponent falls below $p$: $n_L=0.85$ and $0.91$ ($V_A$), $0.77$ and $0.88$ ($V_B$), with $n(T)$ down to $0.49$ at $V_B$, $s_0=0.01t$. All six cases at $d=\pi/2$, $r=1$ and all three at $r=0.5$ ($V_B$) pass both criteria.

For $p=2$, $\sigma_F/\sigma_{\rm bub}$ stays within $0.78$--$1.37$ in all 102 cases. The 18 cases that fail all fail on $n_{AV}$, four of them also on $n_L$. They are of two kinds. At $d\ge0.85\pi$, $r=2$ the exponent falls below $p$: at $\ph=0.20$ for $s_0=0.01t$, $0.03t$ at $d=0.85\pi$ ($V_A$), $s_0=0.03t$, $0.1t$ at $d=0.85\pi$ ($V_B$), and all three $s_0$ at $d=\pi$ (both $V$), with $n_L=1.83$--$1.94$ and $n_{AV}=1.76$--$1.89$; and at $\ph=0.10$ for $V_A$, $d=\pi$, $s_0\le0.03t$, with $n_L=1.853$ and $1.895$. At $d=\pi/2$, $\ph=0.20$, for $s_0=0.01t$ (and for $V_B$, $r=0.5$ also $s_0=0.03t$), $n_{AV}$ rises above $p$ to $2.12$--$2.17$, while $n_L=1.94$--$2.08$ stays within $5\%$ of $p$. All 27 cases at $\ph=0.10$ for $V_B$ pass both criteria; one of them, $d=0.85\pi$, $r=2$, $s_0=0.1t$, lies at the limit of the second criterion, with $n_{AV}=1.900$. The band part is small for $p=2$: $|B/A|\le0.097$ in all 102 cases.

Over the whole range, in the cases with $|n_L-p|/p\le5\%$, $n_L$ of a local form minus that of the full solution lies, for $p=2$ ($\ph=0.10$ and $0.20$), within $-0.011$ to $+0.020$ (Solution 1A) and $-0.014$ to $+0.020$ (1B), $-0.010$ to $+0.033$ (2A) and $-0.015$ to $+0.068$ (2B), and $-0.001$ to $+0.053$ (3A) and $-0.004$ to $+0.096$ (3B); for Solution 1 these are the cases in which $R<1$ on the grid at $T_1$ and $T_2$, 41 of 44 ($V_A$) and 50 of 54 ($V_B$), the others being at $d=\pi/2$, $r=2$, $s_0\le0.03t$. The largest deviations of Solutions 2 and 3 occur at $d=\pi/2$, $r=2$, $s_0=0.01t$, those of Solution 1 at $d\ge0.85\pi$, $r=2$, $s_0=0.01t$. In the 91 cases without a pole of $Y_1$, Solution 3 is the closest to the full solution in 20 ($V_A$) and 28 ($V_B$), Solution 1 in 14 and 16, Solution 2 in 7 and 6. For $p=1$ ($\ph=0.30$) all three local forms overestimate $n_L$, by at most $0.026$ (Solution 1), $0.045$ (Solution 2) and $0.049$ (Solution 3); Solution 3 is the closest in 11 of 17 cases ($V_A$) and 10 of 23 ($V_B$), Solution 1 in the others.

{\it Conditional proximity of $n$ to $p$.} For each case $n_L-p$ is split exactly into the contributions of the bubble, of the exchange and AL parts of the vertex, and of the band part. With $\Lambda[f]=\ln[f(T_2)/f(T_1)]/\ln(T_2/T_1)$, so that $n_L=\Lambda[\rho-\rho(0)]$,
\begin{equation}
\begin{aligned}
n_L-p={}&\delta_{\rm bub}+\delta_{\rm ex}+\delta_{\rm AL}+\delta_b,\\
\delta_{\rm bub}={}&\Lambda[\rho_{\rm bub}-\rho_{\rm res}]-p,\qquad
\delta_{\rm ex}=\Lambda[\rho_{\rm ex}-\rho_{\rm res}]-\Lambda[\rho_{\rm bub}-\rho_{\rm res}],\\
\delta_{\rm AL}={}&\Lambda[\rho-\rho_{\rm res}]-\Lambda[\rho_{\rm ex}-\rho_{\rm res}],\qquad
\delta_b=\Lambda[\rho-\rho(0)]-\Lambda[\rho-\rho_{\rm res}],
\end{aligned}
\label{eq:contrib}
\end{equation}
with $\rho_{\rm bub}$ and $\rho_{\rm ex}$ of (\ref{eq:DAL}). Table~\ref{tab:contrib} gives the contributions for $p=1$, $\ph=0.30$.
\begin{enumerate}
\item Dependence on $r$. $n\simeq p$ is most robust for broad peaks: at $r=0.5$, $|n_L-1|\le0.026$ ($V_A$) and $\le0.006$ ($V_B$) for every $d$ and $s_0$ examined. At $d\ge0.85\pi$ the exchange contribution is positive and grows with $r$, and the AL contribution is negative; the bubble contribution is negative at $r\ge1$ and grows in magnitude with $r$. For narrow peaks $n\simeq p$ therefore relies on the cancellation of exchange against the AL and bubble contributions.
\item Dependence on $d$. The position of the peaks sets the sign of the deviation: $n_L>p$ at $d\ge0.85\pi$, where the exchange contribution prevails, and $n_L<p$ at $d=\pi/2$, where it is small, or negative ($r=2$, $s_0\le0.03t$), and the AL contribution prevails. The six exceptions have $|n_L-1|\le0.006$.
\item Dependence on $s_0$. At $d=\pi/2$ disorder brings $n_L$ closer to $p$: for $r=2$, $n_L-1=-0.155$, $-0.094$, $-0.035$ ($V_A$) and $-0.234$, $-0.117$, $-0.035$ ($V_B$) for $s_0=0.01t$, $0.03t$, $0.1t$. At $d\ge0.85\pi$, $r\ge1$ it does the opposite: for $d=\pi$, $r=2$, $n_L-1=-0.004$, $0.058$, $0.102$ ($V_A$) and $0.000$, $0.036$, $0.064$ ($V_B$). There $\delta_{\rm ex}$ changes by at most $0.010$ between $s_0=0.01t$ and $0.1t$, while $|\delta_{\rm AL}|$ decreases and, for $r=2$, so does $|\delta_{\rm bub}|$: disorder weakens the cancellation.
\item $p=1$ vs.\ $p=2$. The contributions of the vertex have opposite signs. For $p=2$, $\delta_{\rm ex}<0$ in all 102 cases and $\delta_{\rm AL}>0$ in all but three ($V_A$, $\ph=0.20$, $d=\pi$, $r=2$, where it is $-0.001$); for $p=1$, $\delta_{\rm AL}<0$ in all 51 cases and $\delta_{\rm ex}>0$ in all but the four at $d=\pi/2$, $r=2$, $s_0\le0.03t$. For $p=1.5$, $\delta_{\rm ex}>0$ and $\delta_{\rm AL}<0$ in all 24 cases of Section~\ref{sec:wide}, as for $p=1$ at the same $d$ and $r$, with smaller magnitudes. This follows $\kappa_S$ of (\ref{eq:kappaS}), which is larger at $T_2$ than at $T_1$ for $p=1$ and $1.5$, and smaller for $p=2$ (Sections~\ref{sec:rateoff} and \ref{sec:wide}).
\end{enumerate}

\begin{table}[!htbp]
\caption{$p=1$, $\ph=0.30$, full solution, $T_1\le T\le T_2$: the contributions (\ref{eq:contrib}) to $n_L-p$, averaged over $s_0=0.01t$, $0.03t$, $0.1t$ and, for $d\ge0.85\pi$, over $d=0.85\pi$ and $\pi$, and the range of $n_L-1$ over the same cases. $V_A$ at $d=\pi/2$, $r=0.5$ is excluded.}
\label{tab:contrib}
\centering\footnotesize
\begin{adjustbox}{max width=\linewidth}
\begin{tabular}{cc|ccccc|ccccc}
\toprule
 & & \multicolumn{5}{c|}{$V_A$} & \multicolumn{5}{c}{$V_B$}\\
$d$ & $r$ & $\delta_{\rm bub}$ & $\delta_{\rm ex}$ & $\delta_{\rm AL}$ & $\delta_b$ & $n_L-1$ & $\delta_{\rm bub}$ & $\delta_{\rm ex}$ & $\delta_{\rm AL}$ & $\delta_b$ & $n_L-1$\\
\midrule
$\ge0.85\pi$ & 0.5 & $-$0.003 & 0.056 & $-$0.035 & 0.001 & 0.014 to 0.026 & 0.002 & 0.023 & $-$0.024 & 0.001 & $-$0.002 to 0.006\\
$\ge0.85\pi$ & 1 & $-$0.024 & 0.096 & $-$0.042 & 0.004 & 0.008 to 0.056 & $-$0.007 & 0.060 & $-$0.037 & 0.002 & 0.007 to 0.026\\
$\ge0.85\pi$ & 2 & $-$0.047 & 0.116 & $-$0.033 & 0.013 & $-$0.004 to 0.102 & $-$0.036 & 0.101 & $-$0.039 & 0.006 & 0.000 to 0.064\\
\hline
$\pi/2$ & 0.5 & -- & -- & -- & -- & -- & 0.008 & 0.006 & $-$0.010 & 0.000 & $-$0.001 to 0.006\\
$\pi/2$ & 1 & 0.001 & 0.008 & $-$0.029 & 0.001 & $-$0.022 to $-$0.015 & $-$0.002 & 0.009 & $-$0.035 & 0.001 & $-$0.035 to $-$0.018\\
$\pi/2$ & 2 & $-$0.010 & $-$0.017 & $-$0.070 & 0.002 & $-$0.155 to $-$0.035 & $-$0.011 & $-$0.038 & $-$0.082 & 0.003 & $-$0.234 to $-$0.035\\
\bottomrule
\end{tabular}
\end{adjustbox}
\end{table}

\begin{table}[!htbp]
\caption{$p=2$, $\ph=0.20$, $V_A$: cases with $|n_L-p|/p\le5\%$ and $|n_{AV}-p|/p\le6\%$. Values examined: $r=0.5$, $1$, $2$ at $d=(0.5,\,0.85,\,1)\pi$ (except $r=0.5$ at $d=\pi/2$) with $s_0=0.01t$, $0.03t$, $0.1t$. As in Table~\ref{tab:repT1}.}
\label{tab:repT2}
\centering\footnotesize
\begin{adjustbox}{max width=\linewidth}
\begin{tabular}{ccccccccc}
\toprule
$d$ & $r$ & $s_0/t$ & $B/A$ & $n_{\min}$--$n_{\max}$ & $n_L$ & $\frac{|n_L-p|}{p}$ (\%) & $n_{AV}$ & $\frac{|n_{AV}-p|}{p}$ (\%)\\
\midrule
$\pi/2$ & 1 & 0.03 & 0.002 to 0.003 & 1.97--2.17 & 2.037 & 1.8 & 2.093 & 4.7\\
$\pi/2$ & 1 & 0.10 & 0.006 to 0.009 & 2.00--2.09 & 2.022 & 1.1 & 2.051 & 2.5\\
\hline
$\pi/2$ & 2 & 0.03 & 0.005 to 0.007 & 1.85--2.23 & 1.981 & 0.9 & 2.051 & 2.6\\
$\pi/2$ & 2 & 0.10 & 0.015 to 0.021 & 1.96--2.05 & 1.989 & 0.6 & 2.000 & 0.0\\
\hline\hline
$0.85\pi$ & 0.5 & 0.01 & 0.0008 to 0.001 & 1.97--2.03 & 1.997 & 0.2 & 2.005 & 0.3\\
$0.85\pi$ & 0.5 & 0.03 & 0.002 to 0.003 & 1.97--2.00 & 1.988 & 0.6 & 1.990 & 0.5\\
$0.85\pi$ & 0.5 & 0.10 & 0.007 to 0.010 & 1.97--2.00 & 1.979 & 1.1 & 1.971 & 1.5\\
\hline
$0.85\pi$ & 1 & 0.01 & 0.002 to 0.002 & 1.92--2.00 & 1.951 & 2.4 & 1.942 & 2.9\\
$0.85\pi$ & 1 & 0.03 & 0.006 to 0.007 & 1.91--2.00 & 1.951 & 2.5 & 1.926 & 3.7\\
$0.85\pi$ & 1 & 0.10 & 0.017 to 0.022 & 1.88--2.00 & 1.953 & 2.4 & 1.920 & 4.0\\
\hline
$0.85\pi$ & 2 & 0.10 & 0.037 to 0.046 & 1.81--2.00 & 1.938 & 3.1 & 1.887 & 5.7\\
\hline\hline
$\pi$ & 0.5 & 0.01 & 0.0009 to 0.001 & 1.96--2.02 & 1.987 & 0.6 & 1.994 & 0.3\\
$\pi$ & 0.5 & 0.03 & 0.003 to 0.003 & 1.96--2.00 & 1.980 & 1.0 & 1.978 & 1.1\\
$\pi$ & 0.5 & 0.10 & 0.008 to 0.011 & 1.95--2.00 & 1.972 & 1.4 & 1.959 & 2.0\\
\hline
$\pi$ & 1 & 0.01 & 0.002 to 0.003 & 1.88--1.99 & 1.924 & 3.8 & 1.913 & 4.3\\
$\pi$ & 1 & 0.03 & 0.007 to 0.009 & 1.87--1.99 & 1.930 & 3.5 & 1.894 & 5.3\\
$\pi$ & 1 & 0.10 & 0.022 to 0.027 & 1.84--2.00 & 1.941 & 3.0 & 1.897 & 5.1\\
\bottomrule
\end{tabular}
\end{adjustbox}
\end{table}

\begin{table}[!htbp]
\caption{$p=2$, $\ph=0.20$, $V_B$: cases with $|n_L-p|/p\le5\%$ and $|n_{AV}-p|/p\le5\%$. Values examined: $r=0.5$, $1$, $2$ at $d=(0.5,\,0.85,\,1)\pi$ with $s_0=0.01t$, $0.03t$, $0.1t$. As in Table~\ref{tab:repT1}.}
\label{tab:repT2B}
\centering\footnotesize
\begin{adjustbox}{max width=\linewidth}
\begin{tabular}{ccccccccc}
\toprule
$d$ & $r$ & $s_0/t$ & $B/A$ & $n_{\min}$--$n_{\max}$ & $n_L$ & $\frac{|n_L-p|}{p}$ (\%) & $n_{AV}$ & $\frac{|n_{AV}-p|}{p}$ (\%)\\
\midrule
$\pi/2$ & 0.5 & 0.10 & 0.002 to 0.004 & 2.00--2.14 & 2.048 & 2.4 & 2.088 & 4.4\\
\hline
$\pi/2$ & 1 & 0.03 & 0.002 to 0.003 & 1.93--2.20 & 2.025 & 1.3 & 2.095 & 4.7\\
$\pi/2$ & 1 & 0.10 & 0.006 to 0.009 & 1.98--2.09 & 2.014 & 0.7 & 2.042 & 2.1\\
\hline
$\pi/2$ & 2 & 0.03 & 0.008 to 0.011 & 1.83--2.22 & 1.958 & 2.1 & 2.007 & 0.3\\
$\pi/2$ & 2 & 0.10 & 0.022 to 0.032 & 1.96--2.02 & 1.980 & 1.0 & 1.981 & 1.0\\
\hline\hline
$0.85\pi$ & 0.5 & 0.01 & 0.0004 to 0.0006 & 2.01--2.09 & 2.036 & 1.8 & 2.059 & 3.0\\
$0.85\pi$ & 0.5 & 0.03 & 0.001 to 0.002 & 2.00--2.07 & 2.024 & 1.2 & 2.045 & 2.3\\
$0.85\pi$ & 0.5 & 0.10 & 0.004 to 0.006 & 1.99--2.05 & 2.009 & 0.5 & 2.023 & 1.2\\
\hline
$0.85\pi$ & 1 & 0.01 & 0.0008 to 0.0010 & 1.96--2.01 & 1.981 & 1.0 & 1.985 & 0.7\\
$0.85\pi$ & 1 & 0.03 & 0.002 to 0.003 & 1.95--2.00 & 1.973 & 1.3 & 1.969 & 1.6\\
$0.85\pi$ & 1 & 0.10 & 0.007 to 0.010 & 1.94--2.00 & 1.966 & 1.7 & 1.951 & 2.5\\
\hline
$0.85\pi$ & 2 & 0.01 & 0.002 to 0.002 & 1.88--1.99 & 1.920 & 4.0 & 1.901 & 4.9\\
\hline\hline
$\pi$ & 0.5 & 0.01 & 0.0005 to 0.0007 & 2.01--2.09 & 2.036 & 1.8 & 2.058 & 2.9\\
$\pi$ & 0.5 & 0.03 & 0.002 to 0.002 & 2.00--2.07 & 2.024 & 1.2 & 2.045 & 2.3\\
$\pi$ & 0.5 & 0.10 & 0.005 to 0.007 & 2.00--2.05 & 2.010 & 0.5 & 2.023 & 1.2\\
\hline
$\pi$ & 1 & 0.01 & 0.001 to 0.001 & 1.96--2.01 & 1.982 & 0.9 & 1.988 & 0.6\\
$\pi$ & 1 & 0.03 & 0.004 to 0.004 & 1.95--2.00 & 1.976 & 1.2 & 1.971 & 1.4\\
$\pi$ & 1 & 0.10 & 0.010 to 0.014 & 1.94--2.00 & 1.970 & 1.5 & 1.954 & 2.3\\
\bottomrule
\end{tabular}
\end{adjustbox}
\end{table}

\begin{table}[!htbp]
\caption{$p=2$, $\ph=0.10$, $V_A$: cases with $|n_L-p|/p\le5\%$ and $|n_{AV}-p|/p\le6\%$. Values examined: $r=0.5$, $1$, $2$ at $d=(0.5,\,0.85,\,1)\pi$ (except $r=0.5$ at $d=\pi/2$) with $s_0=0.01t$, $0.03t$, $0.1t$. As in Table~\ref{tab:repT1}.}
\label{tab:repT3}
\centering\footnotesize
\begin{adjustbox}{max width=\linewidth}
\begin{tabular}{ccccccccc}
\toprule
$d$ & $r$ & $s_0/t$ & $B/A$ & $n_{\min}$--$n_{\max}$ & $n_L$ & $\frac{|n_L-p|}{p}$ (\%) & $n_{AV}$ & $\frac{|n_{AV}-p|}{p}$ (\%)\\
\midrule
$\pi/2$ & 1 & 0.01 & 0.0005 to 0.0005 & 2.00--2.07 & 2.031 & 1.5 & 2.050 & 2.5\\
$\pi/2$ & 1 & 0.03 & 0.001 to 0.002 & 2.00--2.05 & 2.013 & 0.6 & 2.025 & 1.3\\
$\pi/2$ & 1 & 0.10 & 0.005 to 0.005 & 1.98--2.04 & 1.997 & 0.2 & 2.005 & 0.3\\
\hline
$\pi/2$ & 2 & 0.01 & 0.001 to 0.001 & 1.89--2.12 & 1.968 & 1.6 & 2.011 & 0.5\\
$\pi/2$ & 2 & 0.03 & 0.003 to 0.004 & 1.91--2.02 & 1.960 & 2.0 & 1.956 & 2.2\\
$\pi/2$ & 2 & 0.10 & 0.010 to 0.012 & 1.92--2.00 & 1.961 & 1.9 & 1.944 & 2.8\\
\hline\hline
$0.85\pi$ & 0.5 & 0.01 & 0.0004 to 0.0005 & 1.96--2.01 & 1.993 & 0.4 & 1.983 & 0.8\\
$0.85\pi$ & 0.5 & 0.03 & 0.001 to 0.001 & 1.95--2.00 & 1.980 & 1.0 & 1.967 & 1.7\\
$0.85\pi$ & 0.5 & 0.10 & 0.004 to 0.005 & 1.94--2.00 & 1.968 & 1.6 & 1.953 & 2.3\\
\hline
$0.85\pi$ & 1 & 0.01 & 0.0009 to 0.001 & 1.92--2.01 & 1.964 & 1.8 & 1.963 & 1.9\\
$0.85\pi$ & 1 & 0.03 & 0.003 to 0.003 & 1.92--2.00 & 1.956 & 2.2 & 1.935 & 3.2\\
$0.85\pi$ & 1 & 0.10 & 0.009 to 0.011 & 1.89--2.00 & 1.953 & 2.4 & 1.923 & 3.8\\
\hline
$0.85\pi$ & 2 & 0.01 & 0.002 to 0.002 & 1.84--2.02 & 1.935 & 3.2 & 1.932 & 3.4\\
$0.85\pi$ & 2 & 0.03 & 0.005 to 0.007 & 1.88--2.00 & 1.939 & 3.1 & 1.905 & 4.7\\
$0.85\pi$ & 2 & 0.10 & 0.018 to 0.022 & 1.86--2.00 & 1.948 & 2.6 & 1.911 & 4.4\\
\hline\hline
$\pi$ & 0.5 & 0.01 & 0.0004 to 0.0005 & 1.95--2.01 & 1.985 & 0.7 & 1.975 & 1.2\\
$\pi$ & 0.5 & 0.03 & 0.001 to 0.001 & 1.94--2.00 & 1.972 & 1.4 & 1.958 & 2.1\\
$\pi$ & 0.5 & 0.10 & 0.004 to 0.005 & 1.93--2.00 & 1.962 & 1.9 & 1.944 & 2.8\\
\hline
$\pi$ & 1 & 0.01 & 0.0009 to 0.001 & 1.86--2.04 & 1.946 & 2.7 & 1.968 & 1.6\\
$\pi$ & 1 & 0.03 & 0.003 to 0.004 & 1.90--1.99 & 1.941 & 3.0 & 1.924 & 3.8\\
$\pi$ & 1 & 0.10 & 0.009 to 0.012 & 1.88--2.00 & 1.944 & 2.8 & 1.910 & 4.5\\
\hline
$\pi$ & 2 & 0.10 & 0.030 to 0.040 & 1.83--2.00 & 1.935 & 3.2 & 1.889 & 5.5\\
\bottomrule
\end{tabular}
\end{adjustbox}
\end{table}

\begin{table}[!htbp]
\caption{$p=2$, $\ph=0.10$, $V_B$: cases with $|n_L-p|/p\le5\%$ and $|n_{AV}-p|/p\le5\%$. Values examined: $r=0.5$, $1$, $2$ at $d=(0.5,\,0.85,\,1)\pi$ with $s_0=0.01t$, $0.03t$, $0.1t$. As in Table~\ref{tab:repT1}.}
\label{tab:repT3B}
\centering\footnotesize
\begin{adjustbox}{max width=\linewidth}
\begin{tabular}{ccccccccc}
\toprule
$d$ & $r$ & $s_0/t$ & $B/A$ & $n_{\min}$--$n_{\max}$ & $n_L$ & $\frac{|n_L-p|}{p}$ (\%) & $n_{AV}$ & $\frac{|n_{AV}-p|}{p}$ (\%)\\
\midrule
$\pi/2$ & 0.5 & 0.01 & 0.0002 to 0.0003 & 2.02--2.13 & 2.068 & 3.4 & 2.087 & 4.4\\
$\pi/2$ & 0.5 & 0.03 & 0.0007 to 0.0007 & 2.01--2.13 & 2.046 & 2.3 & 2.071 & 3.5\\
$\pi/2$ & 0.5 & 0.10 & 0.002 to 0.002 & 2.00--2.13 & 2.025 & 1.3 & 2.053 & 2.7\\
\hline
$\pi/2$ & 1 & 0.01 & 0.0005 to 0.0006 & 1.96--2.06 & 2.013 & 0.7 & 2.039 & 2.0\\
$\pi/2$ & 1 & 0.03 & 0.001 to 0.002 & 1.98--2.04 & 1.996 & 0.2 & 2.008 & 0.4\\
$\pi/2$ & 1 & 0.10 & 0.005 to 0.006 & 1.96--2.02 & 1.984 & 0.8 & 1.986 & 0.7\\
\hline
$\pi/2$ & 2 & 0.01 & 0.001 to 0.002 & 1.83--2.15 & 1.947 & 2.7 & 1.981 & 0.9\\
$\pi/2$ & 2 & 0.03 & 0.004 to 0.006 & 1.88--2.00 & 1.949 & 2.6 & 1.932 & 3.4\\
$\pi/2$ & 2 & 0.10 & 0.015 to 0.018 & 1.91--2.00 & 1.958 & 2.1 & 1.933 & 3.4\\
\hline\hline
$0.85\pi$ & 0.5 & 0.01 & 0.0003 to 0.0003 & 2.01--2.06 & 2.030 & 1.5 & 2.035 & 1.7\\
$0.85\pi$ & 0.5 & 0.03 & 0.0007 to 0.0008 & 2.00--2.05 & 2.014 & 0.7 & 2.021 & 1.0\\
$0.85\pi$ & 0.5 & 0.10 & 0.002 to 0.003 & 1.98--2.05 & 1.997 & 0.2 & 2.007 & 0.3\\
\hline
$0.85\pi$ & 1 & 0.01 & 0.0004 to 0.0005 & 1.94--2.01 & 1.979 & 1.0 & 1.973 & 1.4\\
$0.85\pi$ & 1 & 0.03 & 0.001 to 0.001 & 1.94--2.00 & 1.966 & 1.7 & 1.952 & 2.4\\
$0.85\pi$ & 1 & 0.10 & 0.004 to 0.005 & 1.92--2.00 & 1.957 & 2.2 & 1.937 & 3.2\\
\hline
$0.85\pi$ & 2 & 0.01 & 0.0008 to 0.001 & 1.85--2.04 & 1.943 & 2.9 & 1.959 & 2.1\\
$0.85\pi$ & 2 & 0.03 & 0.002 to 0.003 & 1.89--1.99 & 1.936 & 3.2 & 1.913 & 4.4\\
$0.85\pi$ & 2 & 0.10 & 0.008 to 0.011 & 1.87--2.00 & 1.938 & 3.1 & 1.900 & 5.0\\
\hline\hline
$\pi$ & 0.5 & 0.01 & 0.0003 to 0.0003 & 2.01--2.07 & 2.035 & 1.7 & 2.043 & 2.1\\
$\pi$ & 0.5 & 0.03 & 0.0008 to 0.0008 & 2.00--2.06 & 2.018 & 0.9 & 2.027 & 1.4\\
$\pi$ & 0.5 & 0.10 & 0.003 to 0.003 & 1.99--2.06 & 2.001 & 0.0 & 2.012 & 0.6\\
\hline
$\pi$ & 1 & 0.01 & 0.0005 to 0.0006 & 1.95--2.03 & 1.985 & 0.8 & 1.990 & 0.5\\
$\pi$ & 1 & 0.03 & 0.001 to 0.002 & 1.96--2.00 & 1.973 & 1.4 & 1.965 & 1.8\\
$\pi$ & 1 & 0.10 & 0.005 to 0.006 & 1.93--2.00 & 1.964 & 1.8 & 1.947 & 2.6\\
\hline
$\pi$ & 2 & 0.01 & 0.001 to 0.002 & 1.80--2.08 & 1.927 & 3.7 & 1.963 & 1.8\\
$\pi$ & 2 & 0.03 & 0.004 to 0.006 & 1.87--1.99 & 1.932 & 3.4 & 1.912 & 4.4\\
$\pi$ & 2 & 0.10 & 0.015 to 0.019 & 1.87--2.00 & 1.945 & 2.8 & 1.910 & 4.5\\
\bottomrule
\end{tabular}
\end{adjustbox}
\end{table}

\section{Results for $\ph=0.30$, $p=1$, $d=(0.5,\,0.85,\,1)\pi$}\label{sec:dres3}
We consider $\ph=0.30$, $p=1$, $\omega_0=0.2t$, for $V_A$ and $V_B$, at $T=0.04t$ and $0.08t$, both above $\Tst=0.016t$ (Table~\ref{tab:band}). The rate is $S_{\vk}=s_0+b_{\vk}T$, $b_{\vk}$ from (\ref{eq:bk}) for each $V$, $d$ and $r$, and the coupling $g$ is that of (\ref{eq:gpeak}) for $V_A$ and of (\ref{eq:gB}) for $V_B$, with $\Pi_1(\vQ_1)$ at $\mu(T_b)$, $T_b=0.1t$, at both temperatures; $\mu(T)$ at each $T$ (Appendix~\ref{sec:mu}). The vertex corrections are computed with the three local forms and with the full solution of (\ref{eq:vertex}), for all $d$, $r$ and $s_0$. All energy integrals are done numerically, on the energy and momentum grids of Section~\ref{sec:numeval}. The same calculation for $\ph=0.20$, $p=2$ is given in Appendix~\ref{sec:dres}.

\begin{table}[!htbp]
\centering\small
\caption{Coupling quantities at $\ph=0.30$: $\Pi_1(\vQ_1)$ in units of $1/t^2$ at $T_b=0.1t$, and the static peak height $\gpk$, both fixed at $T_b$, for $c^2=1$ and $c^2=10^{-2}$: for $V_A$, $\gpk=g\sum_ja_j(\vQ_1)^{-1}$ with $a_1(\vQ_1)=c^2$ (at $d=\pi$, $\gpk=\geff/c^2$); for $V_B$, $\gpk=g/c^2=1/[\omega_0\Pi_1(\vQ_1)c^2]$ (\ref{eq:gB}), the same for every $r$. $\Pi_1$ does not depend on $c$.}
\label{tab:d3coup}
\begin{adjustbox}{max width=\linewidth}
\begin{tabular}{cc|cccccc|cccccc}
\toprule
 & & \multicolumn{6}{c|}{$\gpk$, $c^2=1$} & \multicolumn{6}{c}{$\gpk$, $c^2=10^{-2}$}\\
 & & \multicolumn{3}{c}{$V_A$} & \multicolumn{3}{c|}{$V_B$} & \multicolumn{3}{c}{$V_A$} & \multicolumn{3}{c}{$V_B$}\\
$d/\pi$ & $\Pi_1$ & $r=0.5$ & $1$ & $2$ & $r=0.5$ & $1$ & $2$ & $r=0.5$ & $1$ & $2$ & $r=0.5$ & $1$ & $2$\\
\midrule
0.5 & 0.479 & -- & 8.64 & 9.85 & 10.45 & 10.45 & 10.45 & -- & 1042 & 1044 & 1045 & 1045 & 1045\\
0.85 & 1.426 & 2.97 & 2.45 & 2.49 & 3.51 & 3.51 & 3.51 & 318 & 341 & 348 & 351 & 351 & 351\\
1 & 1.981 & 2.52 & 2.52 & 2.52 & 2.52 & 2.52 & 2.52 & 252 & 252 & 252 & 252 & 252 & 252\\
\bottomrule
\end{tabular}
\end{adjustbox}
\end{table}

{\it Vertex corrections}. The vertex correction to the resistivity, $100\times(\rho/\rho_{\rm bub}-1)$, from the full solution, lies at $T=0.04t$ between $-2.4\%$ and $+2.4\%$ ($V_A$) and between $-5.9\%$ and $+3.0\%$ ($V_B$) for $d\ge0.85\pi$, and at $T=0.08t$ between $-0.9\%$ and $+6.7\%$ and between $-6.1\%$ and $+7.7\%$. It is negative where the AL terms outweigh the exchange term: at $r=0.5$ for $V_A$ with $s_0\le0.03t$ at $T=0.04t$ and $s_0=0.01t$ at $T=0.08t$, and for $V_B$ with every $s_0$ at both $T$; at $r=1$ for $V_B$ with $s_0=0.01t$ at both $T$ (at $T=0.08t$ only at $d=\pi$), and with $s_0=0.03t$ at $d=\pi$, $T=0.04t$, where it is $-0.01\%$. In all other cases at $d\ge0.85\pi$ it is positive. At $d=\pi/2$ it is negative in every case, down to $-12\%$ ($V_A$) and $-11\%$ ($V_B$) at $T=0.04t$ and $-24\%$ and $-26\%$ at $T=0.08t$, largest for $s_0=0.01t$ and $r\ge1$. Solution 3 is the closest to the full solution in every case at $d\ge0.85\pi$, within $0.005$ ($V_A$) and $0.007$ ($V_B$) in $\rho/\rho_{\rm bub}$ at $T=0.04t$ and $0.015$ at $T=0.08t$; Solution 1 is off by up to $0.015$ at $T=0.04t$ and $0.026$ at $T=0.08t$. At $d=\pi/2$ the local forms give the right sign but only part of the magnitude: Solution 1, the closest to the full solution there in all 9 cases without a pole of $Y_1$, gives in these cases $82$--$100\%$ of the full vertex correction at $T=0.04t$ and $64$--$94\%$ at $T=0.08t$, and Solution 3, over all 15 cases, $54$--$86\%$ and $10$--$71\%$.

On the coupling. $\Pi_1(\vQ_1)$ is 1.3--3.0 times larger than at $\ph=0.20$,
since the hot spots lie closer to the saddle points, where the velocities
are small; $\gpk$ is correspondingly smaller (Table~\ref{tab:d3coup}).

\section{Comparison with the works of Maebashi--Varma and Kontani--Kanki--Ueda}\label{sec:comp}

These works use the Kubo formula, Baym--Kadanoff conserving schemes \cite{bk}
and Eliashberg's continuation \cite{eli}. They consider exchange and AL vertices,
like we do, in order to calculate the conductivity; KKU, however, only estimate the effect of the latter. However, important
differences exist between our approach and theirs. Notably, neither of these works provides the algebraic analysis, which shows that the resistivity exponent $n\sim p$, and which is supported by our numerical analysis.

\subsection{Comparison with Maebashi and Varma (MV) \cite{mv}}

MV do not compute the fluctuation propagator $D$ diagrammatically.
They take it from quantum Monte Carlo calculations [their refs.~31, 32]
and from a renormalization-group extension of Kosterlitz's treatment of the
classical XY model, for the quantum XY model on a lattice coupled to
fermions (their Sec.~II\,A and Appendix~A, Eqs.~A1--A8). The fermion
polarization $\Pi$ is then inferred from $D$ and the bare $D_0$ (their
Eqs.~9--11). Here $V$ is stated
at the outset, its coupling is fixed by the damping identity, and nothing
is imported from another model.

Further, MV evaluate the Kubo formula with the memory-matrix method
(their Sec.~II and Appendix~C) and reduce it to a Boltzmann-type form
(their Sec.~V, Eq.~66, and Appendix~F). Their results hold for a
circular Fermi surface; for a general Fermi surface they state the leading
temperature dependence but find the numerical coefficient too messy to
calculate (their abstract).
Here the conductivity is given by (\ref{eq:sigX}) on the
lattice Fermi surface, with the vertex of the full solution of (\ref{eq:vertex}) computed numerically; the local forms give it as a closed expression, from which the
temperature exponent follows, (\ref{eq:nh}) and (\ref{eq:ntot}).

MV's fluctuation is quantum critical, with a spatial correlation length
exponentially smaller than the temporal one; in the transport kernel it is effectively
momentum-independent (MV Eq.~54). Here $V$ is non-critical for $c>0$ ($a_i\ge c^2$),
peaked at $\vQ_i$ with width $c/r$ ($V_A$) or $\sqrt2\,c/(ra_0)$ ($V_B$), and $T<c^2\omega_0$ for $c^2=1$.

In MV the exchange vertex vanishes, because it is a vector while their
irreducible vertex is a scalar, momentum-independent function
(their Sec.~IV, text after Eq.~54). Here $V$ depends on $\vk'-\vk$,
the exchange term is
finite, and it is the larger vertex correction for $d\ge0.85\pi$ in most cases: at $T_0$ in all but 3 of the 36 cases at $\ph=0.20$ ($V_B$, $r=0.5$; Appendix~\ref{sec:dres}), and in all but 13 of the 36 at $\ph=0.30$, all with $r\le1$ (Section~\ref{sec:altrend}).

The self-energy of MV gives $\rho_{\rm SE}\propto T$ (their Eq.~61), and the
AL vertex multiplies it by a $T$-independent umklapp factor
$\rho/\rho_{\rm SE}$ (their Eqs.~57--60, Figs.~5 and 7), about 0.78 near
20\% hole doping; without umklapp the resistivity would vanish. Here, in the full solution, the AL terms reduce the exchange correction for $d\ge0.85\pi$, at $T=0.04t$ and $0.08t$, by 12--114\% at $\ph=0.20$, $p=2$, and by 23--255\% at $\ph=0.30$, $p=1$; they reverse its sign in 3 of the 72 cases at $\ph=0.20$, all with $r=0.5$, and in 22 of the 72 at $\ph=0.30$, all with $r\le1$ (Section~\ref{sec:altrend} and Appendix~\ref{sec:dres}).

MV treat a clean system, and note that impurity scattering removes the
anomaly of cold regions of the Fermi surface. Here the background rate
$s_0$ is part of the model, and limits the contribution of weakly
scattered states.

\subsection{Comparison with Kontani, Kanki and Ueda (KKU) \cite{kku}}

KKU's conductivity follows from the numerical FLEX solution and its
numerically solved Bethe--Salpeter equation; it is not given as a
closed expression. Here the energy integrals of the exchange kernel, of the pair weight of the AL loop and of the bubble are done in closed form
before the momentum sums, the final formulae of the local forms are explicit, and the
dependence on $S/T$, on $\mu(T)$ and on the exponent $p$ can be read off
(Sections~\ref{sec:muformula} and \ref{sec:np}).

KKU solve their Bethe--Salpeter equation with the exchange term only (their Eq.~(52)). They argue that the AL terms are small for strong fluctuations at $\vQ=(\pi,\pi)$, and they estimate them in their Appendix~B with the energies of the electron lines set to zero; the correction to $\rho$ is small. Here the AL terms are kept in every calculation, with the loop at finite energy. For the interactions considered here they are not small: they cancel a part of the exchange term at $d\ge0.85\pi$, and dominate the vertex correction at $d=\pi/2$ (Section~\ref{sec:altrend}).

KKU attribute $\rho\propto T$ to the damping rate averaged over the Fermi surface, which is linear in $T$ (their Eq.~(35)); they find the same $T$ dependence at the cold spots, which mainly determine $\rho$ (their Sec.~VI\,A). In fact, we attribute this linearity to the proximity of the van Hove energy to $\mu$ \cite{kas97,kas00,kas05}, cf.\ (\ref{eq:Tstar}).
Here $r$, $c$ and $\omega_0$ are $T$-independent, and the $T$-dependence
of $\rho$ follows from $S_{\vk}(T)$ as derived in Section~\ref{sec:np}.

KKU neglect impurity scattering (Sec.~VI\,B).
Here it is the background rate $s_0$.

\section{Overview}\label{sec:overview}

In the Fermi liquid regime, we calculated the conductivity of cuprate-like
metals in 2D with vertex corrections for finite temperature $T$, including the
Aslamazov--Larkin terms and weak disorder; the $T$ dependence of the chemical
potential $\mu(T)$ is explicitly taken into account. The electron-electron
interaction is energy-dependent and peaked at the four points
$\vQ=(\pm d,\pm d)$, $d=\pi/2$--$\pi$, with a width proportional to $c/r$. We
considered two forms of it, $V_A$, a sum of four Lorentzian peaks, and $V_B$,
a single periodic term. All
numerical results are for $c^2=1$. The quasi-particle scattering rate goes
like $T^p$, an input of the model, with $p=1$ at $\ph=0.30$ and $p=2$ at
$\ph=0.10$ and $0.20$, and $p=1.5$ at $\ph=0.20$ and $0.30$; its angular
profile and the coupling are fixed at $T_b$ by the rate that $V$ generates
and by the damping identity, with $T_b=0.1t$ in all cases. All numerical results are for $\Re\Sigma=0$, while the
derivation holds for $\Re\Sigma\neq0$. We presented a formal solution for
the current vertex equation, and three different approximate algebraic
solutions of it, 1, 2 and 3 (hybrid). The resistivity varies
like $T^n$, $\rho(T)=\rho_0+\rho_1T^n$, with
$n=p+\delta n$, both via algebraic analysis and through numerical calculations.
We elaborated on $\delta n$, and in Tables~\ref{tab:repT1}, \ref{tab:repT1B}
and \ref{tab:repT2}--\ref{tab:repT3B} we presented several concrete cases
with $|\delta n|/p\le0.05$ for the
average $n_L$ of the local exponent $n(T)=d\ln[\rho(T)-\rho(0)]/d\ln T$ over
$\ln T$, and $|\delta n|/p\le0.06$ ($p=1$), $\le0.06$ ($p=2$, $V_A$)
and $\le0.05$ ($p=2$, $V_B$) for its average $n_{AV}$ over $T$, for
$T_1=0.006t\le T\le T_2=0.14t$; the other cases at $\ph=0.30$ are given in
Appendix~\ref{sec:res3}.

The full solution of the vertex equation is the reference: it is the exact
solution of (\ref{eq:vertex}), in which the small term $W_{\rm th}$ of (\ref{eq:WRRsplit}) is neglected (Section~\ref{sec:Q}), and all values of $\rho(T)$, of $n$ and of the vertex
corrections that we quote as results are from it, $\Delta_{\rm AL}$ of eq.~(\ref{eq:DAL}) included.
The full solution converged in every case computed. Solutions 1, 2 and 3
give the conductivity as explicit formulae, which allow the algebraic
analysis of $n$, Solution 1 through its Boltzmann transport rate; their
accuracy, vs.\ the full solution, is as follows, for both interactions. We recall that $T_0=0.04t$.
\begin{enumerate}
\item At $d=\pi$ and $0.85\pi$, at $\ph=0.20$ and $0.30$, {\it Solution 3 is
  the best local form in $\sigma$}, i.e.\ in the vertex corrections (at $T_0$
  in all 36 cases at $\ph=0.30$ and in 32 of the 35 without a pole of
  $Y_1$ at $\ph=0.20$), in the magnitude of $\Gamma$, and
  in the exponent $n$ at $T_0$ in most cases (28 of 36 at $\ph=0.30$, 20 of 36
  at $\ph=0.20$). Its deviation from the full solution in $\sigma$ at $T_0$ is
  at most $0.7\%$ at $\ph=0.30$ and $1.9\%$ at $\ph=0.20$. At $\ph=0.10$ the
  deviations are larger, up to $5.8\%$ for Solution 1 and $7.3\%$ for
  Solution 3, and Solution 1 is the closest in 19 of the 35 cases without a
  pole of $Y_1$, Solution 3 in the other 16.
\item At $d=\pi/2$, $\ph=0.30$, {\it Solution 1 is the closest to the full
  solution in $\sigma$} where $Y_1$ has no pole, i.e.\ $R<1$ on the whole
  $(\vk,\eps)$ grid: at $T_0$ in all 9 such cases, to within $0.8\%$; at
  $\ph=0.20$ and $0.10$ it is the closest in 3 and 1 of the 5 such cases,
  Solution 3 in the others. $R$
  exceeds 1 in part of the temperature range for $s_0\le0.03t$, $r\ge1$, in all
  cases but one ($V_A$, $\ph=0.30$, $r=1$, $s_0=0.03t$), and for $V_B$ at $\ph=0.10$, $0.20$
  also at $r=0.5$; $\sigma_1$ is then not used. Solutions 2 and 3 deviate
  from the full solution at $d=\pi/2$ by up to $6.4\%$ in $\sigma$ at $T_0$ and
  $33\%$ at $T_b=0.1t$ ($\ph=0.30$), and give only part of the vertex
  correction. The resistivity at $d=\pi/2$ must be taken from the full
  solution.
\item Over the whole range $T_1\le T\le T_2$, in the cases with $|n_L-p|/p\le5\%$ (Section~\ref{sec:npic}), the local forms give $n_L$ to within $0.048p$ of the full solution for $p=2$, Solution 1 to within $0.011p$ where $Y_1$ has no pole at $T_1$ and $T_2$; for $p=1$ ($\ph=0.30$) all three overestimate $n_L$, by up to $0.026$ (Solution 1), $0.045$ (Solution 2) and $0.049$ (Solution 3). $\rho(T)$ of Solution 1 at $d=0.85\pi$, $r=1$ is shown in Figures~\ref{fig:S1w1}--\ref{fig:S1w3B}, vs.\ Figures~\ref{fig:wide1}--\ref{fig:wide3B} for the full solution.
\item At $T_0$ Solution 2 is never the best in $\sigma$: it is the closest to the full solution in none of the 153 cases at the three dopings. At $T_b$ it is the closest only in 8 cases at $d=\pi/2$, $r=2$, $s_0\le0.03t$, where $Y_1$ has a pole.
\item The dependence on $r$ is not uniform. At $d=\pi$, at $\ph=0.30$, Solution 3 gives $n/p$ at $T_0$ to within $0.002$--$0.007$ on average at every $r$, and $\sigma$ to within $0.03\%$, $0.05\%$, $0.20\%$ on average for $r=2$, $1$, $0.5$, while the mean deviation of Solution 1 grows as $r$ decreases ($0.15\%$, $0.41\%$, $0.63\%$). At $d=\pi/2$ the deviations in $n/p$ grow with $r$. At $d=\pi$ the better locality at small $r$ is outweighed by the growth of the AL terms; at $d=\pi/2$ it is not.
\item The coupling is fixed at $T_b$, where the on-shell rate that $V$
  generates on the Fermi surface equals the imposed rate $b_{\vk}T_b^p$. The
  rate that $V$ generates through the kernel differs from the imposed rate
  (Section~\ref{sec:rateoff}). The ratio of the two rates, $\kappa_S$ of
  (\ref{eq:kappaS}), measures the difference. At $T_b$ it is $0.76$--$0.99$ for $p=2$ and $0.65$--$0.96$ for $p=1$. At $\ph=0.10$ and $0.20$, where
  $p=2$, $\kappa_S$ decreases from $1.10$--$1.37$ at $T_1$ to $0.56$--$0.91$
  at $T_2$. At $\ph=0.30$, where $p=1$, it increases from $0.07$--$0.09$ at
  $T_1$, where $V$ generates less than one tenth of the imposed rate, to
  $0.72$--$1.14$ at $T_2$. For $p=1$ the vertex corrections are therefore very
  small at low $T$ and grow with $T$. As a result, at high $T$ the exponent
  $n$ rises above $p$ at $d\ge0.85\pi$, and lies below $p$ at $d=\pi/2$,
  $r=2$, where the AL terms dominate. For $s_0=0.1t$ the band part of $\rho$
  adds to the rise at $d\ge0.85\pi$ (Section~\ref{sec:bandpart}). Both criteria are met in
  39 of the 51 cases for $p=1$, and in 84 of the 102 cases for $p=2$.
\item With $p=1.5$ imposed at $\ph=0.20$ and $0.30$ ($d=0.85\pi$, $r=1$ and $2$, $T_b=0.1t$; Section~\ref{sec:wide}), $n\simeq p$ holds in all 24 cases, with $|n_L-p|/p\le3.5\%$ and $|n_{AV}-p|/p\le4.4\%$, and without the rise of the exponent at high $T$ found for $p=1$, since $\kappa_S$ varies less with $T$ and stays below 1.
\item For $p=1$, $n\simeq p$ is most robust for broad peaks (small $r$), where $|n_L-1|\le0.026$ ($V_A$) and $\le0.006$ ($V_B$) at $r=0.5$ for every $d$ and $s_0$ examined. For narrow peaks at $d\ge0.85\pi$ it relies on the cancellation of the exchange contribution to $n$ against those of the AL terms and of the bubble, which disorder weakens; at $d=\pi/2$ disorder brings $n_L$ closer to $p$. The contributions of the exchange and AL terms to $n$ have opposite signs for $p=1$ and $p=2$; those for $p=1.5$ have the signs of $p=1$ (cf.\ Section~\ref{sec:npic}, eq.~(\ref{eq:contrib}) and the 4 items following it, and Table~\ref{tab:contrib}).
\end{enumerate}
{\it The AL terms lower $\rho$ in every case} and partly cancel the exchange term at $d\ge0.85\pi$; at $\ph=0.30$ the largest $|\Delta_{\rm AL}|$ of (\ref{eq:DAL}) grows with $T$, up to $0.24$ at $T_2$, and with decreasing $s_0$, and at $d\ge0.85\pi$, $T\le T_0$, with decreasing $r$; at $\ph=0.20$ and $0.30$ they dominate the vertex correction at $d=\pi/2$ (Section~\ref{sec:altrend}, Appendix~\ref{sec:dres}). Their weight in the kernel is reduced to first order in $V$ by the relation of CBE \cite{cbe}, with the fermion loop at finite energy; no low-energy form of the loop is used (Section~\ref{sec:al}).

\section*{AI Use Disclosure}
During the preparation of this work, the author used the Claude Opus AI system (versions 5.5 and 5.6) to assist with writing computational code, performing symbolic algebraic derivations, and drafting sections of the manuscript text. All tasks were executed under the direct supervision and iterative guidance of the author. Following the use of this tool, the author independently verified all algebraic derivations, validated all numerical results, and reviewed and edited the text. The author takes full responsibility for the accuracy, integrity, and content of the published article.

\appendix
\renewcommand{\thesection}{\arabic{section}}
\renewcommand{\theequation}{A\arabic{section}.\arabic{equation}}
\renewcommand{\theHsection}{appendix.\arabic{section}}
\renewcommand{\thesubsection}{A\arabic{section}.\arabic{subsection}}
\titleformat{\section}{\normalfont\Large\bfseries}{Appendix~\thesection:}{0.5em}{}

\section{$\mu(T)$ at fixed density}\label{sec:mu}
At fixed density $n_e=1-\ph$, (\ref{eq:density}) reads
\begin{equation}
2\sum_{\vk}n_F\big(\varepsilon_{\vk}-\mu(T)\big)=2\int_{-\infty}^{+\infty}d\varepsilon\,N(\varepsilon)\,n_F\big(\varepsilon-\mu(T)\big)=1-\ph,\qquad N(\varepsilon)=\sum_{\vk}\delta(\varepsilon-\varepsilon_{\vk}),
\label{eq:mufix}
\end{equation}
with $N$ per spin. For $T\ll\mu-\evh$ the Sommerfeld expansion \cite{am} gives
\begin{equation}
\delta\mu(T)\equiv\mu(T)-\mu(0)=-\frac{\pi^2T^2}{6}\,\frac{N'(\mu)}{N(\mu)}+O(T^4).
\label{eq:sommerfeld}
\end{equation}
$N'(\mu)<0$ at all three dopings (the van Hove peak lies below $\mu$), so $\mu$ rises with $T$. Near the van Hove filling the expansion fails, and (\ref{eq:mufix}) is solved exactly. In the vertex equation $\mu(T)$ is needed on the $256\times256$ grid of the kernel, and the $\vk$-sum in (\ref{eq:mufix}) is then done on the same grid, at every $T$ used. In the band part (\ref{eq:bandexact}), which depends on the small difference $\delta\mu(T)$, $\mu(T)$ and $\mu(0)$ are taken from a fine grid of $16384\times16384$ points. The two values of $\mu(T)$ differ by at most $6\times10^{-6}t$ at $\ph=0.30$. At $\ph=0.10$ and $0.20$ they differ by at most $6\times10^{-5}t$, at $T_1$, and by less than $2\times10^{-6}t$ for $T\ge0.02t$. This difference has no visible effect on the part of $\rho$ due to $V$: for $V_A$, $d=\pi$, $r=2$, $\ph=0.20$, $s_0=0.1t$, $T_1$ it changes $\Delta\rho_V$ by $7\times10^{-6}$ of itself. At very low $T$ no finite grid can resolve $\mu$, since the discrete levels near the Fermi surface are spaced by more than $T$. $\mu(0)$ is therefore the limit $T\to0$ of a fit $\mu(T)=\mu(0)+aT^2+bT^4$ to the values on the fine grid for $0.004t\le T\le0.008t$, below $\Tst$ at all three dopings.

\begin{table}[h]
\centering\small
\caption{$\delta\mu(T)=\mu(T)-\mu(0)$ in units of $t$ from (\ref{eq:mufix}) on the fine grid of $16384\times16384$ points, with $\mu(0)$ as described in the text, and the Sommerfeld value (\ref{eq:sommerfeld}) in brackets. The entries do not depend on $c$.}
\label{tab:mu}
\begin{tabular}{cccccc}
\toprule
$\ph$ & $N'/N$ ($1/t$) & $T=0.01$ & $0.02$ & $0.04$ & $0.08$\\
\midrule
0.10 & $-0.688$ & 0.00011 (0.00011) & 0.00045 (0.00045) & 0.00184 (0.00181) & 0.00785 (0.00724)\\
0.20 & $-1.171$ & 0.00019 (0.00019) & 0.00079 (0.00077) & 0.00334 (0.00308) & 0.01367 (0.01233)\\
0.30 & $-3.508$ & 0.00062 (0.00058) & 0.00259 (0.00231) & 0.00772 (0.00923) & 0.01580 (0.03693)\\
\bottomrule
\end{tabular}
\end{table}

Size. At $\ph=0.10$ and $0.20$, $\delta\mu\le0.014t$ for $T\le0.08t$, and the Sommerfeld
form is accurate to 10\% for $T\le0.08t$. At $\ph=0.30$ it is $11\%$ low at $T=0.02t$ and fails for $T\ge0.04t$, where it overestimates $\delta\mu$ by $20\%$ at $0.04t$ and by a factor $2.3$ at $0.08t$; there $T$ exceeds $\Tst=0.016t$ by a factor $2.5$ or more.

$\Tst$ becomes $T$-dependent: $\Tst(T)=[\mu(T)-\evh]/4$. At $\ph=0.30$ it
rises from $0.016t$ to $0.020t$ between $T=0$ and $0.08t$.

Where $\mu(T)$ enters: everywhere through $\xi_{\vk}=\varepsilon_{\vk}-\mu(T)$;
Section~\ref{sec:muformula} writes it out in the final formulae.

\section{Why the pole terms vanish}\label{sec:poles}
The statement $R_V=R_1=R_2=L=0$ rests on one lemma and on the analytic
properties of $G$, $V$ and $\Gamma$ in each strip between the cut lines.

Lemma. Let $h(z)$ be analytic in each open horizontal strip between the
lines $\Im z=\zeta_1<\zeta_2<\dots$, with boundary values on each line from
either side, and let $\oint_C h\,dz\to0$. Then $\frac{1}{2\pi i}\oint_Ch\,dz$
equals the sum of the residues of the isolated poles of $h$ inside the
strips plus the line integrals $\frac{1}{2\pi i}\int_{-\infty}^{+\infty}dx\,[h(x+i\zeta_j-i0)-h(x+i\zeta_j+i0)]$. If $h$ has no isolated singularity in any
open strip, only the line integrals remain. This is Cauchy's theorem applied
to each strip, closed by the arc of $C$.

The only isolated singularities of $F$ in the open strips are therefore to
be found among the zeros of the denominators of $G$, $V$ and the
singularities of $\Gamma$.
\begin{enumerate}
\item $G$ has no pole off the real axis. $G(\vk,z)=1/[z-\xi_{\vk}-\Sigma(\vk,z)]$, with $\Sigma(\vk,z)$ the continuation of $\Sigma^R$ to $\Im z>0$ and of $\Sigma^A$ to $\Im z<0$. Causality gives $\Im\Sigma(\vk,z)\le0$ for $\Im z>0$ and $\ge0$ for $\Im z<0$, whatever $\Re\Sigma$. For $\Im z>0$ the imaginary part of the denominator is $\Im z-\Im\Sigma\ge\Im z>0$; for $\Im z<0$ it is $\le\Im z<0$. The denominator never vanishes, and $|G|\le1/|\Im z|$; since $\Sigma$ is bounded, $G\to1/z$ for $|z|\to\infty$. In the quasi-particle form (\ref{eq:Gqp}), $G(\vk,z)=Z_{\vk}/(z-\xi^*_{\vk}+iS^*_{\vk}\,\mathrm{sgn}\Im z)$ and $|G|\le Z_{\vk}/(|\Im z|+S^*_{\vk})$. For $\Re\Sigma=0$ and an energy-independent rate, $G(\vk,z)=1/(z-\xi_{\vk}+iS_{\vk}\,\mathrm{sgn}\Im z)$ and $|G|\le1/(|\Im z|+S_{\vk})$.
\item $V$ has no pole off the real axis. For $\Im z>0$, $V(\vq,z)=\sum_ig/(a_i-iz/\omega_0)$ and $\Re(a_i-iz/\omega_0)=a_i+\Im z/\omega_0\ge a_i\ge c^2$; for $\Im z<0$, $V=\sum_ig/(a_i+iz/\omega_0)$ with $\Re(a_i+iz/\omega_0)=a_i-\Im z/\omega_0\ge a_i$. Hence $|V|\le\sum_ig/a_i$ in both half planes. The zero $z=-ia_i\omega_0$ of the upper-half-plane denominator lies in the lower half plane, where the other expression holds, and vice versa: these poles belong to the unphysical sheets. This requires $c>0$: at $c=0$ the pole $z=-ia_i\omega_0$ of $V(\vQ_i,z)$ reaches the real axis at $z=0$.
\item The continuation is the physical one. $G(\vk,i\eps_n)$ and
  $V(\vq,i\omega_m)$ are known only at the Matsubara points. A function
  analytic off the real axis, bounded by $C/|z|$ at large $|z|$ and equal
  to the given values at the Matsubara points, is unique (Baym and
  Mermin \cite{bm}). The expressions above have these properties; they are
  therefore the continuations, and no other continuation with poles off
  the axis is admissible.
\item $\Gamma$ has no singularity off its cut lines.
  $\Gamma(\vk';w,w+i\Omega_l)$ is defined by the vertex equation
  (\ref{eq:BS}), whose iteration gives the series
  $\sum_n\mathcal K_{\rm BS}^n\,\vv$, with $\mathcal K_{\rm BS}$ the kernel of
  (\ref{eq:BS}). Each term
  is a finite combination of momentum sums and Matsubara sums of products
  of $G$'s and $V$'s whose arguments are shifted by $w$ and $w+i\Omega_l$;
  by items 1 and 2 each term is analytic in $w$ in the open strips
  between $\Im w=0$ and $\Im w=-\Omega_l$ and outside them, and bounded
  there. The pole terms of $\Gamma$ are therefore absent in every order of
  the kernel, i.e.\ $L=0$, and the continued vertex equation holds order by
  order. The result does not require the series to converge. Multiply
  $\mathcal K_{\rm BS}$ by a number $\eta$, $0\le\eta\le1$, at fixed $G$, so
  that the kernel $\mathcal K$ of the continued equation (\ref{eq:vertexK})
  becomes $\eta\mathcal K$. For small $\eta$ the series converges, and its sum
  is the solution $(1-\eta\mathcal K)^{-1}\tv$ of the continued equation. This
  solution is analytic in $\eta$ as long as $\eta\lambda\neq1$ for every
  eigenvalue $\lambda$ of $\mathcal K$ in the symmetry sector of the current
  vertex. The eigenvalues calculated are real, and the
  largest positive one is $0.79$ (Section~\ref{sec:full}), so that
  $\eta\lambda<1$ for all $0\le\eta\le1$, and the result extends from small
  $\eta$ to $\eta=1$. A negative eigenvalue $\lambda\le-1$, which occurs in
  one case of Section~\ref{sec:full}, makes the series diverge at $\eta=1$,
  but it does not change this conclusion.
\item Poles of $n_B$ on a cut line. The pole $z=0$ of $n_B$ lies on the cut
  of $V$. Since $V^R(\vq,0)=V^A(\vq,0)$, $V$ is continuous across the line
  at $x=0$, and the half residues from above and below add up to the $m=0$
  term of $W$. In $I_V$ the integrand $\ImV(\vq,x)\,n_B(x)$ is finite
  at $x=0$, since $\ImV\propto x$. The poles $z=i\omega_m$, $m\neq0$, do not
  lie on the lines $\Im z=-\eps_n$ and $\Im z=-\eps_n-\Omega_l$, which
  are fermionic. The same holds for the AL contour of Section~\ref{sec:al},
  where $n_B$ has poles at $z=0$ and $z=i\Omega_l$ on the cut lines.
\end{enumerate}
Items 1--4 show that, in the open strips, $F$ has no pole terms
other than those of $n_B$; item 5 shows that the poles on the cut lines
add nothing. Hence $R_V=R_1=R_2=L=0$. 

\section{On the significance of $W_{RR/AA}$ terms}\label{sec:WRRapp}
We derive (\ref{eq:WRRsplit}) and justify the neglect of $W_{\rm th}$, (\ref{eq:WRR0}).
Everything here holds for general $\Re\Sigma$, with $G$ of (\ref{eq:G}).

{\it For the exchange term}, with (\ref{eq:ward}),
$(G^R)^2\Gamma_{RR}=\nabla_{\vk'}G^R(\vk',\eps')$. A summation by parts over
the zone moves the gradient onto $V^R(\vk'-\vk)$, and (\ref{eq:WRR}) becomes
exactly
\begin{equation}
\begin{gathered}W^{\rm ex}_{RR/AA}(\vk,\eps)=\nabla_{\vk}X(\vk,\eps),\\
X(\vk,\eps)=\frac{1}{2\pi}\sum_{\vk'}\int_{-\infty}^{+\infty}d\eps'\,\tanh\frac{\eps'}{2T}\,\Im\Big\{V^R(\vk'-\vk,\eps'-\eps)\,G^R(\vk',\eps')\Big\}.\end{gathered}
\label{eq:Xdef}
\end{equation}
Writing $\tanh(\eps'/2T)=1-2n_F(\eps')$ in (\ref{eq:Xdef}), the real part (\ref{eq:ReSigR}) of the continuation (\ref{eq:SigR}) is
\begin{equation}
\begin{gathered}\Re\Sigma^R(\vk,\eps)=X(\vk,\eps)+\Delta(\vk,\eps),\\
\Delta(\vk,\eps)=\frac1\pi\sum_{\vk'}\int_{-\infty}^{+\infty}d\eps'\,\ImV(\vk'-\vk,\eps'-\eps)\big[n_B(\eps'-\eps)+n_F(\eps')\big]\Re G^R(\vk',\eps'),\end{gathered}
\label{eq:ReSigX}
\end{equation}
since $\Im\{V^RG^R\}$ integrates to zero over $\eps'$, $V^RG^R$ being analytic in the upper half plane and decaying as $\eps'^{-2}$. Hence, exactly,
\begin{equation}
W^{\rm ex}_{RR/AA}(\vk,\eps)=\nabla_{\vk}\Re\Sigma^R(\vk,\eps)-\nabla_{\vk}\Delta(\vk,\eps).
\label{eq:WexReS}
\end{equation}
The first term is the real part of the RR-sector vertex correction, $\Gamma_{RR}-\vv=\nabla_{\vk}\Sigma^R$ in (\ref{eq:ward}), and it is the term $\nabla_{\vk}\Re\Sigma^R$ of (\ref{eq:WRRsplit}). The second, $-\nabla_{\vk}\Delta$, is part of $W_{\rm th}$. It has the thermal factor $n_B+n_F$, which confines $\eps'$ to $|\eps'-\eps|\lesssim T,|\eps|$.
It vanishes at $T=0$, $\eps=0$, and it lacks the factor $1/S$ that makes
the retained kernel (\ref{eq:WRA}) large, so it is small compared with it.
(\ref{eq:Xdef})--(\ref{eq:WexReS}) use only Ward's identity (\ref{eq:ward}), the analyticity of $V^RG^R$ and its decay, so they hold exactly for any causal $\Sigma^R$, an energy-dependent $S$ and $\Re\Sigma$ included.

{\it For the AL terms}, $V$ depends on $G$ only through $\chi_0(\vq)$, which
does
not depend on $\vk$, so these terms are not part of $\nabla_{\vk}\Re\Sigma^R$.
The outer RR/AA parts vanish identically: with (\ref{eq:ward}) for every RR
and AA pair, the loop $\Pi^{RR}_\Gamma(\vq;\omega)$ above the strip is a sum
of total derivatives over the zone,
\begin{equation}
\begin{split}\Pi_\Gamma^{RR}(\vq;\omega)=\sum_{\vp}\int_{-\infty}^{+\infty}dy\,\Big\{&n_F(y)\,\nabla_{\vp}\big[G^R(\vp+\vq,y+\omega)A(\vp,y)\big]\\&+n_F(y+\omega)\,\nabla_{\vp}\big[G^A(\vp,y)A(\vp+\vq,y+\omega)\big]\Big\}=0,\end{split}
\label{eq:PiRR0}
\end{equation}
for every $\vq$ and $\omega$, and $\Pi_\Gamma^{AA}=(\Pi_\Gamma^{RR})^*=0$. The
inner RR/AA parts, from $J_a$ and $J_b$ in the strip, reduce in the same way to
\begin{equation}
\Pi^{RA}_{\Gamma,RR/AA}(\vq;\omega)=-\frac1\pi\,\nabla_{\vq}\sum_{\vp}\int_{-\infty}^{+\infty}dy\,\big[n_F(y+\omega)-n_F(y)\big]\,\Im\Big\{G^R(\vp,y)\,G^R(\vp+\vq,y+\omega)\Big\}.
\label{eq:PiinRR}
\end{equation}
It enters (\ref{eq:XRA}) with the factor (\ref{eq:cbeRA}) and the same thermal factor as (\ref{eq:WAL}), but
without the factor $1/S$ of $\langle\Gamma/S\rangle_{\vq}$. The effect of the two terms on $\sigma$ is given after (\ref{eq:WRR0}). This term and $-\nabla_{\vk}\Delta$ form $W_{\rm th}$ of (\ref{eq:WRRsplit}).

Why $\nabla\Re\Sigma^R$ is kept together with $\Re\Sigma$ in $G$. $\Re\Sigma$
enters $G$ of (\ref{eq:G}), and its
$\vk$-dependence changes the Fermi-surface measure in $\GG$ by $1/|\nabla_{\vk}(\xi_{\vk}+\Re\Sigma)|$, i.e.\ by $Z/|\vv^*|$ in the quasi-particle form
(\ref{eq:Gqp}). To first order this compensates the normal component of
$\nabla_{\vk}\Re\Sigma^R$ in the driving term $\tv$ of (\ref{eq:vertex}), and
$Z$ drops out of the dc
conductivity (Section~\ref{sec:Q}). The two must therefore be kept together.
Keeping $\nabla_{\vk}\Re\Sigma^R$ in $\Gamma_{RA}$ alone, with $\Re\Sigma=0$
in $G$, would leave
an uncompensated factor $1+\vv_{\vk}\cdot\nabla_{\vk}\Re\Sigma^R/|\vv_{\vk}|^2$,
which would also change $\rho(0)$ and spoil the cancellation in a parabolic
band (Appendix~\ref{sec:parab}); keeping $\Re\Sigma$ in $G$ alone would
leave the inverse factor. The $\vk$-independent part of $\Re\Sigma$
is absorbed into $\mu(T)$, which is fixed by the density
(Appendix~\ref{sec:mu}). For $\Re\Sigma=0$, as in all numerical calculations,
both are absent: $Z=1$, $\tv=\vv$, $\Gamma_{RR}=\vv_{\vk}-i\nabla_{\vk}S_{\vk}$
in (\ref{eq:sigmafinal}), and $W_{RR/AA}=W_{\rm th}$, which is neglected. The band renormalization
by the anisotropic part of
$\Re\Sigma$, including the pinning of the van Hove point \cite{kas00}, is
then not included.

In Ref.~\cite{kas18} the RR/AA contributions give $Q_k$ in
the vertex factor $(1+Q_k)/(1-R_k\GG)$. Here their part $\nabla_{\vk}\Re\Sigma^R$ is contained in $\tv$, and the thermal-window part $W_{\rm th}$ is neglected, (\ref{eq:WRR0}).

\section{Reduction to first order in $V$ in FLEX}\label{sec:flex}
In the FLEX approximation \cite{kas00,sca,kku}, with the Hubbard repulsion $U$ and the bubble per spin $x=\chi_0^R/2$,
\begin{equation}
V^R=U^2\Big[\frac32\,\frac{x}{1-Ux}+\frac12\,\frac{x}{1+Ux}-x\Big].
\label{eq:Vflex}
\end{equation}
The first term is the spin channel, with its three components, the second the charge channel, and the third corrects the double counting of the term of order $U^2$. The AL terms come from the variation $\delta V$ of the interaction, as follows.

(i) What is varied. The irreducible vertex is $\delta\Sigma/\delta G$, and in (\ref{eq:sigma}) $G$ appears twice: explicitly, as the line $G(K+Q)$, and inside $V$, which is a function of $\chi_0$, a bubble of two $G$. The external field transfers the energy $\Omega$ and no momentum. It adds the term $\boldsymbol\lambda\cdot\vv_{\vk}$ to $\xi_{\vk}$, with $\boldsymbol\lambda$ infinitesimal. Below, $\delta G$, $\delta\Sigma$, $\delta\chi_0$ and $\delta V$ denote the derivatives of $G$, $\Sigma$, $\chi_0$ and $V$ with respect to $\boldsymbol\lambda$ at $\boldsymbol\lambda=0$, so that $\boldsymbol\lambda$ itself does not appear. With $\Gamma=\vv+\delta\Sigma$, the propagator changes by
\begin{equation}
\delta G(L,L+\Omega)=G(L)\,\Gamma(L;\Omega)\,G(L+\Omega),
\label{eq:delG}
\end{equation}
which connects two energies that differ by $\Omega$. The product rule in (\ref{eq:sigma}) then gives
\begin{equation}
\delta\Sigma(K,K+\Omega)=T\sum_QV(Q)\,\delta G(K+Q,K+Q+\Omega)+T\sum_Q\delta V(Q,Q-\Omega)\,G(K+Q).
\label{eq:delS}
\end{equation}
The first term is the exchange term of (\ref{eq:BS}): the interaction is left as it is and the field acts on the electron that scatters. The second term contains $\delta V$: the field acts on the electrons that make up the interaction. This second term is the sum of the two AL terms. An interaction that did not depend on $G$ would have $\delta V=0$ and no AL terms.

(ii) The variation of the bubble. $\chi_0$ of (\ref{eq:rpa}) contains two lines, and the field acts on one or on the other:
\begin{equation}
\delta\chi_0(Q,Q-\Omega)=-2T\sum_L\big[G(L+Q)+G(L-Q+\Omega)\big]\,G(L)\,G(L+\Omega)\,\Gamma(L;\Omega).
\label{eq:delchi}
\end{equation}
This is the closed loop of the AL diagrams in Figure~\ref{fig:BS}, with its three propagators and the vertex $\Gamma$; the two terms in the bracket are the two AL terms. The interaction enters the loop with $Q$ and leaves it with $Q-\Omega$, since the field has supplied $\Omega$.

(iii) From $\delta\chi_0$ to $\delta V$. Here $V$ depends on $G$ only through $\chi_0$. Expand it in powers of $\chi_0$, $V=\sum_nc_n\chi_0^n$, with constant $c_n$. In the term $\chi_0^n$, a chain of $n$ bubbles, the field acts on one bubble. The $j$ bubbles before it carry $Q$, and the $n-1-j$ bubbles after it carry $Q-\Omega$. Summing over the position of the varied bubble,
\begin{equation}
\sum_{j=0}^{n-1}\chi_0(Q)^{j}\,\chi_0(Q-\Omega)^{n-1-j}=\frac{\chi_0(Q)^n-\chi_0(Q-\Omega)^n}{\chi_0(Q)-\chi_0(Q-\Omega)},
\label{eq:telesc}
\end{equation}
and summing over $n$ with the coefficients $c_n$,
\begin{equation}
\delta V(Q,Q-\Omega)=\frac{V(Q)-V(Q-\Omega)}{\chi_0(Q)-\chi_0(Q-\Omega)}\;\delta\chi_0(Q,Q-\Omega).
\label{eq:delV}
\end{equation}
(\ref{eq:delV}) holds for any $V$ that is a function of $\chi_0$ alone. Inserted in (\ref{eq:delS}) with (\ref{eq:delchi}), it gives the AL terms of (\ref{eq:BS}), with the difference quotient of (\ref{eq:cbe}) in the place of $V(Q)V(Q-\Omega)$. For the single channel (\ref{eq:rpa}), $V=V_0/(1-V_0\chi_0)$, the quotient equals the product $V(Q)V(Q-\Omega)$, and the two forms are the same; this is (\ref{eq:cbe}).

(iv) The three terms of FLEX. The current vertex is the same for the two spin directions, so that every channel contains the same $\delta x=\delta\chi_0/2$, and in the paramagnetic state the spin and charge channels do not mix. With $x_1=x(Q)$ and $x_2=x(Q-\Omega)$, each channel gives
\begin{equation}
\frac{x_1}{1\mp Ux_1}-\frac{x_2}{1\mp Ux_2}=\frac{x_1-x_2}{(1\mp Ux_1)(1\mp Ux_2)},
\label{eq:chan}
\end{equation}
so that the coefficient of $\delta\chi_0$ in (\ref{eq:delV}) is
\begin{equation}
\frac{V(Q)-V(Q-\Omega)}{\chi_0(Q)-\chi_0(Q-\Omega)}=\frac{U^2}{2}\Big[\frac{3/2}{(1-Ux_1)(1-Ux_2)}+\frac{1/2}{(1+Ux_1)(1+Ux_2)}-1\Big].
\label{eq:Wflex}
\end{equation}
In the first two terms the fluctuation of one channel arrives at the loop with $Q$, and the fluctuation of the same channel leaves it with $Q-\Omega$; the last term removes the double counting. The right-hand side is a sum over the channels of products of two fluctuation propagators. It is not the product $V(Q)V(Q-\Omega)$ of the total $V$, which would contain in addition cross terms between the channels.

(v) The RA sector. There $x_2=x_1^*$ at $\Omega\to0$, with $x_1=x$ at the energy $\omega$. The numerator of the quotient is $2i\,\ImV$ and its denominator $2i\,\Im\chi_0^R$, so that
\begin{equation}
\frac{U^2}{2}\Big[\frac{3/2}{|1-Ux|^2}+\frac{1/2}{|1+Ux|^2}-1\Big]=\frac{\ImV(\vq,\omega)}{\Im\chi_0^R(\vq,\omega)}
\label{eq:WflexRA}
\end{equation}
at every $\vq$, $\omega$ and $T$. The loop supplies the factor $\Im\chi_0^R$ (\ref{eq:Lchi}), which cancels the denominator, and the weight of the AL terms is $\ImV$ of the total $V$ of (\ref{eq:Vflex}). The right-hand side of (\ref{eq:VVPi}) therefore holds in FLEX as well, exactly. The same $\ImV$ gives the rate (\ref{eq:SV}) and the exchange term, as it must in a conserving approximation: all of them follow from the one self-energy (\ref{eq:sigma}).

\section{Parabolic band: cancellation of exchange and AL terms}\label{sec:parab}
For a parabolic band and scattering without umklapp, the AL terms cancel the
current relaxation by the exchange term exactly, and $V$ drops out of the
conductivity. This is the algebraic content of the statement that normal
collisions conserve the current \cite{pym}.

The necessary conditions are the following.
\begin{enumerate}
\item Galilean band: $\xi_{\vk}=k^2/2m-\mu$, so $\vv_{\vk}=\vk/m$ is linear
  in $\vk$.
\item No umklapp: the momentum transfers $\vq$ that contribute are small,
  so $\vk'=\vk+\vq$ and $\vp-\vq$ need no folding into the zone.
\item Conserving, isotropic rate: $S_{\vk}=S=s_0+S_V$ for all $\vk$ near the
  Fermi surface, with $S_V$ the rate generated by $V$, (\ref{eq:SV}).
\item The reduction (\ref{eq:cbeRA}) holds, i.e.\ the damping of $V$ comes
  from the electrons.
\end{enumerate}

The AL vector. By condition 1, $\vv_{\vp-\vq}-\vv_{\vp}=-\vq/m$ for every $\vp$,
and by condition 2, $\vq/m=\vv_{\vk'}-\vv_{\vk}$. With condition 3, for a
vertex of the form $\Gamma_{RA}(\vp)=L\,\vv_{\vp}$, $L$ a constant as in
(\ref{eq:GLL}),
\begin{equation}
S\Big\langle\frac{\Gamma_{RA}(\vp-\vq)}{S}-\frac{\Gamma_{RA}(\vp)}{S}\Big\rangle_{\vq}=L\,\big\langle\vv_{\vp-\vq}-\vv_{\vp}\big\rangle_{\vq}=-L\,\big(\vv_{\vk'}-\vv_{\vk}\big),
\label{eq:parAL}
\end{equation}
independently of the weights in the average.

Exact solution of the vertex equation. Insert $\Gamma_{RA}(\vk',\eps')=L\,\vv_{\vk'}$ in the RA vertex equation, (\ref{eq:WRA}) plus (\ref{eq:WAL}). The bracket $\Gamma_{RA}(\vk')+S\langle\cdots\rangle_{\vq}$ becomes $L\,\vv_{\vk'}-L(\vv_{\vk'}-\vv_{\vk})=L\,\vv_{\vk}$, and
\begin{equation}
\begin{aligned}L\,\vv_{\vk}&=\vv_{\vk}+L\,\vv_{\vk}\,\frac1\pi\sum_{\vk'}\int_{-\infty}^{+\infty}d\eps'\,\ImV(\vk'-\vk,\eps'-\eps)\big[n_B(\eps'-\eps)+n_F(\eps')\big]\,G^R(\vk',\eps')\,G^A(\vk',\eps')\\&=\vv_{\vk}\Big(1+L\,\frac{S_V(\vk,\eps)}{S}\Big),\end{aligned}
\label{eq:parGam}
\end{equation}
where, with $G^R(\vk',\eps')G^A(\vk',\eps')=(\pi/S)\,A(\vk',\eps')$ (\ref{eq:GGA}) and (\ref{eq:SV}),
\begin{equation}
\frac1\pi\sum_{\vk'}\int_{-\infty}^{+\infty}d\eps'\,\ImV(\vk'-\vk,\eps'-\eps)\big[n_B(\eps'-\eps)+n_F(\eps')\big]\,G^R(\vk',\eps')G^A(\vk',\eps')=\frac{S_V(\vk,\eps)}{S}.
\label{eq:parSVS}
\end{equation}
Hence
\begin{equation}
L=\frac{1}{1-S_V/S}=\frac{S}{s_0},\qquad \Gamma_{RA}=\frac{S}{s_0}\,\vv_{\vk}.
\label{eq:parc}
\end{equation}
In (\ref{eq:sigmafinal}), $\int_{-\infty}^{+\infty}d\eps\,\GG\cdot S/s_0=(\pi/S)
(S/s_0)=\pi/s_0$: the conductivity is that of the bubble with rate $s_0$.
The rate $S_V$ generated by $V$ does not relax the current.

Moreover, on the Fermi surface ($|\vv_{\vk'}|=|\vv_{\vk}|$, angle $\theta$
between them), with $\cP$ the exchange kernel of (\ref{eq:Pdef}), the
exchange part is $R_{\rm ex}=\sum_{\vk'}\cP\cos\theta$ and the AL part is
$R_{\rm AL}=\sum_{\vk'}\cP(1-\cos\theta)$, by (\ref{eq:parAL}). Their sum is
$\sum_{\vk'}\cP=S_V/S$, independent of the angular distribution of the
scattering, and the transport rate is $S(1-R)=s_0$.

All local forms are exact here. With $|\vv|$ constant on the Fermi surface
and isotropic scattering, $R=\tilde R$ and $P=\tilde P=0$, and every form of
Section~\ref{sec:final} gives $Y=1/(1-S_V/S)=S/s_0$, the exact solution
(\ref{eq:parc}).

Energy dependence. (\ref{eq:parGam}) holds energy by energy if $S_V/S$ does
not depend on $\eps$ over $\max(T,S)$; otherwise it holds for the thermal
averages that enter the conductivity.

What breaks the cancellation on the lattice. If $\vv$ is not linear
in $\vk$, $\vv_{\vp-\vq}-\vv_{\vp}$ depends on $\vp$ and differs from
$\vv_{\vk'}-\vv_{\vk}$. If $\vq$ is close to $\vQ_i=(\pm d,\pm d)$ with
$d$ of order $\pi$, $\vk+\vq$ must be folded back into the zone (umklapp),
and $\vq/m\neq\vv_{\vk'}-\vv_{\vk}$. In either case (\ref{eq:parAL}) fails,
and $V$ contributes to the resistivity.

\section{The scattering rate generated by $V$}\label{sec:rate}
For $S_{\vk'}\to0$ inside the closed form (\ref{eq:SVP}), $S_{\vk'}\GG(\vk',\eps')\to\pi\delta(\eps'-\xi_{\vk'})$, and the rate at $\eps=0$ becomes the
{\it on-shell} form
\begin{equation}
S_V^{\rm os}(\vk,T)=\sum_{\vk'}\ImV(\vk'-\vk,\xi_{\vk'})\,\big[n_B(\xi_{\vk'})+n_F(\xi_{\vk'})\big]=\sum_{\vk'}\frac{\ImV(\vk'-\vk,\xi_{\vk'})}{\sinh(\xi_{\vk'}/T)},\qquad \xi_{\vk'}=\varepsilon_{\vk'}-\mu(T),
\label{eq:SVT}
\end{equation}
the form whose high-$T$ limit is evaluated in Ref.~\cite{kas00}, Eqs.~(12)
and (18)--(19). The $\vk'$-sum is done on a uniform $1024\times1024$ grid of the zone, restricted to $|\xi'|<14T$, for 241 points $\vk$ on the Fermi surface; on the $256\times256$ grid with $|\xi'|<12T$, used for the vertex equation, $b_{\vk}$ of (\ref{eq:bk}) is the same to within $6\times10^{-4}$ of itself. For $|\xi'|\ll a\omega_0$ the
integrand is $\propto\xi'/\sinh(\xi'/T)$, and the fraction of
$\int_0^\infty x\,dx/\sinh x=\pi^2/4$ beyond $x=X$ is
\begin{equation}
\delta(X)=\frac{4}{\pi^2}\int_X^\infty\frac{x\,dx}{\sinh x}\simeq\frac{8}{\pi^2}(X+1)\,e^{-X},\qquad\delta(12)=6.5\times10^{-5},\quad\delta(14)=1.0\times10^{-5};
\label{eq:window}
\end{equation}
$|\xi'|<14T$ is the window of the on-shell rate, and $|\xi'|\le12T$ that of the energy integrals of the vertex kernel and of the outer $\eps$-integral of the conductivity; in (\ref{eq:bandexact}) the $\xi$-integral extends over the whole band.
Where $\ImV$ saturates ($|\xi'|\gtrsim a\omega_0$) the integrand decays
faster, and $\delta(14)$ and $\delta(12)$ are upper bounds.

\begin{figure}[!ht]
\centering
\includegraphics[width=0.98\linewidth]{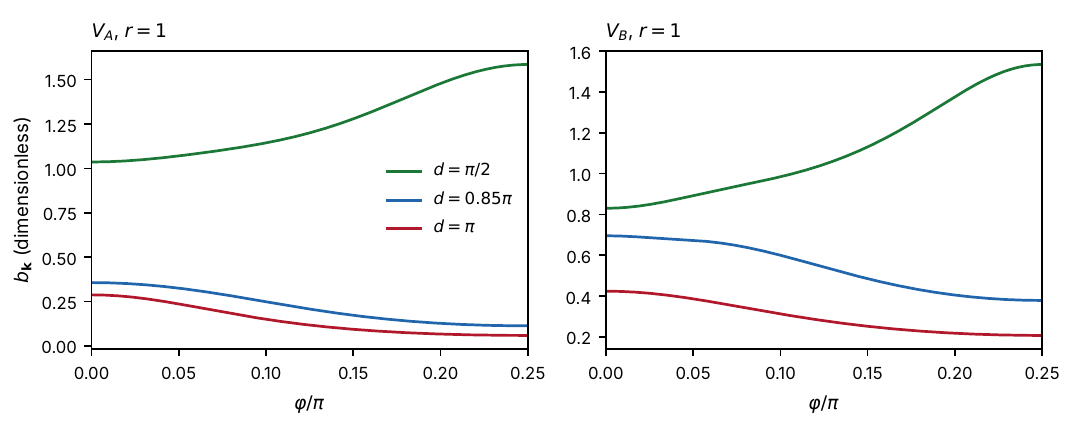}
\caption{$b_{\vk}$ of (\ref{eq:bk}) on the Fermi surface vs.\ the angle
  $\varphi$ ($\varphi=0$ antinode, $\varphi=\pi/4$ node (the Brillouin zone
  diagonal); Figure~\ref{fig:RT}), $0\le\varphi\le\pi/4$, for $\ph=0.30$,
  $p=1$, $T_b=0.1t$, $r=1$, $d=\pi/2$, $0.85\pi$, $\pi$; left $V_A$, right
  $V_B$. $b_{\vk}$ does not depend on $s_0$, so the curves hold for $s_0=0.01t$
  and $0.1t$ alike. All entries are for $c^2=1$. Generated by Claude Opus.}
\label{fig:bk}
\end{figure}

We use the coupling of (\ref{eq:gpeak}) and (\ref{eq:gB}) at $T_b$,
and for all values of $p$, we fix $b_{\vk}$ as follows: 
\begin{equation}
b_{\vk}=\frac{S_V^{\rm os}(\vk,T_b)}{T_b^{\,p}},\qquad T_b=0.1t,
\label{eq:bk}
\end{equation}
with $\mu(T_b)$ in $\xi_{\vk'}$, so that $b_{\vk}T_b^{\,p}=S_V^{\rm os}(\vk,T_b)$:
at $T_b$ the rate and its angular profile are the ones that $V$ generates.
The same $T_b$ is used for all
$p$ and $\ph$. With it every positive eigenvalue of the kernel $\mathcal K$ in the symmetry sector of $v^x$
(Section~\ref{sec:full}) stays below 1, so that $1-\mathcal K$ is not
singular in that sector: the largest positive
eigenvalue found is $0.79$. In the other symmetry sectors, which do not couple to the current, eigenvalues above 1 occur for $p=2$ and $p=1.5$. With this $T_b$ the solution of the vertex equation converges
in all cases. $b_{\vk}$ is a periodic spline
in the angle of $\vk$ around $(\pi,\pi)$, extended off the Fermi surface at
fixed angle; its gradient enters (\ref{eq:sigmafinal}). The rate
$S_{\vk}=s_0+b_{\vk}T^p$ is used at every $T$. Figure~\ref{fig:bk} shows
$b_{\vk}$ on the Fermi
surface at $\ph=0.30$, $p=1$, $r=1$, for $d=\pi/2$, $0.85\pi$ and $\pi$. At
$d=0.85\pi$ and $\pi$ it is largest at the antinode, near the hot spots,
and falls towards the node, by a factor of $3.2$ and $4.9$ for $V_A$
and $1.8$ and $2.0$ for $V_B$; at $d=\pi/2$ the hot spots lie near the node,
and $b_{\vk}$ rises towards it, by a factor of $1.5$ ($V_A$) and
$1.8$ ($V_B$). These are the anisotropies of Table~\ref{tab:aniso} at $r=1$.

\begin{figure}[!ht]
\centering
\includegraphics[width=0.86\linewidth]{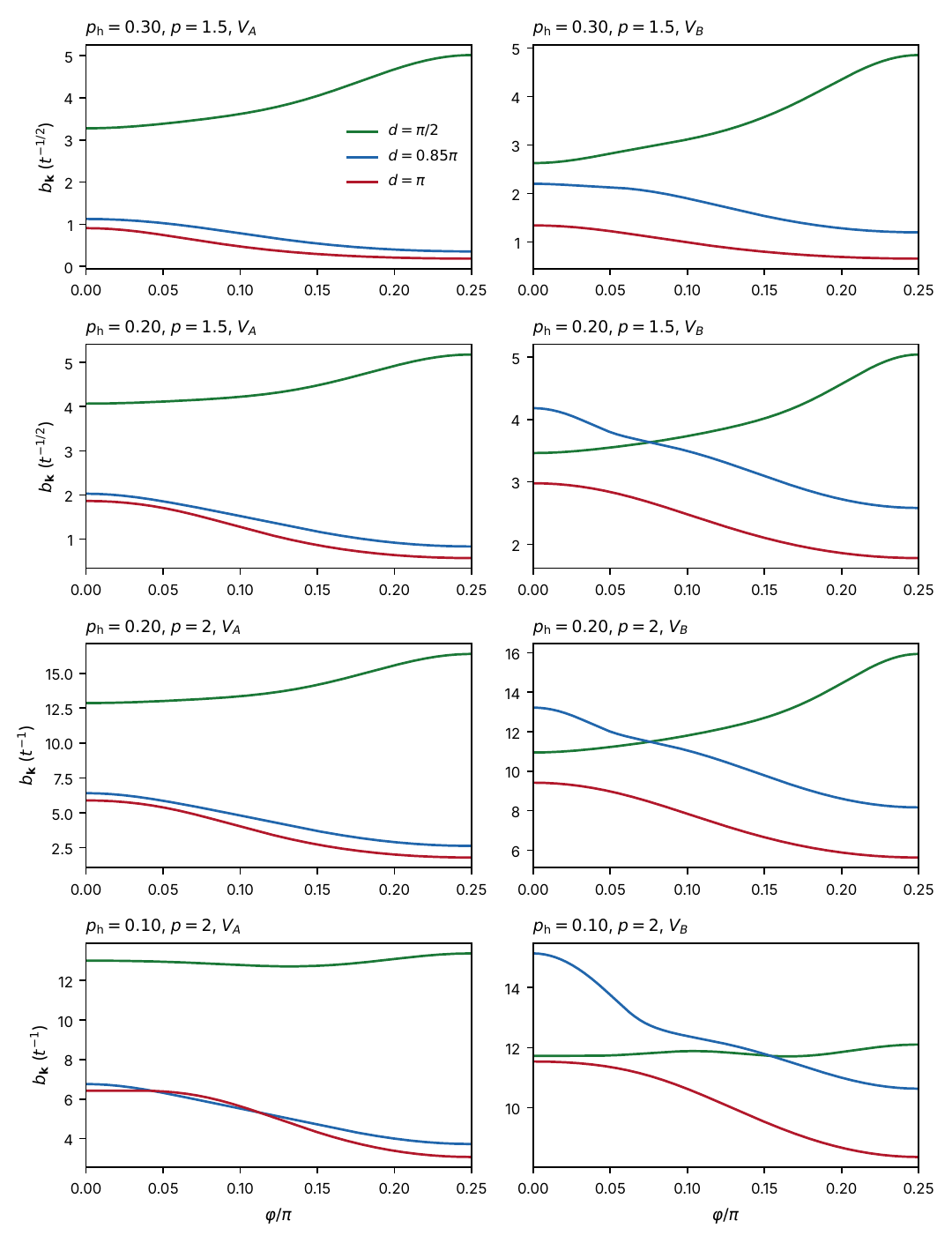}
\caption{$b_{\vk}$ of (\ref{eq:bk}) on the Fermi surface vs.\
  $\varphi$ ($\varphi=0$ antinode, $\varphi=\pi/4$ node (the Brillouin
  zone diagonal)), $0\le\varphi\le\pi/4$, for $r=1$, $d=\pi/2$, $0.85\pi$,
  $\pi$, $T_b=0.1t$; left $V_A$, right $V_B$. Rows, from top to bottom:
  $\ph=0.30$, $p=1.5$; $\ph=0.20$, $p=1.5$; $\ph=0.20$, $p=2$; $\ph=0.10$,
  $p=2$. $b_{\vk}$ does not depend on $s_0$. All entries are for $c^2=1$. Generated by Claude Opus.}
\label{fig:bkmore}
\end{figure}

Figure~\ref{fig:bkmore} shows $b_{\vk}$ for the other settings used
with $r=1$. At fixed $\ph$ and $T_b$ the profiles for different $p$ differ
only by the factor $T_b^{-p}$, since $b_{\vk}T_b^{\,p}=S_V^{\rm os}(\vk,T_b)$
for any $p$: at $\ph=0.30$, $p=1.5$, $b_{\vk}$ is the profile of
Figure~\ref{fig:bk} multiplied by $T_b^{-1/2}=3.16\,t^{-1/2}$. The anisotropy
decreases with decreasing $\ph$: at $\ph=0.20$ the antinode-to-node ratio is
$2.4$ and $3.3$ ($V_A$, $d=0.85\pi$ and $\pi$) and $1.6$ and $1.7$ ($V_B$),
and at $\ph=0.10$ it is $1.8$ and $2.1$ ($V_A$) and $1.4$ and $1.4$ ($V_B$).
At $d=\pi/2$, $b_{\vk}$ rises towards the node by a factor of $1.3$ ($V_A$)
and $1.5$ ($V_B$) at $\ph=0.20$, and at $\ph=0.10$ it varies over the Fermi
surface by only $5\%$ ($V_A$) and $3\%$ ($V_B$).

\section{Numerical convergence for the current vertex}\label{sec:numconv}
The iterative algorithm stops when the largest change of $\Gamma$ on the $(\vk,\eps)$ grid, relative to $\max|\vv|$, falls below $2\times10^{-5}$. In plain iteration each step asymptotically reduces the error by the factor $|\lambda|$, the magnitude of the dominant eigenvalue of $\mathcal K$, so that the number of steps is $N\simeq\ln(2\times10^{-5})/\ln|\lambda|$: 3--4 steps for $|\lambda|\approx0.05$, 11--12 for $|\lambda|\approx0.4$ and 15--16 for $|\lambda|\approx0.5$. The results of Sections~\ref{sec:np}, \ref{sec:dres3} and Appendix~\ref{sec:dres} are obtained with Anderson mixing \cite{and65}, which is as follows. What is iterated is the vertex $\Gamma(\vk,\eps)$ on the whole grid, at fixed $T$, $\mu(T)$ and rate; the conductivity is calculated once, from the converged $\Gamma$. Let $\Gamma_j$ be the vertex at step $j$, and
\begin{equation}
f_j=\vv+\mathcal K\,\Gamma_j-\Gamma_j
\label{eq:resid}
\end{equation}
the amount by which it fails to satisfy (\ref{eq:vertexK}). Plain iteration takes $\Gamma_{n+1}=\Gamma_n+f_n$. Simple mixing takes $\Gamma_{n+1}=a\,\Gamma_n+(1-a)(\vv+\mathcal K\,\Gamma_n)=\Gamma_n+(1-a)f_n$, with a number $a$ chosen beforehand and kept fixed. Anderson mixing combines the last $m+1$ steps, with coefficients that are recalculated at every step:
\begin{equation}
\Gamma_{n+1}=\sum_{j=n-m}^{n}\alpha_j\,\big(\vv+\mathcal K\,\Gamma_j\big)=\sum_{j=n-m}^{n}\alpha_j\,(\Gamma_j+f_j),\qquad \sum_{j=n-m}^{n}\alpha_j=1,
\label{eq:anderson}
\end{equation}
where the $\alpha_j$ are those that minimize
\begin{equation}
\sum_{\vk}\sum_{\eps}\Big[\sum_{j=n-m}^{n}\alpha_j\,f_j^x(\vk,\eps)\Big]^2 ,
\label{eq:andmin}
\end{equation}
the sum over the points of the grid; $\Gamma^y$ follows from $\Gamma^x$ by (\ref{eq:c4}). We use $m=3$, i.e.\ the last four steps, and fewer in the first three. The $\alpha_j$ are fixed by a linear system of at most three equations and can be negative or larger than 1. The first step, from $\Gamma_0=\vv$, is a plain iteration. If $f_n=0$, then $\Gamma_{n+1}=\Gamma_n$ is the solution of (\ref{eq:vertexK}): the mixing changes the number of steps and not the result. Since (\ref{eq:vertexK}) is linear, the combination that minimizes (\ref{eq:andmin}) removes the slowest components of the error, those of the largest $|\lambda|$; fewer steps are then needed for the same $|\lambda|$, and the counts below and in Section~\ref{sec:full} are not converted into $|\lambda|$. The iterates are kept in the symmetry sector of $v^x$: components of other symmetry arise only from rounding, do not contribute to $\sigma_{xx}$, and slow the iteration if they are not removed. Since $\sum_{\vk'}S_{\vk'}\cP=S_V$ of (\ref{eq:SVke}), the size of the kernel at $\vk$ follows the share $S_V/S$ of the rate generated by $V$ in the total rate; projected on $\hat\vv_{\vk}$ it is $R=(b_{\vk}T^p/S)\,C_{\vk}$ of (\ref{eq:Ck}). It follows $\bar y$ of (\ref{eq:ybar}) and the ratio of the rate generated by the kernel to the imposed rate (Section~\ref{sec:rateoff}). At $\ph=0.30$, at $T=0.04t$ and $0.08t$, few steps (3--6) occur for $s_0=0.1t$, where $V$ scatters weakly compared with the disorder; the vertex correction is then at most $2.1\%$ at $T=0.04t$ and $3.1\%$ at $T=0.08t$. Most steps (5--11) occur for $s_0=0.01t$, where $S_V/S$ is large; the terms of all orders in $\mathcal K$ then contribute, and the series must be summed to infinite order, $\Gamma=(1-\mathcal K)^{-1}\vv$. Along the dominant eigenvector the vertex correction $\Gamma-\vv=\mathcal K(1-\mathcal K)^{-1}\vv$ exceeds its first-order term by the factor $1/(1-\lambda)$, i.e.\ by a factor 2 for $\lambda=0.5$, and it is reduced to $2/3$ of it for $\lambda=-0.5$. The vertex corrections then reach $12\%$ ($T=0.04t$) and $26\%$ ($T=0.08t$) in magnitude. There the local forms still follow the full solution at $d\ge0.85\pi$ (Solution 3 to within $0.015$ in $\rho/\rho_{\rm bub}$ at $\ph=0.30$ and $0.042$ at $\ph=0.20$), but not at $d=\pi/2$ (Section~\ref{sec:dres3}, Appendix~\ref{sec:dres}). The number of steps thus measures how far the vertex is from the perturbative regime.

\section{Additional resistivity data}\label{sec:res3}
\subsection{Cases at $\ph=0.30$, $p=1$ not meeting both criteria}\label{sec:res3tab}

Tables~\ref{tab:fail3A} and \ref{tab:fail3B} give, for $p=1$, $\ph=0.30$, the cases examined in Section~\ref{sec:npic} that do not meet both criteria of Tables~\ref{tab:repT1} and \ref{tab:repT1B}, $|n_L-p|/p\le5\%$ and $|n_{AV}-p|/p\le6\%$: 8 of the 24 cases for $V_A$ and 4 of the 27 for $V_B$. Together with Tables~\ref{tab:repT1} and \ref{tab:repT1B} they cover all 51 cases. The quantities and the calculation are as in Table~\ref{tab:repT1}: full solution, complete $\rho(T)$, band part included.

\begin{table}[!ht]
\caption{$p=1$, $\ph=0.30$, $V_A$: cases not meeting both criteria $|n_L-p|/p\le5\%$ and $|n_{AV}-p|/p\le6\%$. As in Table~\ref{tab:repT1}.}
\label{tab:fail3A}
\centering\footnotesize
\begin{adjustbox}{max width=\linewidth}
\begin{tabular}{ccccccccc}
\toprule
$d$ & $r$ & $s_0/t$ & $B/A$ & $n_{\min}$--$n_{\max}$ & $n_L$ & $\frac{|n_L-p|}{p}$ (\%) & $n_{AV}$ & $\frac{|n_{AV}-p|}{p}$ (\%)\\
\midrule
$\pi/2$ & 2 & 0.01 & 0.0004 to 0.004 & 0.74--0.95 & 0.845 & 15.5 & 0.803 & 19.7\\
$\pi/2$ & 2 & 0.03 & 0.001 to 0.008 & 0.86--0.97 & 0.906 & 9.4 & 0.884 & 11.6\\
\hline\hline
$0.85\pi$ & 1 & 0.10 & $-$0.017 to 0.014 & 1.01--1.12 & 1.050 & 5.0 & 1.084 & 8.4\\
\hline
$0.85\pi$ & 2 & 0.03 & 0.009 to 0.031 & 1.02--1.09 & 1.050 & 5.0 & 1.067 & 6.7\\
$0.85\pi$ & 2 & 0.10 & $-$0.039 to 0.031 & 1.00--1.18 & 1.076 & 7.6 & 1.131 & 13.1\\
\hline\hline
$\pi$ & 1 & 0.10 & $-$0.027 to 0.023 & 1.00--1.14 & 1.056 & 5.6 & 1.100 & 10.0\\
\hline
$\pi$ & 2 & 0.03 & 0.025 to 0.090 & 1.04--1.10 & 1.058 & 5.8 & 1.070 & 7.0\\
$\pi$ & 2 & 0.10 & $-$0.115 to 0.090 & 0.92--1.32 & 1.102 & 10.2 & 1.221 & 22.1\\
\bottomrule
\end{tabular}
\end{adjustbox}
\end{table}

\begin{table}[!ht]
\caption{$p=1$, $\ph=0.30$, $V_B$: cases not meeting both criteria $|n_L-p|/p\le5\%$ and $|n_{AV}-p|/p\le6\%$. As in Table~\ref{tab:repT1}.}
\label{tab:fail3B}
\centering\footnotesize
\begin{adjustbox}{max width=\linewidth}
\begin{tabular}{ccccccccc}
\toprule
$d$ & $r$ & $s_0/t$ & $B/A$ & $n_{\min}$--$n_{\max}$ & $n_L$ & $\frac{|n_L-p|}{p}$ (\%) & $n_{AV}$ & $\frac{|n_{AV}-p|}{p}$ (\%)\\
\midrule
$\pi/2$ & 2 & 0.01 & 0.0006 to 0.007 & 0.49--0.96 & 0.766 & 23.4 & 0.632 & 36.8\\
$\pi/2$ & 2 & 0.03 & 0.002 to 0.013 & 0.79--0.97 & 0.883 & 11.7 & 0.832 & 16.8\\
\hline\hline
$0.85\pi$ & 2 & 0.10 & $-$0.017 to 0.015 & 1.01--1.10 & 1.051 & 5.1 & 1.080 & 8.0\\
\hline\hline
$\pi$ & 2 & 0.10 & $-$0.047 to 0.039 & 0.98--1.19 & 1.064 & 6.4 & 1.125 & 12.5\\
\bottomrule
\end{tabular}
\end{adjustbox}
\end{table}

\subsection{$\rho(T)$ from Solution 1: $d=0.85\pi$, $r=1$}\label{sec:resS1}
\begin{figure}[!htbp]
\centering
\includegraphics[width=0.84\linewidth]{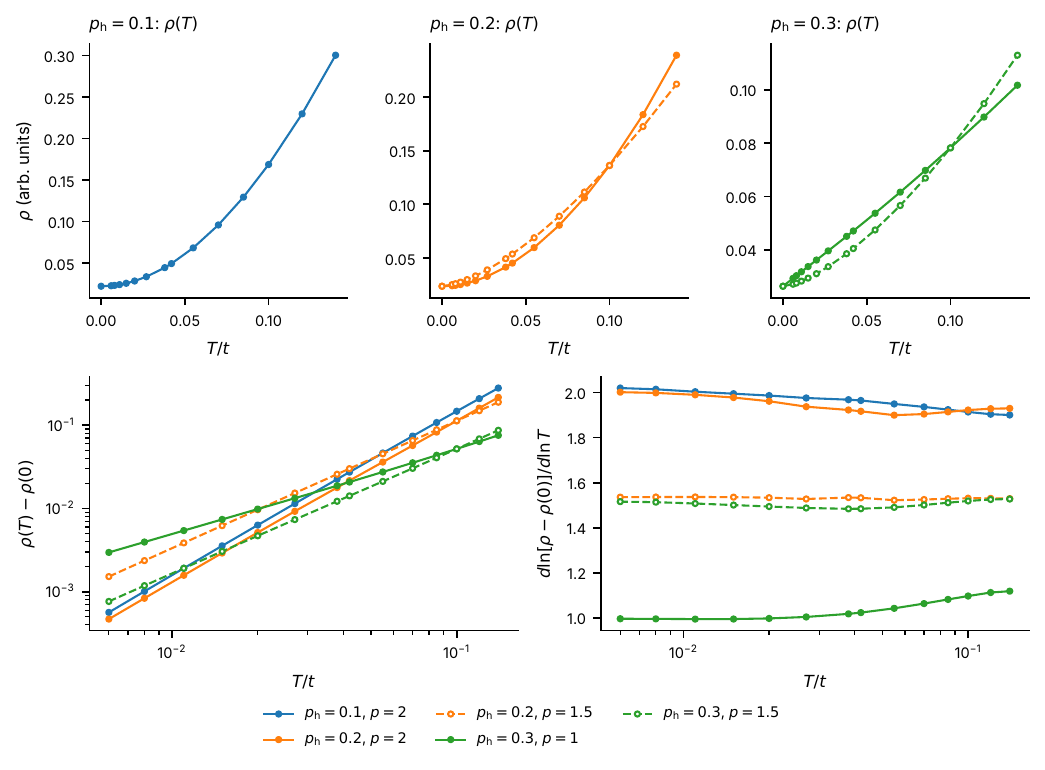}
\caption{The same data as in Figure~\ref{fig:wide1}, but from Solution 1A: $d=0.85\pi$, $r=1$, $s_0=0.01t$, $V_A$, $0.006t\le T\le0.14t$. Top row: $\rho(T)$ for $\ph=0.10$, $0.20$, $0.30$; bottom left: $\rho(T)-\rho(0)$ (logarithmic); bottom right: the local exponent. Complete $\rho(T)$, band part included. Dashed lines with open symbols: $p=1.5$ at $\ph=0.20$ and $0.30$. Generated by Claude Opus.}
\label{fig:S1w1}
\end{figure}

\begin{figure}[!htbp]
\centering
\includegraphics[width=0.84\linewidth]{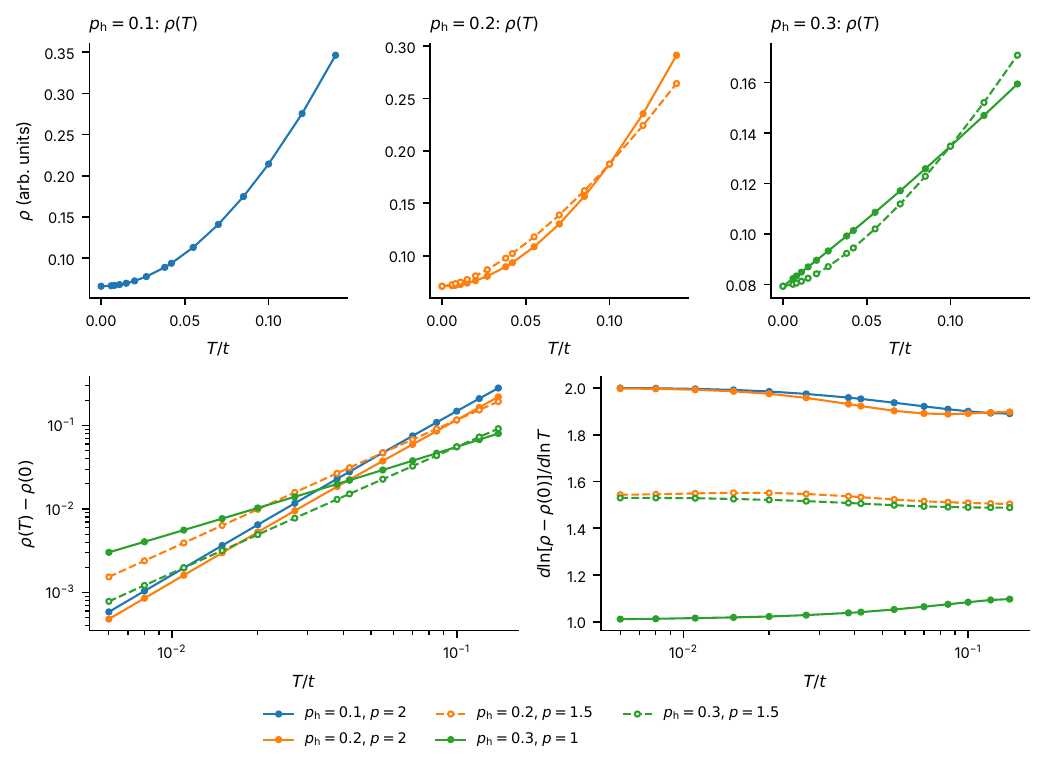}
\caption{As Figure~\ref{fig:S1w1}, for $V_A$, $s_0=0.03t$ (Solution 1A; cf.\ Figure~\ref{fig:wide2}). Generated by Claude Opus.}
\label{fig:S1w2}
\end{figure}

\begin{figure}[!htbp]
\centering
\includegraphics[width=0.84\linewidth]{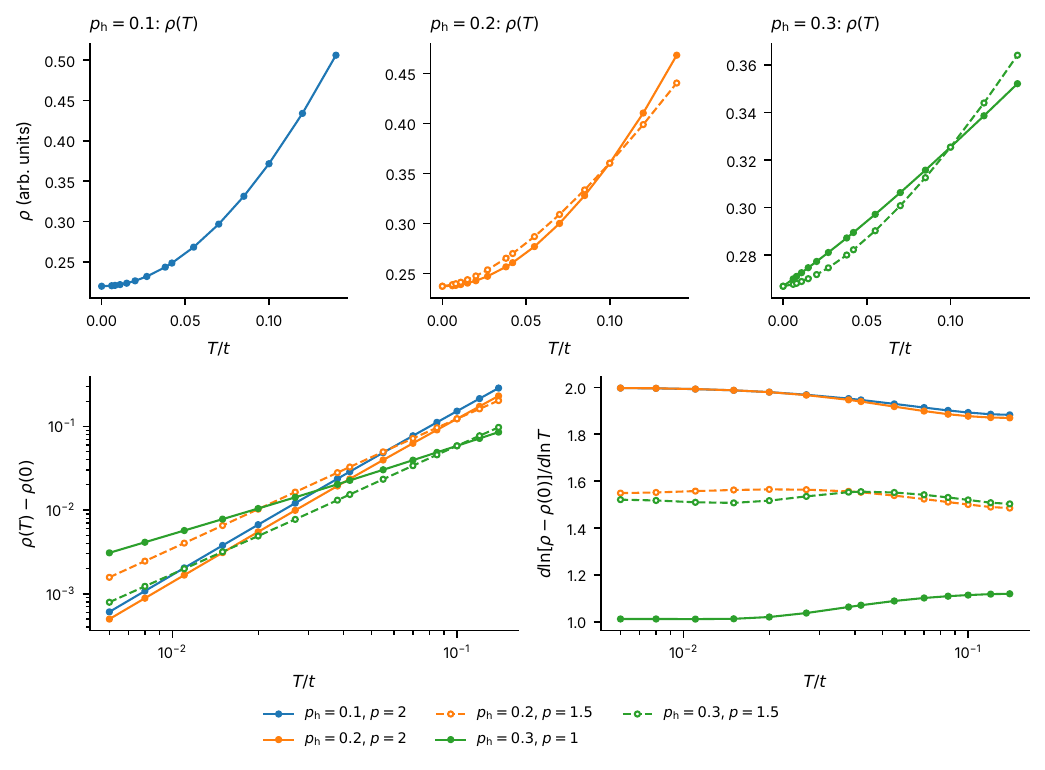}
\caption{As Figure~\ref{fig:S1w1}, for $V_A$, $s_0=0.1t$ (Solution 1A; cf.\ Figure~\ref{fig:wide3}). Generated by Claude Opus.}
\label{fig:S1w3}
\end{figure}

\begin{figure}[!htbp]
\centering
\includegraphics[width=0.84\linewidth]{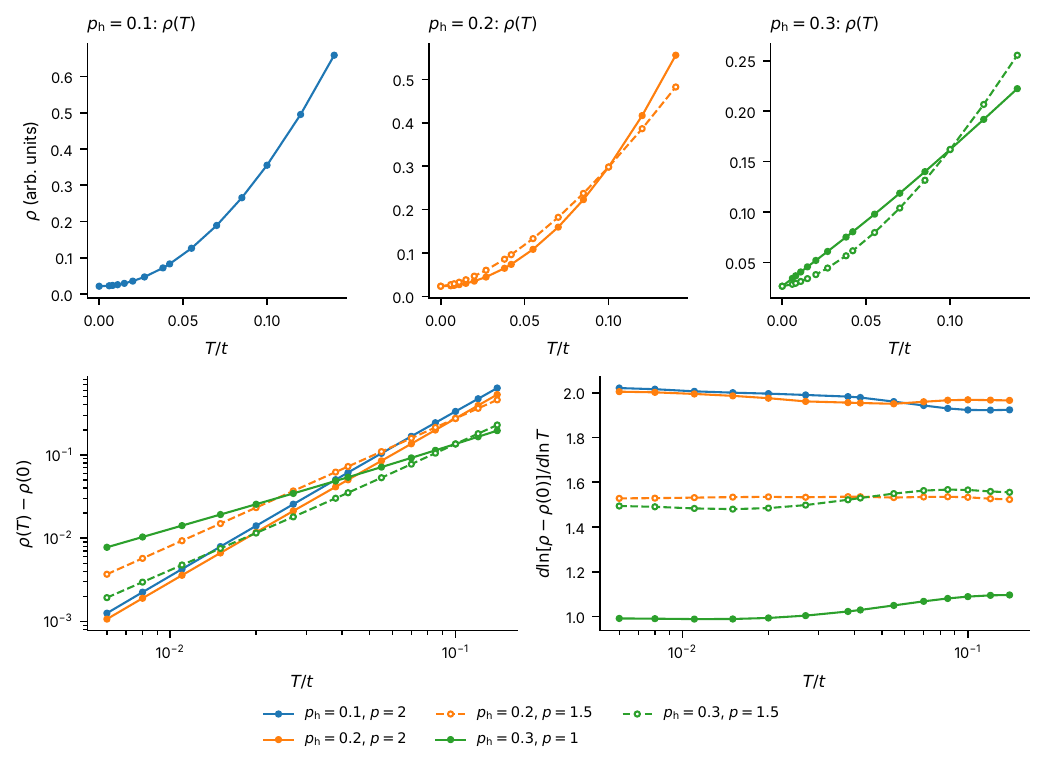}
\caption{As Figure~\ref{fig:S1w1}, for $V_B$, $s_0=0.01t$ (Solution 1B; cf.\ Figure~\ref{fig:wide1B}). Generated by Claude Opus.}
\label{fig:S1w1B}
\end{figure}

\begin{figure}[!htbp]
\centering
\includegraphics[width=0.84\linewidth]{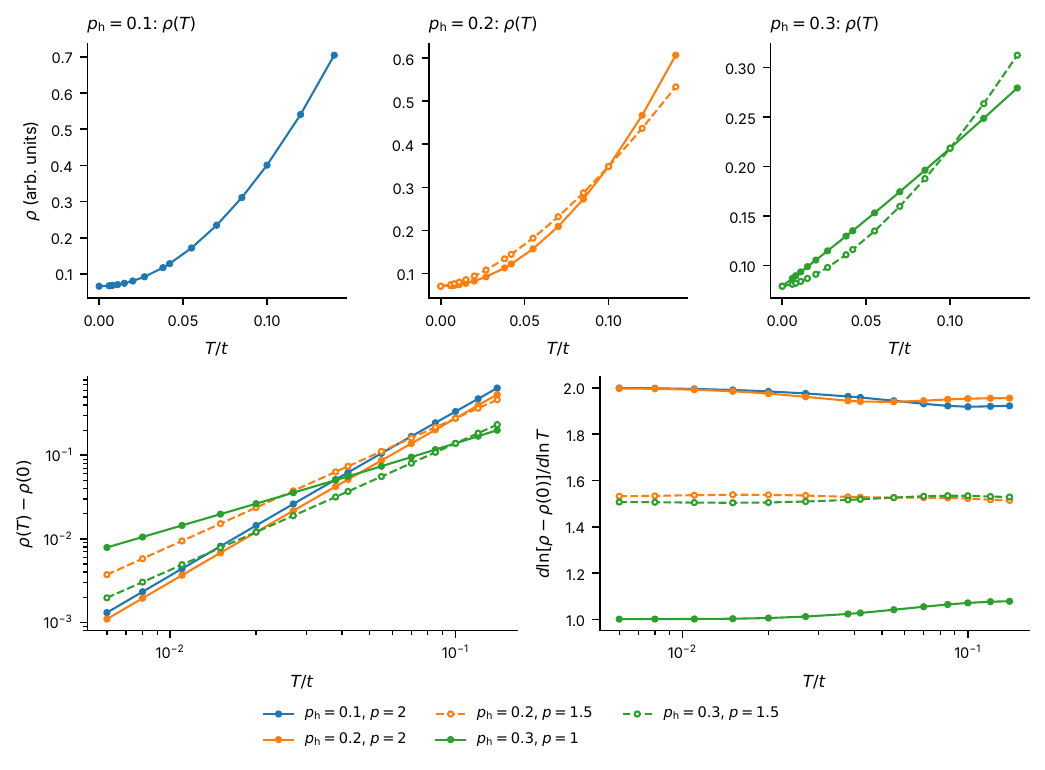}
\caption{As Figure~\ref{fig:S1w1}, for $V_B$, $s_0=0.03t$ (Solution 1B; cf.\ Figure~\ref{fig:wide2B}). Generated by Claude Opus.}
\label{fig:S1w2B}
\end{figure}

\begin{figure}[!htbp]
\centering
\includegraphics[width=0.84\linewidth]{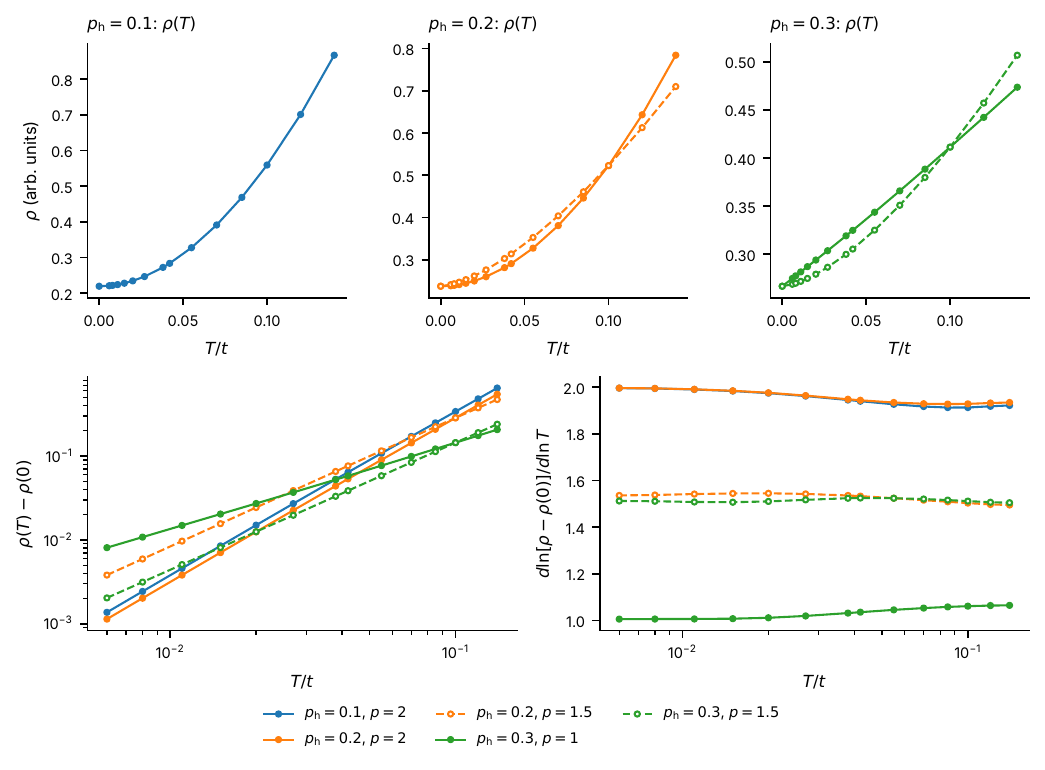}
\caption{As Figure~\ref{fig:S1w1}, for $V_B$, $s_0=0.1t$ (Solution 1B; cf.\ Figure~\ref{fig:wide3B}). Generated by Claude Opus.}
\label{fig:S1w3B}
\end{figure}

Figures~\ref{fig:S1w1}--\ref{fig:S1w3B} show the same data as Figures~\ref{fig:wide1}--\ref{fig:wide3B} of Section~\ref{sec:wide}, but from Solution 1 instead of the full solution: the same $d$, $r$, $s_0$, $\ph$, $p$ and temperatures, for $V_A$ (Figures~\ref{fig:S1w1}--\ref{fig:S1w3}, Solution 1A) and $V_B$ (Figures~\ref{fig:S1w1B}--\ref{fig:S1w3B}, Solution 1B). $\rho(T)$ is complete, with $\Delta\rho_V=1/\sigma_1-1/\sigma_{\rm res}$ and the same $\Delta\rho_b$ (\ref{eq:bandexact}). In all these cases $R<1$ on the whole $(\vk,\eps)$ grid, so that $Y_1$ has no pole.

$\rho(T)$ of Solution 1 lies above that of the full solution at every $T$, by up to $5.7\%$ ($V_A$) and $4.6\%$ ($V_B$) for $s_0=0.01t$, $2.5\%$ and $2.0\%$ for $s_0=0.03t$, and $1.1\%$ and $0.9\%$ for $s_0=0.1t$, in each case at $\ph=0.10$, $p=2$. The local exponent differs from that of the full solution by at most $0.070$ ($V_A$) and $0.054$ ($V_B$), again at $\ph=0.10$, $s_0=0.01t$; for $p=1$ at $\ph=0.30$ the difference is at most $0.013$.


\section{Results for $\ph=0.20$, $p=2$, $d=(0.5,\,0.85,\,1)\pi$}\label{sec:dres}
We consider $\ph=0.20$, $p=2$, $\omega_0=0.2t$, for $V_A$ and $V_B$, at $T=0.04t$ and $0.08t$, with the rate $S_{\vk}=s_0+b_{\vk}T^2$, $b_{\vk}$ from (\ref{eq:bk}) for each $V$, $d$ and $r$, the coupling of (\ref{eq:gpeak}) for $V_A$ and of (\ref{eq:gB}) for $V_B$ with $\Pi_1(\vQ_1)$ at $\mu(T_b)$, $T_b=0.1t$, and $\mu(T)$ at each $T$, as in Section~\ref{sec:dres3}. The resulting $\Pi_1(\vQ_1)$ and static peak heights $\gpk$ are given in Table~\ref{tab:dcoup}. The vertex corrections are computed with the three local forms and with the full solution of (\ref{eq:vertex}), for all $d$, $r$ and $s_0$, on the energy and momentum grids of Section~\ref{sec:numeval}.

\begin{table}[!ht]
\centering\small
\caption{Coupling quantities at $\ph=0.20$ used in the calculations of this appendix (see the text above): $\Pi_1(\vQ_1)$ in units of $1/t^2$ at $T_b=0.1t$, and the static peak height $\gpk$, both fixed at $T_b$, for $c^2=1$ and $c^2=10^{-2}$: for $V_A$, $\gpk=g\sum_ja_j(\vQ_1)^{-1}$ with $a_1(\vQ_1)=c^2$ (at $d=\pi$, $\gpk=\geff/c^2$); for $V_B$, $\gpk=g/c^2=1/[\omega_0\Pi_1(\vQ_1)c^2]$ (\ref{eq:gB}), the same for every $r$. $\Pi_1$ does not depend on $c$.}
\label{tab:dcoup}
\begin{adjustbox}{max width=\linewidth}
\begin{tabular}{cc|cccccc|cccccc}
\toprule
 & & \multicolumn{6}{c|}{$\gpk$, $c^2=1$} & \multicolumn{6}{c}{$\gpk$, $c^2=10^{-2}$}\\
 & & \multicolumn{3}{c}{$V_A$} & \multicolumn{3}{c|}{$V_B$} & \multicolumn{3}{c}{$V_A$} & \multicolumn{3}{c}{$V_B$}\\
$d/\pi$ & $\Pi_1$ & $r=0.5$ & $1$ & $2$ & $r=0.5$ & $1$ & $2$ & $r=0.5$ & $1$ & $2$ & $r=0.5$ & $1$ & $2$\\
\midrule
0.5 & 0.364 & -- & 11.36 & 12.95 & 13.73 & 13.73 & 13.73 & -- & 1370 & 1372 & 1373 & 1373 & 1373\\
0.85 & 0.606 & 6.98 & 5.76 & 5.87 & 8.25 & 8.25 & 8.25 & 747 & 803 & 819 & 825 & 825 & 825\\
1 & 0.661 & 7.56 & 7.56 & 7.56 & 7.56 & 7.56 & 7.56 & 756 & 756 & 756 & 756 & 756 & 756\\
\bottomrule
\end{tabular}
\end{adjustbox}
\end{table}

Vertex corrections. We quote the vertex correction to the resistivity,
$\rho/\rho_{\rm bub}-1$, where $\rho_{\rm bub}$ is the resistivity of the
bubble, without vertex corrections, with the same rate; it is computed for
each local form and for the full solution. For $d\ge0.85\pi$ it is positive,
in the full solution up to $11\%$ ($V_A$) and $13\%$ ($V_B$) at $T=0.04t$
and $18\%$ and $21\%$ at $T=0.08t$; the only exceptions are $V_B$, $r=0.5$ at
$T=0.04t$, with $s_0=0.01t$, where it is $-1.0\%$ ($d=0.85\pi$) and $-1.5\%$
($d=\pi$), and with $s_0=0.03t$, $d=\pi$, where it vanishes to within
$0.01\%$. Without the one case in which $Y_1$ has a pole on the grid
($V_B$, $d=0.85\pi$, $r=2$, $s_0=0.01t$, $T=0.04t$), Solution 1 gives up to
$13\%$ for both $V$ at $T=0.04t$, and Solution 3 is the closest to the full
solution in 32 of 35 cases there at $T=0.04t$ and in 34 of 36 at $T=0.08t$,
within $0.021$ and $0.042$ in $\rho/\rho_{\rm bub}$, vs.\ $0.033$ and $0.036$
for Solution 1. At $d=\pi/2$ the AL terms outweigh the
exchange term in 13 of 15 cases at $T=0.04t$ and in all 15 at $T=0.08t$: in the
full solution the exchange term alone gives $+0.1\%$ to $+5.1\%$ at $T=0.04t$
and $-6.2\%$ to $+5.0\%$ at $T=0.08t$, and the AL part $-0.7\%$ to $-21\%$ and
$-1.8\%$ to $-22\%$. The vertex correction is negative, down to $-14\%$
($V_A$) and $-16\%$ ($V_B$) at $T=0.04t$ and $-24\%$ and $-27\%$ at $T=0.08t$,
largest for $s_0=0.01t$ and $r\ge1$; the only exceptions are $r=2$, $s_0=0.1t$
at $T=0.04t$, where it is $+0.03\%$ ($V_A$) and $+0.14\%$ ($V_B$). Solutions
2 and 3 are not quantitative there: they give $-5.2\%$ to $+5.6\%$ at $T=0.04t$,
i.e.\ neither the size nor, in several cases, the sign; they differ from the
full solution by up to $0.20$ in $\rho/\rho_{\rm bub}$ at $T=0.04t$ and $0.39$
at $T=0.08t$. Solution 1 has a pole of $Y_1$ in 10 of the 15 cases at
$T=0.04t$ and in 7 at $T=0.08t$; where it has none it is the closest to the full
solution in 3 of 5 and in all 8 cases.

The reason is that at $d=\pi/2$ the vertex correction is a difference of two
terms of opposite sign. At $r=1$, $s_0=0.01t$, $T=0.04t$, the full solution
gives $+5.0\%$ ($V_A$) and $+5.1\%$ ($V_B$) for the exchange term alone and
$-18.8\%$ and $-21.0\%$ for the AL terms, in total $-13.8\%$ and $-16.0\%$;
Solution 3 gives $+9.0\%$ and $+12.3\%$ for the exchange term and only
$-10.9\%$ and $-10.0\%$ for the AL terms. An error of a few per cent in either
term is then of the order of the net result. In addition, at $d=\pi/2$,
$\Gamma$ rotates away from $\vv$ near the hot spots (Section~\ref{sec:At}), a
non-local effect that the local forms represent only approximately. The
resistivity at $d=\pi/2$ must therefore be taken from the full solution.


\begin{thebibliography}{99}
\setlength{\itemsep}{-2pt}\setlength{\parsep}{0pt}
\bibitem{takagi} H. Takagi, B. Batlogg, H. L. Kao, J. Kwo, R. J. Cava,
  J. J. Krajewski and W. F. Peck, Jr., Phys. Rev. Lett. 69, 2975 (1992).
\bibitem{cooper} R. A. Cooper, Y. Wang, B. Vignolle, O. J. Lipscombe,
  S. M. Hayden, Y. Tanabe, T. Adachi, Y. Koike, M. Nohara, H. Takagi,
  C. Proust and N. E. Hussey, Science 323, 603 (2009).
\bibitem{kubo} Y. Kubo, Y. Shimakawa, T. Manako, and H. Igarashi,
  Phys. Rev. B 43, 7875 (1991).  
\bibitem{legros} A. Legros et al., Nat. Phys. 15, 142 (2019).
\bibitem{valla99} T. Valla, A. V. Fedorov, P. D. Johnson, B. O. Wells, S. L.
  Hulbert, Q. Li, G. D. Gu and N. Koshizuka, Science 285, 2110 (1999).
\bibitem{valla00} T. Valla, A. V. Fedorov, P. D. Johnson, Q. Li, G. D. Gu
  and N. Koshizuka, Phys. Rev. Lett. 85, 828 (2000).
\bibitem{yuso} Z. M. Yusof, B. O. Wells, T. Valla, A. V. Fedorov,
  P. D. Johnson, Q. Li, C. Kendziora, Sha Jian, and D. G. Hinks,
  Phys. Rev. Lett. 88, 167006 (2002).
\bibitem{kas97} G. Kastrinakis, e-print cond-mat/9703141 (1997).
\bibitem{kas00} G. Kastrinakis, Physica C 340, 119 (2000).
\bibitem{kas05} G. Kastrinakis, Phys. Rev. B 71, 014520 (2005).

\bibitem{gril1} G. Seibold, R. Arpaia, Y. Y. Peng, R. Fumagalli, L. Braicovich,
C. Di Castro, M. Grilli, G. C. Ghiringhelli, and S. Caprara,
Communications Physics 4, 7 (2021).

\bibitem{gril2} S. Caprara, C. Di Castro, G. Mirarchi, G. Seibold, and
M. Grilli, Communications Physics 5, 10 (2022).

\bibitem{gril3} M. Grilli, C. Di Castro, G. Mirarchi, G. Seibold, and
S. Caprara, Symmetry 15, 569 (2023).

\bibitem{feng} X. Ma, M. Zeng, H. Guo, and S. Feng,
Philosophical Magazine 105, 1022 (2025).

\bibitem{jiang} T. Mao and M. Jiang, Phys. Rev. B 109, 245102 (2024).

\bibitem{curr} B. Currie, D. T. S. Perkins, E. Kozik, J. J. Betouras, and
J. Schmalian, Phys. Rev. B 113, 115134 (2026).
\bibitem{pelz} M. Pelz, G. Kotliar, J. von Delft, and A. Gleis, arXiv:2605.15060 (2026).
\bibitem{gril4} S. Caprara, S. Bhattacharyya, C. Di Castro, G. Mirarchi,
G. Seibold, and M. Grilli, arXiv:2607.08476.
\bibitem{deve} X. Ma, E. Z. Zhang, and T. P. Devereaux, arXiv:2609.26971 (2026).
\bibitem{bk} G. Baym and L. P. Kadanoff, Phys. Rev. 124, 287 (1961);
  G. Baym, Phys. Rev. 127, 1391 (1962).
\bibitem{al} L. G. Aslamazov and A. I. Larkin, Sov. Phys. Solid State 10,
  875 (1968); Phys. Lett. 26A, 238 (1968).
\bibitem{pym} H. K. Pal, V. I. Yudson and D. L. Maslov, Lith. J. Phys. 52,
  142 (2012).
\bibitem{yy86} K. Yamada and K. Yosida, Prog. Theor. Phys. 76, 621 (1986).
\bibitem{eli} G. M. Eliashberg, Sov. Phys. JETP 14, 886 (1962).
\bibitem{kku} H. Kontani, K. Kanki and K. Ueda, Phys. Rev. B 59, 14723 (1999).
\bibitem{mv} H. Maebashi and C. M. Varma, Phys. Rev. B 112, 245156 (2025);
  arXiv:2207.11982v4 (the equation numbers quoted are those of this version).
\bibitem{cbe} A. V. Chubukov, J. J. Betouras and D. V. Efremov, Phys.
  Rev. Lett. 112, 037202 (2014).
\bibitem{kas18} G. Kastrinakis, J. Low Temp. Phys. 191, 123 (2018).

\bibitem{pav} E. Pavarini, I. Dasgupta, T. Saha-Dasgupta, O. Jepsen and
  O. K. Andersen, Phys. Rev. Lett. 87, 047003 (2001).
\bibitem{leeram} P. A. Lee and T. V. Ramakrishnan, Rev. Mod. Phys. 57, 287 (1985).
\bibitem{sca} D.J. Scalapino, Rev. Mod. Phys. 84, 1383 (2012).
\bibitem{acs} Ar. Abanov, A. V. Chubukov and J. Schmalian, Adv. Phys. 52,
  119 (2003).
\bibitem{hm} J. A. Hertz, Phys. Rev. B 14, 1165 (1976); A. J. Millis,
  Phys. Rev. B 48, 7183 (1993).
\bibitem{mah} G. D. Mahan, \emph{Many-Particle Physics}, 3rd ed.
  (Kluwer/Plenum, 2000), Ch.~8.
\bibitem{am} N. W. Ashcroft and N. D. Mermin, \emph{Solid State Physics}
  (Holt, Rinehart and Winston, New York, 1976), Appendix~C.
\bibitem{bm} G. Baym and N. D. Mermin, J. Math. Phys. 2, 232 (1961).
\bibitem{and65} D. G. Anderson, J. ACM 12, 547 (1965).
\end{thebibliography}
\end{document}